\documentclass[11pt]{article}

\usepackage[margin=1in]{geometry}
\usepackage{amsmath,amssymb,amsthm,mathtools}
\usepackage{thmtools}
\makeatletter
\@ifundefined{newcounteralias}{}{%
  \renewcommand\thmt@autorefsetup{%
    \@xa\def\csname\thmt@envname autorefname\@xa\endcsname\@xa{\thmt@thmname}%
  }%
}
\makeatother
\usepackage{booktabs,array,tabularx,microtype,needspace,placeins}
\usepackage[shortlabels]{enumitem}
\usepackage{xcolor}
\usepackage{graphicx}
\usepackage{tikz}
\usetikzlibrary{arrows.meta,positioning,shapes.geometric,fit,backgrounds,calc}
\usepackage{quantikz}
\usepackage{algorithm}
\usepackage{algpseudocode}

\definecolor{gslwblue}{RGB}{22,62,118}
\definecolor{gslwred}{RGB}{138,28,36}
\definecolor{boxbg}{RGB}{245,248,252}
\definecolor{boxborder}{RGB}{72,108,158}

\usepackage[
  colorlinks=true,
  linkcolor=gslwblue,
  citecolor=gslwred,
  urlcolor=gslwblue,
  hypertexnames=false
]{hyperref}
\hypersetup{
  pdftitle={Free-Reflection Quantum Signal Processing: Polynomial Completion and Noncommutative Fast-Forwarding},
  pdfsubject={Polynomial isometries, circuit synthesis, and ordered-product quantum algorithms},
  pdfkeywords={quantum signal processing, quantum algorithms, noncommutative polynomials, fast-forwarding}
}
\usepackage[capitalize,nameinlink,noabbrev]{cleveref}

\allowdisplaybreaks[1]
\setlist[enumerate,1]{label=(\roman*), leftmargin=2.2em, itemsep=0.45em, topsep=0.55em}
\setlist[itemize,1]{leftmargin=1.8em, itemsep=0.4em, topsep=0.5em}

\declaretheoremstyle[
  spaceabove=10pt, spacebelow=10pt,
  headfont=\normalfont\bfseries, bodyfont=\itshape,
  postheadspace=0.6em
]{tcsplain}
\declaretheoremstyle[
  spaceabove=10pt, spacebelow=10pt,
  headfont=\normalfont\bfseries, bodyfont=\normalfont,
  postheadspace=0.6em
]{tcsdef}
\declaretheoremstyle[
  spaceabove=8pt, spacebelow=8pt,
  headfont=\normalfont\itshape, bodyfont=\normalfont,
  postheadspace=0.6em
]{tcsrem}

\declaretheorem[name=Theorem, style=tcsplain, numberwithin=section]{theorem}
\declaretheorem[name=Lemma, style=tcsplain, sibling=theorem]{lemma}
\declaretheorem[name=Proposition, style=tcsplain, sibling=theorem]{proposition}
\declaretheorem[name=Observation, style=tcsplain, sibling=theorem]{observation}
\declaretheorem[name=Corollary, style=tcsplain, sibling=theorem]{corollary}
\declaretheorem[name=Definition, style=tcsdef, sibling=theorem]{definition}
\declaretheorem[name=Assumption, style=tcsdef, sibling=theorem]{assumption}
\declaretheorem[name=Remark, style=tcsrem, sibling=theorem]{remark}
\crefname{observation}{Observation}{Observations}
\Crefname{observation}{Observation}{Observations}
\crefname{assumption}{Assumption}{Assumptions}
\Crefname{assumption}{Assumption}{Assumptions}

\crefname{algorithm}{Algorithm}{Algorithms}

\renewcommand{\ket}[1]{\lvert #1\rangle}
\renewcommand{\bra}[1]{\langle #1\rvert}
\renewcommand{\braket}[2]{\langle #1 \vert #2 \rangle}
\newcommand{\ketbra}[2]{\lvert #1\rangle\!\langle #2\rvert}
\newcommand{\norm}[1]{\left\lVert #1\right\rVert}
\newcommand{\ip}[2]{\langle #1,#2\rangle}
\newcommand{\A}{\mathcal{A}}
\newcommand{\SELECT}{\mathrm{SELECT}}
\newcommand{\refnorm}{\mathrm{ref}}
\newcommand{\ctrnorm}{\mathrm{ctr}}
\newcommand{\Vout}{V_{\mathrm{out}}}
\DeclareMathOperator{\diag}{diag}
\DeclareMathOperator{\spanof}{span}
\DeclareMathOperator{\Tr}{Tr}
\DeclareMathOperator{\poly}{poly}

\DeclareRobustCommand{\znote}[1]{{\normalfont\color{blue}[ZJ: #1]}}
\title{Free-Reflection Quantum Signal Processing}
\author{Minbo Gao\thanks{
    Institute of Software, Chinese Academy of Sciences; University of Chinese Academy of Sciences.
    Email: \texttt{gmb17@tsinghua.org.cn}.
  }
  \and
  Zhengfeng Ji\thanks{
    Department of Computer Science, Tsinghua University.
    Email: \texttt{jizhengfeng@tsinghua.edu.cn}.
  }}
\date{}

\begin{document}
\maketitle
\thispagestyle{empty}

\begin{abstract}
  Quantum signal processing (QSP) reduces single-operator quantum algorithm
  design to univariate polynomial approximation, yet many quantum tasks require
  ordered transformations of noncommuting operators.
  To realize such ordered noncommutative transformations, we introduce
  \emph{free-reflection quantum signal processing (FQSP)}, which extends QSP to
  noncommutative polynomials in free Hermitian reflections under indexed oracle
  access.
  Specifically, every universally contractive degree-$d$ reflection polynomial
  admits a degree-preserving isometric completion.
  Every degree-$d$ polynomial isometry can then be synthesized in at most $2d$
  queries without enlarging its ancilla dimension, characterizing query
  complexity up to a factor of two.
  In the two-reflection case, FQSP recovers standard QSP and quantum singular
  value transformation (QSVT), providing a natural noncommutative generalization
  of both frameworks.
  While general completions can have exponential ancilla dimension, for ordered
  product polynomials we show that the universal reflection norm over arbitrary
  dimensions is already attained by traceless single-qubit reflections, yielding
  a $(K+2)\times(K+2)$ Hankel SDP and a completion using only $O(\log K)$
  ancilla qubits at minimum subnormalization.

  As applications, we obtain unified algorithms for ordered operator products
  and quantum dynamics.
  First, we establish \emph{noncommutative quantum fast-forwarding}, showing
  that any ordered product $P_K \cdots P_1$ of $K$ noncommuting projectors can
  be block-encoded with worst-case optimal query complexity
  $\Theta(\min\{K,\sqrt{K\log(1/\varepsilon)}\})$, polylogarithmic gate
  overhead, and $O(\log K)$ ancilla qubits.
  Beyond fast-forwarding, FQSP yields time-dependent Hamiltonian simulation with
  optimal query complexity, logarithmic gate overhead, and $O(1)$ extra ancilla
  qubits in the $\mathrm{HAM}\text{-}T$ model of~\cite{CGWZ26b}; shifted-access
  imaginary-time evolution with optimal square-root time scaling and
  polylogarithmic gate overhead; and deterministic, measurement-free
  time-dependent Lindbladian simulation with optimal query complexity.
\end{abstract}

\clearpage
\pagenumbering{roman}
\tableofcontents
\clearpage
\pagenumbering{arabic}

% ==============================================================================
\section{Introduction}\label{sec:intro}
% ==============================================================================

One of the most powerful ideas in quantum algorithm design is to turn the
polynomial method from a lower-bound technique into a constructive principle.
The polynomial method relates the query complexity of a quantum algorithm to the
degree of its associated polynomials, showing that $q$ oracle queries can only
produce amplitudes of degree at most $q$~\cite{BBC+01,dW08,She09}. Quantum
signal processing (QSP) and quantum singular value transformation (QSVT) provide
a constructive converse for single-operator transformations: bounded univariate
polynomials can be realized by quantum circuits with query complexity
proportional to their degree~\cite{LC17,LC19,GSLW19}. Together, these two
directions turn polynomial approximation into a general methodology for quantum
algorithm design.

The power of the QSP paradigm lies in how it decomposes an algorithmic task into three modular stages: given a target operator transformation $f(A)$, one first constructs a bounded low-degree polynomial approximation $p(A) \approx f(A)$, and then applies polynomial completion and circuit factorization to realize $p(A)$ using $O(\deg p)$ queries. In this framework, an operator $A$ is accessed through a \emph{block encoding} (a larger unitary matrix that contains $A$, up to a known normalization factor, as a selected submatrix), and the target polynomial $p(A)$ is realized as a selected block of a quantum circuit alternating oracle calls with single-qubit ancilla rotations. This abstraction underlies state-of-the-art algorithms for Hamiltonian simulation, linear system solving, spectral filtering, and single-operator quantum fast-forwarding~\cite{LC17,LC19,GSLW19,AS19}. Its defining virtue is conceptual: \emph{Once a bounded low-degree polynomial approximation is found, QSP handles its circuit realization automatically, letting the algorithm designer focus solely on polynomial approximation.}

Many fundamental quantum algorithms, however, require transformations of \emph{multiple} operators rather than a spectral function of a single operator. There is a basic algebraic gap between a univariate polynomial in one operator and a noncommutative polynomial in $N$ operators:
\[
  f(A) = \sum_{k=0}^{d} c_k A^k
  \qquad\text{versus}\qquad
  F(A_1,\ldots,A_N) = \sum_{w} c_w\, A_{w_1}\cdots A_{w_{|w|}}.
\]
In the single-operator case, powers of $A$ commute and the transformation acts independently on each eigenspace or singular value. In the multi-operator case, the operators need not share an eigenbasis and their ordering itself carries essential information: permuting the factors changes the target operator. \Cref{tab:noncomm-examples} illustrates three representative problems where noncommutativity is not a technical complication, but the defining structure of the target transformation.

\begin{table}[htbp]
\centering\small
\renewcommand{\arraystretch}{1.24}
\begin{tabularx}{0.88\textwidth}{@{}>{\raggedright\arraybackslash}p{0.37\textwidth}>{\raggedright\arraybackslash}X@{}}
\toprule
\textbf{Problem} & \textbf{Target noncommutative transformation} \\
\midrule
Sequential projections & Ordered product $P_K \cdots P_1$ of noncommuting orthogonal projectors \\
Time-dependent Hamiltonian dynamics & Time-ordered propagator $\mathcal{T} \exp\!\bigl(-i \int_0^T H(t)\,dt\bigr)$ \\
Open-system dynamics & Time-ordered Lindbladian channel $\mathcal{T} \exp\!\bigl(\int_0^T \mathcal{L}_t\,dt\bigr)$ \\
\bottomrule
\end{tabularx}
\caption{Representative quantum algorithmic tasks whose target transformations depend intrinsically on operator order.}
\label{tab:noncomm-examples}
\end{table}

Extending QSP's synthesis guarantees to multiple noncommuting operators has been a central challenge in multivariate QSP. Rossi and Chuang~\cite{RC22} initiated multivariable QSP in a single-qubit signal model, N\'emeth et al.~\cite{NKK+23} proved counterexamples to early conjectures and highlighted noncommutative product decomposition as a major open problem, Laneve and Wolf~\cite{LW25} analyzed polynomial-state decomposability, and recent transfer-function and Schur--Agler frameworks~\cite{Low26,SWY+26} established realization theories in complex-contraction models. Two structural barriers separate this setting from scalar univariate QSP: positivity certificates generally require sums of squares of growing rank rather than a single complementary square ($m = 2$), and fixed-ancilla circuit ans\"atze impose algebraic restrictions that can prevent factorization. Polynomial degree and completion dimension therefore become distinct resources, pointing to our central question:
\begin{quote}\itshape
Is there a natural noncommutative multivariate QSP framework that preserves the degree--query correspondence of QSP and turns noncommutative polynomial approximation into a general paradigm for quantum algorithm design?
\end{quote}

We answer this question in the affirmative by introducing \emph{free-reflection quantum signal processing (FQSP)}, extending the two-reflection structure of qubitization to $N$ free Hermitian reflections under indexed oracle access. Combining free-product Fej\'er--Riesz factorization~\cite{KLM25,JKLM26} with a new ancilla-preserving layer factorization, FQSP establishes a complete degree--query synthesis characterization while keeping ancilla dimension tractable for ordered operator products, yielding optimal noncommutative quantum fast-forwarding and unified algorithms for time-dependent Hamiltonian, imaginary-time, and Lindbladian dynamics.

% ------------------------------------------------------------------------------
\subsection{From QSP to Free-Reflection QSP}\label{sec:intro-qsp}
% ------------------------------------------------------------------------------

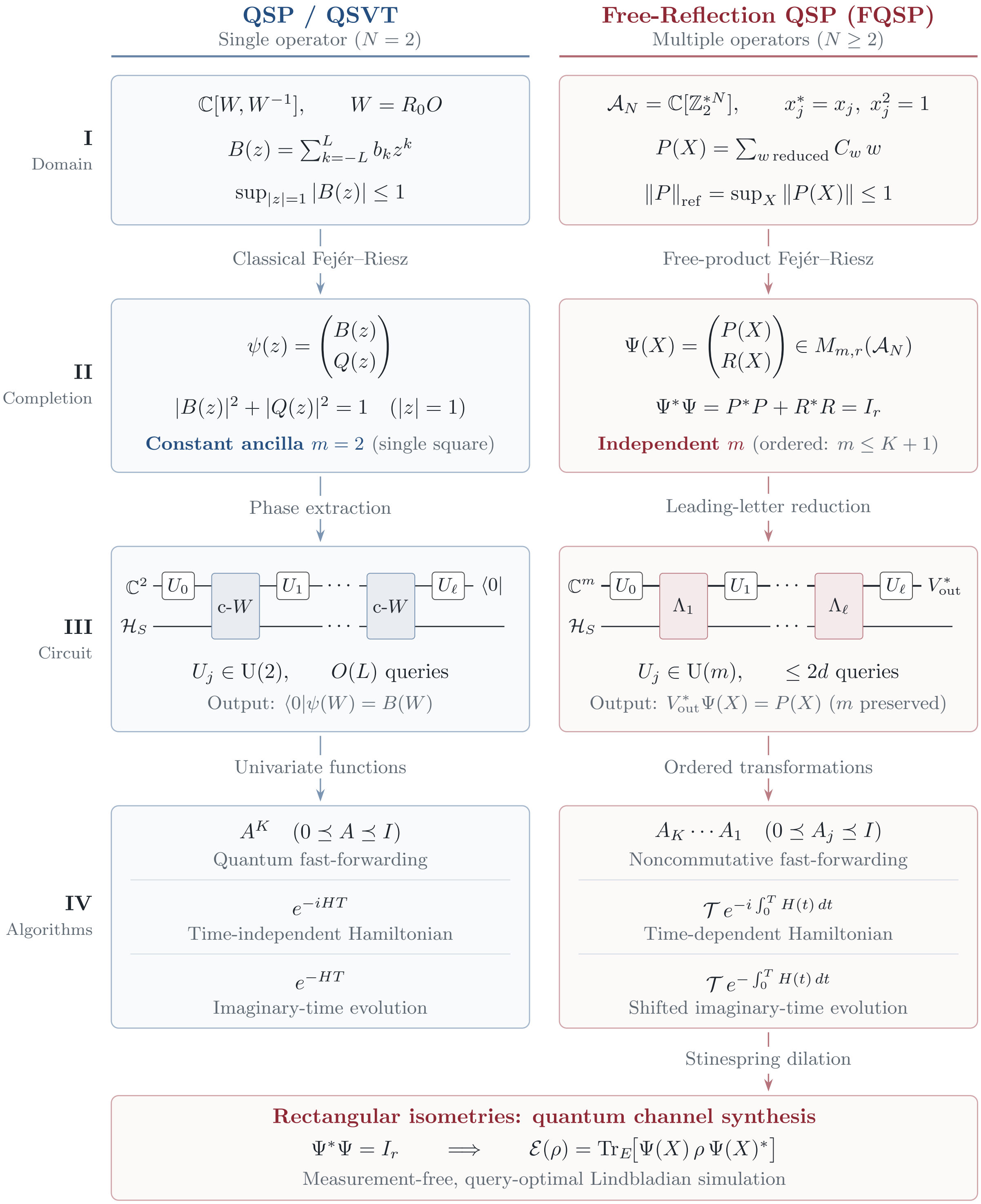
\begin{figure}[p]
  \centering
  \begingroup
  \definecolor{qspblue}{RGB}{36,78,128}
  \definecolor{fqspred}{RGB}{142,40,52}
  \definecolor{figink}{RGB}{30,36,43}
  \definecolor{figmuted}{RGB}{92,102,112}
  \definecolor{figrule}{RGB}{216,222,229}

  \resizebox{0.96\textwidth}{!}{%
  \begin{tikzpicture}[
    x=1cm,y=1cm,
    font=\small,
    text=figink,
    >={Stealth[length=2.1mm,width=1.45mm]},
    flow/.style={->,line width=.65pt},
    qcard/.style={rounded corners=3.5pt,line width=.55pt,draw=qspblue!42,fill=qspblue!3},
    fcard/.style={rounded corners=3.5pt,line width=.55pt,draw=fqspred!42,fill=fqspred!3},
    stagelbl/.style={align=right,anchor=east,inner sep=1pt},
    body/.style={align=center,inner sep=1pt,font=\small},
    note/.style={font=\footnotesize,text=figmuted,align=center,inner sep=1pt},
    pill/.style={font=\footnotesize,text=figmuted,fill=white,inner sep=2.4pt,align=center},
    wire/.style={draw=figink,line width=.55pt},
    proc/.style={draw=black!70,fill=white,rounded corners=1.5pt,
      minimum width=.54cm,minimum height=.46cm,inner sep=0pt,font=\footnotesize},
    signal/.style={rounded corners=1.5pt,minimum width=.80cm,
      minimum height=1.10cm,inner sep=0pt,font=\footnotesize,align=center},
    app/.style={align=center,inner sep=1pt,font=\small}
  ]

    % Horizontal geometry (generous card width 7.0cm)
    \def\LX{-3.75}
    \def\RX{3.75}
    \def\HW{3.50}
    \def\LBLX{-7.52}

    % Paired cards with borderless left stage labels
    \newcommand{\stagecards}[4]{%
      \node[stagelbl] at (\LBLX,{(#1+#2)/2})
        {\textbf{\small #3}\\[-1pt]{\scriptsize\color{figmuted}#4}};
      \path[qcard] ({\LX-\HW},#1) rectangle ({\LX+\HW},#2);
      \path[fcard] ({\RX-\HW},#1) rectangle ({\RX+\HW},#2);
    }

    % Centered vertical transition arrows with generous stem length
    \newcommand{\stagetrans}[4]{%
      \draw[flow,draw=qspblue!60] (\LX,#1) -- (\LX,#2)
        node[pill,pos=.47] {#3};
      \draw[flow,draw=fqspred!60] (\RX,#1) -- (\RX,#2)
        node[pill,pos=.47] {#4};
    }

    % COLUMN LABELS
    \node[font=\normalsize\bfseries,text=qspblue] at (\LX,-0.10) {QSP / QSVT};
    \node[note] at (\LX,-0.50) {Single operator ($N = 2$)};
    \draw[qspblue!70,line width=1.0pt] ({\LX-\HW},-0.76) -- ({\LX+\HW},-0.76);

    \node[font=\normalsize\bfseries,text=fqspred] at (\RX,-0.10) {Free-Reflection QSP (FQSP)};
    \node[note] at (\RX,-0.50) {Multiple operators ($N \ge 2$)};
    \draw[fqspred!70,line width=1.0pt] ({\RX-\HW},-0.76) -- ({\RX+\HW},-0.76);

    % STAGE I: DOMAIN & APPROXIMATION (3 crisp, spacious lines)
    \stagecards{-1.08}{-3.58}{I}{Domain}

    \node[body] at (\LX,-1.58) {$\mathbb{C}[W, W^{-1}],\qquad W = R_0 O$};
    \node[body] at (\LX,-2.32) {$B(z) = \sum_{k=-L}^{L} b_k z^k$};
    \node[body] at (\LX,-3.08) {$\sup_{|z|=1}|B(z)| \le 1$};

    \node[body] at (\RX,-1.58) {$\mathcal{A}_N = \mathbb{C}[\mathbb{Z}_2^{*N}],\qquad x_j^* = x_j,\; x_j^2 = 1$};
    \node[body] at (\RX,-2.32) {$P(X) = \sum_{w\,\text{reduced}} C_w\, w$};
    \node[body] at (\RX,-3.08) {$\norm{P}_{\refnorm} = \sup_{X}\norm{P(X)} \le 1$};

    \stagetrans{-3.65}{-4.75}{Classical Fej\'er--Riesz}{Free-product Fej\'er--Riesz}

    % STAGE II: COMPLETION (3 airy lines, zero bracket crowding)
    \stagecards{-4.82}{-7.72}{II}{Completion}

    \node[body] at (\LX,-5.62) {$\displaystyle \psi(z) = \begin{pmatrix} B(z) \\[2pt] Q(z) \end{pmatrix}$};
    \node[body] at (\LX,-6.64) {$|B(z)|^2 + |Q(z)|^2 = 1 \quad (|z| = 1)$};
    \node[body,font=\footnotesize\bfseries,text=qspblue] at (\LX,-7.26)
      {Constant ancilla $m = 2$ \textnormal{\color{figmuted}(single square)}};

    \node[body] at (\RX,-5.62) {$\displaystyle \Psi(X) = \begin{pmatrix} P(X) \\[2pt] R(X) \end{pmatrix} \in M_{m,r}(\mathcal{A}_N)$};
    \node[body] at (\RX,-6.64) {$\Psi^*\Psi = P^*P + R^*R = I_r$};
    \node[body,font=\footnotesize\bfseries,text=fqspred] at (\RX,-7.26)
      {Independent $m$ \textnormal{\color{figmuted}(ordered: $m \le K+1$)}};

    \stagetrans{-7.79}{-8.89}{Phase extraction}{Leading-letter reduction}

    % STAGE III: CIRCUIT FACTORIZATION (spacious wire gaps, 2 concise lines)
    \stagecards{-8.96}{-12.06}{III}{Circuit}

    \begin{scope}[shift={(\LX,-9.95)}]
      \node[font=\footnotesize,anchor=east,inner sep=1pt] at (-2.84,.33) {$\mathbb{C}^2$};
      \node[font=\footnotesize,anchor=east,inner sep=1pt] at (-2.84,-.35) {$\mathcal{H}_S$};
      \draw[wire] (-2.80,.33) -- (2.56,.33);
      \draw[wire] (-2.80,-.35) -- (3.08,-.35);
      \node[proc] at (-2.38,.33) {$U_0$};
      \node[signal,draw=qspblue!60,fill=qspblue!10] at (-1.42,-.01) {$\mathrm{c}\text{-}W$};
      \node[proc] at (-.46,.33) {$U_1$};
      \node[fill=qspblue!3,inner sep=2pt] at (.34,.33) {$\cdots$};
      \node[fill=qspblue!3,inner sep=2pt] at (.34,-.35) {$\cdots$};
      \node[signal,draw=qspblue!60,fill=qspblue!10] at (1.18,-.01) {$\mathrm{c}\text{-}W$};
      \node[proc] at (2.14,.33) {$U_\ell$};
      \node[font=\footnotesize,anchor=west,inner sep=1pt] at (2.64,.33) {$\bra{0}$};
    \end{scope}
    \node[body] at (\LX,-11.08) {$U_j \in \mathrm{U}(2)$,\qquad $O(L)$ queries};
    \node[note] at (\LX,-11.60) {Output: $\bra{0}\psi(W) = B(W)$};

    \begin{scope}[shift={(\RX,-9.95)}]
      \node[font=\footnotesize,anchor=east,inner sep=1pt] at (-2.84,.33) {$\mathbb{C}^m$};
      \node[font=\footnotesize,anchor=east,inner sep=1pt] at (-2.84,-.35) {$\mathcal{H}_S$};
      \draw[wire,line width=.85pt] (-2.80,.33) -- (2.56,.33);
      \draw[wire] (-2.80,-.35) -- (3.08,-.35);
      \node[proc] at (-2.38,.33) {$U_0$};
      \node[signal,draw=fqspred!60,fill=fqspred!10] at (-1.42,-.01) {$\Lambda_1$};
      \node[proc] at (-.46,.33) {$U_1$};
      \node[fill=fqspred!3,inner sep=2pt] at (.34,.33) {$\cdots$};
      \node[fill=fqspred!3,inner sep=2pt] at (.34,-.35) {$\cdots$};
      \node[signal,draw=fqspred!60,fill=fqspred!10] at (1.18,-.01) {$\Lambda_\ell$};
      \node[proc] at (2.14,.33) {$U_\ell$};
      \node[font=\footnotesize,anchor=west,inner sep=1pt] at (2.62,.33) {$\Vout^*$};
    \end{scope}
    \node[body] at (\RX,-11.08) {$U_j \in \mathrm{U}(m)$,\qquad $\le 2d$ queries};
    \node[note] at (\RX,-11.60) {Output: $\Vout^*\Psi(X) = P(X)$ ($m$ preserved)};

    \stagetrans{-12.13}{-13.23}{Univariate functions}{Ordered transformations}

    % STAGE IV: ALGORITHMIC APPLICATIONS (compact exponential notation, roomy rows)
    \stagecards{-13.30}{-17.02}{IV}{Algorithms}
    \foreach \xx in {\LX,\RX}{%
      \draw[figrule,line width=.45pt] ({\xx-\HW+0.32},-14.54) -- ({\xx+\HW-0.32},-14.54);
      \draw[figrule,line width=.45pt] ({\xx-\HW+0.32},-15.78) -- ({\xx+\HW-0.32},-15.78);
    }

    \node[app] at (\LX,-13.74) {$A^K \quad (0 \preceq A \preceq I)$};
    \node[note] at (\LX,-14.22) {Quantum fast-forwarding};
    \node[app] at (\RX,-13.74) {$A_K \cdots A_1 \quad (0 \preceq A_j \preceq I)$};
    \node[note] at (\RX,-14.22) {Noncommutative fast-forwarding};

    \node[app] at (\LX,-14.98) {$e^{-i H T}$};
    \node[note] at (\LX,-15.46) {Time-independent Hamiltonian};
    \node[app] at (\RX,-14.98) {$\mathcal{T}\, e^{-i \int_0^T H(t)\,dt}$};
    \node[note] at (\RX,-15.46) {Time-dependent Hamiltonian};

    \node[app] at (\LX,-16.22) {$e^{-H T}$};
    \node[note] at (\LX,-16.70) {Imaginary-time evolution};
    \node[app] at (\RX,-16.22) {$\mathcal{T}\, e^{-\int_0^T H(t)\,dt}$};
    \node[note] at (\RX,-16.70) {Shifted imaginary-time evolution};

    % CHANNEL SYNTHESIS BRANCH
    \draw[flow,draw=fqspred!65] (\RX,-17.09) -- (\RX,-18.08)
      node[pill,pos=.47] {Stinespring dilation};

    \path[fcard] ({\LX-\HW},-18.15) rectangle ({\RX+\HW},-19.90);
    \node[font=\small\bfseries,text=fqspred] at (0,-18.52)
      {Rectangular isometries: quantum channel synthesis};
    \node[body] at (0,-19.06)
      {$\Psi^*\Psi = I_r \qquad\Longrightarrow\qquad \mathcal{E}(\rho) = \Tr_E\!\bigl[\Psi(X)\,\rho\,\Psi(X)^*\bigr]$};
    \node[note] at (0,-19.56) {Measurement-free, query-optimal Lindbladian simulation};
  \end{tikzpicture}%
  }
  \endgroup
  \caption{Comparison of single-operator QSP/QSVT ($N=2$, where $W = R_0 O$ generates the even subalgebra of $\mathcal{A}_2$ and $\mathrm{c}\text{-}W$ denotes controlled-$W$; \cref{prop:two-reflections,thm:qsp-reduction,cor:qsvt-reduction}) and free-reflection QSP ($N \ge 2$; \cref{thm:factor,cor:norm,thm:hankel}). Here $L$ is the maximum Laurent degree and $d$ is the reduced reflection degree; circuits omit input/output embeddings, phase conventions, and oracle workspace.}
  \label{fig:qsp-vs-fqsp}
\end{figure}

To formulate noncommutative polynomial synthesis in a model that captures both single-variable QSP and multi-operator quantum algorithms, we consider an $N$-tuple of Hermitian reflections $X = (X_1,\ldots,X_N)$ acting on a system Hilbert space $\mathcal{H}_S$. Each reflection satisfies $X_j^* = X_j$\footnote{Following $*$-algebra conventions, we write $A^*$ for the Hermitian adjoint (conjugate transpose) of an operator or matrix $A$.} and $X_j^2 = I$, with no algebraic relation assumed between distinct reflections, and the algorithm accesses them through the standard indexed oracle
\[
  \SELECT(X) = \sum_{j=1}^{N} \ketbra{j}{j} \otimes X_j.
\]
We call a unitary \emph{index-preserving} if it is block diagonal in the
computational basis of the index register, as $\SELECT(X)$ is here.

\emph{Why reflections?} Although Hermitian reflections satisfy the restrictive algebraic relation $X_j^2 = I$, this constraint applies to the oracle interface rather than to the encoded operators themselves. Orthogonal projectors correspond bijectively to reflections via $P_j = (I + X_j)/2$. More generally, any unitary block encoding $U$ of a Hermitian operator lifts to a reflection via the standard Hermitian dilation
\[
  R_U = \begin{pmatrix} 0 & U \\ U^* & 0 \end{pmatrix},
  \qquad
  R_U^* = R_U,
  \quad
  R_U^2 = I.
\]
Compressing the extra qubit onto $\ket{+}$ recovers $(U + U^*)/2$, preserving the encoded Hermitian operator, its subnormalization, and its block-encoding accuracy, at the cost of one additional ancilla qubit and one controlled call each to $U$ and $U^*$; moreover, the lifting preserves the index register whenever the input oracle is index-preserving (\cref{lem:reflection-lifting}). General projected-unitary encodings can likewise be incorporated with constant query overhead (\cref{prop:free-lifting}). Thus, under controlled indexed access, the reflection model provides a structured algebraic interface for general block-encoded operators without sacrificing asymptotic query efficiency.

Because each generator satisfies $X_j^2 = I$ and distinct generators need not commute, formal polynomials in $X_1,\ldots,X_N$ live in the free-product $*$-algebra
\[
  \A_N = \mathbb{C}\bigl[\underbrace{\mathbb{Z}_2 * \cdots * \mathbb{Z}_2}_{N\text{ factors}}\bigr].
\]
Its basis consists of \emph{reduced words} in the letters $x_1,\ldots,x_N$ (finite strings with no adjacent equal letters), which record chronological operator order while enforcing $x_j^2 = 1$. The \emph{reduced degree} $\deg P$ of a matrix polynomial $P \in M_{s,r}(\A_N)$ is the maximum length of a reduced word appearing with nonzero coefficient. Any $q$-query circuit using $\SELECT(X)$ produces a block of reduced degree at most $q$ (\cref{lem:querydegree}). In the reverse direction, we ask when a target polynomial $P$ can be embedded as a selected block $\Vout^* \Psi = P/\lambda$ of a \emph{formal polynomial isometry} $\Psi \in M_{m,r}(\A_N)$ (a rectangular matrix polynomial satisfying $\Psi^*\Psi = I_r$ identically in $\A_N$), where $\Vout : \mathbb{C}^s \to \mathbb{C}^m$ is a known isometry, $\lambda > 0$ is the subnormalization, and $m$ is the ancilla dimension. A necessary condition for any completion at subnormalization $\lambda$ is $\norm{P}_{\refnorm} \le \lambda$, where $\norm{P}_{\refnorm} \coloneqq \sup_X \norm{P(X)}$ is the \emph{universal reflection norm} over all finite-dimensional reflection tuples. Surprisingly, we found this necessary condition is also sufficient.

\paragraph{A free-reflection perspective on QSP.}
Specializing this free-reflection algebra $\A_N$ to $N = 2$ provides an algebraic explanation of why the signal transformation in qubitization is univariate even though its two underlying reflections do not commute, and clarifies what changes once $N \ge 3$. For two reflections ($N = 2$, say $R_0$ and $O$), every reduced word alternates between $R_0$ and $O$, so all even-length words are powers of the single walk operator $W = R_0 O$:
\[
  \A_2 = \mathbb{C}[\mathbb{Z}_2 * \mathbb{Z}_2] = \mathbb{C}[W, W^{-1}] \oplus R_0\,\mathbb{C}[W, W^{-1}].
\]
The univariate Laurent structure of QSP therefore emerges from the commutativity of the even subalgebra, even when $R_0$ and $O$ do not commute. Conjugation by $R_0$ induces the inversion symmetry $R_0 W R_0 = W^{-1}$. When $O$ block-encodes $H/\alpha$ and $R_0 = 2\Pi - I$ reflects about $\Pi = \ketbra{0^a}{0^a}\otimes I$, the symmetrized walk $S \coloneqq (W + W^{-1})/2$ satisfies $[S, \Pi] = 0$ and $\Pi S \Pi = \Pi O \Pi = H/\alpha$. Multiplying by $2S = W + W^{-1}$ gives the recurrence $2S\, C_k = C_{k+1} + C_{k-1}$ for the inversion-invariant Laurent basis $C_k \coloneqq (W^k + W^{-k})/2$, so $C_k = T_k(S)$ and Chebyshev polynomials provide the natural symmetric basis of the invariant subalgebra~\cite{Haa19,MRTC21,BS25}.
This invariant subalgebra is the center of $\A_2$, and the compression
$\Pi\A_2\Pi$ is a commutative polynomial algebra.
\[
  Z(\A_2) = \mathbb{C}[W, W^{-1}]^{\mathbb{Z}_2} = \mathbb{C}[S],
  \qquad
  \Pi \A_2 \Pi = \mathbb{C}[S]\Pi,
  \qquad
  \Pi W^k \Pi = \Pi\, T_k(S)\, \Pi = T_k(H/\alpha).
\]

Two separate facts underlie this Laurent reduction.
In finite dimension, the representation theory of two reflections
(Jordan's lemma and two-projection operator algebra~\cite{Hal69,RS89})
yields physical invariant subspaces of dimension at most two.
Classical Fej\'er--Riesz factorization guarantees a two-component completion
($m\le2$) for bounded scalar Laurent targets~\cite{Haa19,BS25}.
Likewise, the definite-parity restrictions of standard QSP reflect a
homogeneous signal-sequence symmetry (already relaxed in generalized
single-variable QSP~\cite{MW24}), while QSVT's even/odd singular-vector
sectors reflect the $\mathbb{Z}_2$-grading of Hermitian dilation.
\Cref{prop:two-reflections,thm:qsp-reduction,cor:qsvt-reduction} make this
Laurent reduction and its block-encoding applications explicit.

For scalar targets in the even subalgebra, the case $N=2$ combines a
Chebyshev description after compression with an $m\le2$ completion.
The full algebra $\A_2$ already contains targets requiring $m>2$
(\cref{prop:two-reflection-ancilla}), so the target subalgebra matters as
well as the number of reflections.
Positivity, completion, and degree-reducing factorization extend to
arbitrary tuples of free reflections.
For $N\ge3$, the even subalgebra is a noncommutative free-group algebra
(\cref{rem:two-vs-three}), and no single walk operator parameterizes its
reduced words or yields a universal two-dimensional invariant-subspace
decomposition.
Nevertheless, for the structured family of ordered product polynomials
studied below, the worst-case operator norm over arbitrary finite-dimensional
reflection tuples is still attained on a single qubit (\cref{thm:hankel}).
A nonnegative remainder $\lambda^2 I_r-P^*P$ generally requires a
\emph{sum of squares} $R^*R=\sum_{j=1}^{\ell}r_j^*r_j$
(\cref{rem:single-vs-sos}).
Consequently, extending the QSP paradigm to multiple noncommuting
reflections splits circuit synthesis into three distinct algorithmic
levers (plus classical preprocessing):
\begin{enumerate}
  \item \emph{Query complexity from approximation degree.} FQSP preserves the linear degree--query correspondence, synthesizing any degree-$d$ formal polynomial isometry with at most $2d$ queries to $\SELECT(X)$.
  \item \emph{Ancilla space from completion dimension.} The number of complementary rows in $R^*R = \lambda^2 I_r - P^*P$ determines the formal ancilla dimension $m$ ($\lceil\log_2 m\rceil$ QSP ancilla qubits, plus $1$ phase ancilla and any address/temporary workspace). Unlike in QSP, low degree alone does not guarantee small $m$.
  \item \emph{Gate complexity from structured factorization.} Each FQSP layer alternates an oracle layer with a known $m$-dimensional ancilla unitary $U_j \in \mathrm{U}(m)$. Achieving low gate complexity requires polynomial completions whose ancilla unitaries admit structured decompositions rather than dense matrix synthesis.
\end{enumerate}
Throughout the paper we keep these four resources (queries/degree $d$, formal
ancilla dimension $m$, physical ancilla qubits, and elementary gates plus
classical preprocessing) explicitly separated (\cref{sec:prelim-oracle}).
\Cref{fig:qsp-vs-fqsp} summarizes the structural transition from QSP/QSVT
to FQSP\@.

% ------------------------------------------------------------------------------
\subsection{Main Results}\label{sec:intro-results}
% ------------------------------------------------------------------------------

We organize the algebraic and synthesis theory of FQSP around three questions: which noncommutative reflection polynomials can be block-encoded, how to factor them without enlarging the ancilla space, and when low-ancilla completions exist.

\paragraph{Universal completion and query characterization.}
In single-variable QSP, boundedness on the unit circle ($\sup_{|z|=1}|B(z)| \le 1$) is both necessary and sufficient for implementing $B$ in $O(\deg B)$ queries. Our first result shows that the same equivalence holds for arbitrary noncommutative reflection polynomials, once scalar boundedness is replaced by the \emph{universal reflection norm} $\norm{P}_{\refnorm} \coloneqq \sup_X \norm{P(X)}$, taken over all finite-dimensional reflection tuples $X = (X_1,\ldots,X_N)$.

\begin{theorem}[Noncommutative polynomial synthesis; informal, \cref{thm:factor,cor:norm}]\label{thm:intro-factor}
For any matrix-valued reflection polynomial $P \in M_{s,r}(\A_N)$ of reduced degree at most $d$, the following three statements are equivalent:
\begin{enumerate}
  \item \emph{Universal contractivity.} $\norm{P}_{\refnorm} \le 1$.
  \item \emph{Isometric completion.} For some $\ell \ge 0$, there exists a
    reflection polynomial $R \in M_{\ell,r}(\A_N)$ of degree at most $d$
    such that
    \begin{equation*}
      P^*P + R^*R = I_r.
    \end{equation*}
  \item \emph{Circuit implementation.} There is a quantum circuit making at most $2d$ queries to $\SELECT(X)$ (with all other gates independent of $X$ and acting only on ancilla registers) that implements $P(X)$ as a $(1,a,0)$-block encoding for every reflection tuple $X$, for some $a \ge 0$.
\end{enumerate}
For any nonzero $P$, the minimal subnormalization for a degree-$d$ completion is $\norm{P}_{\refnorm}$.
\end{theorem}

The implication (i)~$\Rightarrow$~(ii) follows from the free-product Fej\'er--Riesz factorization theorem of Jindal, Klep, Levenson, and McCullough~\cite{JKLM26} (see \cref{thm:FR,cor:norm}); our contribution is the ancilla-preserving circuit factorization (ii)~$\Rightarrow$~(iii) (\cref{thm:factor}) together with the algorithmic synthesis framework built from combining both steps.
Finally, (iii) implies (i) since every block of a unitary is contractive.

Paired with the query-degree bound (\cref{lem:querydegree}), \cref{thm:intro-factor} characterizes query complexity in terms of contractive noncommutative polynomial approximation. For a target operator transformation $F(X)$ on finite-dimensional reflection tuples, let
\[
  \deg_\varepsilon^{\refnorm}(F)
  \coloneqq
  \min\left\{
    \deg P :
    \norm{P}_{\refnorm} \le 1,\;
    \sup_{X}\norm{P(X) - F(X)} \le \varepsilon
  \right\}
\]
denote its \emph{contractive reflection-approximation degree}, and let $\mathsf{Q}_\varepsilon(F)$ denote the minimum number of queries to $\SELECT(X)$ (or its controlled version) required by a quantum circuit whose non-oracle gates are independent of $X$ and act only on ancilla registers to implement a $(1,a,\varepsilon)$-block encoding of $F(X)$ (with unrestricted $a$ and gate count).

\begin{corollary}[Query characterization of noncommutative approximation; informal, \cref{lem:querydegree,thm:factor,cor:norm}]\label{cor:intro-query}
For every target transformation $F$ and error $\varepsilon > 0$,
\[
  \deg_\varepsilon^{\refnorm}(F)
  \le \mathsf{Q}_\varepsilon(F)
  \le 2\,\deg_\varepsilon^{\refnorm}(F).
\]
\end{corollary}

Thus, up to a factor of two in queries, designing a block-encoding algorithm with ancilla-only non-oracle gates reduces to constructing a universally contractive low-degree polynomial in $\A_N$.

\paragraph{Ancilla-preserving factorization and the role of ancilla dimension.}
In single-variable QSP, classical Fej\'er--Riesz always completes a bounded polynomial with a single complementary polynomial ($m = 2$), so query complexity and ancilla space never separate. For $N \ge 3$ reflections, by contrast, universal sum-of-squares completion (\cref{cor:norm}) can produce an ancilla dimension $m$ that grows exponentially with the degree $d$. To decouple circuit synthesis from the cost of completion, we prove in \cref{thm:factor} that any formal polynomial isometry $\Psi \in M_{m,r}(\A_N)$ ($\Psi^*\Psi = I_r$) of degree at most $d$ factors as
\[
  \Psi = U_\ell \Lambda_\ell \cdots U_1 \Lambda_1 U_0 J_{m,r} \quad (\ell \le d),
  \qquad
  \Lambda_j(X) = \sum_{c=1}^{m} \ketbra{c}{c} \otimes e^{i\theta_{j,c} X_{\sigma_j(c)}},
\]
where $J_{m,r} = \binom{I_r}{0}$ and $U_0,\ldots,U_\ell \in \mathrm{U}(m)$ are known ancilla unitaries independent of $X$. Just as Laurent QSP uses orthogonality of extreme Fourier coefficients ($v_0^* v_d = 0$) to extract one direction in $\mathbb{C}^2$, FQSP uses the formal identity $\Psi^*\Psi = I_r$ to extract mutually orthogonal leading-letter subspaces in $\mathbb{C}^m$ and lower the degree by one without enlarging $m$ (\cref{prop:leading-coupling,core:degree-reduction}). Each layer uses two queries to $\SELECT(X)$, and the physical circuit requires $\lceil\log_2 m\rceil$ QSP ancilla qubits plus $1$ phase ancilla and $\lceil\log_2 N\rceil$ address qubits that return to zero after every layer. Any excess degree in a completion can also be trimmed without enlarging $m$ or altering the selected block (\cref{obs:completion-degree}).

Unlike in univariate QSP, polynomial degree and ancilla dimension therefore become independent complexity parameters. Even at degree $1$, the average of $N$ free reflections $P = \frac{1}{N}\sum_{j=1}^{N} X_j$ (which has $\norm{P}_{\refnorm} = 1$) requires ancilla dimension $m_{\min} = N$: leading-letter orthogonality forces $m \ge N$ mutually orthogonal subspaces in $\mathbb{C}^m$, while $\Psi = \frac{1}{\sqrt{N}}(X_1,\ldots,X_N)^T$ achieves $m = N$. At higher degree, general ordered multiaffine polynomials of degree $2r$ in $2n$ reflections can require exponential ancilla dimension $m \ge \binom{n}{r}$ (\cref{prop:width}).

\paragraph{Single-qubit norm characterization and low-ancilla completion for ordered operator products.}
The exponential worst-case ancilla dimension above raises a basic algorithmic question: \emph{if general noncommutative polynomials require exponentially large completions, when can FQSP still run in logarithmic ancilla space?}

Fortunately, the ordered operator products arising in quantum algorithms, such as ordered rotations $\prod_{j=K}^1 e^{-i\theta_j X_j}$ and ordered positive or projector products $\prod_{j=K}^1 (P_j + z Q_j)$, are far more structured than arbitrary free polynomials. Their polynomial approximants belong to the family of \emph{ordered product polynomials} $P = \sum_{k=0}^d b_k Q_k(X)$, generated by
\[
  Q(t,X) = \prod_{j=K}^{1}(I - i t w_j X_j) = \sum_{k=0}^{K} t^k Q_k(X)
  \qquad (w_1,\ldots,w_K > 0),
\]
where each component $Q_k(X)$ sums all descending length-$k$ products weighted by $w_{j_k}\cdots w_{j_1}$.
Here we write $K$ instead of $N$ to emphasize the length of the ordered product.
Although three or more free reflections admit no universal two-dimensional invariant-subspace decomposition, our next theorem gives a single-qubit norm characterization for ordered product polynomials.
Traceless single-qubit reflections attain the worst-case operator norm over all finite-dimensional reflection tuples. This characterization reduces norm evaluation to a $(K+2)\times(K+2)$
Hankel SDP and yields a completion at minimum subnormalization with ancilla
dimension $m \le K+1$, or $O(\log K)$ ancilla qubits.
The linear bound on $m$ is essentially tight.

\begin{theorem}[Single-qubit norm characterization and low-ancilla completion; informal, \cref{thm:hankel,prop:width}]\label{thm:intro-hankel}
Let $K \ge 1$ and $P = \sum_{k=0}^d b_k Q_k \ne 0$ ($0 \le d \le K$) over $K$ distinct free reflections.
\begin{enumerate}
  \item \emph{Single-qubit norm characterization.} For any finite-dimensional
    reflection tuple $X$ and unit vectors $\phi,\psi$, traceless $2\times 2$
    reflections can reproduce the matrix element $\ip{\phi}{Q(t,X)\psi}$
    identically in $t$. In particular,
    \begin{equation*}
      \norm{P}_{\refnorm} = \max_{\widetilde X} \norm{P(\widetilde X)},
    \end{equation*}
    where the maximum ranges over all $K$-tuples $\widetilde X$ of
    traceless $2\times 2$ reflections.
  \item \emph{Exact Hankel SDP.} Both $\norm{P}_{\refnorm}$ and an optimal completion are obtained from a Hankel semidefinite program of size $(K+2)\times(K+2)$.
  \item \emph{Logarithmic-space completion.} $P/\norm{P}_{\refnorm}$ (and $P$ itself whenever $\norm{P}_{\refnorm} \le 1$) has a degree-$d$ isometric completion with ancilla dimension $m \le K + 1$ (i.e., $\lceil\log_2(K+1)\rceil$ QSP ancilla qubits).
  \item \emph{Matching lower bound.} Whenever $1 \le d \le K$ and $b_d \ne 0$, every degree-$d$ isometric completion of a nonzero scalar multiple of $P$ has ancilla dimension $m \ge K - d + 1$.
\end{enumerate}
\end{theorem}

Full statements and proofs appear in \cref{thm:hankel,prop:width}. Contrasting the three regimes clarifies the landscape of noncommutative completion: single-variable QSP always has constant $m = 2$, general ordered multiaffine polynomials can require exponential $m \ge \binom{n}{r}$, and ordered product polynomials sit at the tight intermediate regime $m = \Theta(K)$ whenever $d = o(K)$. Any formal completion over distinct free generators remains valid with the same subnormalization when generators are later identified with repeated physical reflections. For arbitrary unequal rotation angles, \cref{sec:hard} also gives an explicit, SDP-free single-remainder completion (\cref{thm:defect,cor:hardmixed}), and \cref{sec:normseparation} shows that imposing the reflection relation $x_j^2 = 1$ yields polynomial and exponential norm savings over unconstrained complex contractions (\cref{prop:normsep,prop:expnormsep,rem:ctr-extension}).

% ------------------------------------------------------------------------------
\subsection{Algorithmic Applications}\label{sec:intro-apps}
% ------------------------------------------------------------------------------

To demonstrate that FQSP translates noncommutative polynomial approximation into concrete quantum speedups, we establish noncommutative quantum fast-forwarding as our flagship algorithmic result and then instantiate the framework on three canonical problems in quantum dynamics: time-dependent Hamiltonian simulation, imaginary-time evolution, and Lindbladian simulation.

\paragraph{Noncommutative quantum fast-forwarding.}
Single-operator quantum fast-forwarding approximates $P^K$ for a single Hermitian or reversible contraction $P$ in $O(\sqrt{K\log(1/\varepsilon)})$ queries using Chebyshev polynomials~\cite{AS19,GTC21}. We extend this speedup to an arbitrary ordered product of $K$ \emph{noncommuting} orthogonal projectors $P_1,\ldots,P_K$ or equal-strength positive contractions $I - \eta Q_j$ ($Q_j = I - P_j$, $X_j = 2P_j - I = I - 2Q_j$), with no commutativity, normality, or smoothness assumptions.

\begin{theorem}[Noncommutative quantum fast-forwarding; informal, \cref{thm:equalpositive,thm:projectors,thm:positivegates}]\label{thm:intro-positive}
Let $0 < \varepsilon \le 1/3$, and let $P_1,\ldots,P_K$ be arbitrary orthogonal projectors with $Q_j = I - P_j$, accessed via controlled indexed reflections $X_j = 2P_j - I$.
\begin{enumerate}
  \item There is a quantum algorithm that implements a $(1, \lceil\log_2 K\rceil + O(1), \varepsilon)$-block encoding of the ordered projector product $P_K \cdots P_1$ using worst-case optimal query complexity
  \[
    \Theta\!\left(\min\bigl\{K,\ \sqrt{K\log(1/\varepsilon)}\bigr\}\right).
  \]
  \item For $0 < \eta \le 1$ with $K\eta \ge 1$, there is a quantum algorithm that implements a $(1, \lceil\log_2 K\rceil + O(1), \varepsilon)$-block encoding of $\prod_{j=K}^{1}(I - \eta Q_j)$ using
  \[
    O\!\left(\min\!\left\{K,\ \sqrt{K\eta\log(1/\varepsilon)}
    + \frac{\log(1/\varepsilon)}{\log\!\bigl(e + \log(1/\varepsilon)/(K\eta)\bigr)}\right\}\right)
  \]
  indexed-reflection queries.
\end{enumerate}
Moreover, letting $Q$ denote the query count in (i) or (ii), both algorithms can be implemented using $\lceil\log_2 K\rceil + O(1)$ ancilla qubits and
\[
  O\!\left(Q \log^2(K+1)\log\frac{K+1}{\varepsilon}\right)
\]
additional elementary gates.
\end{theorem}

The query bounds are proved in \cref{thm:equalpositive,thm:projectors}, and the sublinear-gate synthesis in \cref{thm:positivegates}. In particular, constant-error ordered-projector fast-forwarding uses $O(\sqrt{K}\log^3 K)$ additional elementary gates, which is sublinear in $K$ in both queries and gates. Two immediate corollaries are fast-forwarding of general positive block-encoded contractions (\cref{cor:posbe}) and a sublinear-query detectability-lemma ground-space filter (\cref{cor:detectability})~\cite{AAV16}.

\paragraph{Unified algorithms for time-dependent quantum dynamics.}
Building on a structured ordered-rotation synthesis primitive (\cref{sec:rotationcompiler}) and noncommutative fast-forwarding, we instantiate FQSP across unitary, contractive, and open-system dynamics (\cref{sec:applications}):

\begin{itemize}
  \item \emph{Time-dependent Hamiltonian simulation} (\cref{sec:ham}):
  In the $\mathrm{HAM}\text{-}T$ model of~\cite[Definition~3]{CGWZ26b},
  the time register controls a family of Hermitian block encodings.
  We use midpoint samples on the grid chosen by the algorithm
  in~\eqref{eq:grid} (\cref{assump:ham}).
  For $H : [0,T] \to \operatorname{Herm}(\mathcal{H}_S)$ with
  $\norm{H(t)} \le \alpha$ and $\norm{H(t) - H(s)} \le \beta|t - s|$,
  \cref{thm:hammain} approximates
  $U_H(T,0)$ to coherent error $\varepsilon$ using worst-case optimal query
  complexity
  \[
    Q = O\!\left(\alpha T + \frac{\log(1/\varepsilon)}{\log\!\bigl(e + \log(1/\varepsilon)/(\alpha T)\bigr)}\right)
  \]
  and additional elementary gate complexity
  $O\bigl(Q(a + \log((2+\alpha T+\beta T^2)/\varepsilon))\bigr)$,
  matching the query and gate bounds of~\cite{CGWZ26b,CGJ+26}.
  Our circuit uses
  $a + \log_2\bigl(1 + \alpha T + \beta T^2/\varepsilon + (\alpha T)^{3/2}/\sqrt{\varepsilon}\bigr) + O(1)$
  ancilla qubits in total.
  Our circuit uses $O(1)$ extra ancilla qubits beyond the oracle registers,
  compared with $\Theta(\log Q)$ for just two registers
  in~\cite[Eq.~(48)]{CGJ+26}.
  Furthermore, \cref{thm:bits} gives certified polynomial-time classical
  preprocessing with $O\bigl(\log((a+1)(2+\alpha T+\beta T^2)/\varepsilon)\bigr)$
  bits of working precision.

  \begingroup
  \setlength{\emergencystretch}{3em}
  \item \emph{Shifted-access imaginary-time evolution} (\cref{sec:imaginary}): For $0 \preceq H(t) \preceq \alpha I$ with $\norm{H(t)-H(s)} \le \beta|t-s|$ accessed via shifted midpoint reflection block encodings of $I - 2H(t_j)/\alpha$ (\cref{assump:imag}), \cref{thm:imaginary} implements a $(1, a', \varepsilon)$-block encoding of $U_+(T,0) = \mathcal{T}\exp(-\int_0^T H(t)\,dt)$ using worst-case optimal query complexity
  \[
    Q_+ = O\!\left(\sqrt{\alpha T\log(1/\varepsilon)} + \frac{\log(1/\varepsilon)}{\log\!\bigl(e + \log(1/\varepsilon)/(\alpha T)\bigr)}\right)
  \]
  (extending the optimal time-independent scaling of~\cite{AA22} to time-dependent $H(t)$), additional gate complexity $O\bigl(Q_+[a + \log^3(((\alpha T)^2 + \beta T^2)/\varepsilon)]\bigr)$, and $a' = a + \log_2\bigl(((\alpha T)^2 + \beta T^2)/\varepsilon\bigr) + O(1)$ ancilla qubits. \Cref{prop:unshifted} proves both optimality under shifted access and an $\Omega(\alpha T)$ query lower bound under unshifted access.
  \par
  \endgroup

  \item \emph{Query-optimal Lindbladian simulation} (\cref{sec:lindblad}): For a time-dependent Lindbladian $\mathcal{L}_t$ with Hamiltonian norm $\alpha_H$, jump-operator norm $\alpha_B$, and Lipschitz constant $\beta_L$ under stacked jump-operator access (\cref{assump:lindblad}), \cref{thm:lindblad} implements a deterministic CPTP channel approximating $\mathcal{E}(T,0)$ to diamond-norm error $\varepsilon$, without intermediate measurement, reset, postselection, or amplitude amplification, recovering the worst-case optimal query complexity
  \[
    O\!\left(1 + (\alpha_H + \alpha_B^2)T + \frac{\log(1/\varepsilon)}{\log\!\bigl(e + \log(1/\varepsilon)/((\alpha_H + \alpha_B^2)T)\bigr)}\right)
  \]
  of~\cite{WY26,CGWZ26a,Kit26} (a query-only bound via general sum-of-squares completion; \cref{rem:lindblad-scope}).
\end{itemize}

% ------------------------------------------------------------------------------
\subsection{Related Work}\label{sec:intro-related}
% ------------------------------------------------------------------------------

\paragraph{Polynomial methods and single-variable synthesis.}
The polynomial method bounds quantum query complexity through the degree of
amplitude and acceptance polynomials~\cite{BBC+01,dW08,She09}.
For Boolean query algorithms, Aaronson, Ambainis, Iraids, Kokainis, and
Smotrovs initiated converses to the polynomial method via Grothendieck's
inequality at degree two~\cite{AAI+16}.
Arunachalam, Bri\"et, and Palazuelos gave an all-degree converse using
completely bounded forms~\cite{ABP19}, with semidefinite programming
formulations developed by Gribling and Laurent~\cite{GL19}, while Bri\"et,
Escudero Guti\'errez, and Gribling showed that naive higher-degree commutative
converses fail and characterized such converses via Grothendieck
inequalities~\cite{BEGG24}.
Our synthesis problem instead concerns operator-valued polynomials in free
reflections and preservation of the formal ancilla dimension, where the
universal reflection norm restores a tight degree--query characterization at
all degrees.
For single-operator transformations, QSP and QSVT establish the
completion-and-factorization paradigm~\cite{LC17,LC19,GSLW19,MRTC21}, with
Laurent polynomial factorization developed by Haah~\cite{Haa19}, cosine--sine
interpretations of QSVT by Tang and Tian~\cite{TT24}, parity-free generalized
QSP by Motlagh and Wiebe~\cite{MW24}, and complementary-polynomial construction
via Fej\'er--Riesz theory by Berntson and S\"underhauf~\cite{BS25}.
Several complementary mathematical perspectives illuminate single-variable QSP:
two-projection operator algebra explains its at-most-two-dimensional
irreducible representations~\cite{Hal69,RS89}, while nonlinear Fourier analysis
explains phase factors, stability, and infinite-sequence
generalizations~\cite{AMT24,ALMTW26,Lin26}.
Our free-reflection perspective complements these by identifying which
structures are special to $N = 2$ and extending completion and ancilla-preserving
factorization to $N \ge 3$ free reflections.

\paragraph{Multivariable and noncommutative polynomial frameworks.}
Compared with the multivariable and noncommutative frameworks noted above (single-qubit multivariable QSP~\cite{RC22}, commuting and homogeneous noncommuting variants~\cite{NKK+23}, multivariate polynomial-state decompositions~\cite{LW25}, degree-optimal commuting-unitary synthesis~\cite{JWYZ26}, transfer-function realizations~\cite{Low26}, and Schur--Agler synthesis~\cite{SWY+26}), our framework differs in its signal algebra, oracle interface, and contractivity domain.
Specifically, we work in the free-reflection algebra $\A_N$ defined by $x_j^2 = 1$ under indexed-reflection access, establishing ancilla-preserving reduced-degree factorization, exact-norm completion on the reflection domain (see \cref{sec:normseparation} for polynomial and exponential norm separations from unconstrained complex contractions), and low-ancilla, structured gate synthesis for ordered operator products.

\paragraph{Noncommutative positivity and fast-forwarding.}
Helton's sum-of-squares theorem concerns positivity on unconstrained free
self-adjoint variables~\cite{Hel02}; classical and operator
Fej\'er--Riesz theory is surveyed in~\cite{DR10}.
Our universal completion theorem builds on noncommutative Fej\'er--Riesz
factorization for free reflection groups and free products by Klep, Levenson,
and McCullough~\cite{KLM25} and Jindal, Klep, Levenson, and
McCullough~\cite{JKLM26} (the latter explicitly noting QSP
completion~\cite{BS25} as an application), which supplies the degree bound in
the reflection quotient.
The algebraic ingredients developed here are ancilla-preserving layer
factorization, a single-qubit norm characterization and Hankel completion
for ordered product polynomials, and matching ancilla-dimension lower bounds.
Fixed-operator quantum fast-forwarding~\cite{AS19,GTC21} motivates our
ordered-product problem, and detectability-lemma ground-space
filters~\cite{AALV09,AAV16} provide an application of our
ordered-projector theorem.

\paragraph{Applications to quantum dynamics.}
Time-dependent Hamiltonian simulation has been developed through truncated
Dyson series~\cite{KSB19}, rescaling for $L^1$-norm
scaling~\cite{BCS+20}, and augmented-clock
qubitization~\cite{WWRL24}.
Our Hamiltonian simulation algorithm matches the query and gate complexity
bounds of~\cite{CGWZ26b,CGJ+26}.
For Lindbladian simulation, earlier approaches include linear combinations
of channel operators~\cite{CW17}, higher-order
Duhamel expansions~\cite{LW23}, and enlarged-space
unitary dynamics followed by a partial trace~\cite{DLL24}.
In particular, simulation without postselection predates our construction.
Our contribution is the route from a low-degree Kraus column through
polynomial completion to a deterministic FQSP circuit, recovering the
optimal query complexity of~\cite{WY26,CGWZ26a,Kit26}; this is a query-only bound.
Our Hamiltonian algorithm also gives $O(1)$ extra ancilla qubits and
certified polynomial-time preprocessing, building on dyadic rotations
from~\cite{CGJ+26}, conditionally clean controls~\cite{KG25}, and
interaction-picture residual analysis~\cite{LW18}.

\paragraph{Circuit synthesis and resource models.}
Cosine--sine decompositions, uniformly controlled gates, and isometry
synthesis are standard circuit tools~\cite{MVBS04,BVMS05,
ICK+16}.
We exploit the structure of our completion to implement its ancilla
unitaries without dense decompositions, and distinguish reduced degree,
formal ancilla dimension, physical workspace, and classical preprocessing.
Term-access lower bounds for local Hamiltonian simulation charge term
evolutions in a different oracle
model~\cite{ZAH26}.
Comparison with our indexed reflection queries and additional gates requires
accounting for that access cost.

% ==============================================================================
\section{Preliminaries}\label{sec:prelim}
% ==============================================================================

This section introduces the free-reflection algebra, its universal norm, and formal polynomial isometries (\cref{sec:prelim-algebra}), followed by block-encodings, the indexed-reflection query model, and our error and preprocessing conventions (\cref{sec:prelim-oracle}); for standard quantum computing background we refer to~\cite{NC10}. Unless stated otherwise, $\norm{\cdot}$ denotes the operator (spectral) norm, ordered products $\prod_{j=K}^{1} A_j$ mean $A_K \cdots A_1$, and $\log$ denotes the natural logarithm. Ancilla qubit counts use $\log_2$ and exclude the target system register $\mathcal{H}_S$.
For every integer $n\ge1$, we write $[n]\coloneqq\{1,\ldots,n\}$. For a Hilbert space $\mathcal{H}$, $\operatorname{Herm}(\mathcal{H})$ denotes the space of bounded Hermitian (self-adjoint) operators on $\mathcal{H}$. We will frequently use the term \emph{Hermitian reflections} or simply \emph{reflections} to denote operators $X$ satisfying $X^*=X$ and $X^2=I$.

% ------------------------------------------------------------------------------
\subsection{Free-Reflection Algebra and Formal Polynomial Isometries}\label{sec:prelim-algebra}
% ------------------------------------------------------------------------------

\begin{definition}[Free-reflection $*$-algebra and reduced degree]\label{def:freeref}
For an integer $N \ge 1$, the \emph{free-reflection $*$-algebra}
\[
  \A_N \coloneqq \mathbb{C}[\mathbb{Z}_2 * \cdots * \mathbb{Z}_2]
\]
is the unital complex $*$-algebra generated by $N$ self-adjoint involutions $x_1,\ldots,x_N$ (the formal reflections), satisfying $x_i = x_i^*$ and $x_i^2 = 1$. A \emph{reduced word} in $\A_N$ is a finite string of generators with no equal adjacent letters (including the empty word $1$); the reduced words form a $\mathbb{C}$-basis of $\A_N$. The $*$-operation acts conjugate-linearly and reverses letter order: $(x_{i_1}\cdots x_{i_k})^* = x_{i_k}\cdots x_{i_1}$ and $(c\,w)^* = \overline{c}\,w^*$ for $c \in \mathbb{C}$.

For integers $s,r \ge 1$, let $M_{s,r}(\A_N)$ denote the space of $s \times r$ matrices $P = (p_{ab})$ with entries in $\A_N$, equipped with the adjoint $P^* \in M_{r,s}(\A_N)$ given by $(P^*)_{ba} \coloneqq p_{ab}^*$; we abbreviate $M_r(\A_N) \coloneqq M_{r,r}(\A_N)$. The \emph{reduced degree} $\deg P$ is the maximum reduced word length appearing with a nonzero scalar coefficient in any entry of $P$, with $\deg 0 \coloneqq -\infty$. We write $\mathcal{W}_d$ for the set of reduced words of length at most $d$ and $n_d(N) \coloneqq |\mathcal{W}_d|$ (equal to $1 + N\sum_{k=0}^{d-1}(N-1)^k$ for $N \ge 2$).
\end{definition}

Because reduced words form a $\mathbb{C}$-basis of $\A_N$, every $P = (p_{ab}) \in M_{s,r}(\A_N)$ can equivalently be expanded as a finite sum
\[
  P = \sum_{w} C_w\, w, \qquad C_w \in M_{s,r}(\mathbb{C}),
\]
over reduced words $w$, where $(C_w)_{ab}$ is the coefficient of $w$ in $p_{ab}$ (corresponding to the isomorphism $M_{s,r}(\A_N) \cong M_{s,r}(\mathbb{C}) \otimes_{\mathbb{C}} \A_N$). In this form, $P^* = \sum_w C_w^* w^*$ and $\deg P = \max\{|w| : C_w \neq 0\}$. We use both viewpoints throughout: the matrix-of-polynomials view when forming block matrices or writing isometry identities such as $\Psi^*\Psi = I_r$, and the matrix-coefficient expansion when isolating leading-degree terms or evaluating $P(X) = \sum_w C_w \otimes w(X)$ on a tuple of reflections $X$.

\begin{definition}[Universal reflection norm]\label{def:refnorm}
For $P = \sum_w C_w\,w \in M_{s,r}(\A_N)$ and any $N$-tuple $X = (X_1,\ldots,X_N)$ of Hermitian reflections ($X_i = X_i^* = X_i^{-1}$) on a Hilbert space, let $P(X) \coloneqq \sum_w C_w \otimes w(X)$ denote the operator obtained by substituting $x_i \mapsto X_i$. The \emph{universal reflection norm} of $P$ is
\begin{equation}\label{eq:refnorm}
  \norm{P}_{\refnorm} \coloneqq \sup_{n \ge 1}\ \sup_{\substack{X_1,\ldots,X_N \in M_n(\mathbb{C}) \\ X_i = X_i^* = X_i^{-1}}} \norm{P(X)}.
\end{equation}
We call $P$ \emph{universally contractive} if $\norm{P}_{\refnorm} \le 1$.
\end{definition}

Finite-dimensional reflection tuples suffice both to distinguish nonzero formal polynomials and to compute their universal norm over arbitrary Hilbert spaces.

\begin{lemma}[Finite-dimensional witnesses]\label{lem:separation}
Let $P = \sum_w C_w\,w \in M_{s,r}(\A_N)$ have reduced degree at most $d$, where $d \ge 0$ is an integer.
\begin{enumerate}
  \item There exists a tuple $X = (X_1,\ldots,X_N)$ of Hermitian reflections on the finite-dimensional space $\mathcal{H}_d \coloneqq \spanof\{\ket{w} : w \in \mathcal{W}_d\}$ such that $w(X)\ket{1} = \ket{w}$ for all $w \in \mathcal{W}_d$, and hence
  \[
    \norm{P(X)(v \otimes \ket{1})}^2 = \sum_{w \in \mathcal{W}_d} \norm{C_w v}^2
    \qquad \text{for all } v \in \mathbb{C}^r.
  \]
  In particular, if $P \ne 0$, then $\norm{P}_{\refnorm} \ge \norm{P(X)} > 0$.
\item The universal reflection norm equals the supremum over arbitrary Hilbert
spaces, including infinite-dimensional ones $\mathcal{H}$:
  \[
    \norm{P}_{\refnorm}
    = \sup_{\mathcal{H}}\ \sup_{\substack{X_1,\ldots,X_N \in \mathcal{B}(\mathcal{H}) \\ X_i = X_i^* = X_i^{-1}}} \norm{P(X)}.
  \]
  Here $\mathcal{B}(\mathcal{H})$ denotes the algebra of bounded linear operators on $\mathcal{H}$.
\end{enumerate}
\end{lemma}
\begin{proof}
For (1), let $\operatorname{red}(x_i w)$ denote the reduced word obtained from $x_i w$ by cancelling the leading $x_i$ if $w$ begins with $x_i$. Define $X_i$ on the orthonormal basis $\{\ket{w} : w \in \mathcal{W}_d\}$ of $\mathcal{H}_d$ by
\[
  X_i \ket{w} \coloneqq \begin{cases}
    \ket{\operatorname{red}(x_i w)}, & \text{if } \operatorname{red}(x_i w) \in \mathcal{W}_d,\\
    \ket{w}, & \text{otherwise.}
  \end{cases}
\]
Because $w \mapsto \operatorname{red}(x_i w)$ pairs basis states that remain in $\mathcal{W}_d$ and fixes boundary states, each $X_i$ is a symmetric involution ($X_i = X_i^* = X_i^{-1}$). By induction on $|w| \le d$, every word satisfies $w(X)\ket{1} = \ket{w}$. Thus, for any $v \in \mathbb{C}^r$,
\[
  P(X)(v \otimes \ket{1}) = \sum_{w \in \mathcal{W}_d} (C_w v) \otimes \ket{w},
\]
whose squared norm is $\sum_{w \in \mathcal{W}_d} \norm{C_w v}^2$ by orthonormality of $\{\ket{w}\}$. If $P \ne 0$, choosing $v$ with $C_w v \ne 0$ for some $w \in \mathcal{W}_d$ gives $\norm{P}_{\refnorm} \ge \norm{P(X)} > 0$.

For (2), the inequality ``$\le$'' is immediate. Conversely, let $X = (X_1,\ldots,X_N)$ be Hermitian reflections on any Hilbert space $\mathcal{H}$ and let $\xi = \sum_{a=1}^r \ket{a} \otimes \xi_a \in \mathbb{C}^r \otimes \mathcal{H}$ be a unit vector. The case $d = 0$ is immediate, so assume $d \ge 1$. Define the finite-dimensional subspaces
\[
  \mathcal{K}_k \coloneqq \spanof\{w(X)\xi_a : w \in \mathcal{W}_k,\ 1 \le a \le r\} \subseteq \mathcal{H}
  \qquad (k \ge 0),
\]
and set $\mathcal{M}_i \coloneqq \mathcal{K}_{d-1} + X_i \mathcal{K}_{d-1} \subseteq \mathcal{K}_d$. Since $X_i^2 = I$, each $\mathcal{M}_i$ is $X_i$-invariant, so $X_i|_{\mathcal{M}_i}$ is a Hermitian reflection on $\mathcal{M}_i$. Defining
\[
  Y_i \coloneqq X_i|_{\mathcal{M}_i} \oplus I_{\mathcal{K}_d \ominus \mathcal{M}_i}
\]
gives Hermitian reflections $Y = (Y_1,\ldots,Y_N)$ on the finite-dimensional space $\mathcal{K}_d$ that satisfy $Y_i u = X_i u$ for all $u \in \mathcal{K}_{d-1}$. By induction on $|w| \le d$, we have $w(Y)\xi_a = w(X)\xi_a$ for every $w \in \mathcal{W}_d$ and $1 \le a \le r$, so $P(Y)\xi = P(X)\xi$ and hence $\norm{P(X)\xi} = \norm{P(Y)\xi} \le \norm{P(Y)} \le \norm{P}_{\refnorm}$. Taking the supremum over unit vectors $\xi$ and reflection tuples $X$ establishes (2).
\end{proof}

A unitary circuit restricted to an input subspace is an isometry. We describe this norm preservation by a formal identity in $\A_N$, ensuring that it holds for every reflection tuple; such polynomial isometries are the input to our circuit-factorization theorem (\cref{thm:factor}).

\begin{definition}[Formal polynomial isometry]\label{def:polyiso}
For integers $m \ge r \ge 1$, a matrix polynomial $\Psi \in M_{m,r}(\A_N)$ is a \emph{formal polynomial isometry} if $\Psi^*\Psi = I_r$ in $M_r(\A_N)$. We call $m$ its \emph{ancilla dimension}.
\end{definition}

A target polynomial $P$ is generally not isometric; to synthesize $P/\lambda$ via \cref{thm:factor}, we embed it inside a larger formal polynomial isometry.

\begin{definition}[Isometric completion]\label{def:completion}
For $P \in M_{s,r}(\A_N)$, a \emph{subnormalization factor} $\lambda > 0$, and integers $d \ge 0$ and $m \ge \max\{s,r\}$, a \emph{$(\lambda,d,m)$-isometric completion} of $P$ consists of a formal polynomial isometry $\Psi \in M_{m,r}(\A_N)$ of degree at most $d$ and an isometry $\Vout \in M_{m,s}(\mathbb{C})$ ($\Vout^*\Vout = I_s$), called the \emph{output selector}, such that
\[
  \Vout^*\Psi = \frac{P}{\lambda}.
\]
\end{definition}

After a constant unitary change of basis on $\mathbb{C}^m$ setting $\Vout^* = (I_s\;0)$, an isometric completion takes the block form
\[
  \Psi = \begin{pmatrix} P/\lambda \\ Q \end{pmatrix},
  \qquad
  Q^*Q = I_r - \frac{P^*P}{\lambda^2},
\]
where $Q \in M_{m-s,r}(\A_N)$ has degree at most $d$ (omitted when $m = s$). For scalar polynomials ($r = s = 1$), $\Vout$ is a unit vector in $\mathbb{C}^m$ (typically $\ket{0}$), so $\Vout^*\Psi = \bra{0}\Psi = P/\lambda$ selects the first entry of $\Psi$.

% ------------------------------------------------------------------------------
\subsection{Block-Encodings, Query Model, and Error Conventions}\label{sec:prelim-oracle}
% ------------------------------------------------------------------------------

\begin{definition}[Block-encoding~{\cite{GSLW19}}]\label{def:blockencoding}
A unitary $U$ acting on $\mathbb{C}^{2^a}\otimes\mathcal{H}_S$ is an \emph{$(\alpha,a,\varepsilon)$-block-encoding} of a linear operator $A$ on $\mathcal{H}_S$ if
\[
  \norm{A - \alpha(\bra{0^a}\otimes I)U(\ket{0^a}\otimes I)} \le \varepsilon,
\]
where $\alpha > 0$ is the \emph{subnormalization factor}. We call $(\bra{0^a}\otimes I)U(\ket{0^a}\otimes I)$ the \emph{zero-ancilla block} of $U$, and we call $U$ a \emph{reflection block encoding} when $U = U^\dagger = U^{-1}$.
\end{definition}

\begin{definition}[Indexed-reflection oracle]\label{def:oracle}
Given a tuple $X = (X_1,\ldots,X_N)$ of Hermitian reflections acting on the target system $\mathcal{H}_S$, the \emph{indexed-reflection oracle} is the unitary
\[
  \SELECT(X) \coloneqq \sum_{j=1}^{N} \ketbra{j}{j} \otimes X_j.
\]
\end{definition}

\begin{lemma}[Reflection lifting of indexed block encodings]\label{lem:reflection-lifting}
Let $U = \sum_{j=1}^{N} \ketbra{j}{j} \otimes U_j$ be an index-preserving unitary on $\mathbb{C}^{N} \otimes \mathbb{C}^{2^a} \otimes \mathcal{H}_S$ such that each $U_j$ is an $(\alpha, a, \varepsilon)$-block encoding of a Hermitian operator $H_j = H_j^*$ on $\mathcal{H}_S$. Let $H_{\mathrm{Had}}$ denote the single-qubit Hadamard gate acting on one additional ancilla qubit, and define
\[
  R_j \coloneqq (H_{\mathrm{Had}} \otimes I)\begin{pmatrix} 0 & U_j \\ U_j^* & 0 \end{pmatrix}(H_{\mathrm{Had}} \otimes I)
  \qquad (j \in \{1,\ldots,N\}).
\]
Then:
\begin{enumerate}
  \item Each $R_j$ is an $(\alpha, a+1, \varepsilon)$-reflection block encoding of $H_j$ (with zero-ancilla state $\ket{0}\otimes\ket{0^a}$), and $\SELECT(R) = \sum_{j=1}^{N} \ketbra{j}{j} \otimes R_j$ is index-preserving on the same index register.
  \item Implementing $\SELECT(R)$ uses one controlled call to $U$, one controlled call to $U^*$, and $O(1)$ single-qubit gates. Implementing controlled-$\SELECT(R)$ uses one call each to doubly-controlled $U$ and $U^*$ (or one call each to controlled-$U$ and controlled-$U^*$ using one temporary ancilla qubit) and $O(1)$ elementary gates.
\end{enumerate}
\end{lemma}
\begin{proof}
For each $j$, the Hermitian dilation $D_j \coloneqq \bigl(\begin{smallmatrix} 0 & U_j \\ U_j^* & 0 \end{smallmatrix}\bigr)$ satisfies $D_j^* = D_j$ and $D_j^2 = I$. Since $H_{\mathrm{Had}} \otimes I$ is unitary and Hermitian, $R_j = (H_{\mathrm{Had}} \otimes I) D_j (H_{\mathrm{Had}} \otimes I)$ is also a Hermitian reflection. Its zero-ancilla block on the new qubit is
\[
  (\bra{0} \otimes I) R_j (\ket{0} \otimes I)
  = (\bra{+} \otimes I) D_j (\ket{+} \otimes I)
  = \frac{1}{2}(U_j + U_j^*).
\]
Writing $A_j \coloneqq (\bra{0^a}\otimes I)U_j(\ket{0^a}\otimes I)$, compressing further onto $\ket{0^a}$ gives $(A_j + A_j^*)/2$. Because $H_j = H_j^*$,
\[
  \norm{H_j - \alpha(\bra{0^{a+1}}\otimes I)R_j(\ket{0^{a+1}}\otimes I)}
  = \norm{\frac{H_j - \alpha A_j}{2} + \frac{{(H_j - \alpha A_j)}^*}{2}}
  \le \norm{H_j - \alpha A_j}
  \le \varepsilon,
\]
so $R_j$ is an $(\alpha, a+1, \varepsilon)$-reflection block encoding of $H_j$. Because $U = \sum_{j=1}^{N}\ketbra{j}{j}\otimes U_j$ is block-diagonal in the index register and $H_{\mathrm{Had}}$ acts only on the new ancilla qubit, $\SELECT(R) = \sum_{j=1}^{N}\ketbra{j}{j}\otimes R_j$ is index-preserving.

For the circuit cost, observe that
\[
  \sum_{j=1}^{N} \ketbra{j}{j} \otimes D_j
  = (X \otimes I)\bigl(\ketbra{0}{0} \otimes U^* + \ketbra{1}{1} \otimes U\bigr)
\]
(ordering the new qubit first). Conjugating by $H_{\mathrm{Had}}$ on the new qubit realizes $\SELECT(R)$ with one controlled call each to $U$ and $U^*$ plus $O(1)$ single-qubit gates. Since $H_{\mathrm{Had}} I H_{\mathrm{Had}} = I$ on the inactive branch, controlled-$\SELECT(R)$ is obtained by conjugating the controlled version of $(X \otimes I)(\ketbra{0}{0}\otimes U^* + \ketbra{1}{1}\otimes U)$ by $H_{\mathrm{Had}}$ on the new qubit, which takes one CNOT, $O(1)$ single-qubit gates, and one call each to doubly-controlled $U$ and $U^*$ (or one call each to controlled-$U$ and controlled-$U^*$ with one temporary ancilla qubit storing the AND of the two control qubits).
\end{proof}

\paragraph{Computation model and error conventions.}
We work in the quantum circuit model with oracle access to the input. Elementary gates are input-independent one- and two-qubit gates, with two-qubit gates allowed on any pair of qubits. Unless stated otherwise, we use a continuous universal gate set with exact real rotation angles.

For the reflection oracle of \cref{def:oracle}, we assume access to $\SELECT(X)$ and its controlled version. The \emph{query complexity} $Q$ counts oracle calls, including controlled calls, and the \emph{additional gate complexity} $G$ counts elementary gates outside those calls. Charging unit cost per query gives quantum running time $O(Q+G)$.

We use three error measures depending on the task.
Let $\Psi$ denote the isometry implemented by the circuit with its ancillas
initialized to zero, and let $\Vout$ denote the output selector.
\begin{itemize}
  \item \emph{Block-encoding error.} For a contractive target $A$, we measure
    the error in the selected block by $\norm{\Vout^*\Psi-A}$.
  \item \emph{Coherent error.} For an isometric target $U$, we measure the
    worst-case error in the entire output state by $\norm{\Psi-\Vout U}$.
    When $\Vout=\ket{0}\otimes I$, this also measures how closely the circuit
    returns the ancillas to zero.
  \item \emph{Channel error.} For quantum channels, we use the diamond norm
    of the difference between the implemented and target channels to account
    for inputs entangled with a reference system.
\end{itemize}

The following standard lemma converts block-encoding error into coherent error
when the subnormalization is close to $1$, and removes a subnormalization factor
of $2$ via cubic oblivious amplitude amplification~\cite{BCC+14,GSLW19}.

\begin{lemma}[Coherent error and cubic oblivious amplitude amplification]\label{lem:amp}
\leavevmode
\begin{enumerate}
  \item \emph{Block-encoding error to coherent error.} Let $\Psi \colon \mathcal{H}_{\mathrm{in}} \to \mathcal{H}_{\mathrm{tot}}$, $U \colon \mathcal{H}_{\mathrm{in}} \to \mathcal{H}_{\mathrm{out}}$, and $\Vout \colon \mathcal{H}_{\mathrm{out}} \to \mathcal{H}_{\mathrm{tot}}$ be isometries satisfying $\Vout^*\Psi = P/\lambda$ for an operator $P$ and $\lambda > 0$. Then
  \[
    (\Psi - \Vout U)^*(\Psi - \Vout U) = 2I - \frac{P^* U + U^* P}{\lambda}.
  \]
  In particular, if $\norm{P - U} \le t$ and $\lambda = 1 + t$, then
  \[
    \norm{\Psi - \Vout U} \le 2\sqrt{\frac{t}{1+t}}.
  \]
  \item \emph{Cubic oblivious amplitude amplification.} Let $V$ be a unitary on $\mathcal{H}_{\mathrm{anc}} \otimes \mathcal{H}_S$ and $\ket{0} \in \mathcal{H}_{\mathrm{anc}}$ a unit ancilla state such that $(\bra{0}\otimes I)V(\ket{0}\otimes I) = B/2$. Setting $R \coloneqq 2\ketbra{0}{0}\otimes I - I$ and $V_{\mathrm{amp}} \coloneqq -V R V^* R V$, we have
  \begin{equation}\label{eq:OAA}
    V_{\mathrm{amp}}(\ket{0}\otimes I) = \ket{0}\otimes B + V(\ket{0}\otimes I)(I - B^* B).
  \end{equation}
  In particular, if $U$ is a partial isometry on $\mathcal{H}_S$ with initial projection $P_0 \coloneqq U^*U$ (including a unitary when $P_0 = I$) and $\norm{B - U} \le t \le 1$, then
  \[
    \norm{\bigl(V_{\mathrm{amp}}(\ket{0}\otimes I) - \ket{0}\otimes U\bigr)P_0} \le 4t.
  \]
\end{enumerate}
\end{lemma}
\begin{proof}
For (i), expanding $(\Psi - \Vout U)^*(\Psi - \Vout U)$ using $\Psi^*\Psi = U^*U = \Vout^*\Vout = I$ and $\Vout^*\Psi = P/\lambda$ gives the stated identity. Writing $P = U + \Delta$ with $\norm{\Delta} \le t$ and $\lambda = 1 + t$ yields
\[
  2I - \frac{P^*U + U^*P}{1+t} = \frac{2t I - (\Delta^*U + U^*\Delta)}{1+t} \preceq \frac{4t}{1+t}I,
\]
so $\norm{\Psi - \Vout U} \le 2\sqrt{t/(1+t)}$.

For (ii), set $J \coloneqq \ket{0}\otimes I$ and $W \coloneqq VJ$, so that $J^*W = B/2$ and $R = 2JJ^* - I$. Then $RW = JB - W$ and
\[
  RV^*RW = (2JJ^* - I)(V^*JB - J) = J(B^*B - I) - V^*JB,
\]
using $J^*V^*J = (J^*W)^* = B^*/2$ and $J^*J = I$. Left-multiplying by $-V$ proves \eqref{eq:OAA}. Finally, since $U^*U P_0 = P_0$ and $\norm{B} \le \norm{U} + t \le 1 + t$, we have
\[
  \norm{(I - B^*B)P_0} = \norm{(U^*U - B^*B)P_0} \le \norm{U^* - B^*}\norm{U P_0} + \norm{B^*}\norm{(U - B)P_0} \le (2+t)t,
\]
and combining this with $\norm{(B - U)P_0} \le t$ in \eqref{eq:OAA} gives coherent error at most $t + (2+t)t \le 4t$.
\end{proof}

The FQSP synthesis circuits use input-independent gates only on ancilla
registers. The following lemma applies the standard amplitude-polynomial
argument~\cite{BBC+01} to formal reflection words.

\begin{lemma}[Query-degree bound]\label{lem:querydegree}
Let $U(X)$ be a quantum circuit making $q$ queries to $\SELECT(X)$ or its controlled version. Assume that all other gates are independent of $X$ and act only on ancilla registers.

Then, for any fixed ancilla states $\ket{a},\ket{b}$, there exists $P_{ab} \in \A_N$ with $\deg P_{ab} \le q$ such that, for every reflection tuple $X$,
\[
  (\bra{a}\otimes I)U(X)(\ket{b}\otimes I) = P_{ab}(X).
\]
\end{lemma}
\begin{proof}
Write the circuit as a product of queries and known ancilla gates. In a fixed ancilla basis, an uncontrolled query has entries that are either $0$ or one generator $x_j$, while a controlled query also has constant entries on its inactive branch. A known ancilla gate has scalar entries. Matrix multiplication therefore expresses each circuit entry as a sum of scalar multiples of words of length at most the number of queries used so far: multiplying by a known gate preserves this bound, and multiplying by a query increases it by at most one. This proves the bound by induction over the circuit gates.

Taking the matrix element between $\ket{a}$ and $\ket{b}$ forms a scalar linear combination of these entries. Reducing a word uses only $x_j^2=1$ and removes two letters at a time, so it cannot increase length. The resulting element $P_{ab}\in\A_N$ has reduced degree at most $q$ and evaluates to the selected block on every reflection tuple. If the oracles are scalars, known system gates can also be included: they commute with those scalars, and taking a fixed system matrix element again leaves scalar coefficients of words of length at most $q$.
\end{proof}

% ==============================================================================
\section{Free-Reflection Quantum Signal Processing}\label{sec:fqsp}
% ==============================================================================

We first solve the circuit-factorization half of the synthesis problem: given any formal polynomial isometry $\Psi \in M_{m,r}(\A_N)$ of reduced degree $d$, we factor $\Psi$ into at most $d$ multiplexed reflection-rotation layers alternating with known $m$-dimensional ancilla unitaries, without enlarging its ancilla dimension (\cref{sec:general-factor}). We then prove that specializing to two reflections recovers the Laurent formulation of single-variable QSP, qubitization, and QSVT (\cref{sec:fqsp-qsp}). The complementary problem of \emph{constructing} a low-ancilla isometric completion from a target polynomial $P$ is treated separately in \cref{sec:completion}.

% ------------------------------------------------------------------------------
\subsection{Ancilla-Preserving Layer Factorization}\label{sec:general-factor}
% ------------------------------------------------------------------------------

We begin by defining the elementary oracle-dependent layer used in FQSP circuits.

\begin{definition}[Multiplexed reflection-rotation layer]\label{def:muxlayer}
A \emph{multiplexed reflection-rotation layer} on $\mathbb{C}^m\otimes\mathcal{H}_S$ is a unitary of the form
\begin{equation}\label{eq:muxlayer}
  \Lambda(X) \coloneqq \sum_{c\in[m]} \ketbra{c}{c} \otimes e^{i\vartheta_c X_{\sigma(c)}},
\end{equation}
where $(\ket{c})_{c\in[m]}$ is the computational basis of the QSP ancilla register, $\vartheta_c \in \mathbb{R}$ are known angles, and $\sigma:[m]\to[N]$ is a known map.
\end{definition}

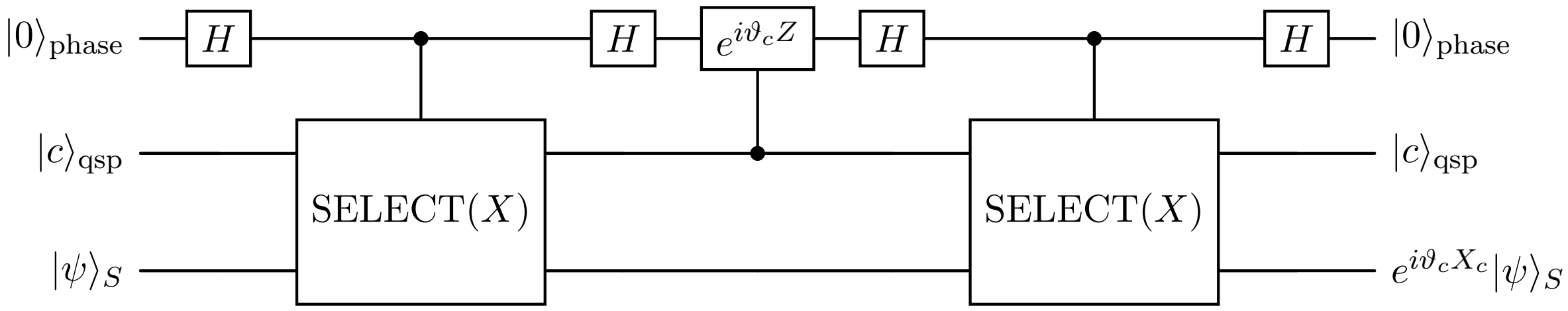
\begin{figure}[htbp]
\centering
\resizebox{0.96\textwidth}{!}{%
\begin{quantikz}[row sep=0.50cm, column sep=0.46cm]
  \lstick{$\ket{0}_{\mathrm{phase}}$} & \gate{H} & \ctrl{1} & \gate{H} & \gate{e^{i\vartheta_c Z}} & \gate{H} & \ctrl{1} & \gate{H} & \rstick{$\ket{0}_{\mathrm{phase}}$} \\
  \lstick{$\ket{c}_{\mathrm{qsp}}$} & \qw & \gate[2]{\SELECT(X)} & \qw & \ctrl{-1} & \qw & \gate[2]{\SELECT(X)} & \qw & \rstick{$\ket{c}_{\mathrm{qsp}}$} \\
  \lstick{$\ket{\psi}_S$} & \qw & \qw & \qw & \qw & \qw & \qw & \qw & \rstick{$e^{i\vartheta_c X_c}\ket{\psi}_S$}
\end{quantikz}}
\caption{Circuit for a multiplexed layer with $\sigma=\mathrm{id}_{[N]}$ (\cref{prop:layer-circuit}).}
\label{fig:layer-circuit}
\end{figure}

\begin{proposition}[Circuit for a multiplexed layer]\label{prop:layer-circuit}
Let $\Lambda(X)$ be a multiplexed reflection-rotation layer on $\mathbb{C}^m\otimes\mathcal{H}_S$ as in \cref{def:muxlayer}. It can be implemented using $2$ queries and $1+\lceil\log_2 N\rceil$ additional ancilla qubits. If $\sigma=\mathrm{id}_{[N]}$, only one additional ancilla qubit is needed.
\end{proposition}
\begin{proof}
Fix $c$ and an eigenstate $\ket{\psi_s}$ of $X_{\sigma(c)}$ with eigenvalue $s\in\{+1,-1\}$. Set $b_s\coloneqq(1-s)/2$. On this eigenstate, the operation $H\,\mathrm{ctrl}(X_{\sigma(c)})\,H$ maps the phase ancilla from $\ket{0}$ to $\ket{b_s}$. The rotation $e^{i\vartheta_c Z}$ then multiplies it by $e^{i\vartheta_c s}$, and reversing the first operation returns it to $\ket{0}$. Thus the circuit in \cref{fig:layer-circuit} acts as
\[
  \ket{0}_{\mathrm{phase}}\ket{c}\ket{\psi_s}
  \longmapsto
  e^{i\vartheta_c s}\ket{0}_{\mathrm{phase}}\ket{c}\ket{\psi_s}.
\]
By linearity over $c$ and the two eigenspaces, this implements $\Lambda(X)$ with $2$ queries and one phase ancilla qubit when $\sigma=\mathrm{id}_{[N]}$.

For general $\sigma$, use a $\lceil\log_2 N\rceil$-qubit address register and a known unitary $A_\sigma$ satisfying $A_\sigma\ket{c}\ket{0}=\ket{c}\ket{\sigma(c)}$. Apply $A_\sigma$ before the two queries and $A_\sigma^*$ afterward. This known unitary has an elementary-gate decomposition on these registers, so no further ancillae are required. The first register stays in $\ket{c}$, so this computation is reversible even when $\sigma$ is many-to-one. Applying $A_\sigma^*$ returns the address register to zero.

If every $\vartheta_c\in\{0,\pi/2\}$, then $e^{i\vartheta_c X_{\sigma(c)}}$ is either $I$ or $iX_{\sigma(c)}$. One query and known ancilla phases therefore suffice, without a phase ancilla.
\end{proof}

In single-variable QSP, the highest-degree polynomial coefficient specifies a single rotation angle that lowers the degree by one. In $\A_N$, the analogous information is carried by subspaces of the ancilla space $\mathbb{C}^m$ indexed by the leftmost letter of a reduced word. Formal isometry forces these leading-letter subspaces to be mutually orthogonal and couples them to the next-to-leading coefficients via skew-adjoint operators.

\begin{proposition}[Leading-letter orthogonality and skew-adjoint coupling]\label{prop:leading-coupling}
\leavevmode\par
Let $\Psi = \sum_{|w|\le d} V_w\,w \in M_{m,r}(\A_N)$ be a formal polynomial isometry of degree $d \ge 1$. For each generator $x_i$, let $\mathcal{U}_i \coloneqq \{u \in \mathcal{W}_{d-1} : |u| = d-1,\ |x_i u| = d\}$ be the set of length-$(d-1)$ reduced words not starting with $x_i$, define the leading-letter subspace
\[
  \mathcal{V}_i \coloneqq \spanof\bigl\{\operatorname{ran} V_{x_i u} : u \in \mathcal{U}_i\bigr\} \subseteq \mathbb{C}^m,
\]
and let $\Pi_i$ be the orthogonal projection onto $\mathcal{V}_i$. Then:
\begin{enumerate}
  \item\label{item:leading-orth} \emph{Orthogonality:} $\mathcal{V}_i \perp \mathcal{V}_j$ for all $i \ne j$.
  \item\label{item:leading-coupling} \emph{Skew-adjoint coupling:} For each $i\in[N]$, form the block-row matrices
  \[
    A_i\coloneqq[V_{x_i u}]_{u\in\mathcal{U}_i},
    \qquad
    B_i\coloneqq[\Pi_i V_u]_{u\in\mathcal{U}_i},
  \]
  collecting the degree-$d$ coefficients and the projections of the corresponding degree-$(d-1)$ coefficients onto $\mathcal{V}_i$, respectively. There exists a unique operator $T_i:\mathcal{V}_i\to\mathcal{V}_i$ such that
  \[
    B_i=T_i A_i,
    \qquad T_i^*=-T_i.
  \]
\end{enumerate}
\end{proposition}
\begin{proof}
Expanding the formal isometry identity $\Psi^*\Psi = I_r$ in the reduced-word basis gives
\begin{equation}\label{eq:psi-star-psi}
  \sum_{|w_1|,|w_2| \le d} V_{w_1}^* V_{w_2}\, w_1^* w_2 = I_r.
\end{equation}
Since reduced words form a basis of $\A_N$, the coefficient of every nonempty reduced word in this expansion is zero.

For orthogonality, fix $i\ne j$, $u\in\mathcal{U}_i$, and $v\in\mathcal{U}_j$. The word $u^*x_ix_jv$ is reduced and has length $2d$. A product $w_1^*w_2$ with $|w_1|,|w_2|\le d$ can have this reduced length only if both factors have length $d$ and no cancellation occurs. Splitting the word at its midpoint therefore gives the unique contributing pair $(w_1,w_2)=(x_i u,x_j v)$. Comparing its coefficient in \eqref{eq:psi-star-psi} gives
\[
  V_{x_i u}^* V_{x_j v} = 0
  \qquad \text{for all } u \in \mathcal{U}_i,\ v \in \mathcal{U}_j.
\]
Thus the ranges of these coefficient matrices are orthogonal. Taking their spans proves $\mathcal{V}_i\perp\mathcal{V}_j$.

For the coupling relation, fix $i\in[N]$ and $u,v\in\mathcal{U}_i$. The word $u^*x_i v$ is reduced and has length $2d-1\ge1$. Cancellation removes letters in pairs, so a product $w_1^*w_2$ with $|w_1|,|w_2|\le d$ can have this reduced length only with no cancellation and factor lengths $(d,d-1)$ or $(d-1,d)$. The two contributing pairs are therefore $(x_i u,v)$ and $(u,x_i v)$. Comparing coefficients gives
\[
  V_{x_i u}^* V_v + V_u^* V_{x_i v} = 0
  \qquad \text{for all } u,v \in \mathcal{U}_i.
\]
Because $\Pi_i V_{x_i u}=V_{x_i u}$, inserting $\Pi_i$ in both terms leaves the identity unchanged. Collecting these identities over $u,v\in\mathcal{U}_i$ yields
\begin{equation}\label{eq:AB-skew}
  A_i^* B_i + B_i^* A_i = 0.
\end{equation}

We now construct $T_i$. By definition, $\operatorname{ran} A_i=\mathcal{V}_i$ and $\operatorname{ran} B_i\subseteq\mathcal{V}_i$. If $A_i z=0$, then \eqref{eq:AB-skew} gives
\[
  A_i^*(B_i z) = -B_i^*(A_i z) = 0.
\]
Hence $B_i z$ lies in both $\mathcal{V}_i$ and $\ker A_i^*=\mathcal{V}_i^\perp$, so $B_i z=0$. The rule
\[
  T_i(A_i z)\coloneqq B_i z
\]
therefore defines a linear operator on $\mathcal{V}_i$. It satisfies $B_i=T_i A_i$ and is unique because $A_i$ maps onto $\mathcal{V}_i$.

Finally, substituting $B_i=T_i A_i$ into \eqref{eq:AB-skew} gives $A_i^*(T_i+T_i^*)A_i=0$. For any $y_1,y_2\in\mathcal{V}_i$, choose $z_1,z_2$ with $A_i z_1=y_1$ and $A_i z_2=y_2$. Then
\[
  y_1^*(T_i + T_i^*)y_2 = z_1^* A_i^*(T_i + T_i^*)A_i z_2 = 0.
\]
Thus $T_i^*=-T_i$. If $\mathcal{V}_i=\{0\}$, then $A_i=B_i=0$ and the same construction gives the unique operator on the zero space.
\end{proof}

Diagonalizing the skew-adjoint coupling operators $T_i$ produces a single multiplexed reflection-rotation layer that lowers the degree of $\Psi$ by one inside the original ancilla space.

\begin{lemma}[One-layer degree reduction]\label{core:degree-reduction}
Let $\Psi \in M_{m,r}(\A_N)$ be a formal polynomial isometry of degree
$d \ge 1$, and let $\mathcal{V}_1,\ldots,\mathcal{V}_N$ be the leading-letter
subspaces defined in \cref{prop:leading-coupling}.
Then there exists $L \in M_m(\A_N)$ with $L^*L = LL^* = I_m$ and
\[
  L(X) = W_1 \Lambda(X) W_2
\]
for every reflection tuple $X$, where $W_1, W_2 \in \mathrm{U}(m)$ act on the ancilla register and are independent of $X$, and $\Lambda(X)$ is a single multiplexed reflection-rotation layer as in \cref{def:muxlayer}. Moreover:
\begin{enumerate}
  \item\label{item:degree-red-deg} $L^*\Psi \in M_{m,r}(\A_N)$ is a formal polynomial isometry with $\deg(L^*\Psi) \le d-1$;
  \item\label{item:degree-red-fix} $L$ acts as the identity on $\bigl(\bigoplus_{i=1}^N \mathcal{V}_i\bigr)^\perp$.
\end{enumerate}
\end{lemma}
\begin{proof}
  Let $\Pi_j$ be the orthogonal projection onto $\mathcal{V}_j$, and let $T_j$
  be the skew-adjoint operator given by
  \cref{prop:leading-coupling}\ref{item:leading-coupling}.
  For each $j\in[N]$, choose an orthonormal basis $\mathcal{E}_j$ of
  $\mathcal{V}_j$ consisting of eigenvectors of $T_j$.
  Each vector $e\in\mathcal{E}_j$ then satisfies
  \begin{equation*}
    T_j e = i\eta_e e,
    \qquad \eta_e\in\mathbb{R}
    \qquad (e\in\mathcal{E}_j).
  \end{equation*}
  The subspaces $\mathcal{V}_j$ are mutually orthogonal by
  \cref{prop:leading-coupling}\ref{item:leading-orth}.
  Their eigenbases, together with an orthonormal basis of
  $\mathcal{V}_\perp\coloneqq(\bigoplus_{j=1}^N\mathcal{V}_j)^\perp$, therefore
  form an orthonormal basis of $\mathbb{C}^m$.

  In this basis, the coupling relation becomes a scalar relation between
  coefficient rows.
  For $e\in\mathcal{E}_j$, we have $e^*\Pi_j=e^*$ and, since $T_j^*=-T_j$ and
  $\eta_e\in\mathbb{R}$,
  \begin{equation*}
    e^*T_j = -(T_j e)^* = -(-i\eta_e e^*) = i\eta_e e^*.
  \end{equation*}
  Applying \cref{prop:leading-coupling}\ref{item:leading-coupling} therefore
  gives
  \begin{equation*}
    e^*V_u = e^*\Pi_j V_u = e^*T_j V_{x_j u}
           = i\eta_e e^*V_{x_j u}
    \qquad (u\in\mathcal{U}_j).
  \end{equation*}
  In the row polynomial $e^*\Psi$, each degree-$d$ term
  $(e^*V_{x_j u})\,x_j u$ is thus paired with the degree-$(d-1)$ term
  $(e^*V_u)\,u$ through the identity $e^*V_u - i\eta_e e^*V_{x_j u} = 0$.
  Left multiplication of $e^*\Psi$ by $x_j - i\eta_e$ shifts $u$ up to $x_j u$
  via $x_j$ while multiplying $x_j u$ by the scalar $-i\eta_e$, so these two
  contributions to the degree-$d$ word $x_j u$ cancel, while the leading letter
  of $x_j u$ cancels under left multiplication by $x_j$ (since $x_j^2 = 1$).
  Because $L^*$ will act on $\Psi$ from the left, we take the adjoint
  $(x_j - i\eta_e)^* = x_j + i\eta_e$ and normalize to a formal unitary by
  defining
  \begin{equation}\label{core:eq:reduction-layer}
    L_e \coloneqq \frac{x_j + i\eta_e}{\sqrt{1+\eta_e^2}}
        = -i\exp\!\bigl(i(\pi/2 + \arctan\eta_e)x_j\bigr).
  \end{equation}
  Let $\Pi_\perp$ be the orthogonal projection onto $\mathcal{V}_\perp$, and
  set
  \begin{equation*}
    L \coloneqq \Pi_\perp + \sum_{j=1}^N\sum_{e\in\mathcal{E}_j} ee^* L_e.
  \end{equation*}
  Thus $L$ is diagonal in the chosen basis, with entry $L_e$ on
  $e\in\mathcal{E}_j$ and entry $1$ on $\mathcal{V}_\perp$.
  Since
  \begin{equation*}
    L_e^*L_e = L_e L_e^*
             = \frac{x_j^2+\eta_e^2}{1+\eta_e^2} = 1,
  \end{equation*}
  we have $L^*L=LL^*=I_m$ and $(L^*\Psi)^*(L^*\Psi)=I_r$.
  The construction also shows that $L$ fixes $\mathcal{V}_\perp$ pointwise.
  If $\mathcal{V}_j=\{0\}$, no basis vectors need to be chosen for that
  subspace.

  To obtain the circuit decomposition, enumerate the orthonormal basis
  constructed above as $e_1,\ldots,e_m$ and define $W$ by
  \begin{equation*}
    W\ket{c} = e_c \qquad (c\in[m]).
  \end{equation*}
  Since $e_1,\ldots,e_m$ are orthonormal, $W\in\mathrm{U}(m)$.
  For each $c$ with $e_c\in\mathcal{E}_j$, choose $\sigma(c)=j$ and
  $\vartheta_c=\pi/2+\arctan\eta_{e_c}$ in \cref{def:muxlayer}; for each $c$
  with $e_c\in\mathcal{V}_\perp$, choose $\vartheta_c=0$ and any
  $\sigma(c)\in[N]$.
  Define the diagonal unitary $D$ by $D\ket{c}=-i\ket{c}$ in the first case and
  $D\ket{c}=\ket{c}$ in the second.
  Equation~\eqref{core:eq:reduction-layer} then gives
  \begin{equation*}
    L(X) = WD\Lambda(X)W^* = W_1\Lambda(X)W_2,
    \qquad W_1 = WD,\quad W_2 = W^*.
  \end{equation*}
  Both $W_1$ and $W_2$ are independent of $X$.

  It remains to check the degree.
  For a basis vector $e\in\mathcal{V}_\perp$, all degree-$d$ coefficients of
  $e^*\Psi$ vanish, and $e^*L^*\Psi=e^*\Psi$ therefore has degree at most
  $d-1$.

  Now fix $j\in[N]$ and $e\in\mathcal{E}_j$.
  For every $k\ne j$ and $u\in\mathcal{U}_k$, we have
  $\operatorname{ran}V_{x_k u}\subseteq\mathcal{V}_k\perp\mathcal{V}_j$ by
  \cref{prop:leading-coupling}\ref{item:leading-orth}, so $e^*V_{x_k u}=0$.
  Hence every nonzero degree-$d$ term in $e^*\Psi$ has the form
  $(e^*V_{x_j u})\,x_j u$ with $u\in\mathcal{U}_j$.
  Since $L^* = \Pi_\perp + \sum_{k=1}^N\sum_{f\in\mathcal{E}_k} ff^*L_f^*$,
  evaluating the row $e^*L^*\Psi$ gives
  \begin{equation*}
    e^*L^*\Psi
    = L_e^*(e^*\Psi)
    = \frac{x_j - i\eta_e}{\sqrt{1+\eta_e^2}}\,(e^*\Psi).
  \end{equation*}
  When we expand this product, left multiplication by $x_j$ cancels the leading
  letter of every degree-$d$ word $x_j u$ (via $x_j^2 = 1$), reducing its
  degree to $d-1$, whereas left multiplication of any word of degree at most
  $d-1$ by $x_j$, or of any word in $e^*\Psi$ by $-i\eta_e$, produces words of
  degree at most $d$.
  Thus $e^*L^*\Psi$ has no terms of degree $d+1$.
  Moreover, a degree-$d$ reduced word can arise only from multiplying a
  degree-$d$ term $x_j u$ ($u\in\mathcal{U}_j$) by $-i\eta_e$, or from left
  multiplying a degree-$(d-1)$ word $w$ by $x_j$ without cancellation.
  The latter occurs if and only if $w$ does not begin with $x_j$, meaning
  $w = u\in\mathcal{U}_j$ (any degree-$(d-1)$ word starting with $x_j$ drops to
  degree $d-2$ upon left multiplication by $x_j$).
  The only possible degree-$d$ words in $e^*L^*\Psi$ are therefore $x_j u$ for
  $u\in\mathcal{U}_j$, and each has coefficient
  \begin{equation*}
    \frac{e^*V_u - i\eta_e e^*V_{x_j u}}{\sqrt{1+\eta_e^2}} = 0
  \end{equation*}
  by the scalar coupling relation above.
  Hence every row in the chosen basis has degree at most $d-1$, proving
  $\deg(L^*\Psi)\le d-1$.
\end{proof}

\begin{figure}[htbp]
\centering
\resizebox{0.96\textwidth}{!}{%
\begin{quantikz}[row sep=0.50cm, column sep=0.44cm]
  \lstick{$\ket{0}_{\mathrm{phase}}$} & \qw & \gate[4, style={fill=boxbg}]{\Lambda_1(X)} & \qw & \gate[4, style={fill=boxbg}]{\Lambda_2(X)} & \qw & \cdots\qw & \gate[4, style={fill=boxbg}]{\Lambda_\ell(X)} & \qw & \qw & \rstick{$\ket{0}_{\mathrm{phase}}$} \\
  \lstick{$\ket{0}_{\mathrm{pad}}$} & \gate[2]{U_0} & \qw & \gate[2]{U_1} & \qw & \gate[2]{U_2} & \cdots\qw & \qw & \gate[2]{U_\ell} & \gate[2]{\widetilde{V}_{\mathrm{out}}^\dagger} & \rstick{$\bra{0}$} \\
  \lstick{$\ket{\phi}_{\mathrm{in}} \in \mathbb{C}^r$} & \qw & \qw & \qw & \qw & \qw & \cdots\qw & \qw & \qw & \qw & \rstick[2]{$\dfrac{P(X)}{\lambda}(\ket{\phi}_{\mathrm{in}}\otimes\ket{\psi}_S)$} \\
  \lstick{$\ket{\psi}_S \in \mathcal{H}_S$} & \qw & \qw & \qw & \qw & \qw & \cdots\qw & \qw & \qw & \qw & \qw
\end{quantikz}}
\caption{FQSP factorization and extraction of the target block $P(X)/\lambda$ (\cref{thm:factor}).}
\label{fig:fqsp-circuit}
\end{figure}
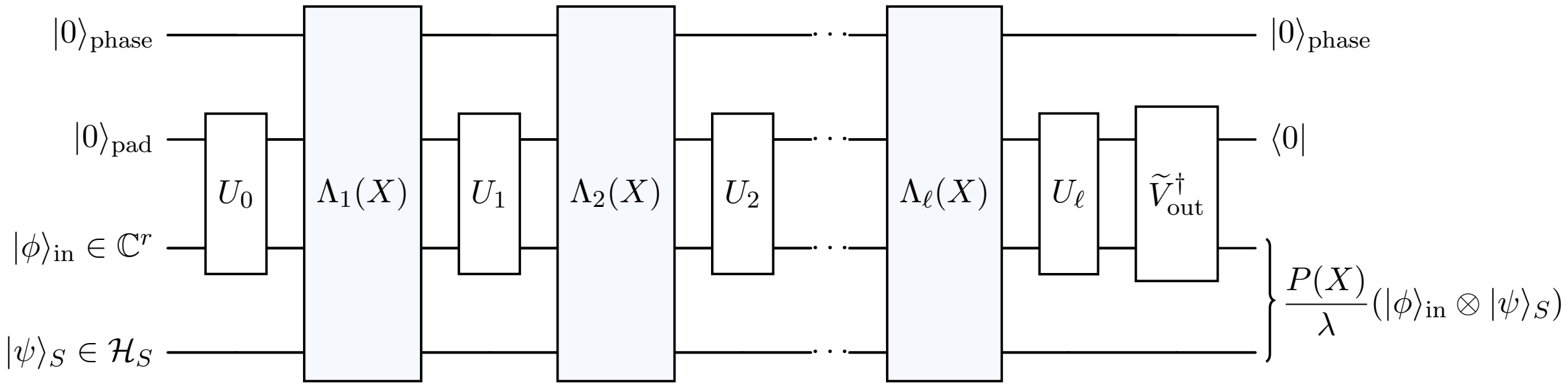

\begin{theorem}[Ancilla-preserving layer factorization]\label{thm:factor}
Let $\Psi\in M_{m,r}(\A_N)$ be a formal polynomial isometry of degree at most $d$. There is a quantum algorithm implementing $\Psi(X)$ for every reflection tuple $X$ using at most $2d$ queries to $\SELECT(X)$ and $\lceil\log_2 m\rceil+1+\lceil\log_2 N\rceil$ ancilla qubits.
\end{theorem}
\begin{proof}
Apply \cref{core:degree-reduction} repeatedly until the remaining polynomial is constant. Each application lowers the degree by at least one while preserving the isometry identity and the ancilla dimension $m$. Thus, after $\ell\le d$ applications, we obtain formal unitaries $L_1,\ldots,L_\ell$ such that
\[
  C\coloneqq L_\ell^*\cdots L_1^*\Psi\in M_{m,r}(\mathbb{C}),
  \qquad C^*C=I_r.
\]
Extend the orthonormal columns of $C$ to a unitary $V\in\mathrm{U}(m)$, so that $C=VJ_{m,r}$, where $J_{m,r}\coloneqq\binom{I_r}{0}$ is the standard coordinate embedding. Since each $L_t$ is unitary, this gives
\[
  \Psi=L_1\cdots L_\ell VJ_{m,r}.
\]

By \cref{core:degree-reduction}, each factor has the form $L_t=W_{t,1}\widetilde{\Lambda}_tW_{t,2}$, where $W_{t,1},W_{t,2}\in\mathrm{U}(m)$ are independent of the reflection variables and $\widetilde{\Lambda}_t$ is one multiplexed layer. Substitute these expressions into the product and combine adjacent constant unitaries. With $\Lambda_j\coloneqq\widetilde{\Lambda}_{\ell+1-j}$, we obtain
\[
  \Psi=U_\ell\Lambda_\ell\cdots U_1\Lambda_1U_0J_{m,r},
  \qquad \ell\le d,
\]
where $U_0,\ldots,U_\ell\in\mathrm{U}(m)$ act on the ancilla register and are independent of $X$. When $\ell=0$, take $U_0=V$. This gives the algorithm in \cref{alg:factor} and the circuit in \cref{fig:fqsp-circuit}.

For the circuit implementation, \cref{prop:layer-circuit} gives $2$ queries per layer, hence at most $2\ell\le2d$ queries in total. The phase and address registers return to zero after each layer and can be reused. They require $1+\lceil\log_2 N\rceil$ qubits in addition to the $\lceil\log_2 m\rceil$-qubit QSP ancilla register.
\end{proof}

For block extraction in \cref{fig:fqsp-circuit}, choose $\widetilde{V}_{\mathrm{out}}\in\mathrm{U}(m)$ whose first $s$ columns are $\Vout$. Applying $\widetilde{V}_{\mathrm{out}}^\dagger$ after the factorization and selecting the first $s$ output coordinates gives the block $\Vout^*\Psi=P/\lambda$.

\begin{algorithm}[htbp]
\caption{Ancilla-preserving FQSP layer factorization (\cref{thm:factor})}\label{alg:factor}
\begin{algorithmic}[1]
  \Require A formal polynomial isometry $\Psi \in M_{m,r}(\A_N)$ of degree at most $d$.
  \Ensure Known $m$-dimensional ancilla unitaries $U_0,\ldots,U_\ell$ and multiplexed layers $\Lambda_1,\ldots,\Lambda_\ell$ ($\ell \le d$) satisfying $\Psi = U_\ell \Lambda_\ell \cdots U_1 \Lambda_1 U_0 J_{m,r}$.
  \State Set $\Phi \gets \Psi$ and initialize an empty list of reduction layers.
  \While{$\deg\Phi > 0$}
    \State Expand $\Phi = \sum_w V_w w$ and set $k \gets \deg\Phi$.
    \For{$i = 1,\ldots,N$}
      \State Form $\mathcal{V}_i$, $A_i$, and $B_i$ from the degree-$k$ and degree-$(k-1)$ coefficients of $\Phi$.
      \State Solve $B_i = T_i A_i$ on $\mathcal{V}_i$ and diagonalize the skew-adjoint operator $T_i$.
    \EndFor
    \State Construct $L$ via \eqref{core:eq:reduction-layer} and record its ancilla basis change and rotation angles.
    \State Append $L$ to the list and update $\Phi \gets L^*\Phi$.
  \EndWhile
  \State Complete the constant isometry $\Phi \in M_{m,r}(\mathbb{C})$ to a known $m$-dimensional unitary.
  \State Reverse the recorded layers and merge adjacent ancilla unitaries.
  \State \Return $(U_0,\ldots,U_\ell;\ \Lambda_1,\ldots,\Lambda_\ell)$.
\end{algorithmic}
\end{algorithm}

\begin{remark}[Classical preprocessing complexity]\label{rem:factor-comp}
\Cref{thm:factor} gives an exact-arithmetic procedure (\cref{alg:factor}) that first writes $\Psi=\sum_w V_w\,w$ and lists its coefficient matrices $V_w$. The number of nonzero coefficients can grow exponentially with the degree, so listing them can take time exponential in the degree. Computing $T_i = B_i A_i^* (A_i A_i^*|_{\mathcal{V}_i})^{-1}$ may also require inverting an ill-conditioned matrix. For the polynomial families in \cref{sec:positive,sec:rotationcompiler}, we instead compute the circuit parameters directly from scalar recurrences and matrix factorizations, without first listing all reduced-word coefficients.
\end{remark}

\FloatBarrier

% ------------------------------------------------------------------------------
\subsection{Recovering Single-Variable QSP and QSVT}\label{sec:fqsp-qsp}
% ------------------------------------------------------------------------------

We now formalize the algebraic reduction outlined in \cref{sec:intro-qsp},
showing that scalar Laurent targets in the even subalgebra of $\A_2$ admit
completions of ancilla dimension at most $2$~\cite{LC17,LC19,GSLW19,Haa19,MW24}
and that block compression recovers qubitization and QSVT\@.
General targets in $\A_2$ need not admit a two-component completion
(\cref{prop:two-reflection-ancilla}).

The starting point is the special algebraic geometry of two reflections ($N = 2$). With only two generators $x_1, x_2$, every reduced word alternates between them and is therefore completely determined by its parity and the number of repetitions of the single walk element $w \coloneqq x_1 x_2$. Geometrically, this is the algebraic counterpart of Jordan's lemma: any two reflections on a Hilbert space split the space into orthogonal two-dimensional invariant planes (plus one-dimensional fixed sectors), on which the symmetrized walk $(W + W^*)/2$ reproduces the projected operator $\Pi O \Pi$.

\begin{proposition}[Two-reflection algebraic decomposition and invariant subspaces]\label{prop:two-reflections}
Let $\A_2 = \mathbb{C}[\mathbb{Z}_2 * \mathbb{Z}_2]$ be generated by two formal reflections $x_1, x_2$, and set $w \coloneqq x_1 x_2$.
\begin{enumerate}
  \item Every even-length reduced word in $\A_2$ is a power $w^k$ ($k \in \mathbb{Z}$) of reduced degree $2|k|$, and every odd-length reduced word has the form $x_1 w^k$ of reduced degree $|2k - 1|$. Thus
  \[
    \A_2 = \mathbb{C}[w, w^{-1}] \oplus x_1\,\mathbb{C}[w, w^{-1}],
    \qquad w^* = w^{-1} = x_1 w x_1.
  \]
  \item For any pair of reflections $(R, O)$ on a Hilbert space $\mathcal{H}$ with $R = 2\Pi - I$ ($\Pi$ an orthogonal projection) and $W \coloneqq R O$, the self-adjoint operator $(W + W^*)/2$ commutes with $\Pi$ and satisfies $\Pi\,\frac{W + W^*}{2}\,\Pi = \Pi O \Pi$. Moreover, in finite dimension $\langle R, O \rangle$ decomposes into orthogonal two-dimensional invariant subspaces (one for each eigenvalue $x \in (-1,1)$ of $\Pi O \Pi|_{\operatorname{ran}\Pi}$) on which
  \[
    R = \begin{pmatrix} 1 & 0 \\ 0 & -1 \end{pmatrix}, \qquad
    O = \begin{pmatrix} x & \sqrt{1-x^2} \\ \sqrt{1-x^2} & -x \end{pmatrix}, \qquad
    W = \begin{pmatrix} x & \sqrt{1-x^2} \\ -\sqrt{1-x^2} & x \end{pmatrix},
  \]
  together with one-dimensional sectors at $x = \pm 1$.
\end{enumerate}
\end{proposition}
\begin{proof}
Every reduced word in two generators alternates between them. An even word of positive length $2k$ is either $(x_1x_2)^k=w^k$ or $(x_2x_1)^k=w^{-k}$, and the empty word is $w^0$. An odd word starting with $x_1$ is $x_1w^{-k}$ for some $k\ge0$, of length $2k+1$; an odd word starting with $x_2$ is $x_1w^{k+1}$, also of length $2k+1$ after cancelling its initial $x_1x_1$. These cases give the asserted degree formulas. They exhaust distinct reduced basis words, so the two Laurent summands have zero intersection and span $\A_2$. Reversing $x_1x_2$ gives $w^*=x_2x_1=w^{-1}$, and $x_1wx_1=x_2x_1$ gives the conjugation relation.

For (ii), $R=2\Pi-I$ gives
\begin{equation*}
  \Pi(W+W^*) = \Pi(2\Pi-I)O + \Pi O(2\Pi-I) = 2\Pi O\Pi.
\end{equation*}
Taking adjoints gives $(W+W^*)\Pi = 2\Pi O\Pi$.
Thus the symmetrized walk $(W+W^*)/2$ commutes with $\Pi$ and satisfies
$\Pi\,\frac{W+W^*}{2}\,\Pi = \Pi O\Pi$, so it restricts to $\Pi O\Pi$ on
$\operatorname{ran}\Pi$, on any Hilbert space.

To prove the finite-dimensional decomposition, take a unit eigenvector $\ket\psi\in\operatorname{ran}\Pi$ of $\Pi O\Pi$ with eigenvalue $x\in(-1,1)$. Orthogonality of the two projected parts of $O\ket\psi$ and unitarity of $O$ give
\[
 \norm{(I-\Pi)O\ket\psi}^2=1-x^2.
\]
Define $\ket{\psi_\perp}=(I-\Pi)O\ket\psi/\sqrt{1-x^2}$. Then $O\ket\psi=x\ket\psi+\sqrt{1-x^2}\ket{\psi_\perp}$. Applying $O$ once more and using $O^2=I$ gives
\[
 O\ket{\psi_\perp}=\sqrt{1-x^2}\ket\psi-x\ket{\psi_\perp}.
\]
The action of $R$ is $+1$ on $\ket\psi$ and $-1$ on $\ket{\psi_\perp}$, proving all three matrices. Orthogonal eigenvectors in $\operatorname{ran}\Pi$ give orthogonal partner vectors: their inner products are computed from $O^*O=I$ after subtracting their projected parts. Hence these invariant planes are mutually orthogonal, including within degenerate eigenspaces.

At $x=\pm1$, the partner has norm zero, so $O\ket\psi=x\ket\psi$ and the eigenvector forms a one-dimensional sector. The orthogonal complement of all sectors constructed so far lies in $\operatorname{ran}(I-\Pi)$ and is invariant under both self-adjoint operators $R$ and $O$. There $R=-I$, and diagonalizing the reflection $O$ yields the remaining one-dimensional sectors. This completes the decomposition. In infinite dimension the spectral decomposition can instead involve a direct integral; the compression identity above does not require a discrete decomposition.
\end{proof}

For scalar targets in the even subalgebra $\mathbb{C}[w,w^{-1}]$,
completion reduces to the classical scalar Fej\'er--Riesz theorem.
A contractive Laurent polynomial $B(z)$ admits a single complementary
polynomial $Q(z)$, giving ancilla dimension at most $2$ independently of
the degree.
Composing with the Joukowsky map $z\mapsto(z+z^{-1})/2$ and compressing
onto the encoded subspace then gives bounded complex polynomials in the
Hermitian operator $\Pi O\Pi=H/\alpha$.

\begin{theorem}[Laurent QSP and qubitization from two-reflection FQSP]\label{thm:qsp-reduction}
Let $w \coloneqq x_1 x_2 \in \A_2$.
\begin{enumerate}
  \item \emph{Laurent QSP.} Any complex Laurent polynomial $B(z) = \sum_{k=-L}^{L} c_k z^k$ with $|B(z)| \le 1$ on $|z| = 1$ admits a formal polynomial isometry $\Psi \in M_{2,1}(\A_2)$ of reduced degree at most $2L$ with first entry $B(w)$. Via \cref{thm:factor}, $\Psi(R, O)$ implements $B(RO)$ with ancilla dimension $2$ and at most $4L$ queries (and for a scalar phase $z = e^{i\theta}$, reduces to standard single-qubit $\mathrm{SU}(2)$ QSP).
  \item \emph{Qubitization.} Let $O$ be a reflection block encoding of
  $H/\alpha$ with orthogonal projection $\Pi$ and $R \coloneqq 2\Pi - I$.
  Any complex polynomial $p$ of degree at most $d$ with $|p(x)| \le 1$ on
  $[-1,1]$ admits $\Psi \in M_{2,1}(\A_2)$ of reduced degree at most $2d$ such
  that
  \begin{equation*}
    (\bra{0}_{\mathrm{qsp}} \otimes \Pi)\,\Psi(R, O)\,\Pi = p(H/\alpha)
  \end{equation*}
  on $\operatorname{ran}\Pi$, where
  $\ket{0}_{\mathrm{qsp}} = (1,0)^T \in \mathbb{C}^2$ is the first basis vector
  of the $2$-dimensional QSP ancilla register (so $\bra{0}_{\mathrm{qsp}}$
  selects the first entry of $\Psi$).
  Via \cref{thm:factor}, $\Psi(R, O)$ can be implemented with ancilla dimension
  $2$ and at most $4d$ queries.
\end{enumerate}
\end{theorem}
\begin{proof}
For (i), $1-|B(z)|^2$ is a nonnegative trigonometric polynomial of degree at
most $2L$ on the unit circle. Classical Fej\'er--Riesz
factorization~\cite{Fej16,DR10} gives a polynomial $g$ of degree at most
$2L$ with $|g(z)|^2=1-|B(z)|^2$ there. This includes the identically zero
remainder, when $g=0$. Put $Q(z)=z^{-L}g(z)$. Both $B$ and $Q$ then have Laurent
exponents between $-L$ and $L$, and
\[
 B(z)^*B(z)+Q(z)^*Q(z)=1
\]
as a Laurent-polynomial identity: its difference from one vanishes on the whole unit circle, so every Fourier coefficient vanishes. Substitution $z=w$ preserves this identity because $w^*=w^{-1}$. Thus $\Psi=(B(w),Q(w))^T$ is a formal isometry. By \cref{prop:two-reflections}(i) its degree is at most $2L$, and \cref{thm:factor} uses at most $4L$ reflection queries with two formal ancilla coordinates.

For the scalar-phase interpretation, $z^L\Psi(z)=(z^LB(z),g(z))^T$ is an ordinary polynomial column, of degree at most $2L$, with unit norm on the circle. If its highest coefficient is nonzero and its degree is positive, the extreme Fourier coefficient of its squared norm says that its highest and constant coefficient vectors are orthogonal. Project onto the highest coefficient line and multiply that component by $z^{-1}$. This removes the highest degree and produces no negative degree, since the constant coefficient has zero projection onto that line. The operation is unitary on the circle. Repeating gives a constant unit vector. Reversing these reductions, and diagonalizing each rank-one projection, gives the usual single-qubit sequence of $\diag(z,1)$ signals and constant unitaries, up to known scalar phases. With definite Laurent parity the reductions pair into the usual $\diag(z,z^{-1})$ signal convention. This explains the standard QSP interpretation without changing the reflection-query accounting.

For (ii), put $B(z)=p((z+z^{-1})/2)$. Its Laurent exponents lie between $-d$ and $d$, and $|B(e^{i\theta})|=|p(\cos\theta)|\le1$. Part (i) therefore supplies the required two-row isometry with first row $B(w)$ and reduced degree at most $2d$. Write $W=RO$. By \cref{prop:two-reflections}(ii), $(W+W^*)/2$ commutes with $\Pi$ and its restriction to $\operatorname{ran}\Pi$ is $H/\alpha$. Every power preserves that subspace, so polynomial functional calculus gives
\[
 \left.\Pi B(W)\Pi\right|_{\operatorname{ran}\Pi}
 =\left.\Pi p((W+W^*)/2)\Pi\right|_{\operatorname{ran}\Pi}
 =p(H/\alpha).
\]
This is the selected QSP block, and \cref{thm:factor} gives at most $4d$ queries, including the constant-polynomial case $d=0$.
\end{proof}

To extend \cref{thm:qsp-reduction} from Hermitian operators to arbitrary
(possibly non-Hermitian or rectangular) block-encoded operators
$A = \Pi_L U \Pi_R$, we embed $U$ and $U^*$ into a single off-diagonal
reflection $\widetilde{O}$ on one extra qubit, paired with the block-diagonal
reflection $\widetilde{R}$ built from $\Pi_R$ and $\Pi_L$. Because the projected
Hermitian operator
$\widetilde{H} = \ketbra{0}{1}\otimes A^* + \ketbra{1}{0}\otimes A$ alternates
between $\operatorname{ran}\Pi_R$ and $\operatorname{ran}\Pi_L$ with every
power, its even powers act on right singular vectors while its odd powers map
right singular vectors to left singular vectors. Applying
\cref{thm:qsp-reduction}(ii) therefore recovers QSVT directly; related Hermitian
embeddings also appear in generalized
QSVT~\cite{Sun23}.

\begin{corollary}[QSVT via two-reflection block embedding]\label{cor:qsvt-reduction}
Let $U$ be a unitary and $\Pi_R, \Pi_L$ be orthogonal projections on $\mathcal{H}$, and let $A \coloneqq \Pi_L U \Pi_R$ have singular value decomposition $\sum_j \sigma_j \ketbra{\tilde\psi_j}{\psi_j}$ (taking $\{\ket{\psi_j}\}$ to span $\operatorname{ran}\Pi_R$, with $\sigma_j = 0$ on $\ker A \cap \operatorname{ran}\Pi_R$). On $\mathbb{C}^2 \otimes \mathcal{H}$, set $\widetilde{\Pi} \coloneqq \ketbra{0}{0}\otimes \Pi_R + \ketbra{1}{1}\otimes \Pi_L$, $\widetilde{R} \coloneqq 2\widetilde{\Pi} - I$, and $\widetilde{O} \coloneqq \ketbra{0}{1}\otimes U^* + \ketbra{1}{0}\otimes U$. Any complex polynomial $p = p_{\mathrm{even}} + p_{\mathrm{odd}}$ of degree at most $d$ with $|p(x)| \le 1$ on $[-1,1]$ admits $\Psi \in M_{2,1}(\A_2)$ of reduced degree at most $2d$ such that
\begin{align*}
  (\bra{0}_{\mathrm{qsp}}\bra{0} \otimes \Pi_R)\,\Psi(\widetilde{R}, \widetilde{O})\,(\ket{0} \otimes \Pi_R)
  &= \sum_j p_{\mathrm{even}}(\sigma_j)\ketbra{\psi_j}{\psi_j}, \\
  (\bra{0}_{\mathrm{qsp}}\bra{1} \otimes \Pi_L)\,\Psi(\widetilde{R}, \widetilde{O})\,(\ket{0} \otimes \Pi_R)
  &= \sum_j p_{\mathrm{odd}}(\sigma_j)\ketbra{\tilde\psi_j}{\psi_j},
\end{align*}
implementable via \cref{thm:factor} with ancilla dimension $2$ and at most $4d$ queries to $(\widetilde{R}, \widetilde{O})$.
\end{corollary}
\begin{proof}
The two off-diagonal blocks of $\widetilde O$ are adjoints of one another and $U$ is unitary, so $\widetilde O^*=\widetilde O$ and $\widetilde O^2=I$. Thus it is a reflection. Compressing by $\widetilde\Pi$ gives
\[
 \widetilde H=\widetilde\Pi\widetilde O\widetilde\Pi
 =\begin{pmatrix}0&A^*\\A&0\end{pmatrix}
\]
on $\operatorname{ran}\Pi_R\oplus\operatorname{ran}\Pi_L$. Its square is $\diag(A^*A,AA^*)$. Multiplying repeatedly therefore gives
\begin{align*}
 \widetilde H^{2k}\widetilde\Pi
 &=\ketbra00\otimes(A^*A)^k\Pi_R
   +\ketbra11\otimes(AA^*)^k\Pi_L,\\
 \widetilde H^{2k+1}\widetilde\Pi
 &=\ketbra01\otimes A^*(AA^*)^k\Pi_L
   +\ketbra10\otimes A(A^*A)^k\Pi_R.
\end{align*}
At $k=0$, the even identity is interpreted on the projected subspaces, so the zero eigenspaces are included.

Apply \cref{thm:qsp-reduction}(ii) to $(\widetilde R,\widetilde O)$. Its selected block is $p(\widetilde H)$ on $\operatorname{ran}\widetilde\Pi$. The $(0,0)$ block receives only even powers. On a right singular vector these powers give $\sigma_j^{2k}\ket{\psi_j}$, so this block is the stated $p_{\mathrm{even}}$ transformation. The $(1,0)$ block receives only odd powers, and $A(A^*A)^k\ket{\psi_j}=\sigma_j^{2k+1}\ket{\tilde\psi_j}$, giving the stated $p_{\mathrm{odd}}$ transformation. When $\sigma_j=0$, every odd term vanishes, independently of the choice of a left vector for that zero singular value. The degree, ancilla dimension, and query bound are exactly those of \cref{thm:qsp-reduction}(ii).
\end{proof}

\begin{remark}[Two reflections versus $N \ge 3$ reflections]\label{rem:two-vs-three}
\Cref{prop:two-reflections,thm:qsp-reduction,cor:qsvt-reduction} clarify both what carries over from single-variable QSP/QSVT and where the noncommutative multi-reflection regime begins:
\begin{itemize}
  \item \emph{Parity, grading, and query constant.} \Cref{thm:qsp-reduction,cor:qsvt-reduction} embed arbitrary bounded complex polynomials without the definite-parity restriction of a single standard QSP/QSVT sequence, since FQSP layers $e^{i\theta X_j} = \cos\theta\,I + i\sin\theta\,X_j$ mix word lengths (a flexibility also present in generalized single-variable QSP). In \cref{cor:qsvt-reduction}, the grading operator $\Gamma = \diag(I,-I)$ satisfies $\Gamma\widetilde H\Gamma = -\widetilde H$, so $[\Gamma, p_{\mathrm{even}}(\widetilde H)] = 0$ and $\{\Gamma, p_{\mathrm{odd}}(\widetilde H)\} = 0$, explaining why even polynomials preserve and odd polynomials swap the left and right singular-vector sectors. The query bound $4d$ reflects the generic factor of $2$ per degree layer in \cref{thm:factor} applied to $\deg\Psi \le 2d$, rather than the optimal constant factor in single-variable QSP/QSVT where the commutative walk $W$ is applied directly.
  \item \emph{Rank-one ($N = 2$) versus non-Abelian ($N \ge 3$) even subgroups.}
  Setting $w_j \coloneqq x_1 x_{j+1}$ ($j = 1,\ldots,N-1$), the even-length
  subgroup of $\mathbb{Z}_2^{*N}$ is the free group $\mathbb{F}_{N-1}$ of rank
  $N - 1$, giving
  $\A_N=\mathbb{C}[\mathbb{F}_{N-1}] \oplus x_1\,\mathbb{C}[\mathbb{F}_{N-1}]$.
  For $N = 2$, $\mathbb{F}_1 \cong \mathbb{Z}$ is commutative, so scalar targets
  in the even subalgebra $\mathbb{C}[w,w^{-1}]$ admit Fej\'er--Riesz completion
  with $m\le2$, and the resulting ancilla unitaries are single-qubit gates. This
  does not bound the completion dimension of general targets in $\A_2$
  (\cref{prop:two-reflection-ancilla}). For $N \ge 3$, $\mathbb{F}_{N-1}$ is
  non-Abelian, so no single walk operator parameterizes even reduced words,
  ancilla dimension $m$ becomes an independent resource that can grow with the
  target polynomial even at degree $1$ (\cref{sec:completion-lb}), and
  structured gate synthesis is required to implement the $m$-dimensional ancilla
  unitaries efficiently (\cref{sec:positivecompiler,sec:rotationcompiler}).
\end{itemize}
\end{remark}

% ==============================================================================
\section{Polynomial Completion in the Free-Reflection Algebra}\label{sec:completion}
% ==============================================================================

We now turn to the second half of the algebraic problem: given a target matrix polynomial $P \in M_{s,r}(\A_N)$ of degree $d$, when does $P/\lambda$ admit a degree-$d$ formal isometric completion, what is the smallest possible subnormalization $\lambda$, and how small can the ancilla dimension $m$ be? \Cref{sec:completion-universal} establishes minimal-subnormalization universal completion via free-product Fej\'er--Riesz theory, together with a general degree-trimming observation, and \cref{sec:global} establishes a single-qubit norm characterization and an ancilla-dimension-$(K+1)$ Hankel completion theorem for ordered product polynomials (matching ancilla-dimension lower bounds are established in \cref{sec:completion-lb}).

% ------------------------------------------------------------------------------
\subsection{Universal Completion at the Exact Reflection Norm}\label{sec:completion-universal}
% ------------------------------------------------------------------------------

For a target matrix polynomial $P \in M_{s,r}(\A_N)$ of degree at most $d$,
completing $P/\lambda$ to a degree-$d$ formal polynomial isometry is equivalent
to finding complementary polynomial rows $Q$ of degree at most $d$ satisfying
the algebraic sum-of-squares identity $\lambda^2 I_r - P^*P = Q^*Q$ in $\A_N$.
Clearly, any such completion forces $P(X)/\lambda$ to be a contraction on every
finite-dimensional reflection tuple $X$, so necessarily
$\lambda \ge \norm{P}_{\refnorm}$ (equivalently,
$\lambda^2 I_r - P(X)^*P(X) \succeq 0$ for all finite-dimensional $X$). A basic
question is whether this semantic positivity condition is also \emph{sufficient}
for a degree-$d$ algebraic completion to exist, with no gap in subnormalization.
For scalar Laurent targets in the even subalgebra of $\A_2$, the classical
Fej\'er--Riesz theorem answers in the affirmative (\cref{thm:qsp-reduction}(i)).
For arbitrary matrix targets and all $N$, the equivalence follows from
free-product Fej\'er--Riesz factorization~\cite{JKLM26,KLM25}.

\begin{theorem}[Free-product Fej\'er--Riesz factorization~{\cite[Theorem~1.1]{JKLM26}}]\label{thm:FR}
Let $S \in M_r(\A_N)$ be a self-adjoint matrix polynomial of reduced degree at most $2d$. If $S(X) \succeq 0$ for every finite-dimensional reflection tuple $X$, then $S = R^* R$ for some $R \in M_{\ell,r}(\A_N)$ with $\deg R \le d$ and $\ell \le r n_d(N)$. Strict positivity is not required.
\end{theorem}

\begin{corollary}[Exact universal subnormalization]\label{cor:norm}
Let $P \in M_{s,r}(\A_N)$ have reduced degree at most $d$.
\begin{enumerate}
  \item If $P \ne 0$, the minimum positive subnormalization $\lambda$ admitting a degree-$d$ isometric completion of $P/\lambda$ is $\lambda = \norm{P}_{\refnorm}$, and this minimum is attained.
  \item If $\norm{P}_{\refnorm} \le 1$, then $P$ admits a $(1,d,m)$-isometric completion with ancilla dimension $m \le s + r n_d(N)$, implementable with at most $2d$ indexed-reflection queries.
\end{enumerate}
\end{corollary}
\begin{proof}
Let $\Psi$ and $\Vout$ be a completion with subnormalization $\lambda$. Evaluation at any reflection tuple preserves the formal identity $\Psi^*\Psi=I_r$, so $\Psi(X)$ is an isometry. Since $\Vout^*\otimes I$ is a contraction,
\[
  \norm{P(X)}/\lambda
  =\norm{(\Vout^*\otimes I)\Psi(X)}\le1.
\]
Taking the supremum over $X$ proves the necessary inequality $\lambda\ge\norm{P}_{\refnorm}$.

Suppose first that $P\ne0$. By \cref{lem:separation}, $\lambda=\norm{P}_{\refnorm}>0$. The self-adjoint polynomial $\lambda^2I_r-P^*P$ has degree at most $2d$ and evaluates to a positive semidefinite operator on every finite-dimensional reflection tuple. Thus all hypotheses of \cref{thm:FR} hold, including at tuples where the remainder is singular. It supplies $R\in M_{\ell,r}(\A_N)$ with $\ell\le r n_d(N)$, $\deg R\le d$, and
\[
  R^*R=\lambda^2I_r-P^*P.
\]
Consequently $\Psi=\lambda^{-1}(P^T,R^T)^T$ satisfies $\Psi^*\Psi=I_r$. Selecting its first $s$ coordinates extracts $P/\lambda$. This attains the necessary lower bound on $\lambda$ and proves (i).

If $\norm{P}_{\refnorm}\le1$, use $I_r-P^*P$ instead and the same construction with $\lambda=1$. This includes $P=0$, so no division by its norm is needed. The stacked column has at most $s+r n_d(N)$ rows and degree at most $d$; \cref{thm:factor} therefore implements it in at most $2d$ queries, proving (ii).
\end{proof}

In structured constructions (such as \cref{sec:global,sec:positive}), it is often much easier to construct a low-ancilla formal isometry $\Psi$ whose degree temporarily exceeds $\deg P$. The next observation shows that any excess degree can always be removed via \cref{core:degree-reduction} without enlarging the ancilla dimension or disturbing the selected block.

\begin{observation}[Reducing the degree of a completion]\label{obs:completion-degree}
Suppose $\Vout^*\Psi=P/\lambda$, where $\Psi\in M_{m,r}(\A_N)$ is a formal polynomial isometry, $\Vout$ is an output selector, $\lambda>0$, and $\deg P\le d$ for an integer $d\ge0$. Then there is a formal polynomial isometry $\widehat{\Psi}\in M_{m,r}(\A_N)$ with
\[
  \deg\widehat{\Psi}\le d,
  \qquad \Vout^*\widehat{\Psi}=P/\lambda,
\]
and, for every reflection tuple $X$ and compatible target isometry $U$,
\[
  \norm{\widehat{\Psi}(X)-(\Vout\otimes I)U}
  =\norm{\Psi(X)-(\Vout\otimes I)U}.
\]
\end{observation}
\begin{proof}
  Suppose $k \coloneqq \deg\Psi > d$, and write $\Psi = \sum_{|w|\le k} V_w\,w$.
  Because $\deg(P/\lambda) \le d < k$, comparing the coefficient of every
  length-$k$ reduced word $w$ in $\Vout^*\Psi = P/\lambda$ gives
  $\Vout^*V_w = 0$.
  Hence every vector in $\operatorname{ran}V_w$ is orthogonal to
  $\operatorname{ran}\Vout$, so $\operatorname{ran}\Vout$ is orthogonal to
  each leading-letter subspace $\mathcal{V}_j$ and therefore lies in
  $\mathcal{V}_\perp \coloneqq (\bigoplus_{j=1}^N \mathcal{V}_j)^\perp$.
  By \cref{core:degree-reduction}\ref{item:degree-red-fix}, the formal unitary
  layer $L \in M_m(\A_N)$ acts as the identity on $\mathcal{V}_\perp$.
  Thus $L v = v$ for every $v \in \operatorname{ran}\Vout$, which yields
  $L\Vout = \Vout$.
  Left-multiplying by $L^*$ and using $L^*L = I_m$ gives $L^*\Vout = \Vout$,
  while taking adjoints of $L\Vout = \Vout$ gives $\Vout^*L^* = \Vout^*$.
  It follows that
  \begin{equation*}
    \Vout^*L^*\Psi = \Vout^*\Psi = P/\lambda.
  \end{equation*}
  By \cref{core:degree-reduction}\ref{item:degree-red-deg}, $L^*\Psi$ is a
  formal polynomial isometry with $\deg(L^*\Psi) \le k - 1$ and the same $m$
  rows.

  For a reflection tuple $X$, evaluating $L^*\Vout = \Vout$ shows that the
  unitary $L(X)^*$ fixes $\Vout\otimes I$, so
  \begin{equation*}
    \norm{L(X)^*\Psi(X) - (\Vout\otimes I)U}
    = \norm{L(X)^*\bigl(\Psi(X) - (\Vout\otimes I)U\bigr)}
    = \norm{\Psi(X) - (\Vout\otimes I)U}.
  \end{equation*}
  Each reduction thus preserves both the selected block and its coherent error.
  Since the degree decreases by at least one at each step, finitely many
  repetitions give the required $\widehat{\Psi}$.
  If $\deg\Psi \le d$ already, take $\widehat{\Psi} = \Psi$.
\end{proof}

\begin{remark}[Single square in classical QSP versus sum of squares in FQSP]\label{rem:single-vs-sos}
  For scalar Laurent targets in the even subalgebra of $\A_2$
  (\cref{thm:qsp-reduction}(i)), classical Fej\'er--Riesz factorization
  supplies a single complementary polynomial $Q(z)$ with
  $1-|B(z)|^2=|Q(z)|^2$ on the unit circle, giving $m\le2$.
  General targets in $\A_2$ need not admit such a completion
  (\cref{prop:two-reflection-ancilla}).
  For a nonzero matrix target $P\in M_{s,r}(\A_N)$ of degree at most $d$,
  \cref{cor:norm} attains the minimum subnormalization
  $\lambda=\norm{P}_{\refnorm}$ through a sum-of-squares identity
  $\lambda^2 I_r-P^*P=R^*R=\sum_{j=1}^{\ell}r_j^*r_j$, with
  $\ell\le r n_d(N)$.
  Thus the ancilla dimension $m=s+\ell$ is an independent resource,
  motivating the low-ancilla completions of \cref{sec:global} and the
  matching lower bounds of \cref{sec:completion-lb}.
\end{remark}

The distinction between scalar Laurent targets and general targets in
$\A_2$ already appears at degree one.

\begin{proposition}[Two-reflection target requiring
  ancilla dimension three]\label{prop:two-reflection-ancilla}
  Let $P=(1+x_1+x_2)/3\in\A_2$.
  Then $\norm{P}_{\refnorm}=1$, and the smallest ancilla dimension of a
  formal isometric completion of $P$ at subnormalization $1$ is $m=3$,
  even when the completion degree is unrestricted.
\end{proposition}
\begin{proof}
  The triangle inequality gives $\norm{P(X)}\le1$ for every reflection
  pair, and the scalar pair $X_1=X_2=1$ attains equality.
  Hence $\norm{P}_{\refnorm}=1$.
  A three-component completion and its output selector are
  \begin{equation*}
    \Psi=\frac1{\sqrt3}\begin{pmatrix}1\\x_1\\x_2\end{pmatrix},
    \qquad
    \Vout=\frac1{\sqrt3}\begin{pmatrix}1\\1\\1\end{pmatrix}.
  \end{equation*}
  Indeed, $x_i^*x_i=1$ gives $\Psi^*\Psi=(1+1+1)/3=1$,
  $\Vout^*\Vout=1$, and $\Vout^*\Psi=P$.

  To prove the lower bound, a completion with $m=1$ can be padded by a zero
  coordinate, together with its selector, to give one with $m=2$.
  It therefore suffices to rule out $m=2$.
  Suppose such a completion exists.
  By \cref{obs:completion-degree}, it can be replaced by one of degree at
  most one with the same selector and ancilla dimension.
  Write this completion as
  \begin{equation*}
    \Psi=v_0+v_1x_1+v_2x_2,
    \qquad v_0,v_1,v_2\in\mathbb{C}^2.
  \end{equation*}
  Comparing coefficients in $\Vout^*\Psi=P$ gives
  \begin{equation*}
    \Vout^*v_0=\Vout^*v_1=\Vout^*v_2=\frac13.
  \end{equation*}
  In particular, $v_1$ and $v_2$ are nonzero.
  In the formal identity $\Psi^*\Psi=1$, the coefficient of the reduced
  word $x_1x_2$ is $v_1^*v_2$, so $v_1^*v_2=0$.
  The nonzero orthogonal vectors $v_1,v_2$ form a basis of
  $\mathbb{C}^2$, and hence $v_0=a_1v_1+a_2v_2$ for some
  $a_1,a_2\in\mathbb{C}$.
  The coefficient of $x_i$ in $\Psi^*\Psi=1$ gives, for $i=1,2$,
  \begin{equation*}
    0=v_0^*v_i+v_i^*v_0
      =2\operatorname{Re}(v_i^*v_0)
      =2\norm{v_i}^2\operatorname{Re}(a_i).
  \end{equation*}
  Since $\norm{v_i}>0$, both $a_1$ and $a_2$ have zero real part.
  Applying the selector to the expansion of $v_0$ now gives
  \begin{equation*}
    \frac13=\Vout^*v_0
      =a_1\Vout^*v_1+a_2\Vout^*v_2
      =\frac{a_1+a_2}{3}.
  \end{equation*}
  The right-hand side has zero real part, whereas the left-hand side is
  positive real, a contradiction.
  Together with the displayed three-component completion, this proves
  that the minimum ancilla dimension is three.
\end{proof}

% ------------------------------------------------------------------------------
\subsection{Single-Qubit Norm Characterization and Low-Ancilla Completion for Ordered Product Polynomials}\label{sec:global}
% ------------------------------------------------------------------------------

The universal ancilla-dimension bound $s + r n_d(N)$ in \cref{cor:norm} grows exponentially with degree $d$. For ordered product polynomials, we reduce the evaluation of the universal
reflection norm to a univariate optimization problem.
This yields a $(K+2)\times(K+2)$ semidefinite program and an isometric
completion with ancilla dimension at most $K+1$.

Fix positive weights $w_1,\ldots,w_K > 0$ and define the generating polynomial
\begin{equation}\label{eq:weighted-gen}
  Q(t,X) \coloneqq \prod_{j=K}^{1}(I - i t w_j X_j) = \sum_{k=0}^{K} t^k Q_k(X),
  \qquad
  N(t) \coloneqq \prod_{j=1}^{K}\sqrt{1 + w_j^2 t^2},
\end{equation}
where each homogeneous component
\[
  Q_k(X) = (-i)^k \sum_{K \ge j_k > \cdots > j_1 \ge 1} w_{j_k}\cdots w_{j_1}\, X_{j_k}\cdots X_{j_1}
\]
sums all length-$k$ products of reflections in descending index order, weighted by $w_{j_k}\cdots w_{j_1}$. We call a linear combination $P = \sum_{k=0}^d b_k Q_k$ ($0 \le d \le K$) an \emph{ordered product polynomial}: every word preserves the chronological order $K \ge j_k > \cdots > j_1 \ge 1$ of an ordered product, and its coefficient depends only on its length $k$ (via $b_k$) and the generator weights $w_j$. Crucially, because each factor $I - i t w_j X_j$ satisfies $(I + i t w_j X_j)(I - i t w_j X_j) = (1 + w_j^2 t^2)I$, the generating polynomial obeys the scalar identity $Q(t,X)^* Q(t,X) = N(t)^2 I$ for all $t \in \mathbb{R}$.
This identity reduces the completion problem from $O(K^d)$ word coordinates
to the $K+1$ components $Q_0,\ldots,Q_K$.

We treat $X_1,\ldots,X_K$ as distinct free reflection generators (any formal completion identity remains valid if some generators are later identified). This single family encompasses both algorithmic targets of the paper: setting $w_j = \tan\theta_j$ produces the ordered rotations $\prod_{j=K}^1 (c_j I - i s_j X_j)$ of \cref{sec:hard,sec:rotationcompiler} and their truncations, while the equal-weight case $w_j \equiv 1$ corresponds via the Cayley transform $z = (1 - it)/(1 + it)$ to the failure-counting polynomials of \cref{sec:positive}. The theorem below gives a general completion with minimal subnormalization and ancilla dimension at most $K+1$ via a semidefinite program; \cref{sec:hard,sec:positive,sec:rotationcompiler} construct explicit, SDP-free instances within this family.

For $P = \sum_{k=0}^d b_k Q_k$ ($0 \le d \le K$), let $b \coloneqq (b_0,\ldots,b_d,0,\ldots,0)^T \in \mathbb{C}^{K+1}$ denote its zero-padded coefficient vector, and let $[t^n] N(t)^2$ denote the coefficient of $t^n$ in $N(t)^2$.

\begin{theorem}[Single-qubit norm characterization and Hankel completion for ordered product polynomials]\label{thm:hankel}
Let $w_1,\ldots,w_K > 0$, let $Q(t,X) = \sum_{k=0}^{K} t^k Q_k(X)$ and $N(t)$ be defined by \eqref{eq:weighted-gen} in distinct free generators, and let $P = \sum_{k=0}^d b_k Q_k \ne 0$ with $0 \le d \le K$. Denote by $\boldsymbol{\sigma} = (\sigma_x,\sigma_y,\sigma_z)$ the vector of Pauli matrices on $\mathbb{C}^2$.
\begin{enumerate}
  \item \emph{Single-qubit norm characterization.} For every finite-dimensional reflection tuple $X = (X_1,\ldots,X_K)$ on a Hilbert space $\mathcal{H}$ and every pair of unit vectors $\phi,\psi \in \mathcal{H}$, there exist unit vectors $\boldsymbol{n}_1,\ldots,\boldsymbol{n}_K \in S^2$ and a unit vector $v_0 \in \mathbb{C}^2$ such that the traceless single-qubit reflections $\widetilde{X}_j \coloneqq \boldsymbol{n}_j \cdot \boldsymbol{\sigma}$ satisfy
  \[
    \ip{\phi}{Q(t,X)\psi} = \bra{0} Q(t,\widetilde{X}) \ket{v_0}
    \qquad\text{for all } t \in \mathbb{R}.
  \]
  In particular, the universal reflection norm of $P$ is attained by traceless single-qubit reflections:
  \begin{equation}\label{eq:single-qubit-norm}
    \norm{P}_{\refnorm}
    = \max_{\boldsymbol{n}_1,\ldots,\boldsymbol{n}_K \in S^2}
      \norm{P(\boldsymbol{n}_1\cdot\boldsymbol{\sigma},\ldots,\boldsymbol{n}_K\cdot\boldsymbol{\sigma})}.
  \end{equation}
  \item \emph{Scalar norm characterization.} The universal reflection norm equals the univariate extremum
  \begin{equation}\label{eq:hankel-scalar-norm}
    \norm{P}_{\refnorm}
    = \max\left\{
        \left|\sum_{k=0}^{d} b_k h_k\right| :
        h(t) = \sum_{k=0}^{K} h_k t^k,\;
        |h(t)| \le N(t)\text{ for all } t \in \mathbb{R}
      \right\}.
  \end{equation}
  \item \emph{Exact Hankel SDP.} The squared norm $\norm{P}_{\refnorm}^2$ is the attained optimum of the semidefinite program
  \begin{equation}\label{eq:hankelsdp}
    \begin{aligned}
      \operatorname*{minimize}_{\gamma,\, g_0,\ldots,g_{2K} \in \mathbb{R}} \quad & \gamma \\[3pt]
      \text{subject to} \quad
      & \begin{pmatrix} G & \bar{b} \\ b^T & \gamma \end{pmatrix} \succeq 0, \\[4pt]
      & G = (g_{k+\ell})_{k,\ell=0}^{K}, \\[2pt]
      & \sum_{n=0}^{2K} g_n [t^n] N(t)^2 = 1,
    \end{aligned}
  \end{equation}
  whose matrix constraint has size $(K+2)\times(K+2)$.
  \item \emph{Degree-preserving low-ancilla completion.} The normalized polynomial $P / \norm{P}_{\refnorm}$ admits a $(1,d,m)$-isometric completion with ancilla dimension $m \le K+1$. Moreover, if $K \ge 1$ and $\norm{P}_{\refnorm} \le 1$, then $P$ itself admits a $(1,d,m)$-isometric completion with $m \le K+1$.
\end{enumerate}
\end{theorem}

The proof of \cref{thm:hankel} follows the reduction chain from high-dimensional noncommutative optimization to low-dimensional completion in three stages. First, the identity $Q(t,X)^*Q(t,X) = N(t)^2 I$ bounds every matrix element $h(t) = \ip{\phi}{Q(t,X)\psi}$ by $N(t)$ on $\mathbb{R}$, and a single-qubit polynomial factorization reproduces any such $h(t)$ using traceless single-qubit reflections $\widetilde{X}_j = \boldsymbol{n}_j \cdot \boldsymbol{\sigma}$ (\cref{prop:2d-realization,thm:weightednorm}), establishing (i) and (ii). Second, Hahn--Banach duality converts the univariate extremum \eqref{eq:hankel-scalar-norm} into a $(K+1)\times(K+1)$ positive semidefinite Hankel matrix $G$ (\cref{core:hankel-duality}), establishing (iii) and yielding via Gram factorization $G = V^*V$ a degree-$K$ formal isometry $\Phi = \sum_{k=0}^K v_k \otimes Q_k$ of ancilla dimension at most $K+1$. Third, \cref{lem:hankel-attenuation} adjusts $G$ so that the output selector has unit norm when $\norm{P}_{\refnorm} < 1$ and $G$ has full rank, and \cref{obs:completion-degree} trims the degree from $K$ to at most $d$, proving (iv). The supporting lemmas and complete proof of \cref{thm:hankel} are given in \cref{app:hankel-proof}. For arbitrary unequal rotation angles $\theta_1,\ldots,\theta_K \in [0,\pi/2]$, an explicit SDP-free single-remainder completion of the degree-$(p-1)$ hard truncation, together with its extension to general ordered degree-one contractions, is recorded in \cref{sec:hard}.

Supplementary hard-cutoff constructions (maximum-index profile invariance, block-sequential synthesis, and conditional shifted-Cauchy synthesis) are collected in \cref{app:supplementary}.

% ------------------------------------------------------------------------------
\subsection{Lower Bounds on Ancilla Dimension}\label{sec:completion-lb}
% ------------------------------------------------------------------------------

We next show that both ancilla-dimension upper bounds in \cref{sec:completion-universal,sec:global} reflect inherent structural limits: the linear-in-$K$ ancilla dimension of \cref{thm:hankel} is asymptotically tight whenever $d = o(K)$, whereas general ordered multiaffine polynomials can require exponentially large ancilla dimension.

\begin{proposition}[Ancilla-dimension lower bounds]\label{prop:width}
The following lower bounds hold for degree-preserving formal isometric completions over distinct free generators:
\begin{enumerate}
  \item If $1 \le d \le K$, $b_d \ne 0$, and all $w_j > 0$, every degree-$d$ isometric completion of a nonzero scalar multiple of $\sum_{k=0}^d b_k Q_k$ has ancilla dimension at least $K - d + 1$.
  \item For every $n \ge r \ge 1$, there exists a universally contractive ordered multiaffine polynomial of degree $2r$ in $2n$ reflections whose every degree-$2r$ isometric completion has ancilla dimension at least $\binom{n}{r}$.
\end{enumerate}
\end{proposition}
\begin{proof}
For (i), let $\Psi$ be such a completion. For each $j\in\{d,\ldots,K\}$, choose a descending length-$d$ word with first letter $x_j$. Its coefficient in $Q_d$ is $(-i)^d$ times a product of positive weights, so its target coefficient is nonzero because $b_d\ne0$ and the selected scalar multiple is nonzero. Consequently its coefficient in $\Psi$ is nonzero as well: applying the output selector to a zero coefficient could not give that target coefficient. Thus each leading-letter subspace $\mathcal V_j$ is nonzero. By \cref{prop:leading-coupling}, these $K-d+1$ subspaces are mutually orthogonal in $\mathbb C^m$. Each has dimension at least one, giving $m\ge K-d+1$.

For (ii), choose disjoint alphabets $x_1,\ldots,x_n$ and $y_1,\ldots,y_n$. For an $r$-subset $S$, let $u_S$ and $v_S$ be its descending words in the respective alphabets, and put
\[
 P=\binom nr^{-1}\sum_{|S|=r}v_Su_S.
\]
Order all $y$ letters after all $x$ letters, so every summand is an ordered multiaffine word of length $2r$. Distinct subsets give distinct reduced words. Each word evaluates to a unitary, and their coefficients are positive and sum to one, so the triangle inequality gives $\norm P_{\refnorm}\le1$.

Factor any degree-$2r$ completion by \cref{thm:factor}. Since its selected block has degree exactly $2r$, the factorization must contain exactly $2r$ degree-one layers; fewer layers cannot produce such a word. A term of length $2r$ must choose a degree-one term from every layer and have no cancellation. Split the product into two groups of $r$ layers. The coefficient of each concatenation $v_Tu_S$ is therefore the product of a row, indexed by $v_T$, and a column, indexed by $u_S$, with the intermediate index in $\mathbb C^m$. Thus the matrix of these target coefficients factors through $\mathbb C^m$ and has rank at most $m$. For the prescribed $P$ it is $\binom nr^{-1}I$, whose rank is $\binom nr$. This proves the second lower bound, independently of the other rows in the completion.
\end{proof}

% ==============================================================================
\section{Noncommutative Quantum Fast-Forwarding}\label{sec:positive}
% ==============================================================================

Quantum fast-forwarding uses low-degree polynomials to approximate many steps of a contractive evolution. For powers $P^K$ of a single Hermitian or reversible operator, Chebyshev polynomials achieve a quadratic speedup via single-variable QSP/QSVT~\cite{AS19,GTC21}. An ordered product of noncommuting operators presents a harder problem: the factors need not share an eigenbasis, and their chronological order must be preserved by the approximation. We show that a univariate polynomial can instead act on the \emph{number of failures} in an ordered product, yielding a low-degree reflection polynomial with subnormalization $1$ that preserves the order of every word.

Throughout this section, $Q_1,\ldots,Q_K$ are arbitrary orthogonal projectors on $\mathcal{H}_S$ (with no commutation or smoothness assumed), $P_j \coloneqq I - Q_j$ are their complementary projectors, and we access them via the corresponding reflections $X_j \coloneqq I - 2Q_j = 2P_j - I$.

% ------------------------------------------------------------------------------
\subsection{Approximating Ordered Positive Products via Failure-Counting Polynomials}\label{sec:poisson-filter}
% ------------------------------------------------------------------------------

For $0 < \eta \le 1$, set $\rho \coloneqq 1 - \eta \in [0,1)$. Expanding the target ordered product by the number of $Q_j$ factors gives
\[
  F(\rho) \coloneqq \prod_{j=K}^{1}(I - \eta Q_j)
  = \prod_{j=K}^{1}(P_j + \rho Q_j)
  = \sum_{n=0}^{K} \rho^n F_n,
  \qquad
  F_n \coloneqq \sum_{\substack{b \in \{0,1\}^K \\ |b| = n}} \prod_{j=K}^{1} P_j^{1-b_j} Q_j^{b_j}.
\]
For any univariate scalar polynomial $q$ of degree at most $d$, define the failure-counting polynomial
\[
  B_q \coloneqq \sum_{n=0}^{K} q(n) F_n.
\]
Since $\deg B_q \le \deg q \le d$ (verified below), approximating $F(\rho)$ reduces to approximating $n \mapsto \rho^n$ on $\{0,\ldots,K\}$ by a degree-$d$ scalar polynomial $q$.

\begin{proposition}[Failure-counting polynomial approximation and completion]\label{ff:poisson-completion}
Let $0 < \eta \le 1$, $\rho \coloneqq 1 - \eta$, and $0 \le d \le K$. There exists an explicit univariate scalar polynomial $\widehat{q}_d$ of degree at most $d$ such that $B_{\widehat{q}_d} = \sum_{n=0}^K \widehat{q}_d(n) F_n$ has reflection degree at most $d$ and satisfies:
\begin{enumerate}
  \item \emph{Isometric completion.} $B_{\widehat{q}_d}$ admits a $(1, d, K+1)$-isometric completion with a unit output selector, and hence can be implemented in at most $2d$ queries by \cref{thm:factor}.
  \item \emph{Approximation error.} For any $0 < \varepsilon \le 1/3$ and $K\eta \ge 1$, taking degree
  \[
    d = O\!\left(\min\!\left\{K,\ \sqrt{K\eta\log(1/\varepsilon)} + \frac{\log(1/\varepsilon)}{\log\!\bigl(e + \log(1/\varepsilon)/(K\eta)\bigr)}\right\}\right)
  \]
  achieves $\norm{B_{\widehat{q}_d} - \prod_{j=K}^{1}(I - \eta Q_j)}_{\refnorm} \le \varepsilon$. At $\eta = 1$, taking $d = O(\min\{K, \sqrt{K\log(1/\varepsilon)}\})$ suffices.
\end{enumerate}
\end{proposition}
\begin{proof}
Define the failure-counting generating polynomial
\begin{equation}\label{eq:failure}
 F(z)=\prod_{j=K}^1(P_j+zQ_j)=\sum_{n=0}^Kz^nF_n.
\end{equation}
The operator $z\frac{d}{dz}$ sends $z^n$ to $nz^n$, so this identity gives
\begin{equation}\label{eq:failuredegree}
 B_q=\left.q\!\left(z\frac{d}{dz}\right)F(z)\right|_{z=1},
 \qquad \deg B_q\le d.
\end{equation}
For the degree assertion, expand $q$ in the falling-factorial basis. The operator corresponding to the basis polynomial $n^{\underline k}$ is $z^k\frac{d^k}{dz^k}$. In $F(z)=\prod_{j=K}^1(I+(z-1)Q_j)$, its value at $z=1$ is $k!$ times the sum of all ordered products of $k$ distinct $Q_j$. Each $Q_j=(I-X_j)/2$ has reflection degree one. Thus every term coming from a degree-$d$ scalar polynomial has reflection degree at most $d$.

For completion and error control, use the positive definite matrix $G_\rho=(\rho^{|i-j|})_{i,j=0}^K$ and its associated norm
\begin{equation}\label{eq:sobolev}
 \norm q_\rho^2=q^*G_\rho^{-1}q
 =|q(0)|^2+\frac{1}{1-\rho^2}\sum_{n=1}^K|q(n)-\rho q(n-1)|^2.
\end{equation}
To verify the inverse-norm formula, apply the invertible lower-triangular map taking $q$ to $q(0)$ and $(q(n)-\rho q(n-1))/\sqrt{1-\rho^2}$. Applied to the covariance $G_\rho$, its rows have Gram matrix $I$: the diagonal differences have variance $1-\rho^2$, and distinct differences have zero covariance. Hence its squared Euclidean norm is $q^*G_\rho^{-1}q$. This also proves positive definiteness, including at $\rho=0$.

The Poisson probability measure
\[
 d\mu_\rho(t)=\frac{1-\rho^2}{|e^{it}-\rho|^2}\frac{dt}{2\pi}
\]
has moments $\int e^{int}d\mu_\rho(t)=\rho^{|n|}$, as follows by expanding both geometric series in its density. Factor $G_\rho=C^*C$ with invertible $C$, and set $\Phi=C(F_0,\ldots,F_K)^T$. Each $P_j+e^{it}Q_j$ is formally unitary, since $P_jQ_j=Q_jP_j=0$ and $P_j+Q_j=I$. Their ordered product is therefore unitary, even though different factors need not commute. Integrating its Gram identity gives
\[
 \Phi^*\Phi=\sum_{i,j=0}^K\rho^{|i-j|}F_i^*F_j=I.
\]
For any value vector $q$, the unique selector $e$ satisfying $C^*e=\bar q$ extracts $e^*\Phi=\sum_nq(n)F_n=B_q$. Since $G_\rho$ is real, $\norm e^2=\bar q^*G_\rho^{-1}\bar q=\norm q_\rho^2$. Consequently
\[
 \norm{B_q}_{\refnorm}\le\norm q_\rho,
 \qquad \norm{B_q-F(\rho)}_{\refnorm}\le\norm{q-v_\rho}_\rho,
 \qquad v_\rho=(\rho^n)_{n=0}^K.
\]
Here $F(\rho)=B_{v_\rho}$, and the second inequality applies the first to the difference of the selectors.

Let $q_d$ be the orthogonal projection of $v_\rho$ onto polynomial value vectors of degree at most $d$, and put
\[
 E_d=\norm{v_\rho-q_d}_\rho,
 \qquad \widehat q_d=q_d/\norm{q_d}_\rho.
\]
The first column of $G_\rho$ is $v_\rho$, so $G_\rho^{-1}v_\rho=e_0$ and $\norm{v_\rho}_\rho=1$. Its inner product with the constant polynomial is one; hence its projection onto a subspace containing the constants is nonzero. Thus the normalization is defined. Orthogonal projection also gives
\[
 \norm{q_d}_\rho^2=1-E_d^2,
 \qquad \langle q_d,v_\rho\rangle_\rho=\norm{q_d}_\rho^2.
\]
Expanding the squared distance between the two unit vectors now yields
\begin{equation}\label{ff:eq-normalized-error}
 \norm{B_{\widehat q_d}-F(\rho)}_{\refnorm}^2
 \le\norm{\widehat q_d-v_\rho}_\rho^2
 =2(1-\sqrt{1-E_d^2})\le2E_d^2.
\end{equation}
The last inequality uses $1-\sqrt{1-x}=x/(1+\sqrt{1-x})\le x$ for $0\le x\le1$.

The selector for $\widehat q_d$ has norm one. Thus $\Phi$, together with this selector, is a completion in $K+1$ coordinates. Its initial degree is at most $K$, whereas the selected block has degree at most $d$ by \eqref{eq:failuredegree}. Apply \cref{obs:completion-degree} to reduce the whole column to degree $d$, and then \cref{thm:factor} uses at most $2d$ queries. This proves (i). The scalar estimates in \cref{app:hahn-christoffel}, derived from \cref{lem:poissonerror} below, give $E_d^2\le\varepsilon^2/2$ at the degree in (ii). At $\eta=1$, \cref{lem:christoffel} gives the sharper bound $E_d^2\le e^{-(d+1)^2/(2K+1)}$. At $d=K$, polynomial interpolation gives $q_d=v_\rho$, so the error is zero. Together with \eqref{ff:eq-normalized-error}, these estimates prove (ii).
\end{proof}

Combining \cref{ff:poisson-completion} with FQSP layer factorization (\cref{thm:factor}) immediately yields our fast-forwarding algorithm for equal-strength positive contractions.

\begin{theorem}[Equal-strength positive fast-forwarding]\label{thm:equalpositive}
Let $Q_1,\ldots,Q_K$ be arbitrary orthogonal projectors, let $0 < \eta \le 1$ with $K\eta \ge 1$, and let $0 < \varepsilon \le 1/3$. Given controlled indexed access to $I - 2Q_j$, there is a quantum algorithm that implements a $(1, \lceil\log_2 K\rceil + O(1), \varepsilon)$-block encoding of $\prod_{j=K}^1 (I - \eta Q_j)$ with ancilla dimension at most $K+1$ using
\[
  O\!\left(\min\!\left\{K,\ \sqrt{K\eta\log(1/\varepsilon)} + \frac{\log(1/\varepsilon)}{\log\!\bigl(e + \log(1/\varepsilon)/(K\eta)\bigr)}\right\}\right)
\]
indexed-reflection queries.
\end{theorem}

At $\eta = 1$ ($\rho = 0$), the target specializes to $F(0) = P_K \cdots P_1$, the weighted norm \eqref{eq:sobolev} reduces to the ordinary Euclidean norm ($G_0 = I_{K+1}$), and the query complexity is worst-case optimal.

\begin{corollary}[Query-optimal ordered-projector fast-forwarding]\label{thm:projectors}
Let $P_1,\ldots,P_K$ be arbitrary orthogonal projectors and $0 < \varepsilon \le 1/3$. Given controlled indexed access to $2P_j - I$, there is a quantum algorithm that implements a $(1, \lceil\log_2 K\rceil + O(1), \varepsilon)$-block encoding of $P_K \cdots P_1$ with ancilla dimension at most $K+1$ using worst-case optimal query complexity
\[
  \Theta\!\left(\min\bigl\{K,\ \sqrt{K\log(1/\varepsilon)}\bigr\}\right).
\]
\end{corollary}
\begin{proof}
Set $\eta=1$ in the construction of \cref{ff:poisson-completion}, so $\rho=0$ and $F(0)=P_K\cdots P_1$. By \cref{lem:christoffel}, choosing $d+1\ge\sqrt{(2K+1)\log(2/\varepsilon^2)}$ makes the normalized block error at most $\varepsilon$. If this choice reaches $K$, take $d=K$, where the construction is exact. The degree-$d$ completion uses $K+1$ coordinates and at most $2d$ queries. The structured implementation in \cref{thm:positivegates}, proved below, places occurrence addresses in the active ancilla register and gives the stated $\lceil\log_2K\rceil+O(1)$ physical ancilla bound.

For the lower bound, let every $P_j$ be the scalar $0$ or $1$. Their product is
$\mathrm{AND}_K$, and the corresponding reflection is $2P_j-1\in\{-1,1\}$. The
real part of a selected block of any $q$-query circuit is a real polynomial of
degree at most $q$ on these Boolean inputs, by \cref{lem:querydegree} and its
scalar-oracle observation. Block error at most $\varepsilon$ makes this
polynomial an $\varepsilon$-uniform approximant to $\mathrm{AND}_K$. Its
approximate degree is
$\Theta(\min\{K,\sqrt{K\log(1/\varepsilon)}\})$~\cite{dW08,She09}. Changing
between $\{0,1\}$ and $\{-1,1\}$ variables is affine and preserves degree. This
proves the matching query lower bound.
\end{proof}

% ------------------------------------------------------------------------------
\subsection{Sublinear-Gate Circuit Synthesis via Binary-Tree Rotations}\label{sec:positivecompiler}
% ------------------------------------------------------------------------------

Low polynomial degree controls query complexity, but achieving sublinear \emph{gate} complexity requires synthesizing the $(K+1)$-dimensional ancilla unitaries without dense matrix decompositions. For the Poisson completion, we prove that every ancilla basis change reduces to a sequence of two-level Givens rotations sharing a single common state, whose closed-form prefix norms allow a logarithmic-depth binary-tree synthesis with polylogarithmic gate overhead per query.

\begin{theorem}[Sublinear-gate circuit synthesis for ordered positive products]\label{thm:positivegates}
Let $Q_1,\ldots,Q_K$ be arbitrary orthogonal projectors, let $0 < \eta \le 1$ with $K\eta \ge 1$, and let $0 < \varepsilon \le 1/3$. Given controlled indexed access to $I - 2Q_j$ (with oracle addresses held in the active ancilla register; external address conversion is charged separately), there is a quantum algorithm that implements a $(1, \lceil\log_2 K\rceil + O(1), \varepsilon)$-block encoding of $\prod_{j=K}^1 (I - \eta Q_j)$ using
\[
  O\!\left(\min\!\left\{K,\ \sqrt{K\eta\log(1/\varepsilon)} + \frac{\log(1/\varepsilon)}{\log\!\bigl(e + \log(1/\varepsilon)/(K\eta)\bigr)}\right\}\right)
\]
indexed-reflection queries,
\begin{equation}\label{eq:positivegates}
  O\!\left(
    \min\!\left\{K,\ \sqrt{K\eta\log(1/\varepsilon)}
    + \frac{\log(1/\varepsilon)}
      {\log\!\bigl(e + \log(1/\varepsilon)/(K\eta)\bigr)}\right\}
    \log^2(K+1)\log\frac{K+1}{\varepsilon}
  \right)
\end{equation}
additional elementary gates, and $\lceil\log_2 K\rceil + O(1)$ ancilla qubits.
\end{theorem}

The exact first-failure circuit is also available for every allowed input,
using $O(K)$ queries and $O(K\log(K+1))$ additional gates with the same
ancilla bound.

In particular, at $\eta = 1$, constant-error ordered-projector fast-forwarding of $P_K \cdots P_1$ uses $O(\sqrt{K}\log^3 K)$ additional gates. Underlying \cref{thm:positivegates} is a per-degree synthesis bound: for any $0 \le d < K$ and $0 < \delta \le 1/2$, the degree-$d$ Poisson completion of \cref{ff:poisson-completion} is implemented to coherent error at most $\delta$ using $O(d)$ queries, $O((d+1)\log^2(K+1)\log\frac{K+1}{\delta})$ additional gates, and $\lceil\log_2 K\rceil + O(1)$ ancilla qubits. This synthesis proceeds in three stages.
\begin{enumerate}
  \item \emph{Closed-form prefix norms.} Changing variables via $x = \cot(t/2)$ maps the Poisson moment space to orthogonal polynomials under an explicit even weight $d\omega_h(x)$, whose monic squared norms $a_r^{(h)}$ admit a closed-form continued-fraction evaluation (\cref{lem:prefixnorm}) and satisfy a simple prefix-difference identity (\cref{ff:prefix-differences}).
  \item \emph{Shared-state Givens rotations and binary-tree merging.} Prefix locality of moment-space degree reduction decomposes every $(K+1)$-dimensional ancilla basis change (as well as endpoint state preparation and output selection) into a descending sequence of two-level Givens rotations sharing a single common state, with consecutive cosines $\sqrt{a_{r-1}^{(k)}/a_{r-1}^{(k-1)}}$ (\cref{prop:one-carry}). By recursively merging adjacent pairs, we factor each length-$K$ sequence into $O(\log(K+1))$ levels of disjoint multiplexed rotations on a binary tree (\cref{lem:dyadic-merge,fig:dyadictree}).
  \item \emph{Analyticity and shared-phase scalar QSP.} Partitioning each tree level into a sparse binary prefix tree yields merged rotation angles that extend analytically to uniform complex disks (\cref{lem:analytic,lem:merge-analytic}). A prefix-to-suffix bit permutation aligns all leaves onto a single shared binary phase gradient, so each tree level is synthesized to coherent error $\delta'$ in $O(\log^2(K+1) + \log(K+1)\log(1/\delta'))$ elementary gates via scalar QSP (\cref{lem:sharedphase}). Summing across $O((d+1)\log(K+1))$ levels gives $O((d+1)\log^2(K+1)\log\frac{K+1}{\delta})$ gates, and choosing $d$ via \cref{ff:poisson-completion} at error $\varepsilon/2$ with $\delta = \varepsilon/2$ yields \eqref{eq:positivegates}.
\end{enumerate}
The complete proof of \cref{thm:positivegates}, together with the supporting lemmas for all three stages, is given in \cref{app:positivegates-proof}.

% ------------------------------------------------------------------------------
\subsection{Unequal Strengths, Positive Block Encodings, and Ground-Space Filters}\label{sec:unequal}
% ------------------------------------------------------------------------------

We record three immediate extensions of equal-strength positive fast-forwarding: unequal attenuation strengths, arbitrary positive contractions, and detectability-lemma ground-space filters. First, Bernoulli sampling extends \cref{thm:projectors} to independently chosen strengths $\eta_1,\ldots,\eta_K \in [0,1]$, replacing $K\eta$ with the total weight $\sum_{j=1}^K \eta_j$.

\begin{proposition}[Unequal-strength Bernoulli compression]\label{prop:unequal}
Let $Q_1,\ldots,Q_K$ be arbitrary orthogonal projectors and $\eta_1,\ldots,\eta_K \in [0,1]$. For $0 < \varepsilon \le 1/3$, there is a quantum algorithm that implements a $(1, a', \varepsilon)$-block encoding of $\prod_{j=K}^1 (I - \eta_j Q_j)$ (for some finite ancilla size $a'$) using
\[
  O\!\left(\min\!\left\{K,\ \sqrt{\max\!\left\{1,\sum_{j=1}^{K}\eta_j\right\}\log(1/\varepsilon)}
  + \frac{\log(1/\varepsilon)}{\log\!\left(e + \dfrac{\log(1/\varepsilon)}{\max\{1,\sum_{j=1}^K \eta_j\}}\right)}\right\}\right)
\]
indexed-reflection queries.
\end{proposition}
\begin{proof}
Write $P_j=I-Q_j$ and choose each index $j$ independently with probability $\eta_j$. Expanding the expectation in descending index order gives
\[
 \mathbb E_S\!\left[\prod_{j\in S}^{\leftarrow}P_j\right]
 =\prod_{j=K}^1\bigl((1-\eta_j)I+\eta_jP_j\bigr)
 =\prod_{j=K}^1(I-\eta_jQ_j).
\]
Independence justifies factoring the expectation; no commutativity is used. Put $s=\max\{1,\sum_j\eta_j\}$ and $L=\log(1/\varepsilon)$.

If $L\le s$, a Chernoff bound gives $\Pr(|S|>Cs)\le\varepsilon/2$ for a sufficiently large absolute constant $C$. For example, the exponential-moment bound $\Pr(|S|\ge t)\le(e s/t)^t$ gives this after increasing $C$. Replace the products on the discarded event by the zero operator. Since every projector product has norm at most one, this changes the expectation by at most $\varepsilon/2$. On the retained event apply \cref{thm:projectors} at error $\varepsilon/2$, padding query sequences to their common maximum length. This uses $O(\sqrt{sL})$ queries, with total error at most $\varepsilon$.

If $L>s$, choose $p$ with $s^p/p!\le\varepsilon$. Indeed,
\[
 \Pr(|S|\ge p)\le\mathbb E\binom{|S|}{p}
 =\sum_{|A|=p}\prod_{j\in A}\eta_j
 \le\frac{(\sum_j\eta_j)^p}{p!}\le\frac{s^p}{p!}.
\]
Keep exact products for $|S|<p$ and use zero otherwise. By \cref{lem:factorial}, $p=O(s+L/\log(e+L/s))$; when $L>s$, the $s$ term is absorbed by the second term. This is bounded by the displayed query expression. Exact synthesis of the full length-$K$ product gives the alternative $O(K)$ bound.

To implement the expectation coherently, prepare a register with amplitudes equal to square roots of the subset probabilities, apply the corresponding controlled block encodings, and unprepare the register. Its zero block is precisely the probability-weighted sum, so its subnormalization is one. The zero branch has an exact unitary block encoding, and all branches can be padded to a common query count. This construction uses finitely many ancillae; no bound on their number or on the gate count is asserted here.
\end{proof}

Unlike single-operator fast-forwarding~\cite{AS19,GTC21}, which applies only to powers $A^K$ of a fixed operator, alternating reflection block encodings with the zero-ancilla projection extends \cref{thm:projectors,thm:positivegates} to ordered products $A_K \cdots A_1$ of arbitrary noncommuting positive contractions with quadratic query speedup in $K$ and sublinear gate complexity.

\begin{corollary}[Positive block-encoding fast-forwarding]\label{cor:posbe}
Let $0 \preceq A_j \preceq I$, and suppose indexed reflections $X_j$ block-encode $2A_j - I$ on a common $a$-qubit zero-ancilla projection $\Pi$. For $0 < \varepsilon \le 1/3$, there is a quantum algorithm that implements a $(1, a + \lceil\log_2(2K+1)\rceil + O(1), \varepsilon)$-block encoding of $A_K \cdots A_1$ using $O(\min\{K,\sqrt{K\log(1/\varepsilon)}\})$ queries and $O(\min\{K,\sqrt{K\log(1/\varepsilon)}\}[a + \log^2(K+1)\log((K+1)/\varepsilon)])$ additional gates.
\end{corollary}
\begin{proof}
Let $P_j=(I+X_j)/2$. Since $X_j$ is a reflection, $P_j$ is an orthogonal projector. On the common zero-ancilla subspace,
\[
 \Pi P_j\Pi=\tfrac12\bigl(\Pi+\Pi X_j\Pi\bigr)=A_j.
\]
Inserting $\Pi$ between every pair of factors therefore gives
\[
 \left.\Pi P_K\Pi\cdots\Pi P_1\Pi\right|_{\operatorname{ran}\Pi}
 =A_K\cdots A_1.
\]
Apply \cref{thm:projectors,thm:positivegates} to this ordered list of $2K+1$ projectors. Restricting its approximating block to $\operatorname{ran}\Pi$ cannot increase the operator error. The associated reflections are the input reflections $X_j$ and the known zero-ancilla reflection $2\Pi-I$. Selecting the two types requires a constant number of flags; the latter reflection costs $O(a)$ elementary gates per use. Thus the number of physical input-oracle queries is $O(\min\{K,\sqrt{K\log(1/\varepsilon)}\})$, and adding the known-reflection cost to the structured synthesis cost gives the stated gate count. The original $a$ block qubits, the occurrence register for $2K+1$ positions, and the constant number of flags give the claimed space bound.
\end{proof}

Finally, consider a frustration-free local Hamiltonian $H = \sum_{j=1}^K Q_j$,
where each $Q_j$ is a local orthogonal projector and $P_{\mathrm{GS}}$ projects
onto the ground space $\ker H$ (so $P_j \coloneqq I - Q_j$ satisfies
$P_j P_{\mathrm{GS}} = P_{\mathrm{GS}}$). The detectability
lemma~\cite{AALV09,AAV16} shows that the ordered product
$F \coloneqq P_K \cdots P_1$ of these local ground-space projectors contracts
the orthogonal complement of $\ker H$, obeying
$\norm{F - P_{\mathrm{GS}}} \le \sigma < 1$ (with $1 - \sigma$ determined by the
spectral gap of $H$ and its interaction degree). Directly iterating $F^r$ to
approximate $P_{\mathrm{GS}}$ uses $O(K\log(1/\varepsilon)/(1-\sigma))$ local
projector queries, while single-variable fast-forwarding in $r$ alone still pays
linear cost $K$ per application of $F$. Treating $F^r$ as a single length-$Kr$
ordered projector product yields a quadratic speedup in both $K$ and
$1/(1-\sigma)$.

\begin{corollary}[Detectability-lemma ground-space filter]\label{cor:detectability}
Suppose $F \coloneqq P_K \cdots P_1$ satisfies $F P_{\mathrm{GS}} = P_{\mathrm{GS}} F = P_{\mathrm{GS}}$ and $\norm{F - P_{\mathrm{GS}}} \le \sigma < 1$ for an orthogonal projector $P_{\mathrm{GS}}$. For $0 < \varepsilon \le 1/3$, there is a quantum algorithm that implements a $(1, a', \varepsilon)$-block encoding of $P_{\mathrm{GS}}$ (for some finite ancilla size $a'$) using
\begin{equation*}
  O\!\left(\sqrt{\frac{K}{1-\sigma}}\log(1/\varepsilon)\right)
\end{equation*}
indexed-reflection queries.
\end{corollary}
\begin{proof}
The assumptions $FP_{\mathrm{GS}}=P_{\mathrm{GS}}F=P_{\mathrm{GS}}$ imply that the decomposition into $\operatorname{ran}P_{\mathrm{GS}}$ and its orthogonal complement reduces $F$. On the first subspace $F$ is the identity, while on the second its norm is at most $\sigma$. Consequently
\[
 F^r-P_{\mathrm{GS}}=(F-P_{\mathrm{GS}})^r,
 \qquad \norm{F^r-P_{\mathrm{GS}}}\le\sigma^r.
\]
If $\sigma=0$, take $r=1$. Otherwise take $r=\max\{1,\lceil\log(2/\varepsilon)/\log(1/\sigma)\rceil\}$. This gives $\sigma^r\le\varepsilon/2$, and $-\log\sigma\ge1-\sigma$ gives $r=O(\log(1/\varepsilon)/(1-\sigma))$.

Regard $F^r$ as a single ordered list of $Kr$ projectors; repeated physical reflections are allowed. Apply \cref{thm:projectors} to this list at error $\varepsilon/2$. The triangle inequality gives error at most $\varepsilon$ relative to $P_{\mathrm{GS}}$, and the query count is
\[
 O\!\left(\min\{Kr,\sqrt{Kr\log(2/\varepsilon)}\}\right).
\]
Taking the second term and substituting
$r=O(\log(1/\varepsilon)/(1-\sigma))$ gives the stated bound, since
$\log(2/\varepsilon)=O(\log(1/\varepsilon))$ for $0<\varepsilon\le1/3$.
An occurrence index is converted to its index modulo $K$ by a known
reversible computation, so repeated occurrences do not change the number of
input-oracle calls.
\end{proof}

% ==============================================================================
\section{Ordered Rotations and Dynamical Applications}\label{sec:applications}
% ==============================================================================

We now apply the FQSP framework to ordered unitary rotations and three noncommutative dynamical problems: logarithmic-gate synthesis of periodic-angle ordered rotations (\cref{sec:rotationcompiler}) directly enables space-efficient time-dependent Hamiltonian simulation (\cref{sec:ham}), noncommutative fast-forwarding yields shifted-access imaginary-time evolution (\cref{sec:imaginary}), and rectangular polynomial completion yields query-optimal Lindbladian simulation (\cref{sec:lindblad}).

% ------------------------------------------------------------------------------
\subsection{Ordered Rotation Synthesis and Coherent Prefix Outputs}\label{sec:rotationcompiler}
% ------------------------------------------------------------------------------

While \cref{thm:factor} bounds oracle query complexity, arbitrary $m$-dimensional ancilla unitaries can be expensive to synthesize. Ordered products of weak reflection rotations $\prod_{j=K}^1 e^{-i\theta_j X_j}$ admit a much simpler ancilla structure when the angle sequence $(\theta_1,\ldots,\theta_K)$ is periodic with constant period $c = O(1)$. Rather than naive degree truncation (which need not remain contractive), representing each weak rotation by a contractive cubic polynomial and propagating degrees unitarily across blocks yields a logarithmic-gate synthesis together with a coherent prefix-output primitive used in \cref{sec:ham}.

\begin{theorem}[Ordered rotation synthesis with periodic angles]\label{thm:orderedgate}
Let $X_1,\ldots,X_K$ be arbitrary Hermitian reflections, and let $\theta_1,\ldots,\theta_K \in [-\pi/6, \pi/6]$ be a known periodic angle sequence of constant period $c = O(1)$, meaning that $\theta_{j+c} = \theta_j$ for all $1 \le j \le K - c$ (while the reflections $X_j$ may vary arbitrarily). Given controlled indexed access to $X_j$, for $0 < \varepsilon \le 1/2$ and $\sum_j|\theta_j| > \varepsilon$, there is a quantum algorithm that implements a unitary approximating $\prod_{j=K}^1 e^{-i\theta_j X_j}$ to coherent error at most $\varepsilon$ using
\[
  O\!\left(\sum_j|\theta_j| + \frac{\log(1/\varepsilon)}{\log\!\bigl(e + \log(1/\varepsilon)/\sum_j|\theta_j|\bigr)}\right)
\]
indexed-reflection queries, the same expression times $O(\log(K+1))$ additional elementary gates, and
\[
  \lceil\log_2 K\rceil + \left\lceil\log_2\!\left(1 + \sum_j|\theta_j| + \frac{\log(1/\varepsilon)}{\log\!\bigl(e + \log(1/\varepsilon)/\sum_j|\theta_j|\bigr)}\right)\right\rceil + O(1)
\]
ancilla qubits (using the identity if $\sum_j|\theta_j| \le \varepsilon$, or direct synthesis if the query bound exceeds $K$).
\end{theorem}

\Cref{thm:orderedgate} follows from a block-level synthesis primitive that also outputs coherent prefix and suffix evolutions without measurement. Group the rotations into $M$ blocks (where $M$ is a power of two), such that each block $j \in \{0,\ldots,M-1\}$ has product $S_j = \prod_{\ell=c}^{1} e^{-i\phi_\ell X_{j,\ell}}$ using the same known angles $\phi_1,\ldots,\phi_c \in [-\pi/6,\pi/6]$ ($c = O(1)$) and arbitrary reflections $X_{j,\ell}$.

\begin{lemma}[Coherent prefix-output synthesis]\label{lem:tap}
Let $M$ be a power of two, let each block $j \in \{0,\ldots,M-1\}$ have product $S_j = \prod_{\ell=c}^{1} e^{-i\phi_\ell X_{j,\ell}}$ with $\sum_{j=0}^{M-1}\sum_{\ell=1}^c|\phi_\ell|\le\Lambda_1$ for a known $\Lambda_1>0$, and let $0 < \eta \le 1/2$. Define $\rho \coloneqq \sqrt{1 - 1/M}$ and
\[
  L \coloneqq \sum_{j=0}^{M-1}\frac{\rho^j}{\sqrt{M}}\ket{j}\otimes S_{j-1}\cdots S_0,
  \qquad
  R \coloneqq \sum_{j=0}^{M-1}\frac{\rho^{M-1-j}}{\sqrt{M}}\ket{j}\otimes(S_{M-1}\cdots S_j)^\dagger
\]
(with empty products equal to $I$, and $0^0=1$ when $M=1$). There are quantum algorithms that implement $(2, a_0, \eta/2)$-block encodings of $L$, $R$, and the full product $S_{M-1}\cdots S_0$, each using
\[
  q = O\!\left(1 + \Lambda_1 + \frac{\log(1/\eta)}{\log\!\bigl(e + \log(1/\eta)/\Lambda_1\bigr)}\right)
\]
indexed-reflection queries, $O(q\log(Mq+1))$ additional elementary gates, and $a_0 = \log_2 M + \lceil\log_2(q+1)\rceil + O(1)$ ancilla qubits. Moreover, if the $M$ blocks query a size-$J$ indexed oracle ($J$ a power of two, $a$ block qubits) at a fixed offset within each size-$(J/M)$ subblock with $J/M \ge 2q$, then all ancillae fit inside the $\log_2 J$ index qubits plus $O(1)$ extra qubits, with oracle addressing adding $O(q(a + \log(J+1)))$ elementary gates.
\end{lemma}

\begin{proof}[Proof of \cref{thm:orderedgate}]
For the trivial case, summing $\norm{e^{-i\theta_jX_j}-I}\le|\theta_j|$ over the product gives error at most $\sum_j|\theta_j|\le\varepsilon$ for the identity circuit. If $K<c$, direct implementation uses $O(1)$ queries, since $c=O(1)$.

Otherwise group the factors into complete periods. Complete a trailing partial period with identity reflections, and pad the number of periods to a power of two with further identity reflections. Every block now has the same signed-angle pattern. Because there is at least one complete period, the added absolute angle is at most a constant multiple of the original angle sum. A rotation with $X=I$ is the known scalar phase $e^{-i\theta}$; record the product of the added phases and undo it at the end. These phases commute with every original factor, so this padding preserves the target after that correction.

Apply the full-product circuit of \cref{lem:tap}, using its bound on the total angle over all blocks, at block error at most $\varepsilon/8$. In the notation of \cref{lem:amp}(ii), its zero block is $B/2$ with $\norm{B-U}\le\varepsilon/8$, where $U$ is the padded target product. Cubic amplification uses two calls to the circuit and one to its inverse, together with two known zero-ancilla reflections. It gives coherent error at most $4(\varepsilon/8)\le\varepsilon$ and changes all resource counts by only a constant factor. The recorded scalar phase is corrected exactly.

By \cref{lem:factorial}, the cutoff in \cref{lem:tap} has the query order in the theorem. Its gate count is $O(q\log(Kq+1))$. If this cutoff exceeds a constant multiple of $K$, use the direct sequence of multiplexed reflection rotations instead, which costs $O(K)$ queries and $O(K\log(K+1))$ gates. Otherwise $q=O(K)$ and $\log(Kq+1)=O(\log(K+1))$, giving the stated gate bound. The block-index register has $\lceil\log_2K\rceil+O(1)$ qubits, the degree register has $\lceil\log_2(q+1)\rceil$ qubits, and all other registers have constant size. This proves the space bound as well.
\end{proof}

The synthesis of \cref{lem:tap} proceeds in three stages:
\begin{enumerate}
  \item \emph{Contractive cubic representation and uniform prefix tail.} Each weak rotation $e^{-i\theta X}$ ($|\theta| \le \pi/6$) is represented by a contractive cubic polynomial $f_\theta(z)$ obeying $f_\theta(X) = e^{-i\theta X}$ with an explicit $2\times 2$ alternating completion (\cref{lem:cubic}). Replacing each factor by $f_{\theta_j}(z X_j)$ and applying a linear degree filter $\mathcal{B}_p$ yields a uniform tail bound $(3e\sum_j|\theta_j|/p)^p$ simultaneously across all prefixes (\cref{dyn:filtered-tail}).
\item \emph{Rank-one cosine--sine decomposition and binary-tree degree layer.}
Separate complementary outputs for each cubic and SWAPs at the shift coordinates
give identical constant block unitaries $W_j$ (\cref{dyn:local-realization}),
coupled through a single shared signal state $\ket{\mathrm{sig}}$. A rank-one
cosine--sine decomposition reduces their product to $M$ equal-angle shared-state
two-level rotations, which factor via a binary tree (\cref{lem:dyadic-merge})
into $2\log_2 M$ levels of nested zero-controlled rotations, implemented in
$O(\log(M+1))$ elementary gates and $O(1)$ clean ancillae
(\cref{dyn:nested-controls}).
  \item \emph{Unitary degree propagation and grid register reuse.} Executing $4p$ sequential degree layers on a $\log_2(4p)$-qubit degree register (initialized in a uniform superposition over $\{0,\ldots,p-1\}$ and projected onto $\ket{0}_{\mathrm{deg}}$ after $H^{\otimes\log_2(4p)}$) realizes $\frac{1}{2}\mathcal{B}_p$ without degree overflow.
    By reusing part of the oracle's index register to store the degree,
    we reduce the total workspace to $\log_2 J + O(1)$ qubits under the
    grid assumptions of \cref{lem:tap}.
\end{enumerate}
The supporting lemmas and complete proof of \cref{lem:tap} are given in \cref{app:rotations}.

% ------------------------------------------------------------------------------
\subsection{Time-Dependent Hamiltonian Simulation}\label{sec:ham}
% ------------------------------------------------------------------------------

We now synthesize time-dependent Hamiltonian evolution matching the optimal
query and gate orders of~\cite{CGWZ26b,CGJ+26} with only $O(1)$ extra ancilla
qubits beyond the oracle registers.

\begin{assumption}[Time-dependent Hamiltonian and midpoint reflection oracle]\label{assump:ham}
\leavevmode
\begin{enumerate}
  \item \emph{Hamiltonian and evolution.} $H : [0,T] \to \operatorname{Herm}(\mathcal{H}_S)$ satisfies $\norm{H(t)} \le \alpha$ ($\alpha > 0$) and $\norm{H(t) - H(s)} \le \beta|t - s|$ for all $s,t \in [0,T]$. Its time-evolution unitary $U_H(T,0)$ is defined by the Schr\"odinger equation
  \[
    \frac{d}{dt}\, U_H(t,0) = -i H(t) U_H(t,0),
    \qquad
    U_H(0,0) = I.
  \]
  \item \emph{Oracle access.}
  The algorithm chooses a power-of-two grid size $J$ as a function of
  $\alpha,\beta,T$ and the target error $\varepsilon$.
  We use the $\mathrm{HAM}\text{-}T$ oracle of~\cite[Definition~3]{CGWZ26b}
  on a grid of size $2J$. Fixing the least significant index bit to one
  selects the $J$ midpoints $t_j=(2j+1)T/(2J)$ for $0\le j<J$.
  Thus a single controlled query implements the midpoint oracle
  \begin{equation*}
    O = \sum_{j=0}^{J-1} \ketbra{j}{j} \otimes O_j,
  \end{equation*}
  where each $O_j$ is an $(\alpha, a, 0)$-reflection block encoding of
  $H(t_j)$, meaning $O_j = O_j^* = O_j^{-1}$ and
  $(\bra{0^a}\otimes I) O_j (\ket{0^a}\otimes I) = H(t_j)/\alpha$.
\end{enumerate}
\end{assumption}

\begin{remark}[Relation to the general $\mathrm{HAM}\text{-}T$ oracle model]\label{rem:ham-t}
\Cref{assump:ham}~(ii) differs from the abstract $\mathrm{HAM}\text{-}T$ definition of~\cite{LW18} in two separate respects: Hermiticity ($O_j = O_j^* = O_j^{-1}$) and global index preservation ($O = \sum_{j=0}^{J-1} \ketbra{j}{j} \otimes O_j$). By \cref{lem:reflection-lifting}, Hermiticity is obtained from any index-preserving unitary block encoding of $H(t_j)$ at the cost of one ancilla qubit and $O(1)$ controlled queries, without changing $\alpha$, accuracy, or the $a + \log_2 J + O(1)$ workspace scaling of \cref{thm:hammain}. Global index preservation matches the time-controlled oracle model used in~\cite{CGJ+26}, making the comparison with~\cite{CGJ+26} direct. By contrast, the abstract definition in~\cite{LW18} constrains only the zero-ancilla block $(\bra{0^a}\otimes I)U(\ket{0^a}\otimes I) = \sum_{j=0}^{J-1}\ketbra{j}{j}\otimes H(t_j)/\alpha$ to be diagonal in the time index; Hermitian dilation alone does not enforce index preservation outside $\ket{0^a}$. A general $\mathrm{HAM}\text{-}T$ unitary $U$ can nevertheless be converted into a globally index-preserving block encoding by allocating a fresh $\log_2 J$-qubit copy of the time register, coherently copying $\ket{j}$ into it via $\log_2 J$ CNOT gates, applying $U$ to the copy, and uncomputing the CNOTs. Absorbing the copied register into the block-encoding ancilla yields an index-preserving $(\alpha, a + \log_2 J, 0)$-block encoding with one call to $U$ and $2\log_2 J$ CNOTs, after which \cref{lem:reflection-lifting} and \cref{thm:hammain} apply with the same asymptotic query and gate bounds and $a + 2\log_2 J + O(1)$ ancilla qubits.
\end{remark}

\begin{theorem}[Joint query, gate, and space bounds for time-dependent Hamiltonian simulation]\label{thm:hammain}
  Under \cref{assump:ham}, let $0 < \varepsilon \le 1/2$.
  If $\alpha T>\varepsilon$, the algorithm chooses $J$ to be the smallest
  power of two satisfying
  \begin{equation}\label{eq:grid}
    J \ge \max\!\left\{1,\ \alpha T,\ \frac{\beta T^2}{\varepsilon},
      \frac{(\alpha T)^{3/2}}{\sqrt{\varepsilon}}\right\},
  \end{equation}
  and uses the midpoint oracle $O$ defined in
  \cref{assump:ham}.
  There is a quantum algorithm that implements a unitary $V$ satisfying
  \begin{equation*}
    \norm{V(\ket{0}\otimes I)
      - \ket{0}\otimes U_H(T,0)} \le \varepsilon.
  \end{equation*}
  The identity circuit suffices if $\alpha T \le \varepsilon$.
  Otherwise, the circuit uses:
\begin{enumerate}
  \item \emph{Queries}:
  \[
    O\!\left(\alpha T + \frac{\log(1/\varepsilon)}{\log\!\bigl(e + \log(1/\varepsilon)/(\alpha T)\bigr)}\right)
  \]
  queries to $O$ (worst-case optimal for $a \ge 1$, $\alpha T \ge 1$, $\varepsilon \le 1/16$);
  \item \emph{Additional gates}:
  \[
    O\!\left(\left(a + \log\frac{2 + \alpha T + \beta T^2}{\varepsilon}\right)\left[\alpha T + \frac{\log(1/\varepsilon)}{\log\!\bigl(e + \log(1/\varepsilon)/(\alpha T)\bigr)}\right]\right)
  \]
  elementary gates;
  \item \emph{Ancilla qubits}:
  \[
    a + \log_2\!\left(1 + \alpha T + \frac{\beta T^2}{\varepsilon} + \frac{(\alpha T)^{3/2}}{\sqrt{\varepsilon}}\right) + O(1)
  \]
  ancilla qubits in total (that is, $O(1)$ extra ancilla qubits beyond the oracle's block and index registers).
\end{enumerate}
\end{theorem}

\begin{remark}[Direct synthesis without register reuse]\label{rem:ham-direct}
Applying \cref{thm:orderedgate} directly to the periodic-angle second-order reflection splitting of $U_H(T,0)$ on the $J$-sample grid \eqref{eq:grid} already achieves the same optimal query complexity $Q = O\bigl(\alpha T + \frac{\log(1/\varepsilon)}{\log(e+\log(1/\varepsilon)/(\alpha T))}\bigr)$ and additional gate complexity $O\bigl(Q(a + \log\frac{2+\alpha T+\beta T^2}{\varepsilon})\bigr)$ as \cref{thm:hammain}, using $a + \log_2 J + \lceil\log_2(1 + Q)\rceil + O(1)$ ancilla qubits (that is, $\lceil\log_2(1 + Q)\rceil + O(1)$ extra degree-register qubits beyond the oracle registers). The sole role of the interval-splitting and coarse-grid residual constructions below (\cref{dyn:ham-windows,dyn:ham-coarse}) is to eliminate those $\lceil\log_2(1 + Q)\rceil$ extra qubits by reusing existing time-index qubits, reducing the extra ancilla workspace to $O(1)$.
\end{remark}

\begin{proposition}[Polynomial-time classical preprocessing]\label{thm:bits}
For binary rational parameters $\alpha, \beta, T, \varepsilon$ (or certified approximations with comparison slack), the circuit of \cref{thm:hammain} admits polynomial-time classical preprocessing using working precision
\[
  O\!\left(\log\frac{(a+1)(2 + \alpha T + \beta T^2)}{\varepsilon}\right)
\]
bits, running in time polynomial in input bit length, output gate count, and working precision, while preserving all three quantum resource bounds.
\end{proposition}

The finite-bit conditioning analysis and proof of \cref{thm:bits} are
deferred to \cref{app:bits}.
For the grid chosen in \cref{thm:hammain}, define the piecewise-constant
midpoint propagator by
\[
  U_f(T,0) \coloneqq \prod_{j=J-1}^{0} \exp\!\left(-i\frac{T}{J}\, H\!\left(\frac{(j+1/2)T}{J}\right)\right),
\]
writing $U_f(t', t)$ for the corresponding ordered subproduct over any grid-aligned subinterval $[t, t'] \subseteq [0,T]$ (Duhamel's formula gives $\norm{U_H(T,0) - U_f(T,0)} \le \beta T^2/(4J) \le \varepsilon/4$). To eliminate the extra degree-register qubits noted in \cref{rem:ham-direct}, we establish two register-reusing decomposition lemmas: splitting $[0,T]$ into intervals in the long-time regime (freeing the high index qubits) and coarsening the grid with a Duhamel residual correction in the short/moderate-time regime (freeing the low fine-offset qubits). Full proofs and the dispatch procedure (\cref{alg:ham}) are deferred to \cref{app:ham-proof}.

\begin{lemma}[Long-time regime: interval-splitting polynomial approximation]\label{dyn:ham-windows}
There exists an absolute constant $C$ such that whenever $\alpha T \ge C\log^2((2+\alpha T)/\varepsilon)$ and $J$ satisfies \eqref{eq:grid}, partitioning $[0,T]$ into $W = \Theta(\alpha T/\log((2+\alpha T)/\varepsilon))$ equal-length power-of-two intervals $[t_w, t_{w+1}]$ yields:
\begin{enumerate}
  \item \emph{Polynomial approximation.} An explicit reflection polynomial $P = P_{W-1}\cdots P_0$ of total degree $O(\alpha T)$ (with each factor $P_w$ of degree $O(\log((2+\alpha T)/\varepsilon))$) satisfying $\norm{P - U_f(T,0)} \le \varepsilon/4$.
  \item \emph{Circuit synthesis.} A unitary circuit approximating $U_f(T,0)$ to coherent error at most $\varepsilon/4$ using $O(\alpha T)$ queries, $O(\alpha T(a + \log(J+1)))$ additional gates, and $a + \log_2 J + O(1)$ ancilla qubits.
\end{enumerate}
\end{lemma}

\noindent\emph{Proof idea.}
On each interval $[t_w, t_{w+1}]$, \cref{lem:tap} and cubic amplification (\cref{lem:amp}(ii)) yield a degree-$O(\log((2+\alpha T)/\varepsilon))$ reflection polynomial $P_w$ obeying $\norm{P_w - U_f(t_{w+1}, t_w)} \le \varepsilon/(4W)$; because the interval index is fixed during each factor, the $\log_2 W$ high index qubits hold the degree register of \cref{lem:tap} with no extra space (details in \cref{app:ham-proof}).

\begin{lemma}[Short- and moderate-time regime: coarse-grid residual polynomial approximation]\label{dyn:ham-coarse}
There exist absolute constants $\varepsilon_0, c_0 > 0$ and $p_0, C_4 \ge 1$ such that whenever $0 < \varepsilon < \varepsilon_0$, $\varepsilon^{1/8} < \alpha T < C\log^2((2+\alpha T)/\varepsilon)$, $p > p_0$ is the least power-of-two cutoff with $p \ge 3C_4\alpha T$ and $(3e C_4\alpha T/p)^p \le c_0\varepsilon$, and $J > 8p$ satisfies \eqref{eq:grid}, setting $M \coloneqq J/(8p)$ yields:
\begin{enumerate}
  \item \emph{Polynomial approximation.} An explicit reflection polynomial $P_{\mathrm{corr}}$ of total degree $O(p + \alpha T + 1)$ satisfying $\norm{P_{\mathrm{corr}} - U_f(T,0)} \le \varepsilon/2$.
  \item \emph{Circuit synthesis.} A unitary circuit whose zero-ancilla block is $P_{\mathrm{corr}}$, approximating $U_f(T,0)$ to coherent error at most $\varepsilon/2$ using $O(p + \alpha T + 1)$ queries, $O((p + \alpha T + 1)(a + \log(J+1)))$ additional gates, and $a + \log_2 J + O(1)$ ancilla qubits.
\end{enumerate}
\end{lemma}

\noindent\emph{Proof idea.}
\emph{Polynomial construction.} Let $U_c$ be the midpoint propagator on the coarse grid of $M = J/(8p)$ intervals of length $h \coloneqq T/M$ ($t_j \coloneqq jh$), with coarse sample $H_{c,j}$ and fine-grid interval average $\overline{H}_j$. Iterating Duhamel's formula (\cref{lem:duhamel}) expands $U_f(T,0)$ around $U_c$ as
\[
  U_f(T,0)
  = U_c(T,0) - i h \sum_{j=0}^{M-1} U_c(T, t_j)(\overline{H}_j - H_{c,j}) U_c(t_j, 0) + E,
  \qquad
  \norm{E} \le \frac{1}{2}\left(\frac{\beta T^2}{M}\right)^2 + \frac{2\alpha\beta T^3}{M^2},
\]
where $\norm{E} = o(\varepsilon)$ in this regime. Replacing $U_c(T,0)$ and its prefix/suffix columns $L_c/2, R_c/2$ (with geometric weights $\rho^j, \rho^{M-1-j}$ from \cref{lem:tap}) by degree-$O(p)$ fourth-order reflection polynomials $P_c, L', R'$, and amplifying each local difference $D_j \coloneqq (\overline{H}_j - H_{c,j})/(2\alpha)$ via the odd Chebyshev polynomial $g_n(D_j) = (-1)^{(n-1)/2}T_n(D_j) \approx n D_j$ of least odd degree $n \ge 32\alpha T$ (\cref{lem:diffamp}), gives (with $c_\Delta \coloneqq 8\alpha T/(n\rho^{M-1}) < 1$)
\[
  -i c_\Delta\, R'^\dagger \!\left(\bigoplus_{j=0}^{M-1} g_n(D_j)\right)\! L'
  \;\approx\; -i h \sum_{j=0}^{M-1} U_c(T, t_j)(\overline{H}_j - H_{c,j}) U_c(t_j, 0).
\]
Forming the subnormalization-$2$ combination $B \coloneqq \frac{1}{2}\bigl(P_c - i c_\Delta R'^\dagger(\bigoplus_j g_n(D_j))L'\bigr)$ and applying cubic amplification (\cref{lem:amp}(ii)) yields the degree-$O(p + \alpha T + 1)$ reflection polynomial $P_{\mathrm{corr}}$ approximating $U_f(T,0)$ to error $\varepsilon/2$.

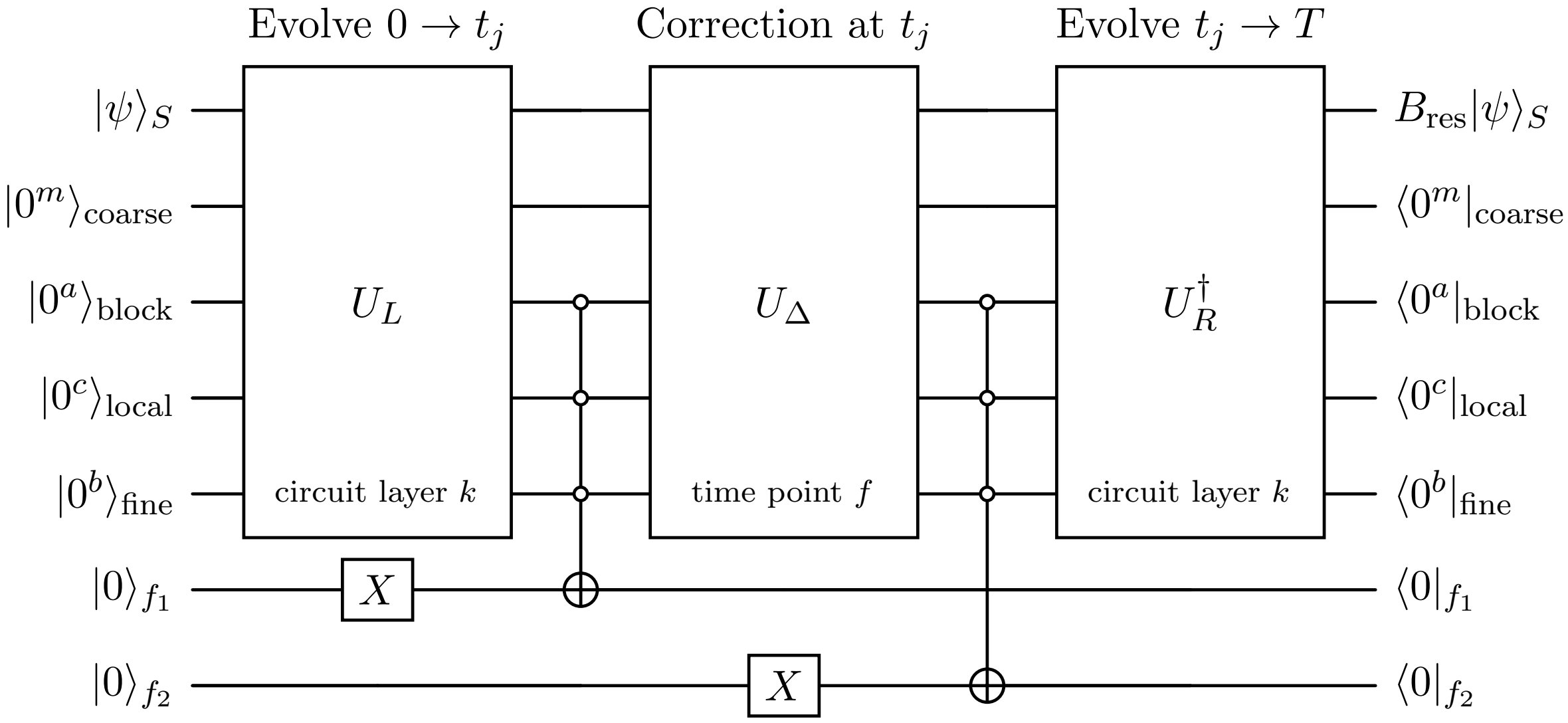
\begin{figure}[htbp]
  \centering
  \resizebox{0.96\textwidth}{!}{%
  \begin{quantikz}[row sep={0.86cm,between origins}, column sep=0.46cm]
    \lstick{$\ket{\psi}_S$}
      & \gate[5,style={label=above:{Evolve $0\to t_j$}}][2.40cm]{\vphantom{U_R^\dagger U_\Delta}U_L}
      & \qw
      & \gate[5,style={label=above:{Correction at $t_j$}}][2.40cm]{\vphantom{U_R^\dagger U_\Delta}U_\Delta}
      & \qw
      & \gate[5,style={label=above:{Evolve $t_j\to T$}}][2.40cm]{\vphantom{U_R^\dagger U_\Delta}U_R^\dagger}
      & \rstick{$B_{\mathrm{res}}\ket{\psi}_S$} \\
    \lstick{$\ket{0^m}_{\mathrm{coarse}}$}
      & \qw & \qw & \qw & \qw & \qw & \rstick{$\bra{0^m}_{\mathrm{coarse}}$} \\
    \lstick{$\ket{0^a}_{\mathrm{block}}$}
      & \qw & \octrl{1} & \qw & \octrl{1} & \qw
      & \rstick{$\bra{0^a}_{\mathrm{block}}$} \\
    \lstick{$\ket{0^c}_{\mathrm{local}}$}
      & \qw & \octrl{1} & \qw & \octrl{1} & \qw
      & \rstick{$\bra{0^c}_{\mathrm{local}}$} \\
    \lstick{$\ket{0^b}_{\mathrm{fine}}$}
      & \gateinput[label style={anchor=center,xshift=1.20cm}]{circuit layer $k$} & \octrl{1}
      & \gateinput[label style={anchor=center,xshift=1.20cm}]{time point $f$} & \octrl{2}
      & \gateinput[label style={anchor=center,xshift=1.20cm}]{circuit layer $k$}
      & \rstick{$\bra{0^b}_{\mathrm{fine}}$} \\
    \lstick{$\ket{0}_{f_1}$}
      & \gate{X} & \targ{} & \qw & \qw & \qw & \rstick{$\bra{0}_{f_1}$} \\
    \lstick{$\ket{0}_{f_2}$}
      & \qw & \qw & \gate{X} & \targ{} & \qw & \rstick{$\bra{0}_{f_2}$}
  \end{quantikz}}
  \caption{Circuit for the residual product
    $B_{\mathrm{res}}=R'^\dagger(\bigoplus_j g_n(D_j))L'$ in
    \cref{dyn:ham-coarse}. The $m=\log_2 M$ coarse qubits identify block $j$.
    The $b=\log_2(J/M)$ fine qubits label a circuit layer $k$ during evolution
    and a time point $f$ within block $j$ during the local correction.
    Each $X$ sets a flag to one. The open controls flip it back to zero
    exactly when the $a$ block qubits, $c=O(1)$ local ancillas, and all
    fine qubits are zero. The bras select the output block without
    measurement (\cref{lem:shared-workspace}).}
  \label{fig:ham-reuse}
\end{figure}

\emph{Circuit synthesis and register reuse.}
The base and residual branches of $B$, together with a zero branch, are
combined by a subnormalization-$2$ LCU and amplified by \cref{lem:amp}(ii).
The high $\log_2 M$ bits of the oracle's time register specify a block $j$.
The low $\log_2(J/M)$ bits form the fine register. In $U_\Delta$ they
specify which time point $f$ within block $j$ to query. Since $J/M=8p$,
the same bits can store the layer number $k$ of the $4p$-layer circuits
for $U_L$ and $U_R^\dagger$ (\cref{fig:ham-reuse}).
At each change of role, a fresh flag records whether any of the low bits,
block-encoding ancillas, or local ancillas is nonzero.
The test leaves the block index and the system unchanged.
Both flags are preserved and included in the final zero-ancilla selector.
Thus, on the selected component, the shared workspace starts each stage
at zero without any measurement or reset (\cref{lem:shared-workspace}).
The construction and resource bounds are proved in \cref{app:ham-proof}.

\begin{proof}[Proof of \cref{thm:hammain}]
  If $\alpha T\le\varepsilon$, the integral equation for the unitary
  propagator gives
  \begin{equation*}
    \norm{U_H(T,0)-I}\le\int_0^T\norm{H(t)}dt\le\varepsilon.
  \end{equation*}
  Assume otherwise and use the oracle supplied on the grid chosen in
  \cref{thm:hammain}.
  Midpoint discretization costs at most
  $\beta T^2/(4J)\le\varepsilon/4$ by \cref{lem:duhamel}(i).

Take the power-of-two cutoff $p$ in \cref{alg:ham}, with a sufficiently small absolute constant $c_0$. By \cref{lem:factorial},
\[
 p=O\!\left(1+\alpha T+
 \frac{\log(1/\varepsilon)}{\log(e+\log(1/\varepsilon)/(\alpha T))}\right).
\]
In the present regime $\alpha T>\varepsilon$, the expression following the $1$ is bounded below by an absolute positive constant, so the additive $1$ is absorbed. We verify that the dispatch covers all parameters.

In the long-time regime use \cref{dyn:ham-windows}; it has coherent error at most $\varepsilon/4$ relative to $U_f$ and $O(\alpha T)$ queries. Outside that regime, if $p\le p_0$, the fine-grid construction of \cref{lem:tap} has a constant-size degree register, so its workspace is $a+\log_2J+O(1)$. Use the symmetric second-order lifted product on the fine grid and amplify its block. Its splitting error is at most $(\alpha T)^3/(16J^2)\le\varepsilon/16$, and its polynomial tail can be made at most a fixed small multiple of $\varepsilon$ by the cutoff condition. If $J\le8p$ instead, implement this second-order fine-grid product directly. It uses $O(J)=O(p)$ queries, $O(p(a+\log(J+1)))$ gates, and no degree register.

The remaining case has $p>p_0$ and $J>8p$. It lies in the hypotheses of \cref{dyn:ham-coarse} after fixing the absolute constants. To justify the lower-time restriction there, when $\alpha T\le\varepsilon^{1/8}$ a sufficiently large fixed cutoff makes $(3eC_4\alpha T/p)^p\le c_0\varepsilon$, so this case would already have $p\le p_0$. Similarly, when $\varepsilon\ge\varepsilon_0$ outside the long-time regime, the inequality $\alpha T<C\log^2((2+\alpha T)/\varepsilon_0)$ bounds $\alpha T$ by an absolute constant and hence bounds $p$ by a constant. Enlarging $p_0$ includes both cases. The coarse-grid construction therefore applies and has coherent error at most $\varepsilon/2$ relative to $U_f$.

  Combining each branch with the midpoint error gives total coherent error
  at most $3\varepsilon/4$; the tail constants in the constant-cutoff branch
  can be fixed to satisfy the same bound.
  This leaves $\varepsilon/4$ for the finite-bit implementation in
  \cref{thm:bits}.
  Each branch uses $O(p)$ queries, $O(p(a+\log(J+1)))$ gates, and
  $a+\log_2 J+O(1)$ ancilla qubits.

  We now express the actual index-register size in terms of the input
  parameters.
  By minimality, $J$ is at least each term in~\eqref{eq:grid} and less than
  twice their maximum.
  Their sum is therefore greater than $J/2$ and at most $4J$, giving
  \begin{equation*}
    \frac{J}{2}
    < 1+\alpha T+\frac{\beta T^2}{\varepsilon}
      +\frac{(\alpha T)^{3/2}}{\sqrt{\varepsilon}}
    \le 4J.
  \end{equation*}
  Taking base-two logarithms shows that the stated ancilla count equals
  $a+\log_2 J+O(1)$, including the oracle's actual index register.
  For the gate bound, the first three terms in~\eqref{eq:grid} are at most
  $(2+\alpha T+\beta T^2)/\varepsilon$, which is greater than one.
  Since $0<\varepsilon\le1/2$, the fourth term satisfies
  \begin{equation*}
    \frac{(\alpha T)^{3/2}}{\sqrt{\varepsilon}}
    \le \left(\frac{\alpha T}{\varepsilon}\right)^{3/2}
    \le \left(\frac{2+\alpha T+\beta T^2}{\varepsilon}\right)^{3/2}.
  \end{equation*}
  Minimality of $J$ consequently gives
  \begin{align*}
    J &<2\left(\frac{2+\alpha T+\beta T^2}{\varepsilon}\right)^{3/2},\\
    \log(J+1)
      &=O\!\left(\log\frac{2+\alpha T+\beta T^2}{\varepsilon}\right).
  \end{align*}
  Substituting these estimates and the bound on $p$ proves all three
  resource bounds.
  Finally, time-independent Hamiltonians are a subclass of the inputs, and
  their scalar-reflection family gives the query lower bound of
  \cref{lem:oscillatory} by symmetrization in the oracle phase.
\end{proof}

% ------------------------------------------------------------------------------
\subsection{Shifted-Access Imaginary-Time Evolution}\label{sec:imaginary}
% ------------------------------------------------------------------------------

Polynomial approximation of time-independent imaginary-time functions
also underlies Gibbs-sampling algorithms~\cite{CS17}.
For contractive imaginary-time evolution, shifted reflection access exposes an equal-strength positive-product structure, yielding square-root time dependence and polylogarithmic gate overhead via \cref{sec:positive} (matching query lower bounds and the separation from unshifted access are established in \cref{prop:unshifted}).

\begin{assumption}[Positive-semidefinite Hamiltonian and shifted reflection oracle]\label{assump:imag}
\leavevmode
\begin{enumerate}
  \item \emph{Hamiltonian and evolution.} $H : [0,T] \to \operatorname{Herm}(\mathcal{H}_S)$ satisfies $0 \preceq H(t) \preceq \alpha I$ ($\alpha > 0$) and $\norm{H(t) - H(s)} \le \beta|t - s|$ for all $s,t \in [0,T]$. Its contractive imaginary-time propagator $U_+(T,0)$ solves
  \[
    \frac{d}{dt}\, U_+(t,0) = -H(t) U_+(t,0),
    \qquad
    U_+(0,0) = I.
  \]
  \item \emph{Shifted oracle access.} On a uniform midpoint grid of power-of-two size $J$ with sample times $t_j \coloneqq (j + 1/2)T/J$ ($j \in \{0,\ldots,J-1\}$), we are given controlled binary-indexed access to an index-preserving unitary $O = \sum_{j=0}^{J-1} \ketbra{j}{j} \otimes O_j$, where each $O_j$ is a $(1, a, 0)$-reflection block encoding of the shifted operator $I - 2H(t_j)/\alpha$ (see \cref{rem:shifted-access} for direct realizations from projector sums and SOS decompositions).
\end{enumerate}
\end{assumption}

\begin{theorem}[Shifted-access imaginary-time evolution]\label{thm:imaginary}
Under \cref{assump:imag}, let $\alpha T \ge 1$ and $0 < \varepsilon \le 1/8$. On a sufficiently fine uniform midpoint grid, there is a quantum algorithm that implements a $(1, a', \varepsilon)$-block encoding of $U_+(T,0)$ using:
\begin{enumerate}
  \item \emph{Queries}:
  \[
    O\!\left(\sqrt{\alpha T\log(1/\varepsilon)} + \frac{\log(1/\varepsilon)}{\log\!\bigl(e + \log(1/\varepsilon)/(\alpha T)\bigr)}\right)
  \]
  queries to $O$ (worst-case optimal; see \cref{prop:unshifted}(i));
  \item \emph{Additional gates}:
  \[
    O\!\left(\left[\sqrt{\alpha T\log(1/\varepsilon)} + \frac{\log(1/\varepsilon)}{\log\!\bigl(e + \log(1/\varepsilon)/(\alpha T)\bigr)}\right]\!\left[a + \log^3\!\frac{(\alpha T)^2 + \beta T^2}{\varepsilon}\right]\right)
  \]
  elementary gates;
  \item \emph{Ancilla qubits}:
  \[
    a' = a + \log_2\!\frac{(\alpha T)^2 + \beta T^2}{\varepsilon} + O(1)
  \]
  ancilla qubits in total.
\end{enumerate}
\end{theorem}
\begin{proof}
Choose the uniform midpoint grid size $J$ to be the smallest power of two satisfying $J \ge C((\alpha T)^2 + \beta T^2)/\varepsilon$ for a sufficiently large absolute constant $C$. Let $\Pi=\ketbra{0^a}{0^a}\otimes I$ and $R_0=2\Pi-I$. Define $Q_j=(I-O_j)/2$ and $\widetilde Q_j=R_0Q_jR_0$. Both are orthogonal projectors. Averaging the two conjugate projectors removes their off-diagonal blocks relative to $\Pi$, and hence
\[
 \left[\Pi,\frac{Q_j+\widetilde Q_j}{2}\right]=0,
 \qquad
 \left.\Pi\frac{Q_j+\widetilde Q_j}{2}\Pi\right|_{\operatorname{ran}\Pi}
 =\frac{H(t_j)}{\alpha}.
\]
Thus the exact exponential of their average preserves zero ancillae and restricts there to the desired constant-Hamiltonian imaginary-time step.

Put $h=T/J$. The first-order product
\[
 e^{-\alpha h\widetilde Q_j/2}e^{-\alpha hQ_j/2}
 =(I-\eta\widetilde Q_j)(I-\eta Q_j),
 \qquad \eta=1-e^{-\alpha T/(2J)},
\]
approximates this exponential. The commutator integral for two negative semidefinite generators bounds its error by $\alpha^2h^2/4$, using $\norm{[Q_j,\widetilde Q_j]}\le2$ and contractivity of all exponentials. Summing over $J$ steps costs at most $(\alpha T)^2/(4J)$. Duhamel's formula for contractive propagators gives midpoint-discretization error at most $\beta T^2/(4J)$. Choosing $C \ge 2$ makes their sum at most $\varepsilon/2$.

There are $2J$ positive factors, all with strength $\eta$, and $2J\eta=\Theta(\alpha T)$ because $\alpha T/(2J)$ is bounded by an absolute constant. If $2J\eta<1$, append $2J$ identity factors, realized by zero projectors. For $\alpha T/(2J)\le1/2$, the inequality $1-e^{-x}\ge x/2$ gives $4J\eta\ge\alpha T\ge1$, as required by \cref{thm:equalpositive}. Apply \cref{thm:equalpositive,thm:positivegates} at error $\varepsilon/2$ to this length-$O(J)$ list. The triangle inequality gives final error at most $\varepsilon$. Substituting its total strength $\Theta(\alpha T)$ gives the stated query expression. The list uses reflections $O_j$ and $R_0O_jR_0$; the latter costs one input query and $O(a)$ known gates, while occurrence-index conversion costs $O(\log(J+1))$ gates. Since $\alpha T \ge 1$ and $\varepsilon \le 1/8$, we have $J = \Theta(((\alpha T)^2 + \beta T^2)/\varepsilon) \ge 1/\varepsilon$, so $\log_2 J = \log_2\frac{(\alpha T)^2 + \beta T^2}{\varepsilon} + O(1)$ and $\log^2(J+1)\log\frac{J+1}{\varepsilon} = \Theta\bigl(\log^3\frac{(\alpha T)^2 + \beta T^2}{\varepsilon}\bigr)$, yielding the stated gate and ancilla bounds.
\end{proof}

\begin{remark}[Realizing shifted access from projector sums and SOS decompositions]\label{rem:shifted-access}
Two standard positive-semidefinite input models yield shifted reflection access directly:
\begin{enumerate}
  \item \emph{Nonnegative combinations of projectors.} If $H(t) = \sum_\ell w_\ell(t) Q_\ell(t)$ with $w_\ell(t) \ge 0$ and $\sum_\ell w_\ell(t) \le \alpha$ (padding with a zero projector if strict), let $P_{\mathrm{prep}}(t)$ prepare $\sum_\ell \sqrt{w_\ell(t)/\alpha}\ket{\ell}$ from $\ket{0^a}$. Then
  \[
    O(t) \coloneqq P_{\mathrm{prep}}(t)^\dagger\,\SELECT\bigl(I - 2Q_\ell(t)\bigr)\,P_{\mathrm{prep}}(t)
  \]
  is a Hermitian reflection with zero-ancilla block $(\bra{0^a}\otimes I)O(t)(\ket{0^a}\otimes I) = I - 2H(t)/\alpha$.
  \item \emph{Sum-of-squares (SOS) decompositions.} If $H = \sum_\ell B_\ell^* B_\ell = B^* B$ for the stacked operator $B = \sum_\ell \ket{\ell}\otimes B_\ell$ ($\norm{B} \le \sqrt{\alpha}$) accessed via a projected-unitary encoding $\Pi_{\mathrm{out}} U (\ket{0^a}\otimes I) = B/\sqrt{\alpha}$, then conjugating the output-subspace reflection $R_{\mathrm{out}} \coloneqq I - 2\Pi_{\mathrm{out}}$ by $U$ gives the Hermitian reflection
  \[
    O \coloneqq U^\dagger R_{\mathrm{out}} U = I - 2 U^\dagger \Pi_{\mathrm{out}} U,
  \]
  whose zero-ancilla block is
  \[
    (\bra{0^a}\otimes I)O(\ket{0^a}\otimes I)
    = I - 2\bigl(\Pi_{\mathrm{out}} U(\ket{0^a}\otimes I)\bigr)^\dagger\bigl(\Pi_{\mathrm{out}} U(\ket{0^a}\otimes I)\bigr)
    = I - \frac{2 B^* B}{\alpha}
    = I - \frac{2H}{\alpha}.
  \]
  In particular, given individual $(\sqrt{\alpha_\ell}, a', 0)$-block encodings $U_\ell$ of $B_\ell$ with $\sum_\ell \alpha_\ell \le \alpha$, setting $U \coloneqq \SELECT(U_\ell)(P_{\mathrm{prep}}\otimes I)$ (where $P_{\mathrm{prep}}\ket{0} = \sum_\ell \sqrt{\alpha_\ell/\alpha}\ket{\ell}$) and $\Pi_{\mathrm{out}} \coloneqq I_{\mathrm{idx}} \otimes \ketbra{0^{a'}}{0^{a'}} \otimes I_S$ realizes $\Pi_{\mathrm{out}} U(\ket{0}\ket{0^{a'}}\otimes I) = \alpha^{-1/2}\sum_\ell \ket{\ell}\ket{0^{a'}}\otimes B_\ell$ and thus $O = U^\dagger(I - 2\Pi_{\mathrm{out}})U$ using one call each to $U, U^\dagger$ and one reflection on the $a'$ block qubits.
\end{enumerate}
For unequal-strength product formulas, \cref{prop:unequal} gives the corresponding query bound in terms of the summed strengths.
\end{remark}

We next verify that the query complexity in \cref{thm:imaginary} is worst-case optimal under shifted reflection access, and that removing the shift eliminates the quadratic speedup in $\alpha T$.

\begin{proposition}[Imaginary-time query lower bounds: shifted versus unshifted access]\label{prop:unshifted}
Let $0 \preceq H \preceq \alpha I$ with $\alpha T \ge 1$.
\begin{enumerate}
  \item \emph{Shifted access.} Given a Hermitian reflection block encoding of $I - 2H/\alpha$, any universal $(1, a', \varepsilon)$-block encoding of $e^{-TH}$ for $\varepsilon \in (0,1/8]$ requires
  \[
    \Omega\!\left(\sqrt{\alpha T\log(1/\varepsilon)} + \frac{\log(1/\varepsilon)}{\log\!\bigl(e + \log(1/\varepsilon)/(\alpha T)\bigr)}\right)
  \]
  queries, matching \cref{thm:imaginary}.
  \item \emph{Unshifted access.} With only an ordinary Hermitian reflection block encoding of $H/\alpha$, any universal $(1, a', \varepsilon)$-block encoding of $e^{-TH}$ for $\varepsilon \in (0,1/16]$ requires $\Omega(\alpha T/\sqrt{\varepsilon})$ queries.
\end{enumerate}
\end{proposition}
\begin{proof}
For (i), take the time-independent scalar Hamiltonian $H=\alpha(1-\cos\phi)/2$ with shifted reflection $O(\phi)=\cos\phi\,Z+\sin\phi\,X$. A $q$-query selected amplitude is a trigonometric polynomial of degree at most $q$. Averaging at $\phi$ and $-\phi$ preserves its approximation error and removes the sine terms, leaving a degree-$q$ polynomial in $\cos\phi$. Under $x=\alpha T(1-\cos\phi)/2$, this approximates $e^{-x}$ uniformly on $[0,\alpha T]$, whose optimal approximation degree is the stated bound~\cite{AA22}.

For (ii), take the scalar Hamiltonian $H=\alpha x$ for $x\in[0,1]$, with reflection encoding
\[
 O(x)=\begin{pmatrix}x&\sqrt{1-x^2}\\\sqrt{1-x^2}&-x\end{pmatrix}.
\]
Run the circuit on its prescribed zero-ancilla input and denote its unit output vector by $\ket{\psi_x}$. Its selected amplitude differs from the positive scalar $e^{-\alpha Tx}$ by at most $\varepsilon$. For a unit vector $\ket\psi$, the identity $\norm{\ket{\psi}-\ket{0}}^2=2-2\operatorname{Re}\braket{0}{\psi}$ converts these amplitude constraints to state-distance bounds.

At $x=0$ this gives $\norm{\ket{\psi_0}-\ket{0}}\le\sqrt{2\varepsilon}$. Put $h=8\varepsilon/(\alpha T)\le1/2$. At $x=h$ it gives
\[
 \norm{\ket{\psi_h}-\ket{0}}^2
 \ge2(1-e^{-8\varepsilon}-\varepsilon)\ge10\varepsilon.
\]
For the last inequality, $e^{-u}\le1-u+u^2/2$ with $u=8\varepsilon\le1/2$ gives $1-e^{-8\varepsilon}\ge8\varepsilon-32\varepsilon^2\ge6\varepsilon$. The reverse triangle inequality now yields
\[
 \norm{\ket{\psi_h}-\ket{\psi_0}}
 \ge(\sqrt{10}-\sqrt2)\sqrt\varepsilon.
\]
Directly from the encoding, $\norm{O(h)-O(0)}\le h+|\sqrt{1-h^2}-1|=O(h)$. The same bound holds for a controlled query. Replacing the queries one at a time in the two circuits, with all other gates fixed and unitary, gives output distance at most $O(qh)$. Comparing with the preceding lower bound and substituting $h$ proves $q=\Omega(\alpha T/\sqrt\varepsilon)$.
\end{proof}

\noindent
Relaxing the subnormalization to a constant $\lambda > 1$ (e.g., $\lambda = 2$ via linear-combination shifting) removes the $1/\sqrt{\varepsilon}$ factor in \cref{prop:unshifted}(ii), but still requires $\Omega(\alpha T)$ queries in the unshifted model, losing the quadratic speedup of \cref{thm:imaginary}.

% ------------------------------------------------------------------------------
\subsection{Query-Optimal Lindbladian Simulation}\label{sec:lindblad}
% ------------------------------------------------------------------------------

Finally, applying rectangular FQSP polynomial isometries
(\cref{sec:fqsp,sec:completion}) yields deterministic, measurement-free
Lindbladian simulation recovering the optimal query complexity
of~\cite{WY26,CGWZ26a,Kit26}. Short-time Kraus approximations and Duhamel expansions
are used in~\cite{CW17,
LW23}.
We first record the standard diamond-norm bounds for completely positive maps
given in Stinespring form.

\begin{lemma}[Diamond norm from Stinespring operators~{\cite{KSW08,Wat18}}]\label{lem:CPerror}
Let $A, B : \mathcal{H}_S \to \mathcal{H}_{\mathrm{env}} \otimes \mathcal{H}_S$ be linear operators sharing an environment register, and define the completely positive maps $\mathcal{E}_A(\rho) \coloneqq \Tr_{\mathrm{env}}(A\rho A^*)$ and $\mathcal{E}_B(\rho) \coloneqq \Tr_{\mathrm{env}}(B\rho B^*)$. Then
\begin{equation}\label{eq:CPerror}
  \norm{\mathcal{E}_A}_\diamond = \norm{A^* A},
  \qquad
  \norm{\mathcal{E}_A - \mathcal{E}_B}_\diamond \le (\norm{A} + \norm{B})\norm{A - B}.
\end{equation}
\end{lemma}
\begin{proof}
Since both $\mathcal{E}_A$ and $\mathcal{E}_A - \mathcal{E}_B$ are Hermiticity-preserving, their diamond norms $\norm{\Phi}_\diamond = \sup_{\norm{X}_1 \le 1}\norm{(\mathrm{id}_R \otimes \Phi)(X)}_1$ are attained on pure states $X = \ketbra{\psi}{\psi}$ on $\mathcal{H}_R \otimes \mathcal{H}_S$~\cite{Wat18}. Because $(\mathrm{id}_R \otimes \mathcal{E}_A)(\ketbra{\psi}{\psi}) \succeq 0$, its trace norm equals its trace $\bra{\psi}(I_R \otimes A^*A)\ket{\psi} \le \norm{A^*A}$, with equality on a product state maximizing $\bra{\phi}A^*A\ket{\phi}$. For the difference bound, set $\ket{u} \coloneqq (I_R \otimes A)\ket{\psi}$ and $\ket{v} \coloneqq (I_R \otimes B)\ket{\psi}$; contractivity of the partial trace under trace norm gives
\begin{align*}
  \norm{(\mathrm{id}_R \otimes (\mathcal{E}_A - \mathcal{E}_B))(\ketbra{\psi}{\psi})}_1
  &\le \norm{\ketbra{u}{u} - \ketbra{v}{v}}_1
  = \norm{\ketbra{u-v}{u} + \ketbra{v}{u-v}}_1 \\
  &\le (\norm{u} + \norm{v})\norm{u - v}
  \le (\norm{A} + \norm{B})\norm{A - B}.\qedhere
\end{align*}
\end{proof}

\begin{assumption}[Time-dependent Lindbladian and stacked jump-operator access]\label{assump:lindblad}
\leavevmode
\begin{enumerate}
  \item \emph{Lindbladian and evolution.} For $t \in [0,T]$, let $H(t) \in \operatorname{Herm}(\mathcal{H}_S)$ and $L_1(t),\ldots,L_m(t)$ be jump operators on $\mathcal{H}_S$, with stacked jump operator $B(t) \coloneqq \sum_{\ell=1}^{m} \ket{\ell}\otimes L_\ell(t)$ and effective drift $A(t) \coloneqq iH(t) + \frac{1}{2}B(t)^*B(t)$. The Lindbladian
  \[
    \mathcal{L}_t(\rho) \coloneqq -A(t)\rho - \rho A(t)^* + \Tr_\ell\!\bigl(B(t)\rho B(t)^*\bigr)
  \]
  satisfies $\norm{H(t)} \le \alpha_H$, $\norm{B(t)} \le \alpha_B$, and $\norm{\mathcal{L}_t - \mathcal{L}_s}_\diamond \le \beta_L|t - s|$ for all $s,t \in [0,T]$, and generates the CPTP evolution $\mathcal{E}(T,0)$ solving
  \[
    \frac{d}{dt}\, \mathcal{E}(t,0) = \mathcal{L}_t \circ \mathcal{E}(t,0),
    \qquad
    \mathcal{E}(0,0) = \mathrm{id}.
  \]
\item \emph{Oracle access.} On a uniform midpoint grid
$t_j \coloneqq (j - 1/2)T/K$ ($j \in \{1,\ldots,K\}$), we are given controlled,
inverse, coherently indexed access to: (a) $(\alpha_H, a_H, 0)$-block encodings
$U_{H,j}$ of $H(t_j)$ (omitted if $\alpha_H = 0$); and (b) projected-unitary
encodings $U_{B,j}$ of $B(t_j)/\alpha_B$ with known orthogonal input and output
projectors $\Pi_{\mathrm{in}}, \Pi_{\mathrm{out}}$ satisfying
$\Pi_{\mathrm{out}} U_{B,j} \Pi_{\mathrm{in}} = B(t_j)/\alpha_B$ (omitted if
$\alpha_B = 0$), matching the stacked jump-access model of~\cite{CGWZ26a}.
\end{enumerate}
\end{assumption}

Because FQSP factorization (\cref{thm:factor}) and free-product Fej\'er--Riesz completion (\cref{thm:FR}) operate on formal polynomials in Hermitian reflections (requiring both norm bounds and self-adjointness to hold identically in $\A_N$), we first lift the general (non-Hermitian) unitary oracles $(U_{H,j}, U_{B,j})$ of \cref{assump:lindblad} into constant-degree reflection polynomials $(\widehat{H}_j, \widehat{B}_j)$ via Hermitian dilation and known projection reflections.

\begin{proposition}[Free-algebra lifting of block and projected-unitary oracles]\label{prop:free-lifting}
Assigning each time step $j \in \{1,\ldots,K\}$ a fresh copy of its block and jump ancillae together with the Hermitian dilation $R_U \coloneqq \left(\begin{smallmatrix}0 & U \\ U^* & 0\end{smallmatrix}\right)$ ($R_U(X\otimes I) = \diag(U, U^*)$), the formal operators
\[
  \widehat{H}_j \coloneqq \alpha_H \Pi_{H,j} R_{H,j} \Pi_{H,j},
  \qquad
  \widehat{B}_j \coloneqq \alpha_B \Pi_{\mathrm{out},j} R_{U_{B,j}}(X\otimes I)\Pi_{\mathrm{in},j}
\]
satisfy $\deg \widehat{H}_j \le 3$, $\deg \widehat{B}_j \le 4$, $\norm{\widehat{H}_j}_{\refnorm} \le \alpha_H$, $\norm{\widehat{B}_j}_{\refnorm} \le \alpha_B$, and $\widehat{H}_j = \widehat{H}_j^*$ in $\A_N$, recover $H(t_j)$ and $B(t_j)$ when evaluated on the input oracles $(U_{H,j}, U_{B,j})$, and each formal query costs $O(1)$ calls to the original indexed oracles.
\end{proposition}
\begin{proof}
Represent each known projection $\Pi$ by $(I+R)/2$ for its associated reflection $R=2\Pi-I$. On an arbitrary reflection tuple this formula is still an orthogonal projection, with norm at most one. The Hermitian dilation
\[
 R_U=\begin{pmatrix}0&U\\U^*&0\end{pmatrix}
\]
is a reflection for every unitary $U$. Multiplication by the known qubit reflection $X\otimes I$ gives $\diag(U,U^*)$, so selecting the first qubit sector and then the specified input and output subspaces recovers the intended projected-unitary map. For a general block encoding of Hermitian $H$, compression of this dilation to $\ket+$ gives the Hermitian part $(U+U^*)/2$, whose selected system block is $H/\alpha_H$ (as in \cref{lem:reflection-lifting}). Include this known $\ket+$ projection in $\Pi_{H,j}$.

In the formal algebra, regard the queried reflections and the known projection reflections as generators; known qubit reflections may be included as well. The expression $\Pi_{H,j}R_{H,j}\Pi_{H,j}$ has degree at most three and is self-adjoint. The expression for $\widehat B_j$ has two degree-one projections and two reflection factors, so its degree is at most four. For every reflection tuple, projections are contractions and products of reflections are unitary. Therefore
\[
 \norm{\widehat H_j}_{\refnorm}\le\alpha_H,
 \qquad \norm{\widehat B_j}_{\refnorm}\le\alpha_B.
\]
These statements do not require relations between distinct formal generators; any additional relations satisfied by the input oracles only specialize the identities.

Allocate fresh copies of the block and jump registers for each step. At a query to the $j$th copy, swap its registers into the input oracle's registers, invoke the input oracle, and swap back. Known reflections require no input-oracle query; the dilation requires only a constant number of calls to $U$ or $U^*$. Thus each formal query costs $O(1)$ input-oracle queries. Keeping all copies until the end makes the embeddings compatible under composition and requires no reset. This is a query-count construction; it makes no additional gate or workspace bound.
\end{proof}

To approximate the $K$-step Euler Kraus column by a low-degree polynomial in $\A_N$, notice that each step's drift term $-h\widehat{A}_j$ has reflection degree at most $8$ and norm $O(h)$, whereas its jump term $\sqrt{h}\,\widehat{B}_j$ has reflection degree at most $4$ and norm $O(\sqrt{h})$. Introducing a formal variable $z$ that weights drift by $z^2$ and jumps by $z$ aligns both the reflection degrees and the time-step powers, so truncating in $z$ yields a low-degree Kraus-column approximation with a super-exponential tail.

\begin{lemma}[Low-degree Kraus-column truncation]\label{lem:kraus-tail}
Let $\widehat{H}_j, \widehat{B}_j$ be as in \cref{prop:free-lifting}, and set $\widehat{A}_j \coloneqq i\widehat{H}_j + \frac{1}{2}\widehat{B}_j^*\widehat{B}_j$, $a_0 \coloneqq \alpha_H + \frac{1}{2}\alpha_B^2$, $\alpha \coloneqq \alpha_H + \alpha_B^2$, $h \coloneqq T/K$, and $n_h \coloneqq \sqrt{1 + h^2 a_0^2}$. For each step $j \in \{1,\ldots,K\}$, define the single-step Kraus column (appending a fresh jump/no-jump flag qubit $\ket{0}_j, \ket{1}_j$) and their $K$-step composition
\[
  C_j(z) \coloneqq \frac{1}{n_h}\begin{pmatrix} I - h z^2 \widehat{A}_j \\ \sqrt{h}\, z \widehat{B}_j \end{pmatrix},
  \qquad
  F(z) \coloneqq C_K(z)\cdots C_1(z) = \sum_{k \ge 0} z^k F_k.
\]
Then the exact $K$-step Euler Kraus column $F(1)$ and its degree-weighted components $F_k$ satisfy:
\begin{enumerate}
  \item \emph{Degree bound.} $\deg F_k \le 4k$ for every $k \ge 0$ (so $\deg\!\bigl(\sum_{k < p} F_k\bigr) \le 4(p-1)$).
  \item \emph{Near-isometry.} $0 \preceq I - F(1)^*F(1) \preceq K h^2 a_0^2 I$ (in particular, $\norm{F(1)}_{\refnorm} \le 1$).
  \item \emph{Truncation error.} For every integer $p \ge 8\alpha T$,
  \[
    \norm{F(1) - \sum_{k < p} F_k}_{\refnorm} \le \eta_p \coloneqq 2\left(\frac{2e\alpha T}{p}\right)^{p/2}.
  \]
\end{enumerate}
\end{lemma}
\begin{proof}
The degree bounds from \cref{prop:free-lifting} give $\deg\widehat A_j\le8$ and $\deg\widehat B_j\le4$. A drift term has $z$-degree two and reflection degree at most eight, while a jump term has $z$-degree one and reflection degree at most four. Multiplying terms adds both degree bounds, and reducing reflection words can only lower degree. Thus every coefficient $F_k$ has reflection degree at most $4k$.

The formal identity $\widehat A_j+\widehat A_j^*=\widehat B_j^*\widehat B_j$ cancels the terms linear in $h$ at $z=1$, giving
\[
 C_j(1)^*C_j(1)
 =\frac{I+h^2\widehat A_j^*\widehat A_j}{1+h^2a_0^2}.
\]
Since $\norm{\widehat A_j}_{\refnorm}\le a_0$, each step is a contraction and
\[
 0\preceq I-C_j(1)^*C_j(1)\preceq h^2a_0^2 I.
\]
The remainder for a product of contractions is the sum of these remainders conjugated by earlier partial products. Each conjugating product has norm at most one, so $0\preceq I-F(1)^*F(1)\preceq Kh^2a_0^2I$. Appending a new flag at every step ensures that this product is exactly the Kraus column of the composed steps.

For complex $z$ with $|z|=R$, the two output rows of $C_j(z)$ occupy orthogonal flag states. The triangle inequality and the uniform bounds on the formal operators therefore imply
\begin{align*}
 \norm{C_j(z)}_{\refnorm}^2
 &\le\frac{(1+hR^2a_0)^2+hR^2\alpha_B^2}{n_h^2}\\
 &\le1+2hR^2\alpha+h^2R^4\alpha^2
 =(1+hR^2\alpha)^2.
\end{align*}
Here $2a_0+\alpha_B^2=2\alpha$, $a_0\le\alpha$, and $n_h\ge1$. Multiplying over the $K$ steps and using $1+x\le e^x$ gives $\norm{F(z)}_{\refnorm}\le e^{\alpha TR^2}$.

Cauchy's coefficient formula, applied on the circle of radius $R>1$, now gives $\norm{F_k}_{\refnorm}\le R^{-k}e^{\alpha TR^2}$. This holds uniformly over reflection tuples, so it also holds in the universal norm. Summing the geometric series from $k=p$ yields
\[
 \norm{F(1)-\sum_{k<p}F_k}_{\refnorm}
 \le\frac{e^{\alpha TR^2}R^{-p}}{1-R^{-1}}.
\]
For $\alpha T>0$, choose $R=\sqrt{p/(2\alpha T)}\ge2$. The right side is at most $2(2e\alpha T/p)^{p/2}$. If $\alpha T=0$, all drift and jump terms vanish and the tail is zero, so that case requires no division by $\alpha T$.
\end{proof}

\begin{proposition}[Channel error after isometric completion]\label{dyn:completion-channel}
Let $F$ and $P$ be contraction columns sharing an output space with $\norm{P - F} \le \delta$ and $0 \preceq I - F^*F \preceq \gamma I$. If $(P, Q)^T$ is an isometric completion with $P$ and $Q$ assigned orthogonal environment states, then $\norm{\mathcal{E}_P + \mathcal{E}_Q - \mathcal{E}_F}_\diamond \le \gamma + 4\delta$.
\end{proposition}
\begin{proof}
Because $P$ and $F$ are contractions, \eqref{eq:CPerror} gives
\[
 \norm{\mathcal E_P-\mathcal E_F}_\diamond
 \le(\norm P+\norm F)\norm{P-F}\le2\delta.
\]
The completion identity is $Q^*Q=I-P^*P$. Adding and subtracting $F^*F$, and expanding the difference of the two Gram operators, gives
\begin{align*}
 \norm{Q^*Q}
 &\le\norm{I-F^*F}+\norm{F^*F-P^*P}\\
 &\le\gamma+\norm{F^*(F-P)+(F^*-P^*)P}
 \le\gamma+2\delta.
\end{align*}
The map $\mathcal E_Q$ is completely positive, so \eqref{eq:CPerror} identifies its diamond norm with $\norm{Q^*Q}$. Since the $P$ and $Q$ rows are assigned orthogonal environment states, tracing out that environment removes the cross terms and the completed channel is exactly $\mathcal E_P+\mathcal E_Q$. The triangle inequality now gives $2\delta+(\gamma+2\delta)=\gamma+4\delta$.
\end{proof}

\begin{lemma}[Normalized Euler step error]\label{dyn:euler-channel}
Under \cref{assump:lindblad}, on the $j$th midpoint interval $[t_j - h/2, t_j + h/2]$ of length $h \coloneqq T/K$, write $A_j \coloneqq A(t_j)$, $B_j \coloneqq B(t_j)$, and $a_0 \coloneqq \alpha_H + \frac{1}{2}\alpha_B^2$, and let $\mathcal{E}_j \coloneqq \mathcal{E}(t_j + h/2, t_j - h/2)$ denote the exact CPTP evolution over this step. Then the normalized Euler map (induced by $C_j(1)$ in \cref{lem:kraus-tail} on the input oracles),
\[
  \mathcal{C}_j(\rho) \coloneqq \frac{(I - h A_j)\rho(I - h A_j)^* + h\Tr_\ell\!\bigl(B_j \rho B_j^*\bigr)}{1 + h^2 a_0^2},
\]
is completely positive and trace-nonincreasing, and satisfies
\[
  \norm{\mathcal{C}_j - \mathcal{E}_j}_\diamond \le 4 h^2 (\alpha_H + \alpha_B^2)^2 + \frac{\beta_L h^2}{4}.
\]
\end{lemma}
\begin{proof}
The identity $A_j+A_j^*=B_j^*B_j$ gives the Kraus Gram operator
\[
 \frac{(I-hA_j)^*(I-hA_j)+hB_j^*B_j}
 {1+h^2(\alpha_H+\alpha_B^2/2)^2}
 =\frac{I+h^2A_j^*A_j}{1+h^2(\alpha_H+\alpha_B^2/2)^2}
 \preceq I.
\]
Thus the map is completely positive and trace-nonincreasing, and its diamond norm is at most one. Before normalization its expansion is
\[
 I+h\mathcal L_{t_j}+h^2A_j(\,\cdot\,)A_j^*.
\]
The last term has diamond norm at most $h^2\norm{A_j}^2\le h^2(\alpha_H+\alpha_B^2/2)^2$. Removing the normalization changes the map by at most the same amount: the unnormalized map is $(1+h^2(\alpha_H+\alpha_B^2/2)^2)\mathcal C_j$, and $\norm{\mathcal C_j}_\diamond\le1$.

For the frozen Lindbladian, $\norm{\mathcal L_{t_j}}_\diamond\le2(\alpha_H+\alpha_B^2)$. Its semigroup is CPTP and has diamond norm one. The integral remainder formula therefore gives, without an exponentially growing factor,
\[
 \norm{e^{h\mathcal L_{t_j}}-I-h\mathcal L_{t_j}}_\diamond
 \le\int_0^h(h-s)\norm{\mathcal L_{t_j}}_\diamond^2\,ds
 \le2h^2(\alpha_H+\alpha_B^2)^2.
\]
Finally, comparing the time-dependent step with the frozen semigroup by Duhamel's formula costs at most
\[
 \int_{t_j-h/2}^{t_j+h/2}\norm{\mathcal L_t-\mathcal L_{t_j}}_\diamond\,dt
 \le\beta_L\int_{-h/2}^{h/2}|s|\,ds=\beta_Lh^2/4.
\]
Both surrounding propagators in this comparison are CPTP, so their diamond norms do not enlarge the integral. Adding these three bounds and using $(\alpha_H+\alpha_B^2/2)^2\le(\alpha_H+\alpha_B^2)^2$ proves the claim.
\end{proof}

\begin{theorem}[Query-optimal Lindbladian simulation with stacked jump access]\label{thm:lindblad}
Under \cref{assump:lindblad}, let $(\alpha_H + \alpha_B^2)T > 0$ and $0 < \varepsilon \le 1/2$, and take a midpoint grid of size a sufficiently large constant multiple of $1 + [(\alpha_H + \alpha_B^2)^2 T^2 + \beta_L T^2]/\varepsilon$. There is a deterministic quantum algorithm (discarding its environment only at the end, with no intermediate measurement, reset, postselection, or amplitude amplification) that implements a CPTP map $\widetilde{\mathcal{E}}$ obeying $\norm{\widetilde{\mathcal{E}} - \mathcal{E}(T,0)}_\diamond \le \varepsilon$ using
\[
  O\!\left(1 + (\alpha_H + \alpha_B^2)T + \frac{\log(1/\varepsilon)}{\log\!\bigl(e + \log(1/\varepsilon)/((\alpha_H + \alpha_B^2)T)\bigr)}\right)
\]
indexed queries (the identity suffices if $2(\alpha_H + \alpha_B^2)T \le \varepsilon$). For $(\alpha_H + \alpha_B^2)T \ge 1$ and $\varepsilon \le 1/16$, this query order is worst-case optimal over all inputs with total normalization $\alpha_H + \alpha_B^2$.
\end{theorem}
\begin{proof}
Write $\alpha=\alpha_H+\alpha_B^2$. If $2\alpha T\le\varepsilon$, Duhamel's formula and $\norm{\mathcal L_t}_\diamond\le2\alpha$ show that the identity channel has error at most $\varepsilon$. Otherwise choose an integer $p\ge\max\{1,8\alpha T\}$ for which the tail $\eta_p$ in \cref{lem:kraus-tail} is at most $\varepsilon/32$. Applying \cref{lem:factorial} to the power $p/2$ gives a choice with the query order in the theorem.

Let $F=F(1)$ be the normalized Euler Kraus column and set
\[
 P=\frac{1}{1+\eta_p}\sum_{k<p}F_k.
\]
By \cref{lem:kraus-tail}, $\norm F_{\refnorm}\le1$ and $\norm{\sum_{k<p}F_k-F}_{\refnorm}\le\eta_p$, so $\norm P_{\refnorm}\le1$. Also
\[
 \norm{P-F}_{\refnorm}
 \le\frac{\eta_p+\eta_p\norm F_{\refnorm}}{1+\eta_p}
 \le2\eta_p,
 \qquad \deg P\le4(p-1).
\]
Apply \cref{thm:FR} to $I-P^*P$. It gives a finite polynomial column $Q$ of the same degree such that $(P,Q)^T$ is a formal isometry. By \cref{thm:factor}, its implementation uses $O(p)$ formal reflection queries; by \cref{prop:free-lifting}, each is realized with $O(1)$ calls to the input oracles. Give the $Q$ rows environment labels orthogonal to the original Kraus histories. The resulting unitary extension, followed by a final environment trace, implements a CPTP map, without measurement or amplification during the circuit.

For the error, \cref{dyn:completion-channel} gives distance at most $Kh^2a_0^2+8\eta_p$ from the Euler product map. By \cref{dyn:euler-channel}, the latter differs from the exact time-dependent channel by at most
\[
 K(4h^2\alpha^2+\beta_Lh^2/4)
 =\frac{4\alpha^2T^2+\beta_LT^2/4}{K}.
\]
This summation is valid because each normalized Euler step is completely positive and trace-nonincreasing, and each exact step is CPTP, so all partial products have diamond norm at most one. Since $a_0\le\alpha$, the total error is at most
\[
 8\eta_p+\frac{5\alpha^2T^2+\beta_LT^2/4}{K}.
\]
The prescribed sufficiently large constant in the grid size makes the second term at most $3\varepsilon/4$, while $8\eta_p\le\varepsilon/4$. This proves the upper bound.

For worst-case optimality, take zero jumps and $H=\alpha\cos\phi\,\ketbra11$. This is an allowed family with total normalization $\alpha$. Its channel sends $\ketbra10$ to $e^{-i\alpha T\cos\phi}\ketbra10$. A $q$-query circuit has amplitudes of trigonometric degree at most $q$ in $\phi$, so its induced channel entries, which are products of an amplitude and a conjugate amplitude, have degree at most $2q$. Diamond error at most $\varepsilon$ bounds this channel entry by the same error. Averaging the entry at $\phi$ and $-\phi$ removes its sine terms and gives a polynomial of degree at most $2q$ in $x=\cos\phi$. Apply \cref{lem:oscillatory} to obtain the claimed lower bound.
\end{proof}

\begin{remark}[Gate and ancilla-dimension scope]\label{rem:lindblad-scope}
\Cref{thm:lindblad} establishes optimal query complexity via general
sum-of-squares completion; compressing its jump-history register and SOS ancilla
dimension to match the gate and space bounds of~\cite{CGWZ26a} remains open.
\end{remark}

% ==============================================================================
\section{Conclusions and Open Problems}\label{sec:conclusions}
% ==============================================================================

Free-reflection QSP decouples noncommutative polynomial synthesis into ancilla-preserving layer factorization and isometric completion. The universal reflection norm fixes the minimal subnormalization, while for ordered product polynomials the single-qubit norm characterization reduces norm evaluation to a $(K+2)\times(K+2)$ Hankel SDP and yields an ancilla-dimension bound of $K+1$ (asymptotically tight for $d = o(K)$). Built on this framework, noncommutative quantum fast-forwarding achieves worst-case optimal query complexity and sublinear gate complexity at constant error for arbitrary ordered projector and positive-contraction products, and instantiating the same interface yields space-efficient time-dependent Hamiltonian simulation, shifted-access imaginary-time evolution, and query-optimal Lindbladian simulation.

Several open questions concern bridging algebraic existence and fully efficient quantum circuits:
\begin{enumerate}
  \item \emph{Gate and space complexity for ordered rotations.} Can one match the logarithmic gate overhead of \cref{thm:orderedgate} while keeping $\lceil\log_2 K\rceil + O(1)$ ancilla qubits for broader angle patterns?
  \item \emph{Polynomial-time classical preprocessing for positive-product synthesis.} Can the scalar QSP phases in \cref{sec:positivecompiler} be computed classically in polynomial time with logarithmic bit precision, and can the gate overhead be reduced to $O((d+1)\log(K+1))$?
  \item \emph{Structured synthesis for unequal-strength positive products.} Does an explicit low-ancilla completion and sublinear-gate synthesis exist for independently specified strengths $\eta_1,\ldots,\eta_K$ (\cref{prop:unequal})?
  \item \emph{Kraus-history compression for Lindbladian simulation.} Can the sum-of-squares ancilla dimension and jump-history register of \cref{thm:lindblad} be compressed to achieve gate- and space-efficient polynomial-isometry channel simulation?
\end{enumerate}

\section*{AI Usage}
We began this project by asking whether we could simulate time-dependent Hamiltonians
without using the transducer construction of~\cite{CGWZ26b}.
Over many rounds of discussion with large language models, we developed
an alternative simulation algorithm.
Further explorations with the models led us to realize the central importance of the Hermitian condition and generalize the construction
underlying this algorithm into the framework of free-reflection quantum
signal processing (FQSP).
In later discussions with the models, we worked out how single-variable
QSP emerges from FQSP when there are just two reflections.

We also used large language models to explore proof strategies and to
revise portions of every section of the paper.
We reviewed and validated the mathematical claims, algorithms, proofs,
and citations, edited the final text, and take responsibility for the
entire paper.

% ==============================================================================
\clearpage
%\begingroup
%\small
%\setlength{\parskip}{0pt}
\bibliographystyle{alpha}
\bibliography{references}
%\endgroup

\clearpage
% ==============================================================================
\appendix
\section{Factorial Inversion, Oscillatory Approximation, and Coherent Error Accumulation}\label{app:tail}
% ==============================================================================

\begin{lemma}[Factorial inversion]\label{lem:factorial}
For fixed $c, C > 0$, any $u > 0$, and $0 < \delta \le 1/2$, there exists an integer (or power of two) $p \ge Cu$ satisfying $(cu/p)^p \le \delta$ with $p = O\bigl(1 + u + \log(1/\delta)/\log(e + \log(1/\delta)/u)\bigr)$. Replacing $\delta$ by $\delta^\gamma$ ($\gamma > 0$ fixed) changes $p$ by at most a constant factor.
\end{lemma}
\begin{proof}
Put $L=\log(1/\delta)>0$. It suffices to choose $p\ge Cu$ so that $p\log(p/(cu))\ge L$. Take $p$ to be an integer at least a sufficiently large constant multiple of
\[
 1+u+\frac{L}{\log(e+L/u)}.
\]
If $L/u$ is bounded by a fixed constant, this choice has $p\ge Au$ and $p\ge1$, where $A$ can be made large enough that $\log(p/(cu))\ge1$ and $p\ge L$. This proves the desired inequality in that regime, including when $u<1$.

If $L/u$ exceeds a sufficiently large fixed constant, the elementary estimate
\[
 \log\!\left(\frac{L/u}{\log(e+L/u)}\right)
 \ge\tfrac12\log(e+L/u)
\]
holds after increasing that constant. Therefore the chosen lower bound on $p$ gives $\log(p/(cu))\ge\tfrac12\log(e+L/u)$, and a sufficiently large multiplicative constant makes their product at least $L$. Values between the two regimes are covered by the first case after enlarging its fixed constant.

We may arrange $p\ge ceu$, on which $p\mapsto p\log(p/(cu))$ is increasing. Rounding $p$ up to a power of two thus preserves the inequality and increases it by less than a factor of two. Finally, replacing $\delta$ by $\delta^\gamma$ replaces $L$ by $\gamma L$. For fixed $\gamma>0$, the displayed choice changes by at most a constant factor, proving the last assertion.
\end{proof}

\begin{lemma}[Oscillatory approximation]\label{lem:oscillatory}
For $\tau \ge 1$ and $0 < \varepsilon \le 1/16$, any polynomial approximating $e^{-i\tau x}$ uniformly on $[-1,1]$ to error $\varepsilon$ has degree $\Omega\!\left(\tau + \frac{\log(1/\varepsilon)}{\log(e + \log(1/\varepsilon)/\tau)}\right)$.
\end{lemma}
\begin{proof}
Let the approximating polynomial have degree $d$ and put $r=d+1$. Choose $h=\min\{2/r,\pi/\tau\}$, so the $r+1$ points $-1,-1+h,\ldots,-1+rh$ lie in $[-1,1]$. The $r$th forward difference annihilates every polynomial of degree less than $r$. For the exponential it is
\[
 e^{i\tau}(e^{-i\tau h}-1)^r,
\]
whose modulus is $2^r|\sin(\tau h/2)|^r$. On the other hand, the difference of an error bounded by $\varepsilon$ has modulus at most $\varepsilon\sum_{j=0}^r\binom rj=2^r\varepsilon$. Hence
\[
 \varepsilon\ge|\sin(\tau h/2)|^r.
\]
If $h=\pi/\tau$, this says $\varepsilon\ge1$, a contradiction. Thus $h=2/r<\pi/\tau$, giving $r>2\tau/\pi$ and $0<\tau/r<\pi/2$. The inequality $\sin u\ge2u/\pi$ on $[0,\pi/2]$ implies
\[
 \log(1/\varepsilon)\le r\log\frac{\pi r}{2\tau}.
\]
Writing $L=\log(1/\varepsilon)$, if $L\le C\tau$ the already established $r=\Omega(\tau)$ suffices. Otherwise, if $r<L$, the logarithm on the right is at most $\log(\pi L/(2\tau))$, giving $r=\Omega(L/\log(e+L/\tau))$; if $r\ge L$, this conclusion is immediate. Combining the two lower bounds gives the claimed expression for $r$.

Finally $d$ cannot be zero: the values at $x=\pm1/\tau$ differ by $2\sin1>2\varepsilon$. Thus $d\ge1$ and $r=d+1\le2d$, so the same lower bound holds for $d$ itself.
\end{proof}

\begin{lemma}[Coherent error accumulation]\label{lem:telescoping}
If ideal unitaries $U_1,\ldots,U_m$ preserve $\ket{0}_{\mathrm{work}}\otimes\mathcal{H}_S$ and $\norm{(\widetilde{U}_k - U_k)(\ket{0}_{\mathrm{work}}\otimes I)} \le \delta_k$, then $\norm{(\widetilde{U}_m\cdots\widetilde{U}_1 - U_m\cdots U_1)(\ket{0}_{\mathrm{work}}\otimes I)} \le \sum_{k=1}^m \delta_k$, even if earlier $\widetilde{U}_j$ introduce error outside $\ket{0}_{\mathrm{work}}$.
\end{lemma}
\begin{proof}
The product difference has the exact expansion
\[
 \widetilde U_m\cdots\widetilde U_1-U_m\cdots U_1
 =\sum_{k=1}^m\widetilde U_m\cdots\widetilde U_{k+1}
 (\widetilde U_k-U_k)U_{k-1}\cdots U_1.
\]
This follows by inserting products in which one factor at a time is changed from ideal to implemented, or directly by induction on $m$. In each summand the factors to the right of $\widetilde U_k-U_k$ are ideal. By assumption they preserve $\ket0_{\mathrm{work}}\otimes\mathcal H_S$, so the stated error bound $\delta_k$ applies to their output on every zero-workspace input. The implemented factors to its left are unitary, so they preserve the norm of that error vector, including its component outside the zero-workspace subspace. The triangle inequality therefore bounds the whole difference on that input subspace by $\sum_k\delta_k$. Taking the supremum over unit inputs gives the operator-norm assertion.
\end{proof}

% ==============================================================================
\section{Proofs and Explicit Constructions for Polynomial Completion}\label{app:completion}
% ==============================================================================

\subsection{Proof of the Hankel Completion Theorem}\label{app:hankel-proof}

Define the linear functional $\mathcal{L}(h) \coloneqq \sum_{k=0}^d b_k h_k$ on scalar polynomials $h(t) = \sum_{k=0}^K h_k t^k$. We first show that every scalar polynomial bounded by $N(t)$ on $\mathbb{R}$ arises as a matrix element of traceless single-qubit reflections.

\begin{lemma}[Traceless single-qubit realization of bounded scalar polynomials]\label{prop:2d-realization}
Let $w_1,\ldots,w_K > 0$, and let $Q(t,X)$ and $N(t)$ be defined as in \eqref{eq:weighted-gen}. If $h$ is a complex polynomial of degree at most $K$ satisfying $|h(t)| \le N(t)$ for all $t \in \mathbb{R}$, then there exist unit vectors $\boldsymbol{n}_1,\ldots,\boldsymbol{n}_K \in S^2$ and a unit vector $v_0 \in \mathbb{C}^2$ such that the traceless single-qubit reflections $X_j \coloneqq \boldsymbol{n}_j \cdot \boldsymbol{\sigma}$ satisfy
\[
  h(t) = \bra{0} Q(t,X) \ket{v_0}
  \qquad\text{for all } t \in \mathbb{R}.
\]
\end{lemma}
\begin{proof}
The real polynomial $N(t)^2-h(t)\overline{h(\bar t)}$ is nonnegative on $\mathbb R$ and has degree at most $2K$. Every real root has even multiplicity, nonreal roots occur in conjugate pairs, and its leading coefficient is positive unless the polynomial is zero. Taking half of each real-root multiplicity and one root from each conjugate pair, with the positive square root of the leading coefficient, gives a polynomial $g$ of degree at most $K$ satisfying
\[
 h(t)\overline{h(\bar t)}+g(t)\overline{g(\bar t)}=N(t)^2.
\]
If the remainder is zero, take $g=0$. Thus $v(t)=(h(t),g(t))^T$ has squared norm $N(t)^2$ for real $t$.

We remove the factors of $N(t)^2$ in the order $j=K,K-1,\ldots,1$. For the current index $j$, evaluating the preceding polynomial identity at $t=i/w_j$ says
\[
  v(-i/w_j)^*v(i/w_j)=0.
\]
Choose a rank-one orthogonal projection $\Pi$ on $\mathbb{C}^2$ as follows: if $v(-i/w_j) \ne 0$, let $\Pi$ project onto $\spanof\{v(-i/w_j)\}$; if $v(-i/w_j) = 0$ and $v(i/w_j) \ne 0$, let $\Pi$ project onto $\spanof\{v(i/w_j)\}^\perp$; if both vectors vanish, let $\Pi$ be any rank-one orthogonal projection on $\mathbb{C}^2$ (for example $\ketbra{0}{0}$). In every case, $\Pi$ has rank one, $(I-\Pi)v(-i/w_j)=0$, and $\Pi v(i/w_j)=0$ (using the orthogonality $v(-i/w_j)^*v(i/w_j)=0$ in the first case). Therefore both quotients in
\[
 \widetilde v(t)=\frac{(I-\Pi)v(t)}{1-iw_jt}
                  +\frac{\Pi v(t)}{1+iw_jt}
\]
are vector polynomials: their numerators vanish at the respective roots $-i/w_j$ and $i/w_j$ of the denominators. Each has degree at most $K-1$. Since $\Pi$ is a rank-one orthogonal projection on $\mathbb{C}^2$, the operator $X_j \coloneqq I - 2\Pi$ is a traceless Hermitian reflection on $\mathbb{C}^2$ and hence has the form $X_j = \boldsymbol{n}_j \cdot \boldsymbol{\sigma}$ for some unit vector $\boldsymbol{n}_j \in S^2$. Multiplication on the two orthogonal ranges gives
\[
 v(t)=(I-itw_jX_j)\widetilde v(t),\qquad
 \norm{\widetilde v(t)}^2=\frac{N(t)^2}{1+w_j^2t^2}\quad(t\in\mathbb R).
\]
The remaining norm polynomial is again a product of the required positive quadratic factors, so the same argument applies at the next index, even if some weights coincide or a vector at a root is zero. After $K$ removals we obtain a constant vector $v_0$ of norm one and
\[
 v(t)=(I-itw_KX_K)\cdots(I-itw_1X_1)v_0.
\]
Taking its first coordinate proves the assertion. For $K=0$, the initial vector is already constant and no removal is needed.
\end{proof}

\begin{lemma}[Single-qubit and scalar norm characterizations]\label{thm:weightednorm}
Let $w_1,\ldots,w_K > 0$, let $Q(t,X) = \sum_{k=0}^K t^k Q_k(X)$ and $N(t)$ be defined by \eqref{eq:weighted-gen} in distinct free generators, and let $P = \sum_{k=0}^d b_k Q_k$ ($0 \le d \le K$).
\begin{enumerate}
  \item For every finite-dimensional reflection tuple $X = (X_1,\ldots,X_K)$ on a Hilbert space $\mathcal{H}$ and every pair of unit vectors $\phi,\psi \in \mathcal{H}$, there exist unit vectors $\boldsymbol{n}_1,\ldots,\boldsymbol{n}_K \in S^2$ and a unit vector $v_0 \in \mathbb{C}^2$ such that $\widetilde{X}_j \coloneqq \boldsymbol{n}_j \cdot \boldsymbol{\sigma}$ satisfies $\ip{\phi}{Q(t,X)\psi} = \bra{0} Q(t,\widetilde{X}) \ket{v_0}$ for all $t \in \mathbb{R}$.
  \item The universal reflection norm satisfies
  \begin{equation}\label{eq:weightednorm}
    \begin{aligned}
      \norm{P}_{\refnorm}
      &= \max_{\boldsymbol{n}_1,\ldots,\boldsymbol{n}_K \in S^2}
         \norm{P(\boldsymbol{n}_1\cdot\boldsymbol{\sigma},\ldots,\boldsymbol{n}_K\cdot\boldsymbol{\sigma})} \\[3pt]
      &= \max\left\{\left|\sum_{k=0}^{d} b_k h_k\right| : h(t) = \sum_{k=0}^{K} h_k t^k,\; |h(t)| \le N(t)\text{ for all } t \in \mathbb{R}\right\}.
    \end{aligned}
  \end{equation}
\end{enumerate}
\end{lemma}
\begin{proof}
For any reflection tuple $X$, each factor in $Q(t,X)$ is a scalar multiple of a unitary for real $t$, because
\[
 (I+itw_jX_j)(I-itw_jX_j)=(1+w_j^2t^2)I.
\]
Cancelling these factors in order gives $Q(t,X)^*Q(t,X)=N(t)^2I$. Thus, for unit vectors $\phi,\psi$, the scalar polynomial $h(t)=\ip{\phi}{Q(t,X)\psi}$ has degree at most $K$ and satisfies $|h(t)| \le N(t)$ for all $t \in \mathbb{R}$. Applying \cref{prop:2d-realization} to $h$ immediately yields (i).

For (ii), comparing coefficients of $t^k$ gives $\mathcal L(h)=\ip{\phi}{P(X)\psi}$ for $h(t)=\ip{\phi}{Q(t,X)\psi}$. Taking the supremum over unit vectors $\phi,\psi$ and over all finite-dimensional reflection tuples $X$ bounds $\norm{P}_{\refnorm}$ by the scalar supremum in \eqref{eq:weightednorm}. Conversely, \cref{prop:2d-realization} realizes every feasible $h$ by traceless single-qubit reflections $\widetilde{X}_j = \boldsymbol{n}_j \cdot \boldsymbol{\sigma}$ and a unit vector $v_0 \in \mathbb{C}^2$. For that tuple,
\[
 |\mathcal L(h)|=|\bra0P(\widetilde{X})\ket{v_0}|\le\norm{P(\widetilde{X})}\le\sup_{\boldsymbol{n}_1,\ldots,\boldsymbol{n}_K\in S^2}\norm{P(\boldsymbol{n}_1\cdot\boldsymbol{\sigma},\ldots,\boldsymbol{n}_K\cdot\boldsymbol{\sigma})}\le\norm{P}_{\refnorm}.
\]
This proves equality of all three suprema.

To see that the maxima are attained, choose $K+1$ distinct real points. Feasibility bounds $h$ at each point by the corresponding finite value of $N$. The inverse Vandermonde matrix expresses every coefficient $h_k$ as a fixed linear combination of these values, so the feasible coefficient vectors are bounded. They form a closed set, since each constraint $|h(t)|\le N(t)$ is closed. The feasible set is therefore compact in $\mathbb C^{K+1}$, and the continuous objective $|\mathcal L(h)|$ attains its maximum. Realizing a maximizer via \cref{prop:2d-realization} also proves attainment of the reflection norm by traceless single-qubit reflections.
\end{proof}

We now dualize \cref{thm:weightednorm} to construct a $(K+1)\times(K+1)$ Hankel matrix attaining the optimal norm.

\begin{lemma}[Dual Hankel matrix at the optimal norm]\label{core:hankel-duality}
For nonzero $P = \sum_{k=0}^d b_k Q_k$, set $\lambda \coloneqq \norm{P}_{\refnorm}$. There exists a real positive semidefinite Hankel matrix $G = (g_{k+\ell})_{k,\ell=0}^K$ satisfying
\[
  \sum_{n=0}^{2K} g_n [t^n] N(t)^2 = 1,
  \qquad
  \begin{pmatrix} G & \bar{b} \\ b^T & \lambda^2 \end{pmatrix} \succeq 0.
\]
\end{lemma}
\begin{proof}
View $h/N$ as a continuous function on the two-point compactification of $\mathbb R$. This is legitimate because $\deg h\le K$ and $N(t)$ grows as a positive constant times $|t|^K$, so finite limits exist at both endpoints. By \cref{thm:weightednorm}, the functional $h/N\mapsto\mathcal L(h)$ on this finite-dimensional subspace has norm $\lambda$. The complex Hahn--Banach theorem extends it to a functional of the same norm on the continuous functions. Representing that functional by a complex measure, and taking its total variation, gives a probability measure and unit-modulus phases with
\[
 \mathcal L(h)=\lambda\sum_\ell p_\ell u_\ell\frac{h(t_\ell)}{N(t_\ell)},
 \qquad p_\ell\ge0,\quad\sum_\ell p_\ell=1,\quad |u_\ell|=1.
\]
Here a finite sum suffices: the normalized coefficient functional is in the convex hull of the compact set of phased evaluation functionals, and finite-dimensional convexity gives a finite convex representation. Endpoint evaluations mean limits.

Set $a(t)=(1,t,\ldots,t^K)^T/N(t)$, also interpreted by limits at infinity, and define $G=\sum_\ell p_\ell a(t_\ell)a(t_\ell)^T$. Its entries are real, it is positive semidefinite, and the $(k,j)$ entry depends only on $k+j$, so it is Hankel. Moreover,
\[
 \sum_{n=0}^{2K}g_n[t^n]N(t)^2
 =\sum_\ell p_\ell\frac{N(t_\ell)^2}{N(t_\ell)^2}=1,
\]
where the quotient at an endpoint is its limit. Comparing the coefficient of $h_k$ in the functional representation gives $\bar b=\lambda\sum_\ell p_\ell\bar u_\ell a(t_\ell)$. Finally,
\[
 \begin{pmatrix}G&\bar b\\b^T&\lambda^2\end{pmatrix}
 =\sum_\ell p_\ell
 \begin{pmatrix}a(t_\ell)\\\lambda u_\ell\end{pmatrix}
 \begin{pmatrix}a(t_\ell)^T&\lambda\bar u_\ell\end{pmatrix}
 \succeq0.
\]
This also specifies the complex conjugations in the off-diagonal blocks.
\end{proof}

When $0 < \norm{P}_{\refnorm} < 1$ and the optimal Hankel matrix already has full rank $K+1$, the following interpolation adjusts $G$ to achieve unit-norm selection without enlarging the ancilla dimension.

\begin{lemma}[Unit-norm adjustment for full-rank Hankel matrices]\label{lem:hankel-attenuation}
Let $K \ge 1$ and $b \ne 0$. If a positive definite Hankel matrix $G_0 = (g^{(0)}_{k+\ell})_{k,\ell=0}^K$ satisfies $\sum_{n=0}^{2K} g^{(0)}_n [t^n] N(t)^2 = 1$ and $\bar{b}^* G_0^{-1} \bar{b} < 1$, then there exists a positive definite Hankel matrix $G = (g_{k+\ell})_{k,\ell=0}^K$ satisfying $\sum_{n=0}^{2K} g_n [t^n] N(t)^2 = 1$ and $\bar{b}^* G^{-1} \bar{b} = 1$.
\end{lemma}
\begin{proof}
Recall $a(t)=(1,t,\ldots,t^K)^T/N(t)$. Since $K\ge1$, these vectors do not all lie in one line: evaluations at $K+1$ distinct real points give an invertible Vandermonde matrix after column rescaling. Choose $t_0$ so that $\bar b\notin\spanof\{a(t_0)\}$ and put $G_1=a(t_0)a(t_0)^T$. This matrix is positive semidefinite, Hankel, and satisfies the same normalization as $G_0$, because evaluating $N(t)^2/N(t)^2$ at $t_0$ gives one.

For $0\le\theta<1$, the matrix $G(\theta)=(1-\theta)G_0+\theta G_1$ is positive definite, Hankel, and normalized. Since $\bar b$ has a nonzero projection onto $\ker G_1$, choose $z$ in that kernel with $z^*\bar b\ne0$. Apply Cauchy--Schwarz to $G(\theta)^{1/2}z$ and $G(\theta)^{-1/2}\bar b$ to obtain
\[
 \bar b^*G(\theta)^{-1}\bar b
 \ge\frac{|z^*\bar b|^2}{z^*G(\theta)z}
 =\frac{|z^*\bar b|^2}{(1-\theta)z^*G_0z}\longrightarrow+\infty.
\]
The denominator $z^*G_0z$ is positive, because $z\ne0$ and $G_0$ is positive definite. At $\theta=0$ the expression is less than one by assumption. Matrix inversion is continuous on the positive definite matrices, so the intermediate value theorem gives some $\theta^*\in(0,1)$ where the expression equals one. Taking $G=G(\theta^*)$ proves the assertion; monotonicity is not needed.
\end{proof}

\begin{proof}[Proof of \cref{thm:hankel}]
Statements (i) and (ii) are proved in \cref{thm:weightednorm}.

For (iii) and (iv), take any feasible pair $(G,\gamma)$ in \eqref{eq:hankelsdp}, and choose a full-row-rank Gram factorization $G=V^*V$, where $V=[v_0,\ldots,v_K]$ has $m=\operatorname{rank}G\le K+1$ rows. The normalization constraint ensures $G\ne0$. Define $\Phi=\sum_{k=0}^K v_k\otimes Q_k$. Expanding its Gram identity and grouping terms with equal $k+\ell$ gives
\begin{align*}
 \Phi^*\Phi
 &=\sum_{k,\ell=0}^K g_{k+\ell}Q_k^*Q_\ell\\
 &=\sum_{n=0}^{2K}g_n[t^n]\bigl(Q(t)^*Q(t)\bigr)
 =\sum_{n=0}^{2K}g_n[t^n]N(t)^2\,I=I.
\end{align*}
The middle equality uses real $t$, for which the generating identity holds coefficient by coefficient.

Block positivity first forces $\bar b\in\operatorname{ran}G$: if $z\in\ker G$, positivity of the quadratic form on $(z,t)$ for arbitrary complex $t$ forces $z^*\bar b=0$. Since $\operatorname{ran}G=\operatorname{ran}V^*$, there is a unique $e\in\mathbb C^m$ with $V^*e=\bar b$. The same quadratic form, minimized over its first coordinate, gives $\norm e^2\le\gamma$. Taking adjoints of $V^*e=\bar b$ yields $e^*v_k=b_k$, and hence
\[
 e^*\Phi=P,\qquad \norm{P}_{\refnorm}\le\norm e\le\sqrt\gamma.
\]
Thus every feasible objective is at least $\norm{P}_{\refnorm}^2$.

Set $\lambda=\norm{P}_{\refnorm}>0$. By \cref{core:hankel-duality}, a feasible matrix exists at $\gamma=\lambda^2$, proving attainment and (iii). Its selector satisfies $\lambda\le\norm e\le\lambda$, so $e/\lambda$ is a unit vector selecting $P/\lambda$. The column $\Phi$ initially has degree at most $K$; \cref{obs:completion-degree} reduces it to degree at most $d$ while preserving this selector and $m$, yielding the claimed completion of $P/\norm{P}_{\refnorm}$ in (iv).

For the second part of (iv), suppose $K\ge1$ and $\lambda\le1$. The case $\lambda=1$ is already covered. If $0<\lambda<1$ and $m\le K$, append a zero coordinate to $\Phi$ and append $\sqrt{1-\lambda^2}$ to $e$. The resulting selector has norm one, still extracts $P$, and uses at most $K+1$ coordinates. If instead $m=K+1$, then $G$ is positive definite and $\norm e^2=\bar b^*G^{-1}\bar b=\lambda^2<1$. Apply \cref{lem:hankel-attenuation} to obtain a normalized positive definite Hankel matrix for which this expression is one. Its Gram construction gives a unit selector for $P$ in the same $K+1$ coordinates. In either case, \cref{obs:completion-degree} again removes any excess degree.
\end{proof}

\subsection{Explicit Single-Remainder Completion for Unequal Angles}\label{sec:hard}

When the rotation angles $\theta_1,\ldots,\theta_K \in [0,\pi/2]$ are arbitrary and unequal, the degree-$(p-1)$ hard truncation $F_K$ of $\prod_{j=K}^1 e^{-i\theta_j X_j} = \prod_{j=K}^1 (\cos\theta_j I - i\sin\theta_j X_j)$ (retaining all words of length at most $p - 1$) admits an explicit closed-form isometric completion using only scalar recurrences and square roots, avoiding the SDP of \cref{sec:global}.

\begin{theorem}[Single-remainder completion]\label{thm:defect}
Let $X_1,\ldots,X_K$ be arbitrary Hermitian reflections, let $0 \le \theta_1,\ldots,\theta_K \le \pi/2$, and let $p \ge 1$. There exists a scalar subnormalization factor $1 \le \lambda_K \le 1 + (\sum_j \theta_j)^p/p!$ such that the degree-$(p-1)$ truncation $F_K$ of $\prod_{j=K}^1 e^{-i\theta_j X_j}$ admits an explicit $(\lambda_K, p-1, m)$-isometric completion with ancilla dimension $m \le Kp - p + 2$. Consequently, given controlled indexed access to $X_j$, there is a quantum algorithm that approximates $\prod_{j=K}^1 e^{-i\theta_j X_j}$ to squared coherent error at most $4(\sum_j\theta_j)^p/(p! + (\sum_j\theta_j)^p)$ using at most $2(p-1)$ indexed-reflection queries.
\end{theorem}
\begin{proof}
Write $y_j \coloneqq -i x_j$, $c_j \coloneqq \cos\theta_j$, $s_j \coloneqq \sin\theta_j$, and $U_j \coloneqq c_j + s_j y_j$. Define the degree-$k$ homogeneous prefixes $P_{j,k} = c_j P_{j-1,k} + s_j y_j P_{j-1,k-1}$ and scalar weights $a_{j,k} = c_j a_{j-1,k} + s_j a_{j-1,k-1}$ (with $P_{0,0}=a_{0,0}=1$, $P_{0,k}=a_{0,k}=0$ for $k>0$, and $P_{j,-1}=a_{j,-1}=0$). Put $F_j \coloneqq \sum_{k=0}^{p-1} P_{j,k}$, $\Gamma_j \coloneqq P_{j,p-1}$, $\xi_j \coloneqq s_j a_{j-1,p-1}$, and $\lambda_j \coloneqq 1 + \sum_{\ell \le j} \xi_\ell$, yielding
\begin{equation}\label{eq:hardtail}
  F_j = U_j F_{j-1} - s_j y_j \Gamma_{j-1},
  \qquad
  \norm{F_K - U_K\cdots U_1}_{\refnorm} \le \lambda_K - 1 \le \frac{(\sum_j \theta_j)^p}{p!}.
\end{equation}
To justify \eqref{eq:hardtail}, expand the recurrence for $F_j$ and compare it with $U_jF_{j-1}$. Their only difference is the degree-$p$ contribution $s_jy_j\Gamma_{j-1}$. Its norm is at most $\xi_j$, since each coefficient of $P_{j-1,p-1}$ has absolute value counted by $a_{j-1,p-1}$. Summing these errors over unitary partial products gives the first inequality in \eqref{eq:hardtail}. In $\sum_j\xi_j$, each set of $p$ chosen sine factors is counted at its largest index, with all intervening cosine factors at most one. Thus
\[
 \sum_j\xi_j\le\sum_{|S|=p}\prod_{j\in S}s_j
 \le\frac{(\sum_js_j)^p}{p!}\le\frac{(\sum_j\theta_j)^p}{p!}.
\]
The middle inequality follows by expanding the $p$th power: each product with distinct indices appears $p!$ times and all other terms are nonnegative.

Set $D_a(A) \coloneqq aI - A^*A/a$ for $a > 0$, with the convention $D_0(0) \coloneqq 0$. For $a,b \ge 0$ and operators $A,B$ (with $A = 0$ whenever $a = 0$ and $B = 0$ whenever $b = 0$), we have the elementary identities
\begin{align*}
  D_{a+b}(A+B) &= D_a(A) + D_b(B) + Z(a,b;A,B)^* Z(a,b;A,B), \\
  D_{sa}(sVA) &= s D_a(A) \qquad (s \ge 0,\ V^*V = I),
\end{align*}
where $Z(a,b;A,B) \coloneqq \sqrt{\frac{ab}{a+b}}(A/a - B/b)$ when $a, b > 0$ and $Z(a,b;A,B) \coloneqq 0$ whenever $a = 0$ or $b = 0$. For positive $a,b$, the first identity follows by expanding its right side: the coefficients of $A^*A$ and $B^*B$ are each $-1/(a+b)$, and the two cross coefficients are also $-1/(a+b)$. If a weight vanishes, its associated operator is zero, so the same identity reduces to the remaining term without a division by zero. If both weights vanish, all terms are zero. The second identity follows from $V^*V=I$, with the zero cases interpreted by the stated convention.

Applying these identities to the recurrences for $P_{j,k}$ and $F_j = U_j F_{j-1} - s_j y_j \Gamma_{j-1}$ gives
\[
  D_{j,k} = c_j D_{j-1,k} + s_j D_{j-1,k-1} + Z_{j,k}^* Z_{j,k},
  \qquad
  \Delta_j = \Delta_{j-1} + s_j D_{j-1,p-1} + Y_j^* Y_j
\]
for $D_{j,k} \coloneqq D_{a_{j,k}}(P_{j,k})$ and $\Delta_j \coloneqq D_{\lambda_j}(F_j)$ (note $P_{j,k} = 0$ whenever $a_{j,k} = 0$, including $k > j$ or boundary angles $\theta_\ell \in \{0,\pi/2\}$), where
\[
  Z_{j,k} \coloneqq \sqrt{\frac{c_j s_j a_{j-1,k} a_{j-1,k-1}}{a_{j,k}}}\!\left(\frac{P_{j-1,k}}{a_{j-1,k}} - y_j\frac{P_{j-1,k-1}}{a_{j-1,k-1}}\right),
  \quad
  Y_j \coloneqq \sqrt{\frac{\lambda_{j-1}\xi_j}{\lambda_j}}\!\left(\frac{U_j F_{j-1}}{\lambda_{j-1}} + y_j\frac{\Gamma_{j-1}}{a_{j-1,p-1}}\right)
\]
whenever both participating scalar weights are positive, and $Z_{j,k} \coloneqq 0$ (respectively $Y_j \coloneqq 0$) whenever $c_j a_{j-1,k} = 0$ or $s_j a_{j-1,k-1} = 0$ (respectively $\xi_j = s_j a_{j-1,p-1} = 0$). All $D_{0,k}$ and $\Delta_0$ are zero. To substitute the homogeneous recurrences into $\sum_js_jD_{j-1,p-1}$, use the nonnegative backward weights defined by
\[
 g_{K,k}=g_{j,p}=0,\qquad
 g_{j-1,k}=c_jg_{j,k}+s_jg_{j,k+1}+s_j\mathbf1_{k=p-1}.
\]
Multiplying the recurrence for $D_{j,k}$ by $g_{j,k}$ and summing over $j$ and $0\le k<p$ makes the coefficient of $D_{j-1,k}$ on the right equal $g_{j-1,k}-s_j\mathbf1_{k=p-1}$. The initial and terminal terms vanish, leaving
\[
 \sum_js_jD_{j-1,p-1}=\sum_{j,k}g_{j,k}Z_{j,k}^*Z_{j,k}.
\]
Summing the recurrence for $\Delta_j$ and multiplying by $\lambda_K$ now gives the required sum of squares
\[
 \lambda_K^2I-F_K^*F_K
 =\lambda_K\left(\sum_jY_j^*Y_j+
                  \sum_{j,k}g_{j,k}Z_{j,k}^*Z_{j,k}\right).
\]

Each $Z_{j,k}$ has degree at most $k\le p-1$, but $Y_j$ can have degree $p$. If $Y_j\ne0$, set
\[
 M_j=c_j+(s_j+\lambda_{j-1}/a_{j-1,p-1})y_j,
 \qquad R_j=\frac{M_j^*}{\sqrt{M_j^*M_j}}.
\]
The denominator is the positive scalar
$\sqrt{c_j^2+(s_j+\lambda_{j-1}/a_{j-1,p-1})^2}$, so $R_j$ is a formal unitary and is defined even when $c_j=0$. Inside the parentheses defining $Y_j$, write the numerator as
\[
 U_jF_{j-1}+(\lambda_{j-1}/a_{j-1,p-1})y_j\Gamma_{j-1}
 =U_j(F_{j-1}-\Gamma_{j-1})+M_j\Gamma_{j-1}.
\]
Here $F_{j-1}-\Gamma_{j-1}$ has degree at most $p-2$ (it is zero when $p=1$). The product $R_jU_j$ is linear in $y_j$, since $y_j^2=-1$, and $R_jM_j$ is a scalar. Thus $R_jY_j$ has degree at most $p-1$ and $(R_jY_j)^*(R_jY_j)=Y_j^*Y_j$. If $Y_j=0$, omit it and do not form any denominator.

Stack $F_K/\lambda_K$, the rows $R_jY_j/\sqrt{\lambda_K}$, and $\sqrt{g_{j,k}/\lambda_K}Z_{j,k}$. The sum-of-squares identity proves that this column is a formal isometry. There are at most $K$ rows of the second type and $(K-1)(p-1)$ of the third type: $Z_{j,0}=0$, and at $j=1$ one of its two weights is always zero. Including the target row gives at most $1+K+(K-1)(p-1)=Kp-p+2$ coordinates. Its degree is at most $p-1$.

Finally, put $t=\lambda_K-1$. Equation~\eqref{eq:hardtail} gives $\norm{F_K-U_K\cdots U_1}_{\refnorm}\le t$. Applying \cref{lem:amp}(i) to this completion gives squared coherent error at most $4t/(1+t)$. Since $t\le(\sum_j\theta_j)^p/p!$ and $t/(1+t)$ is increasing, this is the stated bound. \Cref{thm:factor} uses at most $2(p-1)$ queries. In particular, if $t=0$ the selected target is already unitary and the completion has no error.
\end{proof}

The same single-remainder recurrence extends beyond unitary rotations to ordered products of arbitrary degree-one contractions $T_j = c_j I + b_j X_j$.

\begin{corollary}[Ordered degree-one contractions]\label{cor:hardmixed}
Let $X_1,\ldots,X_K$ be arbitrary Hermitian reflections, and let $T_j = c_j I + b_j X_j$ satisfy $|c_j \pm b_j| \le 1$. For any $p \ge 1$, given controlled indexed access to $X_j$, there is a quantum algorithm that implements a $(1, a', 2(\sum_j|b_j|)^p/p!)$-block encoding of $T_K \cdots T_1$ with ancilla dimension at most $1 + 2K + (K-1)(p-1)$ using at most $2(p-1)$ indexed-reflection queries.
\end{corollary}
\begin{proof}
Use $P_{0,0}=I$, $a_{0,0}=1$, and $P_{0,k}=a_{0,k}=0$ for $k>0$. Define
\[
 P_{j,k}=c_jP_{j-1,k}+b_jx_jP_{j-1,k-1},\qquad
 a_{j,k}=|c_j|a_{j-1,k}+|b_j|a_{j-1,k-1},
\]
with negative indices zero. Let $F_j=\sum_{k=0}^{p-1}P_{j,k}$, $\Gamma_j=P_{j,p-1}$, $\xi_j=|b_j|a_{j-1,p-1}$, and $\lambda_j=1+\sum_{\ell\le j}\xi_\ell$. Since $|c_j\pm b_j|\le1$, both $|c_j|\le1$ and $|b_j|\le1$. The weights $a_{j,k}$ bound the absolute coefficient sums of $P_{j,k}$, so $\norm{P_{j,k}}_{\refnorm}\le a_{j,k}$ and $P_{j,k}=0$ whenever $a_{j,k}=0$. Counting sets of $p$ selected $b$ factors as in \eqref{eq:hardtail} gives
\[
 \lambda_K-1\le\sum_{|S|=p}\prod_{j\in S}|b_j|
 \le\frac{(\sum_j|b_j|)^p}{p!}.
\]
The identity $F_j=T_jF_{j-1}-b_jx_j\Gamma_{j-1}$ and $\norm{T_j}_{\refnorm}\le1$ give $\norm{F_K-T_K\cdots T_1}_{\refnorm}\le\lambda_K-1$ by summing the omitted terms over contractive partial products.

The two spectral projections of $x_j$ are $(I\pm x_j)/2$. Hence the positive square root of $I-T_j^*T_j$ is the degree-one polynomial
\[
 S_j=\frac{\sqrt{1-|c_j+b_j|^2}+\sqrt{1-|c_j-b_j|^2}}2I
 +\frac{\sqrt{1-|c_j+b_j|^2}-\sqrt{1-|c_j-b_j|^2}}2x_j.
\]
Its radicands are nonnegative by hypothesis, including on the boundary $|c_j\pm b_j|=1$.

Use $D_a$ and $Z(a,b;A,B)$ from the proof of \cref{thm:defect}, with their zero-weight conventions, and put $D_{j,k}=D_{a_{j,k}}(P_{j,k})$. To keep the complex phases explicit, the rows needed here are
\begin{align*}
 Z_{j,k}&=Z\bigl(|c_j|a_{j-1,k},|b_j|a_{j-1,k-1};
                  c_jP_{j-1,k},b_jx_jP_{j-1,k-1}\bigr),\\
 Y_j&=Z\bigl(\lambda_{j-1},\xi_j;
                  T_jF_{j-1},-b_jx_j\Gamma_{j-1}\bigr),\\
 W_j&=\lambda_{j-1}^{-1/2}S_jF_{j-1}.
\end{align*}
For nonzero coefficients, $c_j/|c_j|$ and $(b_j/|b_j|)x_j$ are formal unitaries, so the same elementary identities give
\begin{align*}
 D_{j,k}&=|c_j|D_{j-1,k}+|b_j|D_{j-1,k-1}+Z_{j,k}^*Z_{j,k},\\
 D_{\lambda_j}(F_j)
 &=D_{\lambda_{j-1}}(F_{j-1})+W_j^*W_j
   +|b_j|D_{j-1,p-1}+Y_j^*Y_j.
\end{align*}
In the second identity the extra term is exactly $W_j^*W_j$, since
$D_{\lambda_{j-1}}(T_jF_{j-1})-D_{\lambda_{j-1}}(F_{j-1})
=F_{j-1}^*(I-T_j^*T_j)F_{j-1}/\lambda_{j-1}$.
If a coefficient is zero, omit its branch before applying the identity, so no phase or inverse of that coefficient is needed.

The backward weights $g_{j,k}$ of \cref{thm:defect}, with $|c_j|,|b_j|$ in place of $c_j,s_j$, are nonnegative. The same coefficient-by-coefficient backward summation yields
\[
 \lambda_K^2I-F_K^*F_K
 =\lambda_K\left(\sum_{j=1}^K(Y_j^*Y_j+W_j^*W_j)
 +\sum_{j=2}^K\sum_{k=1}^{p-1}g_{j,k}Z_{j,k}^*Z_{j,k}\right).
\]
Stacking the indicated rows, divided by $\sqrt{\lambda_K}$, below $F_K/\lambda_K$ gives a formal isometry with at most $1+2K+(K-1)(p-1)$ rows. Its degree is at most $p$, and its selected row has degree at most $p-1$. Thus \cref{obs:completion-degree} reduces the entire column to degree $p-1$ in the same ancilla dimension, and \cref{thm:factor} uses at most $2(p-1)$ queries.

Finally, since $T_K\cdots T_1$ is a contraction and $\lambda_K\ge1$,
\[
 \norm{F_K/\lambda_K-T_K\cdots T_1}_{\refnorm}
 \le\frac{\norm{F_K-T_K\cdots T_1}_{\refnorm}+\lambda_K-1}{\lambda_K}
 \le2(\lambda_K-1).
\]
Substituting the earlier tail bound proves the stated block error.
\end{proof}

% ==============================================================================
\section{Proofs for Noncommutative Quantum Fast-Forwarding}\label{app:positivegates}
% ==============================================================================

\subsection{Exact Projection Error Bounds via Hahn and Christoffel Polynomials}\label{app:hahn-christoffel}

We use standard Hahn orthogonality and finite hypergeometric
representations~\cite{KLS10,DLMF} to derive the projection
identities below.
Writing $x^{\underline{\ell}} \coloneqq x(x-1)\cdots(x-\ell+1)$ and $x^{\overline{\ell}} \coloneqq x(x+1)\cdots(x+\ell-1)$ (empty products equal $1$), we first establish the discrete Christoffel formula for the projector case ($\rho = 0$) and then the exact Hahn-polynomial error formula for general $\rho = 1 - \eta \in [0,1)$.

\begin{lemma}[Exact discrete Christoffel formula]\label{lem:christoffel}
Let $\mathcal{P}_d$ be the space of degree-$d$ polynomial value vectors on $\{0,\ldots,K\}$ under the Euclidean norm, and let $h_d \coloneqq \norm{\operatorname{proj}_{\mathcal{P}_d} e_0}_2^2$ for $0 \le d \le K$. Then
\begin{equation}\label{eq:christoffel}
  h_d = 1 - \prod_{j=0}^{d}\frac{K-j}{K+j+1},
\end{equation}
and the unit vector $q \coloneqq \operatorname{proj}_{\mathcal{P}_d} e_0/\sqrt{h_d}$ satisfies $\norm{q - e_0}_2^2 = 2(1 - \sqrt{h_d}) \le 2\exp(-(d+1)^2/(2K+1))$ (with $q = e_0$ at $d = K$).
\end{lemma}
\begin{proof}
Let $\Delta f(n)=f(n+1)-f(n)$ and
\[
 g_j(n)=\Delta^j\!\left[n^{\underline j}(n-K-1)^{\underline j}\right]
 \qquad(0\le j\le K).
\]
The expression inside the brackets vanishes at $0,\ldots,j-1$ and $K+1,\ldots,K+j$. Thus repeated discrete summation by parts has no boundary terms. For a polynomial $v$ of degree less than $j$, its $j$th backward difference is zero, so $\sum_{n=0}^Kg_j(n)v(n)=0$. Hence the $g_j$ form an orthogonal basis, since their degrees are $j$.

A forward difference reduces degree by one and multiplies the leading coefficient by the old degree. It follows that the leading coefficient of $g_j$ is $(2j)!/j!$. At $n=0$, only the last term in the $j$th difference survives, giving $g_j(0)=(-1)^j j!K!/(K-j)!$. Applying summation by parts to $v=g_j$ gives its squared norm: the $j$th backward difference of $g_j$ is the constant $(2j)!$, and
\begin{align*}
 \norm{g_j}_2^2
 &=(2j)!(j!)^2\sum_{n=j}^K\binom nj\binom{K+j-n}{j}\\
 &=(2j)!(j!)^2\binom{K+j+1}{2j+1}.
\end{align*}
The last convolution follows by choosing a $(2j+1)$-element subset according to its middle element. These formulas also hold at $j=0$.

Projection onto an orthogonal basis now gives
\[
 h_d=\sum_{j=0}^d\frac{|g_j(0)|^2}{\norm{g_j}_2^2}
 =\sum_{j=0}^d(R_j-R_{j+1})=1-R_{d+1},
 \qquad R_j=\frac{(K!)^2}{(K-j)!(K+j)!},
\]
with $R_{K+1}=0$. Since $R_{d+1}=\prod_{j=0}^d(K-j)/(K+j+1)$, this is \eqref{eq:christoffel}.

For $d<K$, write each factor as $1-(2j+1)/(K+j+1)$. Then
\[
 \log R_{d+1}
 \le-\sum_{j=0}^d\frac{2j+1}{K+j+1}
 \le-\frac{(d+1)^2}{2K+1}.
\]
The projection has inner product $h_d$ with $e_0$ and squared norm $h_d>0$, so its unit normalization satisfies $\norm{q-e_0}_2^2=2(1-\sqrt{h_d})\le2R_{d+1}$. This proves the error bound. At $d=K$, polynomial interpolation spans every value vector, so the projection is exactly $e_0$ and the error is zero.
\end{proof}

\begin{lemma}[Exact Poisson filter error]\label{lem:poissonerror}
For $0 \le d < K$, let $H_k$ be the real Hahn polynomial of degree $k$ on $\{0,\ldots,K-1\}$, orthogonal with respect to counting measure and normalized by $H_k(0) = 1$, with squared norm
\[
  h_k = \frac{K}{2k+1}\prod_{j=1}^{k}\frac{K+j}{K-j}.
\]
Define $L(p) \coloneqq \sum_{j \ge 0} \rho^j p(-j)$ and $S_d \coloneqq \sum_{k=0}^d L(H_k(n-1))^2 / h_k$. Then the projection error $E_d$ in the proof of \cref{ff:poisson-completion} satisfies
\begin{equation}\label{eq:poissonexact}
  E_d^2 = \frac{1}{1 + (1-\rho^2)S_d},
\end{equation}
where each term evaluates explicitly as
\begin{equation}\label{ff:eq-hahn-functional}
  L(H_k(n-1)) = \frac{1}{\eta}\sum_{\ell=0}^{k}
    \frac{(k+\ell)!}{(k-\ell)!\,\ell!\,\eta^\ell (K-1)^{\underline{\ell}}}.
\end{equation}
All formulas remain valid at $\rho = 0$ (and for $K = 1$, only $k = 0$ occurs).
\end{lemma}
\begin{proof}
The map $q(n)\mapsto p(n)=q(n)-\rho q(n-1)$ preserves the space of degree-at-most-$d$ polynomials and multiplies each leading coefficient by $1-\rho=\eta>0$. Its triangular matrix in the monomial basis is therefore invertible. Its inverse is
\[
 q(n)=\sum_{j\ge0}\rho^jp(n-j),\qquad q(0)=L(p).
\]
For $0<\rho<1$ the series converges absolutely, including after expanding any coefficient, because a polynomial grows only polynomially in $j$. Subtracting its shifted version verifies the inverse formula. At $\rho=0$ it reduces to $q=p$.

The target vector $v_\rho(n)=\rho^n$ has $v_\rho(0)=1$ and $v_\rho(n)-\rho v_\rho(n-1)=0$ for $n\ge1$. In the norm \eqref{eq:sobolev}, the squared approximation error is consequently
\[
 |L(p)-1|^2+\frac{1}{1-\rho^2}\sum_{n=1}^K|p(n)|^2.
\]
Expand $p$ in the real orthogonal basis $H_k(n-1)$ on $\{1,\ldots,K\}$. Cauchy--Schwarz shows $|L(p)|^2\le S_d\sum_{n=1}^K|p(n)|^2$, with equality when the expansion coefficients are proportional to $L(H_k(n-1))/h_k$. Since the constant basis element has $L(1)=1/\eta$, $S_d>0$. Thus, for a fixed value $u=L(p)$, the minimum squared norm is $|u|^2/S_d$, and every complex $u$ is attainable. Minimizing
\[
 |u-1|^2+\frac{|u|^2}{(1-\rho^2)S_d}
\]
by completing the square gives $u=(1-\rho^2)S_d/(1+(1-\rho^2)S_d)$ and minimum \eqref{eq:poissonexact}.

For the explicit evaluation, the counting-measure Hahn polynomials have expansion
\[
 H_k(x)=\sum_{\ell=0}^k(-1)^\ell
 \frac{(k+\ell)!}{(k-\ell)!(\ell!)^2}
 \frac{x^{\underline\ell}}{(K-1)^{\underline\ell}}.
\]
This is the normalization of the orthogonal polynomials constructed in \cref{lem:christoffel}, with $K$ replaced by $K-1$; dividing their norm by the square of their endpoint value gives the stated $h_k$. Substituting $x=-j-1$ cancels the sign $(-1)^\ell$, because $(-j-1)^{\underline\ell}=(-1)^\ell(j+1)^{\overline\ell}$. Finally,
\[
 \sum_{j\ge0}\rho^j(j+1)^{\overline\ell}
 =\ell!\sum_{j\ge0}\binom{j+\ell}{\ell}\rho^j
 =\frac{\ell!}{(1-\rho)^{\ell+1}}.
\]
Applying $L$ term by term to the finite Hahn expansion proves \eqref{ff:eq-hahn-functional}. The denominators $(K-1)^{\underline\ell}$ are nonzero because $\ell\le k\le d<K$. For $K=1$ only $k=\ell=0$ occurs, with empty products equal to one.
\end{proof}

\begin{proof}[Proof of \cref{thm:equalpositive}]
We give the scalar degree estimate needed in \cref{ff:poisson-completion}. Write $\nu=K\eta\ge1$, $R_k=\prod_{j=1}^k(K+j)/(K-j)$, and $A_k=\eta L(H_k(n-1))$ for $k<K$. Every summand of $A_k$ in \eqref{ff:eq-hahn-functional} is nonnegative and contains a factor $\eta^{-\ell}$. Decreasing $\eta$ from one can therefore only increase $A_k$. At $\eta=1$ the same sum is $H_k(-1)=R_k$, so $A_k\ge R_k$. Since $h_k=KR_k/(2k+1)$ and $1-\rho^2=\eta(1+\rho)$, we have
\begin{equation}\label{ff:eq-error-growth}
 (1-\rho^2)S_d
 =\frac{1+\rho}{\nu}\sum_{k=0}^d(2k+1)\frac{A_k^2}{R_k}
 \ge\frac{1}{\nu}\sum_{k=0}^d(2k+1)A_k.
\end{equation}
We now bound the growth of $A_k$ directly.

For $0\le\ell\le k/2$, the ratio $(k+\ell)!/(k-\ell)!$ is a product of $\ell$ pairs $(k-j)(k+j+1)$, each at least $k^2/2$. Also $(K-1)^{\underline\ell}\le K^\ell$. Thus the $\ell$th summand of $A_k$ is at least $(k^2/(2\nu))^\ell/\ell!$. For $k$ at most any fixed constant multiple of $\nu$, choose $\ell=\lfloor c k^2/\nu\rfloor$ with a sufficiently small fixed $c>0$. Then $\ell\le k/2$, and $\ell!\le\ell^\ell$ makes this summand grow exponentially in $k^2/\nu$. When the floor is zero, the constant summand $1$ supplies the missing uniform bound. In particular, for fixed absolute constants in this range,
\[
 A_k\ge c_1\exp(c_2k^2/\nu).
\]
For $k\ge2\nu$, use instead the $\ell=k$ term. Since $(2k)!/k!\ge k^k$ and $(K-1)^{\underline k}\le K^k$, it gives $A_k\ge(k/\nu)^k$.

Put $L=\log(1/\varepsilon)$. If $L\le\nu$, choose $d$ to be a sufficiently large constant multiple of $\sqrt{\nu L}$, unless this reaches $K$. For $\lceil d/2\rceil\le k\le d$, the preceding exponential bound and \eqref{ff:eq-error-growth} give a lower bound of the form $c(d^2/\nu)\exp(c'd^2/\nu)$ on $(1-\rho^2)S_d$. Increasing the constant in $d$ makes this at least $2/\varepsilon^2$. If $L>\nu$, choose $d$ to be a sufficiently large constant multiple of $L/\log(e+L/\nu)$. This ensures $d/2\ge2\nu$ and $d\log(d/\nu)\ge C L$, by the same inversion as in \cref{lem:factorial}. Summing the $(k/\nu)^k$ lower bound over the upper half of the indices again makes $(1-\rho^2)S_d\ge2/\varepsilon^2$. Both arguments concern $d<K$; if the prescribed degree reaches $K$, interpolation is exact instead.

Equation~\eqref{eq:poissonexact} therefore gives $E_d^2\le\varepsilon^2/2$ at the degree claimed in the theorem. By \cref{ff:poisson-completion,thm:factor}, the unit-selector completion has ancilla dimension at most $K+1$, block error at most $\varepsilon$, and $O(d)$ queries. The occurrence-register implementation of \cref{thm:positivegates}, established independently from this scalar estimate below, gives $\lceil\log_2K\rceil+O(1)$ physical ancilla qubits.

For completeness, at $d=K$ the same space bound has a direct implementation. Keep one shared active state and $K$ orthogonal first-failure states. At occurrence $j$, use a constant-dimensional unitary on the active state, its new failure state, and the system whose selected active block is $I-\eta Q_j$. Such a unitary uses $O(1)$ calls to $X_j$, by its two eigenspaces. Freeze the earlier failure states and proceed to the next occurrence. The active block is then the required ordered product, with $K+1$ formal coordinates. Testing an occurrence address costs $O(\log(K+1))$ gates, and the address is stored in the same register. This gives $O(K)$ queries and $O(K\log(K+1))$ gates without a second address register.
\end{proof}

\subsection{Proof of Sublinear-Gate Circuit Synthesis}\label{app:positivegates-proof}

We now give the complete proof of \cref{thm:positivegates}, organized along the three stages outlined in \cref{sec:positivecompiler}: closed-form prefix norms, shared-state two-level rotation factorization, and binary-tree synthesis via shared-phase scalar QSP.

\paragraph{Prefix norms.}
We use standard Jacobi matrices and Christoffel transforms for the
recurrence and measure calculations below~\cite{Gau04}.
Setting $y_j \coloneqq -i X_j$ gives $P_j + e^{it} Q_j = e^{it/2}(\cos(t/2)I + \sin(t/2)y_j)$. Removing the common scalar phase and substituting $x \coloneqq \cot(t/2)$ transforms the length-$h$ prefix coefficient functions into $x^{h-k}$ under the even measure
\begin{equation}\label{eq:reverseweight}
  d\omega_h(x) \coloneqq \frac{\zeta\,dx}{\pi(x^2 + \zeta^2)(1 + x^2)^h},
  \qquad \zeta \coloneqq \frac{1+\rho}{1-\rho} \ge 1.
\end{equation}
Let $a_r^{(h)}$ denote the squared norm of the monic orthogonal polynomial of degree $h-r$ in $L^2(\omega_h)$ ($0 \le r \le h$), with $a_0^{(0)} \coloneqq 1$.

\begin{lemma}[Continued-fraction prefix norms]\label{lem:prefixnorm}
For $h \ge 1$, set $\beta_1(h) \coloneqq \zeta h$, $\beta_k(h) \coloneqq [h^2 - (k-1)^2]/[(2k-3)(2k-1)]$ ($2 \le k \le h+1$), $t_1 \coloneqq \zeta$, and $t_{k+1} \coloneqq \zeta + \beta_k(h)/t_k$. Then
\begin{equation}\label{eq:anorm}
  a_r^{(h)} = \frac{\zeta^2}{t_{r+1} t_{r+2} \prod_{k=1}^{r} \beta_k(h)}
  \qquad (0 \le r \le h).
\end{equation}
In the projector case $\zeta = 1$, this simplifies to $a_r^{(h)} = \frac{(h-r)!(2r+1)!}{(h+r+1)!}\frac{\binom{2r}{r}}{4^r}$.
\end{lemma}
\begin{proof}
Set $D_h(x) \coloneqq (x + i\zeta)(x + i)^h$ and $S \coloneqq \zeta + h$. For every polynomial $q$ of degree at most $h-1$, the rational function $\frac{q(z)D_h(z)}{(z^2+\zeta^2)(z^2+1)^h} = \frac{q(z)}{(z-i\zeta)(z-i)^h}$ decays as $O(|z|^{-2})$ and is analytic in the lower half-plane $\operatorname{Im} z < 0$, so closing the contour below gives $\int_{-\infty}^\infty q(x) D_h(x)\,d\omega_h(x) = 0$. Taking real and imaginary parts shows that both $\operatorname{Re} D_h$ (monic of degree $h+1$) and $\operatorname{Im} D_h/S$ (monic of degree $h$) are orthogonal to $1,\ldots,x^{h-1}$ under $d\omega_h$. Likewise, $\frac{x^h}{(x-i\zeta)(x-i)^h} = \frac{1}{x} + O(x^{-2})$ contributes $i\pi$ from the lower semicircle, giving $\int x^h D_h(x)\,d\omega_h(x) = i\zeta$ and hence $a_0^{(h)} = \frac{1}{S}\int x^h\operatorname{Im} D_h(x)\,d\omega_h(x) = \zeta/S$.

Since $d\omega_h$ is even, its monic orthogonal polynomials satisfy $p_{k+1}(x) = x p_k(x) - \gamma_k p_{k-1}(x)$ with $\gamma_k = a_{h-k}^{(h)}/a_{h-k+1}^{(h)}$ ($1 \le k \le h$), where $p_h=\operatorname{Im}D_h/S$ and $p_{h+1}=\operatorname{Re}D_h$. The latter is the next recurrence polynomial: only its orthogonality against degrees at most $h-1$ is used, not a finite squared norm for degree $h+1$. Its parity and monicity, together with those orthogonality conditions, identify it uniquely. Dividing $p_{k+1}$ by $p_k$ downward from $k = h$ expresses the rational Weyl function as the terminating J-fraction
\[
  m_{\mathrm{rev}}(x) \coloneqq \frac{\operatorname{Im} D_h(x)}{S\operatorname{Re} D_h(x)}
  = \cfrac{1}{x - \cfrac{\gamma_h}{x - \cfrac{\gamma_{h-1}}{\ddots - \cfrac{\gamma_1}{x}}}},
\]
so $\gamma_h,\ldots,\gamma_1$ are the Jacobi off-diagonal parameters of the discrete probability measure $\mu_{\mathrm{rev}}$ associated with $m_{\mathrm{rev}}$.

To compute these parameters, write $(x+i)^h = A_h(x) + i B_h(x)$ with $A_h = \operatorname{Re}(x+i)^h$ (monic of degree $h$) and $B_h = \operatorname{Im}(x+i)^h$ (degree $h-1$, leading coefficient $h$). By the same lower-half-plane contour argument on $d\nu_h(x) \coloneqq \frac{dx}{\pi(1+x^2)^h}$, $B_h/h$ is the monic orthogonal polynomial of degree $h-1$ for $d\nu_h$, while $A_h$ is the next monic recurrence polynomial, orthogonal to degrees at most $h-2$. The measure has finite moments through degree $2h-2$, which are exactly the moments used below; no squared norm of $A_h$ is required. On the other hand, for $0 \le n \le h-1$, the Rodrigues polynomials $R_n(x) \coloneqq (1+x^2)^h \frac{d^n}{dx^n}[(1+x^2)^{n-h}]$ have degree $n$ and leading coefficient $c_n = (-1)^n (2h-n-1)!/(2h-2n-1)!$; $n$-fold integration by parts (all boundary terms are $O(|x|^{2n-2h}) = O(|x|^{-2})$) shows $R_n \perp \mathcal{P}_{n-1}$ in $L^2(\nu_h)$, and yields the monic squared norms
\[
  N_n = \frac{(-1)^n n!}{c_n\pi}\int_{-\infty}^{\infty}\frac{dx}{(1+x^2)^{h-n}}
  = \frac{n!\,(2h-2n-1)!\,(2h-2n-2)!}{4^{h-n-1}((h-n-1)!)^2 (2h-n-1)!}.
\]
Setting $m \coloneqq h - n \in \{1,\ldots,h-1\}$ gives the adjacent norm ratio
\[
  \frac{N_{h-m}}{N_{h-m-1}} = \frac{h^2 - m^2}{(2m-1)(2m+1)} = \beta_{m+1}(h),
\]
so the J-fraction of $B_h/(h A_h)$ has off-diagonals $\beta_2(h),\ldots,\beta_h(h)$. Multiplying by $\zeta h = \beta_1(h)$ yields the J-fraction
\[
  m_Q(x) \coloneqq \cfrac{1}{x - \cfrac{\beta_1(h)}{x - \cfrac{\beta_2(h)}{\ddots - \cfrac{\beta_h(h)}{x}}}}
  = \frac{1}{x - \zeta B_h(x)/A_h(x)} = \frac{A_h(x)}{\operatorname{Re} D_h(x)},
\]
whose discrete probability measure $\mu_Q$ is supported on the same $h+1$ simple real roots of $\operatorname{Re} D_h(x) = x A_h(x) - \zeta B_h(x)$ as $\mu_{\mathrm{rev}}$. At every root $x_j$ of $\operatorname{Re} D_h$, $B_h(x_j) = (x_j/\zeta)A_h(x_j)$ gives $\operatorname{Im} D_h(x_j)/S = \frac{x_j^2 + \zeta^2}{\zeta S}A_h(x_j)$, so comparing residues yields $d\mu_{\mathrm{rev}}(x) = \frac{x^2 + \zeta^2}{\zeta S}\,d\mu_Q(x)$.

Let $Q_0=1, Q_1=x, Q_{k+1} = xQ_k - \beta_k(h) Q_{k-1}$ be the monic orthogonal polynomials of $\mu_Q$, with squared norms $H_r = \prod_{k=1}^r \beta_k(h)$ ($H_0 = 1$). Since $d\mu_{\mathrm{rev}} = \frac{(x-i\zeta)(x+i\zeta)}{\zeta S}d\mu_Q$, the two-point Christoffel formula gives the squared norms $\widetilde{H}_r$ of the monic orthogonal polynomials of $\mu_{\mathrm{rev}}$ as
\[
  \widetilde{H}_r = \frac{H_r}{\zeta S}\frac{\mathcal{D}_{r+1}}{\mathcal{D}_r},
  \qquad \mathcal{D}_r \coloneqq Q_r(i\zeta)Q_{r+1}(-i\zeta) - Q_{r+1}(i\zeta)Q_r(-i\zeta).
\]
Writing $Q_k(i\zeta) = i^k u_k$ gives $u_0=1$, $u_1=\zeta$, $u_{k+1} = \zeta u_k + \beta_k(h) u_{k-1} > 0$, so $\mathcal{D}_r = -2i u_r u_{r+1}$ and $\widetilde{H}_r = \frac{H_r}{\zeta S}\frac{u_{r+2}}{u_r}$ (note $\widetilde{H}_0 = u_2/(\zeta S) = 1$). Finally, since $\gamma_{h-j} = a_j^{(h)}/a_{j+1}^{(h)} = \widetilde{H}_{j+1}/\widetilde{H}_j$, we have $a_r^{(h)}/a_0^{(h)} = \widetilde{H}_0/\widetilde{H}_r = 1/\widetilde{H}_r$, and setting $t_k \coloneqq u_k/u_{k-1}$ yields
\[
  a_r^{(h)} = \frac{\zeta/S}{\widetilde{H}_r} = \frac{\zeta^2 u_r}{H_r u_{r+2}} = \frac{\zeta^2}{t_{r+1} t_{r+2} \prod_{k=1}^r \beta_k(h)}.
\]
At $\zeta=1$, the initial value $t_2=h+1$ and the recurrence give $t_{k+1}=(h+k)/(2k-1)$ for $1\le k\le h+1$. Inserting these values and the factors $\beta_k$ into \eqref{eq:anorm}, and cancelling the products of consecutive integers, gives the stated factorial formula. The endpoint $r=h$ is included: $\beta_{h+1}=0$ gives $t_{h+2}=\zeta$, while the denominator product only runs to $h$, where all $\beta_k$ are positive. Thus no division by the zero terminal recurrence coefficient occurs.
\end{proof}

\begin{lemma}[Prefix differences and reciprocal sums]\label{ff:prefix-differences}
For $1 \le r \le h$, define $n_{r,h} \coloneqq a_{r-1}^{(h-1)} - a_{r-1}^{(h)}$. Then $n_{r,h} > 0$, $n_{r,r} = a_r^{(r)}$, and
\begin{equation}\label{ff:eq-prefix-differences}
  \frac{1}{a_r^{(h)}} - \frac{1}{a_r^{(h-1)}} = \frac{1}{n_{r,h}} \quad (h > r),
  \qquad
  \sum_{j=r}^{h} \frac{1}{n_{r,j}} = \frac{1}{a_r^{(h)}}.
\end{equation}
\end{lemma}
\begin{proof}
Fix $h$, and let $p_k,H_k$ be the monic orthogonal polynomials and their squared norms for $\omega_h$. Use $\widetilde p_k,\widetilde H_k$ for $\omega_{h-1}=(1+x^2)\omega_h$. Evenness gives
\[
 p_{k+1}=xp_k-(H_k/H_{k-1})p_{k-1}.
\]
Write $p_k(i)=i^ku_k$. Then $u_0=u_1=1$ and $u_{k+1}=u_k+(H_k/H_{k-1})u_{k-1}>0$. In particular, none of the following denominators vanish.

The polynomial $p_{k+2}+(u_{k+2}/u_k)p_k$ vanishes at $i$ and $-i$. Dividing it by $1+x^2$ gives a monic degree-$k$ polynomial. Its inner product against any lower-degree polynomial in the measure $\omega_{h-1}$ is zero, because after multiplying by $1+x^2$ both terms are orthogonal to that polynomial in $\omega_h$. Hence
\[
 \widetilde p_k=\frac{p_{k+2}+(u_{k+2}/u_k)p_k}{1+x^2},
 \qquad \widetilde H_k=(u_{k+2}/u_k)H_k.
\]
For the norm identity, pair the numerator with $\widetilde p_k$ in $\omega_h$: the $p_{k+2}$ term is orthogonal, while $\widetilde p_k$ is monic and its inner product with $p_k$ is $H_k$.

The recurrence for $u_k$ now gives
\[
 \widetilde H_k-H_{k+1}=(u_{k+1}/u_k)H_k>0.
\]
For $k\ge1$, use $\widetilde H_{k-1}=(u_{k+1}/u_{k-1})H_{k-1}$ and the same recurrence to calculate
\[
 \frac1{H_k}-\frac1{\widetilde H_{k-1}}
 =\frac{u_k}{H_ku_{k+1}}
 =\frac1{\widetilde H_k-H_{k+1}}.
\]
Set $k=h-r$. Then $a_r^{(h)}=H_k$, $a_r^{(h-1)}=\widetilde H_{k-1}$, and $n_{r,h}=\widetilde H_k-H_{k+1}$, proving the first identity and strict positivity when $h>r$. At $h=r$, $k=0$ and $\widetilde H_0=H_0+H_1$, so $n_{r,r}=H_0=a_r^{(r)}>0$. Summing the reciprocal identity from $h=r+1$ to the desired upper endpoint, with this initial value, gives the second formula.
\end{proof}

\paragraph{Identifying the degree-reduction rotations.}
Let $\mathcal{H}_h$ denote the space of polynomials of degree at most $h$ equipped with the $L^2(\omega_h)$ inner product, and write $\mathcal{P}_t \subseteq \mathcal{H}_K$ for polynomials of degree at most $t$ ($\mathcal{P}_{-1} = \{0\}$). Under the change of variables preceding \eqref{eq:reverseweight}, the Poisson moment column is isometrically equivalent to the $\mathcal{H}_K$-valued polynomial
\[
  \Phi_K(y) \coloneqq \prod_{j=K}^{1}(x + y_j) = \sum_{S \subseteq [K]} x^{K-|S|} y_S,
  \qquad y_j = -i X_j.
\]

\begin{lemma}[Moment-space degree reduction]\label{core:moment-profiles}
After reducing $\Phi_K$ to degree $r$, its polynomial column contains only descending words, and every descending word $w$ of length $k \le r$ has ancilla vector $C_w \in \mathcal{H}_K$ satisfying $C_w - x^{K-k} \in \mathcal{P}_{K-r-1}$. The degree-$r$ leading-letter subspaces are lines indexed by $j = r,\ldots,K$ whose vectors $v_{r,j}$ are monic polynomials of degree $K-r$ forming an orthogonal basis of $\mathcal{P}_{K-r}$. Moreover, $C_w \perp \mathcal{P}_{K-r}$ whenever $r - |w|$ is odd, so the next degree-reduction layer acts simply as $-y_j = iX_j$ on each leading line.
\end{lemma}
\begin{proof}
We induct downward on $r$. At $r=K$, the coefficient of a descending word of length $k$ is $x^{K-k}$, and the only leading word has length $K$. The coefficient invariant is immediate. If $K-k$ is odd, evenness of $\omega_K$ makes $x^{K-k}$ orthogonal to the constants, proving the initial odd-gap condition.

Suppose the assertions hold at degree $r$, and set $n=K-r$. Every leading coefficient is monic of degree $n$, since it differs from $x^n$ by an element of $\mathcal P_{n-1}$. Each possible leading letter $j=r,\ldots,K$ occurs in a descending word, so its leading-letter subspace is nonzero and lies in $\mathcal P_n$. There are $n+1$ such mutually orthogonal subspaces by \cref{prop:leading-coupling}, in a space of dimension $n+1$. Hence each is a line. Normalize its vector to be monic and call it $v_{r,j}$; these vectors form an orthogonal basis of $\mathcal P_n$.

We also need to know which coefficients project onto each line. If a leading descending word starts with $i$ and another descending word starts with $j>i$, their product in the isometry identity has a unique allowable split into two descending words. Moving the split toward the first word would exceed its maximal length $r$, while moving it the other way would put $i$ before the larger letter $j$ in the second descending word. Adding a common cancelled prefix would again exceed length $r$ on the leading side. Its coefficient is therefore the inner product of these two coefficient vectors and must vanish. Thus $\Pi_i C_w=0$ whenever $\max w>i$.

The odd-gap condition at length $r-1$ says that all next-to-leading coefficients are orthogonal to $\mathcal P_n$. Thus the skew-adjoint coupling in \cref{prop:leading-coupling} is zero. In the $y_j=-iX_j$ convention we may consequently take
\[
 L_r^*=I-\Pi_{\mathcal P_n}+\sum_{j=r}^K(-y_j)\Pi_j.
\]
Multiplication by $-y_j$ either cancels a first letter $y_j$, prepends a larger letter, or has zero projection by the preceding paragraph. It therefore creates no non-descending word. All coefficient changes lie in $\mathcal P_n$, because every $\Pi_j$ has range there. The new coefficient of a word of length $k$ still differs from $x^{K-k}$ by an element of $\mathcal P_n$, which is the required invariant at degree $r-1$.

Finally, suppose $(r-1)-k$ is odd. The old coefficients of lengths $k-1$ and $k+1$, which could contribute through multiplication or cancellation by $y_j$, have odd gap from $r$ and hence zero projection onto $\mathcal P_n$. The new coefficient is therefore $(I-\Pi_{\mathcal P_n})x^{K-k}$. It is orthogonal to $\mathcal P_n$ by construction. The monic orthogonal polynomial of degree $n+1$ has the parity of $n+1$, whereas $K-k$ has the opposite parity under the present odd-gap condition. Evenness gives orthogonality to this remaining direction as well, hence to all of $\mathcal P_{n+1}$. This closes the induction, including the final reduction to degree zero.
\end{proof}

\begin{lemma}[Prefix invariance of the leading vectors]\label{core:prefix-covariance}
Let $n_{r,j}^{(K)} \coloneqq \norm{v_{r,j}}_{\mathcal{H}_K}^2$. Whenever $r \le j \le h \le K$, we have $n_{r,j}^{(K)} = n_{r,j}^{(h)}$, and consequently
\begin{equation}\label{core:eq:actual-prefix}
  \sum_{j=r}^{h} \frac{1}{n_{r,j}^{(K)}} = \frac{1}{a_r^{(h)}}.
\end{equation}
\end{lemma}
\begin{proof}
Specialize $y_j=iI$ for $j>h$. Before reduction, this maps the length-$h$ moment column into the length-$K$ space by
\[
 (J_hq)(x)=(x+i)^{K-h}q(x).
\]
It is an isometry because $|x+i|^{2(K-h)}d\omega_K=d\omega_h$. All layers above degree $h$ have leading indices $j>h$; after specialization they are known ancilla unitaries. Their product with $J_h$ is therefore an isometry $U_h$ taking the length-$h$ column to the specialized degree-$h$ column.

Suppose such an isometry $U_r$ identifies the two columns at degree $r\le h$. A length-$r$ word using only indices at most $h$ cannot receive a contribution from a word with a specialized suffix index: that word would have had length greater than $r$ before specialization. Its coefficient is consequently unchanged by specialization. Comparing the monic leading coefficients gives
\[
 v_{r,j}^{(K)}=U_rv_{r,j}^{(h)}\qquad(r\le j\le h).
\]
The projections onto these active lines are thus carried to each other by $U_r$. The other leading lines, indexed by $j>h$, are orthogonal to them and their specialized layer acts by the known phase $-i$. Let $D_r$ be this known unitary, equal to the identity on the active lines and the remaining complement. It commutes with the active degree layer. Hence the next specialized column equals the next length-$h$ column mapped by $U_{r-1}=D_rU_r$, again an isometry. This proves the identification by induction and, on taking squared norms, $n_{r,j}^{(K)}=n_{r,j}^{(h)}$.

Let $p$ be the monic orthogonal polynomial of degree $h-r$ in $\mathcal H_h$, of squared norm $a_r^{(h)}$. Each monic $v_{r,j}^{(h)}$ differs from $p$ by a lower-degree polynomial, so $\langle v_{r,j}^{(h)},p\rangle=a_r^{(h)}$. Expanding $p$ in their orthogonal basis of $\mathcal P_{h-r}$ gives
\[
 p=a_r^{(h)}\sum_{j=r}^h\frac{v_{r,j}^{(h)}}{n_{r,j}^{(h)}}.
\]
Its squared norm is $(a_r^{(h)})^2\sum_{j=r}^h1/n_{r,j}^{(h)}$. Divide by the positive $a_r^{(h)}$ and use the norm identification to obtain \eqref{core:eq:actual-prefix}. Comparing this formula at $h$ and $h-1$, with \cref{ff:prefix-differences}, also identifies these actual squared norms with $n_{r,j}$ defined there.
\end{proof}

Let $e_t$ denote the normalized monic orthogonal polynomial of degree $K - t$ in $\mathcal{H}_K$. At degree $r$, we assign binary ancilla indices $0,\ldots,K$ to the orthonormal basis
\[
  e_0,\ldots,e_{r-1},\quad v_{r,r}/\sqrt{n_{r,r}},\ldots,v_{r,K}/\sqrt{n_{r,K}}.
\]

\begin{proposition}[Prefix locality and sequential two-level rotations]\label{prop:one-carry}
The unit-selector Poisson completion admits a layer factorization with the following properties:
\begin{enumerate}
  \item At degree $r$, each active leading subspace is one-dimensional with ancilla index $j \in \{r,\ldots,K\}$, squared norm $n_{r,j}$ from \cref{ff:prefix-differences}, and oracle layer $-y_j = iX_j$ (one indexed query per layer), satisfying
  \begin{equation}\label{eq:prefixlocal}
    \sum_{j=r}^{h} \frac{1}{n_{r,j}} = \frac{1}{a_r^{(h)}} \qquad (h \ge r).
  \end{equation}
  \item For $r \ge 2$, the basis change from degree-$r$ to degree-$(r-1)$ ancilla states is a descending sequence of two-level Givens rotations sharing the common state $r-1$, with single-step and interval cosines
  \begin{equation}\label{eq:carrycos}
    \cos^2\gamma_{r,j} = \frac{a_{r-1}^{(j)}}{a_{r-1}^{(j-1)}},
    \qquad
    c_{r,[\ell,h]}^2 = \frac{a_{r-1}^{(h)}}{a_{r-1}^{(\ell-1)}}.
  \end{equation}
  \item Both the terminal constant-state preparation and the unit output selector for $B_{\widehat{q}_d}$ (which lies in $\spanof\{e_0,\ldots,e_d\}$) reduce to one such rotation sequence plus $O(d\log(K+1))$ elementary gates on the $d+O(1)$ residual states.
\end{enumerate}
\end{proposition}
\begin{proof}
Part (i) follows from \cref{core:moment-profiles,core:prefix-covariance}: the leading lines have the stated occurrence indices and query phases, and their reciprocal prefix norms are \eqref{eq:prefixlocal}. Comparing that identity at two consecutive prefixes and using \cref{ff:prefix-differences} gives $n_{r,j}=a_{r-1}^{(j-1)}-a_{r-1}^{(j)}$. Each norm is positive, so the normalizations in the basis are defined.

For (ii), let $p$ be the monic orthogonal polynomial of degree $K-r+1$, with squared norm $a_{r-1}^{(K)}$. It is orthogonal to all the old leading vectors $v_{r,j}$. The coefficient update in \cref{core:moment-profiles} shows that the new leading directions have common monic part $p$ and are supported on the corresponding suffix of the old leading vectors. Orthogonality therefore gives the vectors
\[
 p+\sum_{j=r}^Kv_{r,j},\qquad
 p+\sum_{j>k}v_{r,j}-\lambda_kv_{r,k}\quad(k\ge r).
\]
Indeed, putting $s_k=a_{r-1}^{(K)}+\sum_{j>k}n_{r,j}$, the inner product of the second vector with the first is $s_k-\lambda_kn_{r,k}$. It vanishes exactly when $\lambda_k=s_k/n_{r,k}$. For two of the second vectors at indices $k<\ell$, their inner product is likewise $s_\ell-\lambda_\ell n_{r,\ell}=0$, so this choice gives all the required orthogonal directions. The prefix-difference formula makes the norm sum simplify to $s_k=a_{r-1}^{(k)}$.

Start with the state in direction $p$ and merge old directions in descending order. At index $k$, the accumulated tail has norm $\sqrt{s_k}$ and the new direction has norm $\sqrt{n_{r,k}}$. The corresponding Givens rotation has cosine
\[
 \sqrt{\frac{s_k}{s_k+n_{r,k}}}
 =\sqrt{\frac{a_{r-1}^{(k)}}{a_{r-1}^{(k-1)}}}.
\]
The orthogonal output is the normalized new leading direction at $k$, while the remaining sum is carried in the common state $r-1$. Multiplying consecutive cosines cancels intermediate ratios and proves the interval formula in \eqref{eq:carrycos}. This also explains why only one common state is needed.

For (iii), the terminal constant state decomposes as
\[
 \sqrt{a_0^{(K)}}e_0+
 \sum_{j=1}^K\sqrt{n_{1,j}}\,\frac{v_{1,j}}{\sqrt{n_{1,j}}}.
\]
The prefix-difference identity gives exactly the preceding rotation sequence with norm index $s=0$. At the output end, the monic-polynomial expansion in \cref{core:prefix-covariance} gives
\[
 e_d=\sum_{j=d}^K\sqrt{\frac{a_d^{(K)}}{n_{d,j}}}
                         \frac{v_{d,j}}{\sqrt{n_{d,j}}}.
\]
Its squared mass on indices through $h$ is $a_d^{(K)}/a_d^{(h)}$, by the reciprocal prefix sum. Preparing these successive prefix masses gives the same interval cosines with $s=d$. The selector for $B_{\widehat q_d}$ lies in $\spanof\{e_0,\ldots,e_d\}$ because it represents a polynomial of degree at most $d$ in the original Poisson value space. After preparing $e_d$, at most $O(d)$ further two-level rotations prepare the required vector in this subspace. Each rotation between specified binary basis states costs $O(\log(K+1))$ gates with a constant number of temporary ancillae. This proves (iii), with the degree-zero endpoint handled directly.
\end{proof}

\needspace{20\baselineskip}
\paragraph{Binary-tree synthesis of a rotation sequence.}
Because consecutive two-level rotations in the sequence interact only through the single shared state, adjacent pairs merge recursively into a binary tree of logarithmic depth.

\begin{figure}[htbp]
  \centering
  \resizebox{0.96\textwidth}{!}{%
  \begin{tikzpicture}[
    x=1cm,y=1cm,font=\small,
    panel/.style={anchor=west,font=\small\bfseries,inner sep=0pt},
    axis/.style={black!42,line width=.4pt},
    pair/.style={line width=1pt,preaction={draw=white,line width=3pt}},
    heading/.style={font=\small,inner sep=1pt},
    group/.style={black!65,line width=.5pt}
  ]
    % Each row represents a basis state of the same register.
    \newcommand{\staterows}[2]{%
      \foreach \j in {0,...,#1}{
        \node[anchor=east,inner sep=2pt] at (.68,{-.46*\j}) {$\ket{\j}$};
        \draw[axis] (.76,{-.46*\j}) -- (#2,{-.46*\j});
      }
    }
    % Arguments: column, first state, second state, endpoint fill.
    \newcommand{\statepair}[4]{%
      \draw[pair] (#1,{-.46*#2}) -- (#1,{-.46*#3});
      \draw[fill=#4,line width=.85pt] (#1,{-.46*#2}) circle[radius=2.65pt];
      \draw[fill=#4,line width=.85pt] (#1,{-.46*#3}) circle[radius=2.65pt];
    }
    \node[panel] at (0,1.17) {(a) Eight rotations sharing $\ket{0}$};
    \node[anchor=east,font=\footnotesize] at (13.55,1.17) {Application order};
    \draw[-{Stealth[length=5pt]},line width=.55pt] (13.65,1.17) -- (15.6,1.17);
    \staterows{8}{15.6}
    \foreach \j in {1,...,8}{
      \pgfmathsetmacro{\xpos}{1.74+1.84*(\j-1)}
      \node[heading] at (\xpos,.53) {$R_{0\j}(c_{\j})$};
      \statepair{\xpos}{0}{\j}{black}
    }

    \begin{scope}[yshift=-5.65cm]
      \node[panel] at (0,1.17) {(b) Merging two consecutive rotations};
      \staterows{2}{5.65}
      \node[heading] at (1.90,.53) {$R_{01}(a)$};
      \node[heading] at (4.48,.53) {$R_{02}(b)$};
      \statepair{1.90}{0}{1}{black}
      \statepair{4.48}{0}{2}{black}
      \node[font=\large] at (6.49,-.46) {$=$};
      \begin{scope}[xshift=6.92cm]
        \staterows{2}{8.68}
        \node[heading] at (2.02,.53) {$R_{\mathrm{pre}}$};
        \node[heading] at (4.72,.53) {$R_{01}(ab)$};
        \node[heading] at (7.42,.53) {$R_{\mathrm{post}}$};
        \statepair{2.02}{1}{2}{white}
        \statepair{4.72}{0}{1}{black}
        \statepair{7.42}{1}{2}{white}
      \end{scope}
    \end{scope}

    \begin{scope}[yshift=-8.83cm]
      \node[panel] at (0,1.46) {(c) Binary-tree factorization of (a)};
      \node[heading] at (3.93,.85) {Pre-rotations};
      \node[heading] at (8.18,.85) {Root};
      \node[heading] at (12.43,.85) {Post-rotations};
      \draw[group] (.76,.48) -- (6.94,.48);
      \draw[group] (7.30,.48) -- (9.06,.48);
      \draw[group] (9.42,.48) -- (15.6,.48);
      \staterows{8}{15.6}
      % Each merge keeps the first of its two auxiliary states.
      \foreach \xpos in {1.805,14.555}{
        \foreach \i/\j in {1/2,3/4,5/6,7/8}{\statepair{\xpos}{\i}{\j}{white}}
      }
      \foreach \xpos in {3.93,12.43}{
        \foreach \i/\j in {1/3,5/7}{\statepair{\xpos}{\i}{\j}{white}}
      }
      \foreach \xpos in {6.055,10.305}{\statepair{\xpos}{1}{5}{white}}
      \statepair{8.18}{0}{1}{black}
    \end{scope}
  \end{tikzpicture}}
  \caption{Binary-tree factorization of a shared-state rotation sequence
    (\cref{lem:dyadic-merge}). Each row represents a basis state of one
    register. A vertical segment joins the two states mixed by a rotation.
    Filled endpoints mark rotations involving $\ket{0}$, and open endpoints
    mark rotations between auxiliary states. In (a) and (b), $R_{ij}(c)$
    has cosine $c$ on the ordered pair $(\ket{i},\ket{j})$.
    Applying (b) recursively gives (c), where the root rotation has cosine
    $\prod_{j=1}^8 c_j$. Rotations in each column act on disjoint pairs,
    giving $2\lceil\log_2 K\rceil+1$ layers for $K\ge 1$ after padding
    with identities to a power of two.}
  \label{fig:dyadictree}
\end{figure}
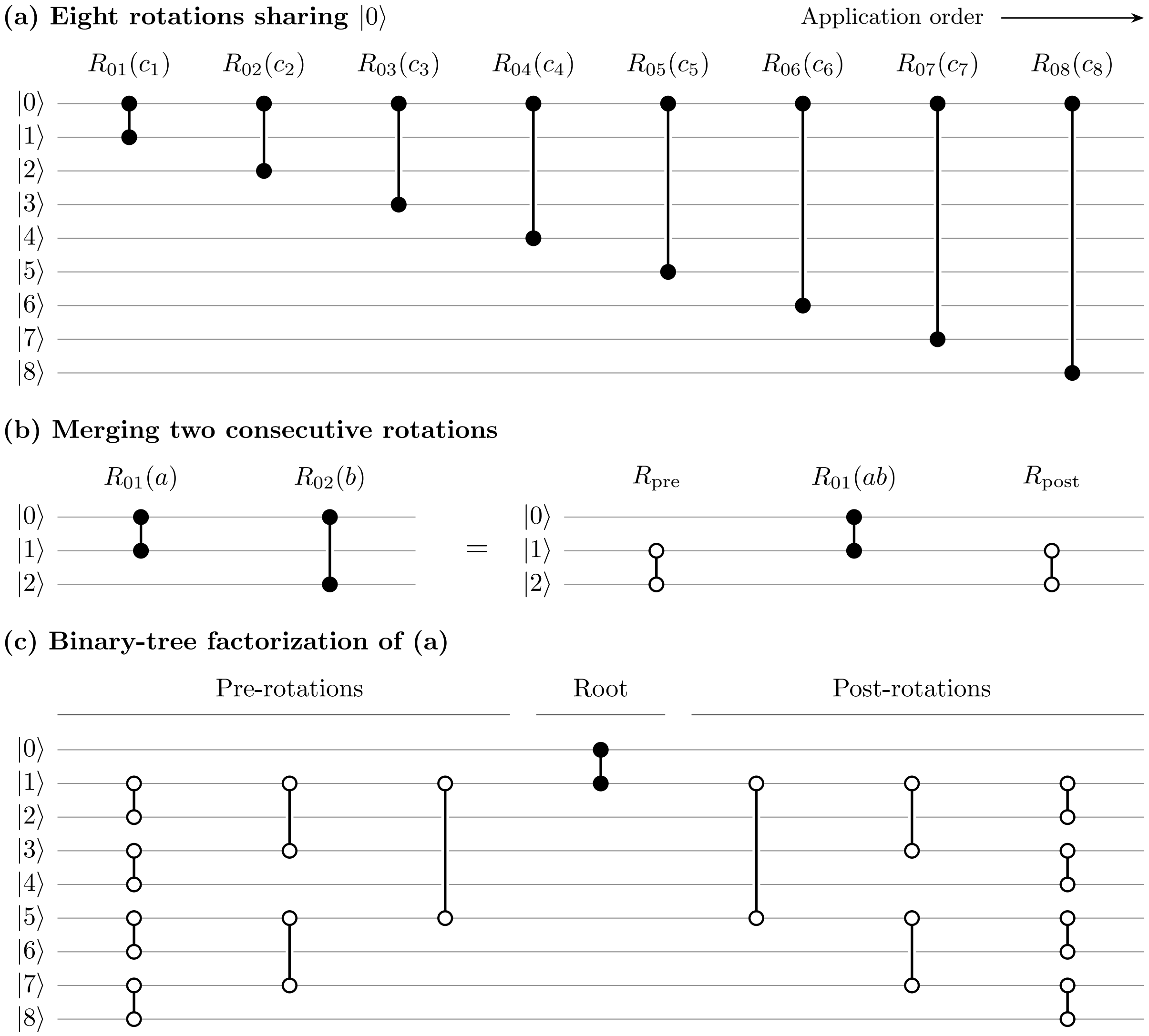

\begin{lemma}[Rank-one dyadic rotation merge]\label{lem:dyadic-merge}
  Let $a,b\in[0,1]$, $s_a=\sqrt{1-a^2}$, $s_b=\sqrt{1-b^2}$, and
  $s=\sqrt{1-a^2b^2}$.
  Order the basis as the shared state followed by the two auxiliary states.
  Apply first the cosine-$a$ rotation on the shared state and the first
  auxiliary state, then the cosine-$b$ rotation on the shared state and the
  second auxiliary state, with nonnegative sine entries below the
  shared-state diagonal.
  For $s>0$, their product is
  $R_{\mathrm{post}}R_{\mathrm{merged}}R_{\mathrm{pre}}$, where
  \begin{align*}
    R_{\mathrm{pre}}
      &=1\oplus\frac1s\begin{pmatrix}
        b s_a&s_b\\-s_b&b s_a
      \end{pmatrix},\\
    R_{\mathrm{post}}
      &=1\oplus\frac1s\begin{pmatrix}
        s_a&-a s_b\\a s_b&s_a
      \end{pmatrix},\\
    R_{\mathrm{merged}}
      &=\begin{pmatrix}ab&-s&0\\s&ab&0\\0&0&1\end{pmatrix}.
  \end{align*}
  Thus the pre-rotation acts first and the post-rotation acts last.
  If $s=0$, take all three factors to be the identity.
  Recursively, any length-$K$ sequence factors into two binary-tree passes
  of disjoint two-level rotations plus one root rotation
  (\cref{fig:dyadictree}).
\end{lemma}
\begin{proof}
  The original product, with the rightmost factor acting first, is
  \begin{equation*}
    \begin{pmatrix}b&0&-s_b\\0&1&0\\s_b&0&b\end{pmatrix}
    \begin{pmatrix}a&-s_a&0\\s_a&a&0\\0&0&1\end{pmatrix}
    =\begin{pmatrix}
      ab&-b s_a&-s_b\\s_a&a&0\\a s_b&-s_a s_b&b
    \end{pmatrix}.
  \end{equation*}
  Suppose $s>0$.
  The two auxiliary vectors in its first row and first column have norm
  $s$, since
  \begin{equation*}
    b^2s_a^2+s_b^2=1-a^2b^2=s^2,
    \qquad
    s_a^2+a^2s_b^2=1-a^2b^2=s^2.
  \end{equation*}
  These identities also show that $R_{\mathrm{pre}}$ and
  $R_{\mathrm{post}}$ are orthogonal and have determinant one.
  Right-multiplication by $R_{\mathrm{pre}}^T$ sends the auxiliary part
  $-(b s_a,s_b)$ of the first row to $(-s,0)$ and leaves the first column
  unchanged.
  Left-multiplication by $R_{\mathrm{post}}^T$ then sends the auxiliary
  part $(s_a,a s_b)^T$ of that column to $(s,0)^T$ and leaves the first row
  unchanged.
  The resulting orthogonal matrix has first row $(ab,-s,0)$ and first
  column $(ab,s,0)^T$.
  Since $s>0$, orthogonality of the first row with the second row forces
  its $(2,2)$ entry to be $ab$, and orthogonality with the third row forces
  its $(3,2)$ entry to be zero.
  Orthogonality of the first column with the third column forces its
  $(2,3)$ entry to be zero.
  The upper-left block has determinant $a^2b^2+s^2=1$, so determinant one
  forces the remaining $(3,3)$ entry to be one.
  The transformed matrix is therefore $R_{\mathrm{merged}}$.
  Multiplying back on the left by $R_{\mathrm{post}}$ and on the right by
  $R_{\mathrm{pre}}$ gives the stated factorization in its stated order.
  Changing the sign of either auxiliary basis vector conjugates the
  original product and every factor by the same known diagonal sign
  matrix, giving the corresponding orientation convention.

  If $s=0$, then $ab=1$, and $a,b\in[0,1]$ imply $a=b=1$.
  Both original rotations are identities, so choosing identity factors
  avoids all divisions by zero.
  At $a=0$ or $b=0$, one has $s=1$, and the displayed formulas apply
  without a singularity.

  Pair adjacent rotations in the sequence.
  Within each pair, the pre- and post-rotations act only on that pair's
  auxiliary states and fix the shared state.
  They therefore commute with every rotation belonging to another pair.
  All pre-rotations at this level can be placed before the ordered
  sequence of merged rotations, and all post-rotations after it.
  Each of these two collections consists of disjoint two-level rotations.
  Repeat on the surviving shared-state rotations until one root rotation
  remains.
  This gives the two binary-tree passes.
  A length-one sequence needs only its root rotation; an empty sequence
  is the identity.
  Padding with identity rotations covers lengths that are not powers of
  two.
\end{proof}

\begin{lemma}[Analytic prefix increments]\label{lem:analytic}
Extend $f_s(x) \coloneqq -\log a_s^{(x)}$ to real $x \ge s+1$ via \eqref{eq:anorm}. There is an absolute constant $c > 0$ such that $f_s$ is analytic on $|z - x| \le c(x - s)$ with $f_s'(x) > 0$ and $|f_s'(z) - f_s'(x)| \le \frac{1}{8}f_s'(x)$ throughout that disk, uniformly in $s \ge 1$ and $\zeta \ge 1$ (and on $x \ge 1$ for $f_0(x) = \log(1 + x/\zeta)$).
\end{lemma}
\begin{proof}
For $s=0$, $f_0(z)=\log(1+z/\zeta)$ has derivative $1/(z+\zeta)$. Its only zero or logarithmic singularity is at $-\zeta$, a distance at least $x$ from a real $x\ge1$. On a sufficiently small fixed fraction of that distance, direct division gives the stated relative derivative bound.

For $s\ge1$, use the positive real continued fraction in \eqref{eq:anorm}. Set $b_k=(\log\beta_k)'$. Explicitly,
\[
 b_1(x)=1/x,\qquad
 b_k(x)=\frac1{x-k+1}+\frac1{x+k-1}\quad(k\ge2).
\]
These functions are positive and increasing in $k$ for $x\ge s+1$ and $k\le s+1$, and $b_{s+1}(x)\le Cb_s(x)$ for an absolute $C$. Differentiating the recurrence for $t_k$ gives
\[
 (\log t_{k+1})'
 =\frac{\beta_k/t_k}{\zeta+\beta_k/t_k}
   \bigl(b_k-(\log t_k)'\bigr).
\]
Starting from $(\log t_1)'=0$, induction and the monotonicity of $b_k$ show $0\le(\log t_{k+1})'(x)\le b_k(x)$. Differentiating the logarithm of \eqref{eq:anorm} consequently gives
\[
 f_s'(x)\ge\sum_{k=1}^sb_k(x)>0.
\]

We justify a uniform complex neighborhood rather than only a real derivative estimate. On the upper half of $|z-x|\le(x-s)/4$, all factors $z\pm(k-1)$ have positive real part. The arguments of $\beta_k(z)$ are nonnegative, increase with $k$, and stay in a fixed subinterval of $(-\pi/2,\pi/2)$. The recurrence $t_{k+1}=\zeta+\beta_k/t_k$ then inductively keeps $\arg t_{k+1}$ between zero and $\arg\beta_k$. In particular, no $t_k$ vanishes and analytic logarithms exist on this disk. Conjugation gives the same conclusion in the lower half.

The explicit factors of $\beta_k$ bound their arguments, and hence $|\operatorname{Im}\log t_{k+1}(z)|$, by $C(x-s)b_k(x)$ there. Borel--Carath\'eodory applied to these logarithms, followed by Cauchy's estimate on a smaller concentric disk, bounds their second derivatives by $Cb_k(x)/(x-s)$. The same estimate follows directly for $\log\beta_k$. Integrating these second-derivative bounds from $x$ to $z$, and using
\[
 f_s=\sum_{k=1}^s\log\beta_k+\log t_{s+1}+\log t_{s+2}-2\log\zeta,
\]
gives a variation at most $C'c\sum_{k=1}^sb_k(x)$ on $|z-x|\le c(x-s)$. Choose the absolute $c$ small enough that $C'c\le1/8$, and use the positive lower bound on $f_s'(x)$. This proves the claimed relative bound uniformly in $s$ and $\zeta$.
\end{proof}

\begin{lemma}[Uniform complex-disk analyticity of dyadic merge rotations]\label{lem:merge-analytic}
Let $c > 0$ be the absolute constant from \cref{lem:analytic}, and let $a(z)^2 = e^{-u_1(z)}$, $b(z)^2 = e^{-u_2(z)}$ be the squared interval cosines of a level-$\ell$ dyadic merge ($L = 2^\ell$) at grid position $x(z) = 2^{\ell+1}z + x_0$, where $u_1(z) = f_s(x(z)+L) - f_s(x(z))$ and $u_2(z) = f_s(x(z)+2L) - f_s(x(z)+L)$. On any dyadic index block of length $M$ and midpoint $j_0$ satisfying $x(j_0) - s \ge C_0(2^{\ell+1}M + 2L)$ with $C_0 \coloneqq \lceil 16/c \rceil + 4$:
\begin{enumerate}
  \item Both $u_1(z)$ and $u_2(z)$ are analytic on $|z - j_0| \le 8M$ and satisfy $\operatorname{Re} u_i(z) > 0$, $|\operatorname{Im} u_i(z)| \le \frac{1}{7}\operatorname{Re} u_i(z)$ ($i=1,2$), and $\frac{1}{2}\operatorname{Re} u_1(z) \le \operatorname{Re} u_2(z) \le 2\operatorname{Re} u_1(z)$.
  \item The ratios $q_1(z) \coloneqq \frac{1 - e^{-u_1(z)}}{1 - e^{-(u_1(z)+u_2(z))}}$ and $q_2(z) \coloneqq \frac{1 - e^{-u_2(z)}}{1 - e^{-(u_1(z)+u_2(z))}}$ are analytic, nonzero, and satisfy $\operatorname{Re} q_i(z) > 0$ and $|q_i(z)| \le 6$ throughout $|z - j_0| \le 8M$.
  \item For the convention
  $\bigl(\begin{smallmatrix}c&-s\\s&c\end{smallmatrix}\bigr)$,
  the cosine and signed-sine pairs for the pre- and post-rotations in
  \cref{lem:dyadic-merge} are, respectively,
  \begin{equation*}
    \bigl(e^{-u_2(z)/2}\sqrt{q_1(z)},\ -\sqrt{q_2(z)}\bigr)
    \quad\text{and}\quad
    \bigl(\sqrt{q_1(z)},\ e^{-u_1(z)/2}\sqrt{q_2(z)}\bigr).
  \end{equation*}
  Using the principal square root on the right half-plane, they extend
  analytically to $|z-j_0|\le8M$ with a uniform $O(1)$ bound independent
  of $K,s,\ell,\zeta$.
  Each pair satisfies $c(z)^2+s(z)^2=1$ on the real diameter.
  The negative sine in the pre-rotation agrees with the matrix convention
  in \cref{lem:dyadic-merge}.
\end{enumerate}
\end{lemma}
\begin{proof}
For $|z - j_0| \le 8M$ and $t \in [0, 2L]$, we have $|(x(z)+t) - (x(j_0)+t)| = 2^{\ell+1}|z - j_0| \le 16\cdot 2^\ell M \le c(x(j_0) - s) \le c(x(j_0)+t - s)$. By \cref{lem:analytic}, $|f_s'(x(z)+t) - f_s'(x(j_0)+t)| \le \frac{1}{8}f_s'(x(j_0)+t)$. Integrating over $t \in [0,L]$ and $t \in [L,2L]$ gives $|u_i(z) - u_i(j_0)| \le \frac{1}{8}u_i(j_0)$, whence $\operatorname{Re} u_i(z) \ge \frac{7}{8}u_i(j_0) > 0$ and $|\operatorname{Im} u_i(z)| \le \frac{1}{7}\operatorname{Re} u_i(z)$. Moreover, $2L \le c(x(j_0)-s)$ implies $f_s'(x(j_0)+t)$ varies by at most a factor of $\frac{9/8}{7/8} = \frac{9}{7}$ on $[0,2L]$, so $\frac{7}{9}u_1(j_0) \le u_2(j_0) \le \frac{9}{7}u_1(j_0)$ and $\frac{1}{2} \le \operatorname{Re} u_2(z)/\operatorname{Re} u_1(z) \le 2$, proving (i).

For any $w = r + iy$ with $r > 0$ and $|y| \le r/7$: if $r \ge 1/2$, then $|e^{-w}| = e^{-r} \le e^{-1/2} < 0.61$, so $0.39 < 1 - e^{-1/2} \le |1 - e^{-w}| \le 2$ and $|\arg(1 - e^{-w})| \le \arcsin(e^{-1/2}) < \pi/4$; if $0 < r < 1/2$, then $|w| \le \frac{\sqrt{50}}{7}r < 0.51$ and $|(1 - e^{-w})/w - 1| = |\int_0^1 (1-t)w e^{-tw}\,dt| \le |w|/2 < 0.26$, so $0.74|w| \le |1 - e^{-w}| \le 1.26|w|$ and $|\arg(1 - e^{-w})| \le \arctan(1/7) + \arcsin(0.26) < \pi/4$. Applying this to $u_1(z), u_2(z)$, and $u_1(z)+u_2(z)$ shows that $1 - e^{-(u_1+u_2)}$ never vanishes and $|\arg q_i(z)| < \pi/2$ ($\operatorname{Re} q_i(z) > 0$). For the magnitude bound, if $\operatorname{Re}(u_1+u_2) \ge 1/2$ then $|q_i(z)| \le 2/0.39 < 6$; otherwise both $\operatorname{Re} u_1, \operatorname{Re} u_2 < 1/2$ and $|q_i(z)| \le \frac{1.26|u_i|}{0.74\operatorname{Re}(u_1+u_2)} < 2$, proving (ii). Since $e^{-u_i(z)/2}$ is analytic with $|e^{-u_i(z)/2}| = e^{-\operatorname{Re} u_i(z)/2} \le 1$ and the principal square root is analytic on $\operatorname{Re} q > 0$, the entries in (iii) are analytic and uniformly bounded. Their normalization follows directly from
\begin{equation*}
  e^{-u_2}q_1+q_2=1,\qquad q_1+e^{-u_1}q_2=1.
\end{equation*}
On the real diameter the chosen square roots are positive.
The first identity normalizes the pre-rotation pair, and the second
normalizes the post-rotation pair in (iii).
The fixed orientation signs in \cref{lem:dyadic-merge} preserve
analyticity and all bounds.
\end{proof}

\begin{lemma}[Linear-gate selection on a sparse prefix tree]\label{core:prefix-selection}
Let a binary prefix partition of an $m$-bit register have $O(1)$ internal nodes at each depth, and assign each leaf $p$ a known unitary $U_p$ on $O(1)$ target qubits. Then $\sum_p \ketbra{p}{p}\otimes I_{\mathrm{suffix}(p)}\otimes U_p$ is implemented exactly using $O(m+1)$ elementary gates and $O(1)$ clean ancilla qubits (with the register restored). The same holds for a suffix partition.
\end{lemma}
\begin{proof}
Treat leaves of depth zero or one directly. Group the remaining depths into bands $(k,2k]$, with $k=1,2,4,\ldots$. Only $O(1)$ internal nodes exist at depth $k$, and their descendant subtrees contain $O(k)$ nodes down to depth $2k$, because the node count at every depth is bounded by a constant.

For each such root prefix, compute its equality flag $F$ using $O(k)$ gates and
$O(1)$ clean ancillae~\cite[\S5.2]{KG25}. On the branch $F=1$, flip the matching
prefix bits to zero by their known pattern. These $k$ address bits are now
conditionally clean and can store a stack of at most $k$ further
prefix-conjunction flags. Traverse the subtree depth first: compute a child flag
from its parent and the next suffix bit, apply the constant-size target unitary
at a leaf, then reverse the flag computation on returning from that child. Every
edge is traversed a constant number of times, so this costs $O(k)$ gates.
Control the stack operations and target gates on $F$; hence the other branches
are untouched, even though their borrowed prefix bits need not be zero.

After traversal the stack is empty. Restore the original prefix pattern and uncompute $F$, so all address bits and clean ancillae are restored. Leaves outside the current depth band receive no target gate during that band, and each actual leaf receives its assigned gate once. Each band costs $O(k)$ gates, and the geometric sum of its band sizes through depth $m$ is $O(m+1)$. Reversing the bit order gives the same construction for suffix partitions.
\end{proof}

\begin{lemma}[Prefix-to-suffix bit permutation]\label{core:prefix-routing}
For a sparse prefix partition as in \cref{core:prefix-selection}, writing each label uniquely as $ps$ ($p$ a leaf prefix), the permutation $\ket{ps} \mapsto \ket{s\,\operatorname{rev}(p)}$ is implemented exactly in $O((m+1)^2)$ elementary gates and $O(1)$ clean ancilla qubits, inducing a suffix partition with the same node count per depth.
\end{lemma}
\begin{proof}
Process only internal nodes, in increasing depth. Suppose $k$ prefix bits have already been moved. Their reverse now occupies the last $k$ positions, while the unprocessed suffix occupies the leading $m-k$ positions. For the current node, compute the equality flag of that known reversed prefix in $O(k+1)$ gates, using the constant-clean-ancilla construction of \cref{core:prefix-selection}. Controlled on this flag, cyclically shift the leading $m-k$ bits left by one. This moves the next path bit just before the already reversed prefix, so the new suffix is the reverse of the first $k+1$ path bits. The shift uses $O(m-k)$ controlled swaps. It leaves the old last $k$ bits unchanged, so the equality flag can then be uncomputed.

A completed leaf has no internal descendants and is unaffected by later node operations: prefix-freeness makes its reversed suffix incompatible with the reversed prefix of any such node. Induction on depth therefore proves the mapping $ps\mapsto s\operatorname{rev}(p)$ on every label. There are $O(m+1)$ internal nodes in total and each costs $O(m+1)$ gates, giving $O((m+1)^2)$. All flags are uncomputed with $O(1)$ clean ancillae. Reversing prefix paths turns the tree into a suffix tree with exactly the same depth counts.
\end{proof}

\begin{lemma}[Shared-phase scalar QSP synthesis]\label{lem:sharedphase}
Let an $m$-bit register control a real rotation $(c(j), s(j))$ on each interval of a binary prefix partition with $O(1)$ internal nodes per depth. If on every nonsingleton interval of length $M$ and midpoint $j_0$, both functions extend analytically to $|z - j_0| \le 8M$, are $O(1)$-bounded there, and satisfy $c(z)^2 + s(z)^2 = 1$ on the real diameter, then for $0 < \delta \le 1/2$ the multiplexed rotation is implemented to coherent error $\delta$ using $O(1)$ clean ancilla qubits and $O((m+1)^2 + (m+1)\log(1/\delta))$ elementary gates.
\end{lemma}
\begin{proof}
The circuit acts on the $m$-bit index register $\ket{j}$, a $1$-qubit target rotation register $\ket{q}_{\mathrm{tgt}}$, a $1$-qubit QSP work register $\ket{0}_{\mathrm{qsp}}$, and $O(1)$ clean temporary ancilla qubits. For the real rotation $R(j)=\bigl(\begin{smallmatrix}c(j)&-s(j)\\s(j)&c(j)\end{smallmatrix}\bigr)$, the basis change $V_Y=HS^\dagger$ satisfies
\[
 R(j)=V_Y^*\diag(c(j)-is(j),c(j)+is(j))V_Y.
\]
It therefore suffices to implement the two diagonal phases, using the target bit $q$ to select $c(j)-(-1)^qi s(j)$. Give their $\ket0_{\mathrm{qsp}}$ blocks error $O(\delta^2)$. The identity in \cref{lem:amp}(i), with a unitary target and a contractive selected block, then bounds the squared coherent error by twice that block error. Fixing its constant gives coherent error at most $\delta$.

On each nonsingleton leaf $p$ (length $M$, midpoint $j_0$), the function $g_p(x) \coloneqq c(j_0 + 2M\arcsin x) - i s(j_0 + 2M\arcsin x)$ is analytic and $O(1)$-bounded on $|x| \le 3/4$ and unimodular on $[-1/2,1/2]$. Cauchy's coefficient estimate on $|x|\le3/4$ gives a degree-$O(\log(1/\xi))$ Taylor polynomial approximating $g_p$ within $O(\xi)$ on $[-1/2,1/2]$. The original real-rotation identity makes $|g_p|=1$ on this real interval. Multiply the Taylor polynomial by
\[
 \chi_n(x)=\sum_{k=0}^{\lfloor n/8\rfloor}\binom nkx^{2k}(1-x^2)^{n-k}.
\]
For real $|x|\le1$, this is a binomial lower-tail probability and lies between zero and one. Chernoff bounds give $1-\chi_n(x)\le e^{-cn}$ on $|x|\le1/4$, and $\chi_n(x)\le e^{-cn}$ on $|x|\ge1/2$, with an absolute $c>0$ for sufficiently large $n$. On $[-1,1]$ the Taylor polynomial grows by at most an exponential in its degree, by the same coefficient estimate. Choose $n$ to be a sufficiently large constant multiple of that degree plus $\log(1/\xi)$. The product is then bounded by $1+O(\xi)$ on $[-1/2,1/2]$ and by $O(\xi)$ outside it, and differs from $g_p$ by $O(\xi)$ on $[-1/4,1/4]$. Dividing by its certified upper bound $1+O(\xi)$ gives the required contractive polynomial, still of degree $O(\log(1/\xi))$. Substituting $x = \sin\theta_p(j)$ with $\theta_p(j) \coloneqq (j - j_0)/(2M)$ gives a contractive Laurent polynomial of degree at most $L = O(\log(1/\delta))$ (choosing $\xi = \Theta(\delta^2)$), which by scalar QSP (\cref{thm:qsp-reduction}(i)) is realized by factoring the ordinary polynomial column obtained after multiplication by $z^L$: this uses $2L$ signal gates $\diag(e^{i\theta_p(j)},1)$ and $2L+1$ leaf-dependent single-qubit processing unitaries $U_{p,t} \in \mathrm{U}(2)$ on $\ket{0}_{\mathrm{qsp}}$ (synthesizing the conjugate target with its own processing sequence when $q=1$, using the same Laurent signal convention and padding both sequences to a common length $L$). Both processing sequences use the same signal operator, and their selection by the target bit acts on two qubits. Singleton leaves use their exact known phases and identity padding. Undo the factor $z^L$ by the scalar phase $e^{-iL\theta_p(j)}$ on the index register at the end. Keeping this scalar phase is necessary when index values are in superposition. The $\diag(e^{i\theta},1)$ convention also handles Laurent polynomials of mixed parity; no parity restriction on the approximant is needed.

To share the signal operator across all leaves, apply the prefix-to-suffix bit permutation of \cref{core:prefix-routing} once, mapping $\ket{ps} \mapsto \ket{s\,\operatorname{rev}(p)}$ in $O((m+1)^2)$ gates. Writing $j' = 2^\ell s + \operatorname{rev}(p)$ and $N = 2^m$, every leaf satisfies
\[
  \theta_p(j) = \frac{j'}{2N} - \alpha_p,
  \qquad \alpha_p \coloneqq \frac{M-1}{4M} + \frac{\operatorname{rev}(p)}{2N}.
\]
Each of the $2L$ QSP signal layers therefore consists of:
\begin{enumerate}
  \item a \emph{shared} binary phase gradient $\diag(e^{i j'/(2N)},1)$, implemented by $m$ controlled-$Z$ rotations (one per bit of $j'$, costing $O(m)$ gates independent of $p$);
  \item a \emph{leaf-dependent} single-qubit gate $U_{p,t}(q)\,\diag(e^{-i\alpha_p},1)$ acting on $\ket{q}_{\mathrm{tgt}}\ket{0}_{\mathrm{qsp}}$, selected across all leaves in $O(m+1)$ gates via \cref{core:prefix-selection} on the induced suffix partition.
\end{enumerate}
The final scalar phase is implemented as $e^{-iLj'/(2N)}$ on the shared index and $e^{iL\alpha_p}$ on each leaf. The first uses $O(m)$ single-bit phases and the second $O(m+1)$ gates by \cref{core:prefix-selection}. Both are exact known gates, so this adds only $O(m+1)$ gates. Reversing the bit permutation of \cref{core:prefix-routing} restores $\ket{j}$ and uncomputes all temporary ancillae; applying $V_Y$ before the diagonal phase circuit and $V_Y^*$ afterward produces $R(j)$ by the displayed identity. The total gate count is $O((m+1)^2 + (m+1)L) = O((m+1)^2 + (m+1)\log(1/\delta))$. Because the leaves partition the index register orthogonally and \cref{lem:amp}(i) bounds the coherent error (including any error outside $\ket{0}_{\mathrm{qsp}}$) by $\delta$ on every leaf, the overall operator error is at most $\delta$.
\end{proof}

\begin{proof}[Proof of \cref{thm:positivegates}]
First fix $d<K$ and a desired coherent synthesis error $\delta$. By \cref{prop:one-carry}, each degree layer uses one indexed reflection query in the active occurrence register, together with a shared-state rotation sequence for its ancilla basis change. The endpoint preparation and output selector add only a constant number of such sequences and $O(d\log(K+1))$ gates. Thus there are $d+O(1)$ sequences and $O(d)$ queries, with no separate occurrence-address register.

Apply \cref{lem:dyadic-merge} to each sequence. It has $O(\log(K+1))$ levels. At a level with half-width $L=2^\ell$, partition the position indices relative to the active boundary $s$. Indices with $x(j)-s<C_0(2^{\ell+1}+2L)$ are singletons; there are only $O(1)$ of them because $x(j)$ advances by $2^{\ell+1}$ per index. Away from that boundary take maximal dyadic prefix blocks of length $M$ whose midpoint $j_0$ satisfies
\[
 x(j_0)-s\ge C_0(2^{\ell+1}M+2L).
\]
A block can fail this condition only within a constant number of block lengths of the boundary. Consequently only $O(1)$ nodes need subdivision at any depth. This is a sparse prefix partition of the type required in \cref{lem:sharedphase}. On every nonsingleton leaf, \cref{lem:merge-analytic} supplies its radius-$8M$ analytic continuation and uniform bound. Singletons use their exact known rotation.

There are $O((d+1)\log(K+1))$ level multiplexors. Give each coherent error at most $\delta/[C(d+1)\log(K+1)]$, with an absolute $C$ large enough to include endpoints. For $m=O(\log(K+1))$, \cref{lem:sharedphase} bounds the cost of one multiplexor by
\[
 O\!\left(\log^2(K+1)+\log(K+1)
 \log\frac{C(d+1)\log(K+1)}{\delta}\right).
\]
Multiplication by the number of levels, using $d<K$, yields $O((d+1)\log^2(K+1)\log((K+1)/\delta))$ gates. Each multiplexor restores its work registers in the ideal implementation; \cref{lem:telescoping} therefore sums their coherent errors to at most $\delta$ even though the implemented gates can leave a small component outside zero workspace. The occurrence register and the constant-size work registers use $\lceil\log_2K\rceil+O(1)$ qubits throughout.

Choose a sufficiently large absolute constant $C$ and set
\begin{equation*}
  d=\min\!\left\{K,\ \left\lceil C\!\left(
    \sqrt{K\eta\log(1/\varepsilon)}
    +\frac{\log(1/\varepsilon)}
      {\log\!\bigl(e+\log(1/\varepsilon)/(K\eta)\bigr)}
  \right)\right\rceil\right\}.
\end{equation*}
By \cref{ff:poisson-completion}, this degree gives block approximation error
at most $\varepsilon/2$; increasing $C$ absorbs the change from $\varepsilon$
to $\varepsilon/2$ in that proposition.
Since $K\eta\ge1$ and $\varepsilon\le1/3$, the square-root term is at least
$\sqrt{\log3}>1$.
Consequently $d\ge1$, $d+1\le2d$, and the ceiling changes the stated degree
bound by only an absolute constant factor.

If $d<K$, use the structured circuit above with $\delta=\varepsilon/2$.
Its approximation and coherent synthesis errors add to at most $\varepsilon$,
because restriction to the selected block cannot increase either error.
The circuit uses $O(d)$ queries and
$O(d\log^2(K+1)\log((K+1)/\varepsilon))$ additional gates.

If $d=K$, use the exact first-failure construction from the proof of
\cref{thm:equalpositive}.
It uses $O(K)=O(d)$ queries and $O(K\log(K+1))$ additional gates in the same
ancilla space.
This gate count is also
$O(d\log^2(K+1)\log((K+1)/\varepsilon))$.
Thus the single algorithm selected by whether $d<K$ or $d=K$ satisfies both
the query bound and~\eqref{eq:positivegates}.
\end{proof}

% ==============================================================================
\section{Proofs for Ordered Rotations and Hamiltonian Simulation}\label{app:rotations}
% ==============================================================================

\subsection{Proof of Coherent Prefix-Output Synthesis}\label{app:tap-proof}

We prove the supporting lemmas and complete the synthesis of \cref{lem:tap} along the three stages outlined in \cref{sec:rotationcompiler}.

\begin{lemma}[Contractive cubic representation of a reflection rotation]\label{lem:cubic}
For $0 \le \theta \le \pi/6$, set $s \coloneqq \sin\theta$, $c \coloneqq \cos\theta$, and $b \coloneqq 2s - 1$, and define
\begin{equation}\label{eq:cubic}
  f_\theta(z) \coloneqq c(1 - s + s z^2) - \frac{i s}{2}\bigl[(3 - 2s)z + (2s - 1)z^3\bigr],
\end{equation}
with $f_{-\theta}(z) \coloneqq \overline{f_\theta(\bar{z})}$ for negative angles.
\begin{enumerate}
  \item For every Hermitian reflection $X$, $f_\theta(X) = e^{-i\theta X}$. Moreover, $|f_\theta(z)| \le 1$ on $|z| \le 1$, and the magnitudes of the nonconstant coefficients of $f_\theta$ sum to at most $3|\sin\theta|$.
  \item For $\theta \ge 0$, set $A \coloneqq 4s - 7s^2 + 4s^3$, $D \coloneqq -2csb(b-1)$, $u \coloneqq \frac{1}{2}(\sqrt{A+D}+\sqrt{A-D})$, $v \coloneqq \frac{1}{2}(\sqrt{A+D}-\sqrt{A-D})$, and $g_\theta(z) \coloneqq (1-z^2)(u - ivz)/2$. Then $|f_\theta|^2 + |g_\theta|^2 = 1$ on the unit circle. Writing $h^\sharp(z) \coloneqq z^3\overline{h(1/\bar{z})}$, the polynomial matrix $\left(\begin{smallmatrix}f_\theta & -g_\theta^\sharp \\ g_\theta & f_\theta^\sharp\end{smallmatrix}\right)$ factors into four constant $2\times 2$ unitaries alternating with three $\diag(1,z)$ shift gates (with negative angles handled by conjugation).
\end{enumerate}
\end{lemma}
\begin{proof}
Since $X^2=I$, substituting $z=X$ in \eqref{eq:cubic} reduces every even power to $I$ and every odd power to $X$, giving $f_\theta(X)=cI-isX=e^{-i\theta X}$. Equivalently, $f_\theta(\pm1)=e^{\mp i\theta}$. For $0\le s\le1/2$, the sum of the nonconstant coefficient magnitudes is
\[
 cs+\frac{s}{2}(3-2s)+\frac{s}{2}(1-2s)
 =cs+2s(1-s)\le3s.
\]
Negative angles conjugate the coefficients and preserve this bound.

Expanding on $z=e^{it}$, using $\cos^2t+\sin^2t=1$, gives
\[
 1-|f_\theta(e^{it})|^2=\sin^2t\,(A+D\sin t).
\]
Here $D=-4cs(1-2s)(1-s)$, so $c\le1$ gives
\[
 A-|D|\ge4s-7s^2+4s^3-4s(1-2s)(1-s)
 =5s^2-4s^3\ge0.
\]
Thus $|f_\theta|\le1$ on the circle and hence on the closed disk by the maximum-modulus principle. The square roots defining $u,v$ are real and defined, and direct expansion gives $u^2+v^2=A$, $2uv=D$. Also $|1-e^{2it}|^2/4=\sin^2t$, so
\[
 |g_\theta(e^{it})|^2=\sin^2t\,|u-ive^{it}|^2
 =\sin^2t\,(A+D\sin t).
\]
This proves the complementary-square identity, including $\theta=0$, where $g_\theta=0$.

Let $U(z)$ be the displayed $2\times2$ matrix. On the unit circle its columns have norm one and are orthogonal, because $h^\sharp(z)=z^3\overline{h(z)}$ there. Thus it is unitary there, and $\det U(z)=z^3$ as a polynomial identity. Its first constant entry is $f_\theta(0)=c(1-s)\ge\sqrt3/4$, so $U(0)$ has rank one. If $P$ projects onto $\ker U(0)$, then $U(z)(I-P+z^{-1}P)$ is polynomial, since $U(0)P=0$, and is unitary on the circle. If $U_n$ is the highest coefficient, the extreme coefficient of $U(z)U(z)^*=I$ gives $U_nU(0)^*=0$, so $U_n(I-P)=0$; the multiplication also lowers the degree. Its determinant is $z^2$. Repeating gives determinants $z$ and then $1$, and a constant unitary remains after three removals. Reversing the removals yields three rank-one shift factors. Diagonalize each projection and combine adjacent constant unitaries to obtain four constant unitaries alternating with three $\diag(1,z)$ shifts. Conjugating this construction handles negative angles.
\end{proof}

\begin{lemma}[Local unitary realization with separate complementary outputs]%
\label{dyn:local-realization}
  Let $M,c\ge1$ be integers, let $|\phi_\ell|\le\pi/6$ for
  $1\le\ell\le c$, and set $\rho=\sqrt{1-1/M}$.
  Fix a block $j\in\{0,\ldots,M-1\}$ and Hermitian reflections
  $X_{j,1},\ldots,X_{j,c}$ on a common system space $\mathcal H_S$.
  Let $\mathcal H_j$ have the orthonormal basis
  \begin{equation*}
    \ket{j,\mathrm{out}},\qquad
    \ket{j,\ell,\mathrm{comp}}\ (1\le\ell\le c),\qquad
    \ket{j,\nu}\ (1\le\nu\le3c).
  \end{equation*}
  Thus $d_{\mathrm{loc}}=\dim\mathcal H_j=4c+1$.
  Label the $t$th shift of cubic factor $\ell$ by
  $\nu=3(\ell-1)+t$, where $1\le t\le3$ follows circuit execution order.
  There is a known unitary $W_j$ on
  $\mathbb C\ket{\mathrm{sig}}\oplus\mathcal H_j$ with the following
  properties.
  \begin{enumerate}
    \item Its coefficient matrix is independent of $j$ and of the reflections
      $X_{j,\ell}$, and it is a product of $O(c)$ constant two-level gates.
    \item Let $v_\nu(z),w_\nu(z)$ be the system-valued input and output
      coordinates of shift state $\ket{j,\nu}$.
      Supply input $u\in\mathcal H_S$ on the signal and zero input on every
      complementary and prefix-output coordinate.
      The equations
      \begin{equation}\label{eq:local-reconnection}
        v_\nu(z)=zX_{j,\ell}w_\nu(z),
        \qquad \nu=3(\ell-1)+t,
      \end{equation}
      together with the linear input-output relation of $W_j$, have a unique
      polynomial solution.
      In that solution the signal and prefix outputs are respectively
      \begin{equation*}
        \rho\left(\prod_{\ell=c}^{1}
          f_{\phi_\ell}(zX_{j,\ell})\right)u,
        \qquad \frac{u}{\sqrt M}.
      \end{equation*}
      Complementary outputs are separate coordinates and are not reconnected.
      If the prefix rotation is placed after the cubics, its prefix output
      is instead
      \begin{equation*}
        \frac{1}{\sqrt M}\left(\prod_{\ell=c}^{1}
          f_{\phi_\ell}(zX_{j,\ell})\right)u;
      \end{equation*}
      the signal output and all other assertions are unchanged.
    \item The signal-to-signal matrix entry is
      \begin{equation}\label{eq:local-signal-entry}
        \bra{\mathrm{sig}}W_j\ket{\mathrm{sig}}
        =\rho\prod_{\ell=1}^c f_{\phi_\ell}(0)
        \in[0,\rho].
      \end{equation}
  \end{enumerate}
\end{lemma}
\begin{proof}
  Start with a separate complementary state $\ket{j,\ell,\mathrm{comp}}$
  for each cubic factor.
  Apply the alternating factorization from part~(ii) of \cref{lem:cubic}
  to the pair consisting of that state and $\ket{\mathrm{sig}}$.
  Its four constant unitaries act on this pair and as the identity on all
  other coordinates; each of its three shifts is
  $\operatorname{diag}(I,zX_{j,\ell})$ on the same pair.
  Substitute $zX_{j,\ell}$ into the scalar polynomial factorization to see
  that its selected signal entry is $f_{\phi_\ell}(zX_{j,\ell})$.
  This substitution preserves multiplication because every coefficient of
  that factorization is scalar on the system register.

  Apply the factors in chronological order $\ell=1,\ldots,c$.
  Before factor $\ell$, its complementary input is zero, since no earlier
  factor has acted on $\ket{j,\ell,\mathrm{comp}}$.
  Thus this factor multiplies the incoming signal by
  $f_{\phi_\ell}(zX_{j,\ell})$.
  Its complementary output is left unchanged by every later factor.
  Induction on $\ell$ therefore gives the ordered product of the selected
  entries, without any return from an earlier complementary output.
  No commutation between distinct reflections is used.

  Before the first cubic, apply the constant rotation
  \begin{equation*}
    \begin{pmatrix}
      \rho&-1/\sqrt M\\
      1/\sqrt M&\rho
    \end{pmatrix}
  \end{equation*}
  on the signal and prefix-output coordinates.
  It is unitary because $\rho^2+1/M=1$.
  With zero prefix input, it sends $u$ to $\rho u$ on the signal and
  $u/\sqrt M$ on the prefix output.
  The cubics do not act on the prefix output.
  This proves the asserted outputs for the original polynomial circuit.
  If the rotation is applied after the cubics, it acts on their already
  formed signal output and a zero prefix input.
  The same two-by-two matrix then gives the stated alternative prefix
  output and the same signal output.

  We now construct the constant unitary $W_j$ explicitly.
  For the $t$th shift in factor $\ell$, replace
  $\operatorname{diag}(I,zX_{j,\ell})$ by the SWAP of
  $\ket{j,\ell,\mathrm{comp}}$ and the new state $\ket{j,\nu}$, with
  $\nu=3(\ell-1)+t$.
  Keep every constant gate and the prefix rotation in its original order.
  Each new shift state participates in exactly one SWAP and in no other
  gate of $W_j$.
  This is a product of unitaries on $1+(4c+1)$ coordinates, so $W_j$ is
  unitary on the whole space, including inputs on the new coordinates.
  Its gates depend only on the angles and $M$, and use no reflection query.
  The common angle pattern gives the same coefficient matrix for every $j$.

  To verify reconnection, examine one replaced shift.
  The SWAP stores the value just before that shift in its output coordinate
  $w_\nu$ and inserts $v_\nu$ into the coordinate just after the shift.
  No later gate of $W_j$ changes the stored $w_\nu$.
  Equation~\eqref{eq:local-reconnection} therefore inserts exactly the
  original shift output $zX_{j,\ell}w_\nu$.
  Moreover, $w_\nu$ depends only on the external inputs and on
  $v_1,\ldots,v_{\nu-1}$.
  Indeed, the input on shift state $\nu$ cannot enter the running circuit
  before its own SWAP, and the same holds for all later shift states.
  The reconnection equations can consequently be solved in increasing
  order of $\nu$ by finite substitution.
  They have a unique solution, and every coordinate is a polynomial of
  degree at most $3c$.
  Reconnecting the shifts in this order restores the original polynomial
  circuit gate by gate, proving (ii).

  Set all shift inputs to zero.
  At each SWAP this inserts zero after the removed shift, exactly as the
  original $\operatorname{diag}(I,zX_{j,\ell})$ does at $z=0$.
  The signal entry is therefore the constant coefficient of the selected
  product, giving~\eqref{eq:local-signal-entry}.
  For both signs of $\phi_\ell$,
  $f_{\phi_\ell}(0)=\cos\phi_\ell(1-|\sin\phi_\ell|)$ lies in $[0,1]$.
  The construction uses no division by a complementary coefficient and
  also applies when an angle is zero.
  At $M=1$, $\rho=0$ and the prefix rotation exchanges the two coordinates,
  so this endpoint also requires no limiting argument.
\end{proof}

\begin{lemma}[Uniform prefix tail bound]\label{dyn:filtered-tail}
Let $|\theta_j| \le \pi/6$ and $F(z) \coloneqq \prod_{j=K}^1 f_{\theta_j}(z X_j) = \sum_{k \ge 0} z^k F_k$. For any integer $p \ge \max\{1, 3\sum_j |\theta_j|\}$, define the linearly filtered sum $\mathcal{B}_p(F) \coloneqq \sum_{k=0}^{4p-1}\min\{1, (4p-k)/p\}F_k$. Then
\begin{equation}\label{eq:tail}
  \norm{\mathcal{B}_p(F) - F(1)}_{\refnorm}
  \le \left(\frac{3e\sum_j|\theta_j|}{p}\right)^p,
\end{equation}
and the same bound holds for every prefix of $F$ using the full angle sum.
\end{lemma}
\begin{proof}
If $\sum_j|\theta_j|=0$, every factor is the constant $1$, so the claimed error is zero. Assume $\sum_j|\theta_j|>0$. The constant coefficient of each cubic has magnitude at most one, while by \cref{lem:cubic}(i) its nonconstant coefficients have total magnitude at most $3|\theta_j|$. Each nonconstant term has degree at most three. Consequently, for $R\ge1$, submultiplicativity of the universal norm gives
\[
 \sum_k\norm{F_k}_{\refnorm}R^k
 \le\prod_j(1+3|\theta_j|R^3)
 \le e^{3R^3\sum_j|\theta_j|}.
\]
The filter weight is one for $k\le3p$, between zero and one for $3p<k<4p$, and zero for $k\ge4p$. Its difference from the full sum is thus bounded by the absolute coefficient tail above $3p$:
\[
 \norm{\mathcal B_p(F)-F(1)}_{\refnorm}
 \le\sum_{k>3p}\norm{F_k}_{\refnorm}
 \le R^{-3p}e^{3R^3\sum_j|\theta_j|}.
\]
Choose $R=(p/(3\sum_j|\theta_j|))^{1/3}\ge1$. Substitution gives $(3e\sum_j|\theta_j|/p)^p$, proving \eqref{eq:tail}. For a prefix, the same coefficient argument uses a smaller angle sum. Bounding it by the original $\sum_j|\theta_j|$ gives the asserted simultaneous estimate, without taking a union bound or multiplying the error by the number of prefixes.
\end{proof}

\begin{lemma}[Nested controls with constant clean ancillae]\label{dyn:nested-controls}
On an $m$-qubit register, suppose a circuit applies one known single-qubit gate to each target qubit $j$ in decreasing order, conditioned on qubits $0,\ldots,j-1$ being $\ket{0}$ (optionally with a common control testing a fixed pattern on $a$ additional qubits). The circuit can be implemented using $O(a + m + 1)$ elementary gates and $O(1)$ clean ancilla qubits, all returned to $\ket{0}$.
\end{lemma}
\begin{proof}
Compute the optional common fixed-pattern control once in $O(a+1)$ gates and $O(1)$ clean ancillae. If no such control is present, use the constant true flag. Process the targets in decreasing order, grouped into dyadic bands $[\ell,2\ell)$, and treat target zero separately.

At a band, compute a guard testing the common control and the condition that
bits $0,\ldots,\ell-1$ are zero. This costs $O(\ell+1)$ gates with $O(1)$ clean
ancillae~\cite{KG25}. When the guard is true, these $\ell$ lower bits are
conditionally clean and can store the within-band prefix conjunctions, one for
each next bit. Compute those conjunctions, apply the target gates from highest
index downwards, and erase each conjunction immediately after its final use.
This uncomputation is valid because its inputs are lower bits, which have not
yet been changed in the decreasing target order. Control all stack operations on
the guard, so its false branch is unchanged.

The borrowed bits are restored before the guard is uncomputed. They also lie below the current band and will only be targets in later bands, so the decreasing execution order is preserved. Each band costs $O(\ell+1)$ gates. Their lengths form a geometric sequence with sum $O(m)$; adding the common-control computation and its inverse gives $O(a+m+1)$. Only the common flag, the guard, and a constant number of temporary clean ancillae are needed, and all return to zero.
\end{proof}

\begin{proof}[Proof of \cref{lem:tap}]
Choose the least power of two $p \ge \max\{1, 3\Lambda_1\}$ satisfying $(3e\Lambda_1/p)^p \le \eta/4$; by \cref{lem:factorial}, $q \coloneqq 4p$ satisfies the stated query bound (and $J/M \ge 2q = 8p$). We construct an explicit finite-dimensional unitary circuit in four parts: local block structure, cosine--sine reduction of a single degree layer, unitary propagation across $4p$ degree layers without aliasing, and register reuse on a $J$-sample grid.

\emph{Local block unitary.}
Apply \cref{dyn:local-realization} to every block.
In addition to its prefix-output state and $3c$ shift states, each block now
has $c$ separate complementary output states.
Thus $d_{\mathrm{loc}}=4c+1$.
Every $W_j$ is the same known constant matrix on its relabeled coordinates.
The complementary and prefix outputs are terminal coordinates; only the
shift outputs are reconnected through reflection queries.

For clarity, define the prefix polynomials recursively by
\begin{equation*}
  F_{<0}(z)=I,\qquad
  F_{<j+1}(z)=\left(\prod_{\ell=c}^{1}
    f_{\phi_\ell}(zX_{j,\ell})\right)F_{<j}(z).
\end{equation*}
After reconnecting the shifts, the signal entering block $j$ is
$\rho^jF_{<j}(z)u$ for signal input $u$.
This holds at $j=0$; part~(ii) of \cref{dyn:local-realization} gives
$\rho^jF_{<j}(z)u/\sqrt M$ and outgoing signal
$\rho^{j+1}F_{<j+1}(z)u$, proving the claim inductively.
The separate complementary outputs of earlier factors and blocks are never
used as inputs to later factors.
For $R$, reverse the order of all rotation factors, including those within
each block, negate their angles, and place the prefix rotation after each
reversed block.
The resulting prefix at label $j$ equals, at $z=1$,
$\rho^{M-1-j}(S_{M-1}\cdots S_j)^\dagger/\sqrt M$.
Each such output is a prefix of the reversed cubic sequence, so
\cref{dyn:filtered-tail} applies to it as well.
The absolute angle sum and the local dimension are unchanged.

\emph{Single degree-layer unitary and CSD reduction.}
Composing $W_{M-1}\cdots W_0$ sequentially along the single shared line
$\ket{\mathrm{sig}}$ defines a unitary $U_{\mathrm{layer}}$ on
$\mathbb{C}\ket{\mathrm{sig}} \oplus \bigoplus_{j=0}^{M-1}\mathcal{H}_j$.
Because $\mathbb{C}\ket{\mathrm{sig}}$ is one-dimensional, the cosine--sine
decomposition~\cite{MVBS04} of $W$ with respect to
$\mathbb{C}\ket{\mathrm{sig}} \oplus \mathcal{H}_j$ factors
\[
  W_j = (1 \oplus V_{\mathrm{post}})\, R_j(\beta)\, (1 \oplus V_{\mathrm{pre}}),
\]
where $V_{\mathrm{pre}}, V_{\mathrm{post}}$ are block-independent
$d_{\mathrm{loc}}\times d_{\mathrm{loc}}$ constant unitaries on $\mathcal{H}_j$
(acting in parallel across all $j$ in $O(1)$ gates) and $R_j(\beta)$ is a
two-level rotation between $\ket{\mathrm{sig}}$ and a single basis state
$\ket{j,0} \in \mathcal{H}_j$ with identical real nonnegative cosine
$\beta = \rho\prod_{\ell=1}^c f_{\phi_\ell}(0)$ as given
by~\eqref{eq:local-signal-entry}. Hence
\[
  U_{\mathrm{layer}} = \Bigl(1 \oplus \bigoplus_{j=0}^{M-1} V_{\mathrm{post}}\Bigr)\bigl(R_{M-1}(\beta)\cdots R_0(\beta)\bigr)\Bigl(1 \oplus \bigoplus_{j=0}^{M-1} V_{\mathrm{pre}}\Bigr).
\]
Because all $M$ rotations $R_j(\beta)$ share the single state
$\ket{\mathrm{sig}}$ and have the same angle $\arccos\beta$, the product
$R_{M-1}(\beta)\cdots R_0(\beta)$ admits the exact dyadic binary-tree
factorization of \cref{lem:dyadic-merge} (see~\cite[Lemma~10]{CGJ+26}):
$2\log_2 M$ levels of identical two-level rotations controlled by nested
zero-checks on the $\log_2 M$ block qubits. By \cref{dyn:nested-controls},
$U_{\mathrm{layer}}$ is implemented exactly in $O(\log(M+1))$ elementary gates
and $O(1)$ temporary ancilla qubits.

\emph{Unitary propagation across $4p$ degree layers.}
Introduce a degree register with basis $\ket{k}_{\mathrm{deg}}$ for
$0\le k<4p$, initialized in
\begin{equation*}
  \ket{\psi_{\mathrm{in}}}_{\mathrm{deg}}\ket{\mathrm{sig}}
  =p^{-1/2}\sum_{r=0}^{p-1}
    \ket{r}_{\mathrm{deg}}\ket{\mathrm{sig}}.
\end{equation*}
For $k=0,\ldots,4p-1$, execute the following operations.
\begin{enumerate}
  \item Conditioned on degree $k$, apply $U_{\mathrm{layer}}$.
    Its signal, shift, prefix and complementary outputs all have degree $k$.
  \item Conditioned on degree $k$ and a shift coordinate
    $\ket{j,\nu}$, apply $X_{j,\ell}$, where
    $\nu=3(\ell-1)+t$ and $1\le t\le3$.
    One controlled indexed-reflection query implements all these operations;
    every other coordinate type is left unchanged.
  \item If $k<4p-1$, apply the bitwise XOR by $k\oplus(k+1)$ to the degree
    register, controlled on the shift-coordinate flag.
    On the reachable shift outputs this changes degree $k$ to $k+1$.
    Signal, prefix-output, and complementary-output coordinates do not
    advance.
    At $k=4p-1$ omit the XOR, so no amplitude returns to a lower degree.
\end{enumerate}
Each operation is unitary on the entire register space.
Compute the common degree-equality flag before operation (i), use it in
operations (i)--(ii), and uncompute it before operation (iii).
This uncomputation is valid because the degree bits have not yet changed.
The shift-coordinate flag depends only on the local coordinate, which is
unchanged by the query and the XOR, so it can also be uncomputed.
A terminal output at degree $k$ is not queried or advanced, and every later
$U_{\mathrm{layer}}$ is conditioned on a larger degree.
It therefore stays unchanged for the remainder of the degree loop.
In particular, complementary outputs cannot return to the signal in a
later degree layer.

Here is the coefficient identity implemented by this circuit.
First take a signal input at degree zero and set every other input
coordinate to zero.
Order the shift states by block execution order and then by $\nu$.
The triangular dependence proved in \cref{dyn:local-realization} also holds
for $U_{\mathrm{layer}}$, since later blocks do not act on the shift outputs
of earlier blocks.
Its reconnection equations thus have the unique polynomial solution
obtained by reconnecting the original finite circuit.
Writing $v_{j,\nu}(z),w_{j,\nu}(z)$ for its shift input and output
coordinates, these equations imply
\begin{equation*}
  [z^0]v_{j,\nu}(z)=0,\qquad
  [z^{k+1}]v_{j,\nu}(z)=X_{j,\ell}[z^k]w_{j,\nu}(z),
  \quad \nu=3(\ell-1)+t.
\end{equation*}
Because $U_{\mathrm{layer}}$ is constant, it acts separately on each
coefficient.
At degree zero, operation (i) therefore computes the constant outputs with
all shift inputs zero.
If degree-$k$ outputs are the correct coefficients, operations (ii)--(iii)
feed exactly the displayed degree-$(k+1)$ shift inputs into the next layer.
There are no new external inputs at that degree.
Induction proves that every output through degree $4p-1$ is its polynomial
coefficient, even when the reflections do not commute.
In particular the prefix-output coefficient at label $j$ is
$[z^k](\rho^jF_{<j}(z)/\sqrt M)$.

For a signal input at degree $r$, the same induction starts at $k=r$.
Its output at degree $n\ge r$ is consequently
$[z^{n-r}](\rho^jF_{<j}(z)/\sqrt M)$.
Linearity combines these identities for the uniform input superposition.
Applying $H^{\otimes\log_2(4p)}$ to the degree register and selecting
$\ket0_{\mathrm{deg}}$ gives each degree-$k$ coefficient the weight
\begin{equation*}
  \frac{|\{r:0\le r<p,\ r+k<4p\}|}{\sqrt{p\cdot4p}}
  =\frac12\min\!\left\{1,\frac{4p-k}{p}\right\},
  \qquad 0\le k<4p.
\end{equation*}
The final selection also selects prefix-output coordinates.
Complementary outputs remain orthogonal to them, since the Hadamards act
only on the degree register.
The selected prefix block is therefore exactly $\mathcal B_p/2$ applied to
the prefix polynomial column.
The same argument applies to the reversed circuit for $R$.

Each prefix error is at most $\eta/4$ by \cref{dyn:filtered-tail}. Their output
labels are orthogonal and $\sum_{j=0}^{M-1}\rho^{2j}/M\le1$, so the stacked
numerator error is at most $\eta/4$ as well: on any unit input its squared norm
is bounded by $(\eta/4)^2$ times this weight sum. The selected block
consequently approximates $L/2$ (respectively $R/2$) to error at most $\eta/8$.
With subnormalization two this is in particular a $(2,a_0,\eta/2)$-block
encoding under \cref{def:blockencoding}. For the full product, omit every
prefix-output rotation and select the signal coordinate. The same construction
then has signal entry $\prod_\ell f_{\phi_\ell}(0)$ in its local constant
unitary. If this entry is one, unitarity makes the signal row and column
orthogonal to every other coordinate, so the shared-state rotations in the
cosine--sine decomposition are identities. Thus this case also needs no division
by a vanishing sine. The coefficient argument gives the direct circuit
approximating $S_{M-1}\cdots S_0/2$.

For the register count, use a $\log_2 M$-qubit block register and a
constant-sized local register, with a constant flag distinguishing the
shared signal from block-local coordinates.
Pad the local dimension to a fixed power of two and act as the identity on
unused basis states.
This embeds the $1+M(4c+1)$ coordinates in $\log_2 M+O(1)$ qubits.
The block-independent $V_{\mathrm{pre}}$ and $V_{\mathrm{post}}$ act only on
the local register, conditioned on the block-local flag, so applying them
for every $j$ costs $O(1)$ gates.
A shift label $\nu$ determines its factor $\ell$ and the active-shift flag
using only the constant-sized local register.
The existing block register supplies $j$; no second block-address register
is needed.

At each of the $4p$ layers, the degree-equality test and controlled XOR cost
$O(\log(p+1))$ gates and $O(1)$ temporary clean ancillae.
The common degree control can be included in the nested controls of
\cref{dyn:nested-controls}, so the controlled $U_{\mathrm{layer}}$ costs
$O(\log(M+1)+\log(p+1))$ gates.
Its shift outputs require one controlled indexed query.
Preparing the uniform degree input and applying the final Hadamards cost
$O(\log(p+1))$ further gates, since $p$ is a power of two.
The resulting totals are at most $4p$ queries,
$O(p\log(Mp+1))$ additional gates, and
$\log_2 M+\lceil\log_2(4p+1)\rceil+O(1)$ ancilla qubits.

\emph{Register reuse on a $J$-sample grid.}
When $J/M \ge 8p$, the $\log_2 J$ time qubits split into $\log_2 M$ coarse-block qubits $\ket{j}_{\mathrm{coarse}}$ and $\log_2(J/M) \ge \log_2(4p) + 1$ fine-offset qubits $\ket{f}_{\mathrm{fine}}$, and every block queries the physical oracle at a single fixed fine offset $f_0$. Store the $\log_2(4p)$-bit degree register inside $\ket{f}_{\mathrm{fine}}$. At step (2) of layer $k$, first store the degree-equality test and the active-shift condition in a temporary flag. Controlled on this stored flag, XOR the fine register by $k\oplus f_0$, call the controlled physical oracle at fine address $f_0$, and XOR by the same value again to restore degree $k$. Now uncompute the flag using the restored register. Perform the shift-flag-controlled XOR by $k\oplus(k+1)$ from step (3) separately, except at the final layer. The equality test is stored while its tested register changes, so each operation is reversible on all basis states, rather than only on the intended input. Computing and uncomputing the flag and the two bitwise XORs cost $O(\log(J+1))$ gates per layer and use $O(1)$ temporary ancillae. Applying $H^{\otimes\log_2(4p)}$ to the degree qubits at the end stores all registers in $\log_2 J + O(1)$ qubits, adds $O(p(a + \log(J+1)))$ gates for $a$ block qubits, and returns $\ket{f}_{\mathrm{fine}}$ to $\ket{0}$ on the selected prefix-output subspace.
\end{proof}

\subsection{Proofs for Time-Dependent Hamiltonian Simulation}\label{app:ham-proof}

We now establish the Duhamel residual bound, Chebyshev difference amplification, and the two regime lemmas (\cref{dyn:ham-windows,dyn:ham-coarse}) used in \cref{sec:ham}.

\begin{lemma}[Coarse-grid fourth-order splitting and double Duhamel residual]\label{lem:duhamel}
Let $H_f$ be the piecewise-constant midpoint Hamiltonian on the $J$-sample grid (propagator $U_f$). For any power of two $M \mid J$, set $h \coloneqq T/M$, $t_j \coloneqq jh$, let $H_c$ take the fixed-offset sample $H_{c,j}$ nearest the center of interval $j$ (propagator $U_c$), and let $\overline{H}_j$ be the average of the $J/M$ samples in interval $j$.
\begin{enumerate}
  \item $\norm{U_H(T,0) - U_f(T,0)} \le \beta T^2/(4J)$, and
  \begin{align}
    U_f(T,0) &= U_c(T,0) - i h \sum_{j=0}^{M-1} U_c(T,t_j)(\overline{H}_j - H_{c,j}) U_c(t_j,0) + E,
    \label{eq:correction}\\
    \norm{E} &\le \frac{1}{2}\left(\frac{\beta T^2}{M}\right)^2 + \frac{2\alpha\beta T^3}{M^2}.
    \label{eq:duhamel}
  \end{align}
  \item With zero-ancilla reflection $R_0 = 2\ketbra{0^a}{0^a}\otimes I - I$, lifted reflection $\widetilde{O}_{c,j} \coloneqq R_0 O_{c,j} R_0$, $A \coloneqq -i O_{c,j}/2$, $D \coloneqq -i \widetilde{O}_{c,j}/2$, $S_2(t) \coloneqq e^{tA/2}e^{tD}e^{tA/2}$, and $c_4 \coloneqq (4 - 4^{1/3})^{-1}$, the fourth-order product $S_j \coloneqq S_2(c_4\alpha T/M)^2 S_2((1-4c_4)\alpha T/M) S_2(c_4\alpha T/M)^2$ has total absolute angle $O(\alpha T)$ and, whenever $\alpha T/M \le c$ for a sufficiently small absolute constant $c > 0$, approximates every prefix, suffix, and adjoint of $U_c$ on zero-ancilla inputs to error $C_s(\alpha T)^5/M^4$.
\end{enumerate}
\end{lemma}
\begin{proof}
On a fine grid cell of length $T/J$, the Lipschitz bound gives integrated deviation from its midpoint sample at most $\beta(T/J)^2/4$. Duhamel's formula, with unitary propagators on either side of the integrand, therefore gives $\norm{U_H-U_f}\le\beta T^2/(4J)$.

On a coarse interval of length $h=T/M$, every fine sample differs from the chosen central coarse sample by at most $\beta h$, so $\int_0^T\norm{H_f-H_c}dt\le\beta T^2/M$. In the Duhamel identity comparing $U_f$ with $U_c$, substitute the same identity once into the remaining $U_f$ factor. The terms with two insertions are bounded by
\[
 \int_{0\le s\le t\le T}\norm{H_f(t)-H_c(t)}
                       \norm{H_f(s)-H_c(s)}\,ds\,dt
 \le\tfrac12(\beta T^2/M)^2.
\]
All intervening propagators are unitary, so no further norm factor is needed. In the single-insertion term, replace $U_c(T,t)$ and $U_c(t,0)$ by their values at the left endpoint $t_j$ of the containing interval. Each replacement costs at most $\alpha|t-t_j|$ in norm. The resulting integrand change is at most $2\alpha h\norm{H_f(t)-H_c(t)}$, with total at most $2\alpha\beta T^3/M^2$. The remaining integral on interval $j$ is exactly $h(\overline H_j-H_{c,j})$, proving \eqref{eq:correction} and \eqref{eq:duhamel}.

For (ii), conjugation by $R_0$ exchanges $O_{c,j}$ and $\widetilde O_{c,j}$. Thus their sum commutes with $R_0$, and its zero-ancilla restriction is $2H_{c,j}/\alpha$. Hence $\alpha(A+D)$ restricts to $-iH_{c,j}$ and its exponential preserves the zero-ancilla subspace.

The symmetric product $S_2(t)$ satisfies $S_2(-t)=S_2(t)^{-1}$. For sufficiently
small $|t|$, its analytic logarithm is consequently odd in $t$ and has expansion
$t(A+D)+t^3$ times a bounded operator plus terms of order $t^5$. Following
Suzuki's fourth-order composition~\cite{Suz90}, compose the five
symmetric factors with coefficients $c_4,c_4,1-4c_4,c_4,c_4$. Their linear
coefficients sum to one and their cubic coefficients sum to
$4c_4^3+(1-4c_4)^3=0$. The composition is again symmetric, so the fourth-order
term also vanishes. Since $\norm A,\norm D\le1/2$, Taylor remainder bounds are
uniform for $|t|\le c$, giving local error $O(t^5)$. Summing over at most $M$
intervals gives $C_s(\alpha T)^5/M^4$ by \cref{lem:telescoping}. The same bound
applies to shorter prefixes and suffixes, and to adjoints by unitary invariance
of norm. The absolute angles in each interval sum to a constant multiple of
$\alpha T/M$, so their sum over all intervals is $O(\alpha T)$.
\end{proof}

\begin{lemma}[Coherent block multiplication with shared workspace]%
  \label{lem:shared-workspace}
  Let $U_1,U_2,U_3$ be unitaries on a common Hilbert space and let
  $\Pi_0$ be a known orthogonal projection on that space.
  Two additional flag qubits $f=(f_1,f_2)$ suffice to implement a unitary
  $W$ satisfying
  \begin{equation}\label{eq:shared-block-product}
    (\bra{00}_f\otimes I)W(\ket{00}_f\otimes I)
    =U_3\Pi_0U_2\Pi_0U_1.
  \end{equation}
  The circuit calls each $U_i$ once.
  If $\Pi_0$ tests a fixed computational-basis pattern on $b$ qubits,
  its additional cost is $O(b+1)$ elementary gates and $O(1)$ temporary
  ancilla qubits, which return to zero, besides the two flags.
  The tests make no input-oracle queries.
\end{lemma}
\begin{proof}
  For $i=1,2$, define the failure-marking unitary on $f_i$ and the
  original registers by
  \begin{equation*}
    F_i=I_{f_i}\otimes\Pi_0+X_{f_i}\otimes(I-\Pi_0),
  \end{equation*}
  Here $X_{f_i}$ is the Pauli $X$ on $f_i$, and the other flag is unchanged.
  Orthogonality of $\Pi_0$ and $I-\Pi_0$ gives $F_i^*=F_i$ and $F_i^2=I$.
  Set
  \begin{equation*}
    W=(I_f\otimes U_3)F_2(I_f\otimes U_2)F_1(I_f\otimes U_1).
  \end{equation*}
  For every input vector $u$ of the original registers, expanding the two
  orthogonal components at each test gives
  \begin{align*}
    W(\ket{00}_f\otimes u)
      &={}\ket{00}_f\otimes U_3\Pi_0U_2\Pi_0U_1u\\
      &\quad+\ket{01}_f\otimes U_3(I-\Pi_0)U_2\Pi_0U_1u\\
      &\quad+\ket{10}_f\otimes U_3\Pi_0U_2(I-\Pi_0)U_1u\\
      &\quad+\ket{11}_f\otimes U_3(I-\Pi_0)U_2(I-\Pi_0)U_1u.
  \end{align*}
  Selecting $\ket{00}_f$ proves~\eqref{eq:shared-block-product}.
  In particular, a component that fails either test cannot contribute to
  this block even if a later $U_i$ maps its workspace back into
  $\operatorname{ran}\Pi_0$.
  The flags are separate and are not uncomputed between stages.
  Every factor defining $W$ is unitary on all flag inputs, so $W^*$ is
  implemented by reversing the full circuit, including the tests.

  For a fixed pattern, flip its nonzero bits, toggle $f_i$ once, apply an
  all-zero-controlled $X$ to $f_i$, and restore the pattern bits.
  This toggles $f_i$ exactly on the complement of the selected pattern.
  The fixed-pattern control costs $O(b+1)$ gates and $O(1)$ temporary
  ancillae by \cref{core:prefix-selection}; those ancillae are uncomputed
  within the test before the workspace changes.
  There are two tests, proving the resource claim.
  For an empty pattern, $\Pi_0=I$ and the two toggles cancel.
\end{proof}

\begin{lemma}[Local difference block and Chebyshev amplification]\label{lem:diffamp}
Let $C_4$ bound the ratio of the fourth-order splitting's total absolute angle to $\alpha T$, and assume $M \mid J$, $J/M \ge 8p$, $\alpha T/M \le c$, and $(3e C_4\alpha T/p)^p \le \eta$.
\begin{enumerate}
  \item A one-qubit signed LCU conjugating $O$ by fine-qubit Hadamards and fixed-offset bit flips yields a single-query reflection $O_\Delta$ with zero-ancilla block $D_j \coloneqq (\overline{H}_j - H_{c,j})/(2\alpha)$.
  \item For the least odd $n \ge 32\alpha T$, denoting by $R_\Delta$ the zero-ancilla reflection for $O_\Delta$, the operator $(-1)^{(n-1)/2}(R_\Delta O_\Delta)^n$ has zero-ancilla block $g_n(D_j)$, where $g_n(x) = (-1)^{(n-1)/2}T_n(x) = \sin(n\arcsin x)$ obeys $|g_n(x) - nx| \le C n^3|x|^3$ for $|x| \le 1/2$ (zero error at $n = 1$), using $n = O(1+\alpha T)$ queries and $O(n(a + \log(J+1)))$ gates.
  \item Combining the amplified base block $P_c$ and $R'^\dagger(\bigoplus_j g_n(D_j))L'$ (\cref{fig:ham-reuse}) via a three-branch LCU ($c_\Delta \coloneqq 8\alpha T/(n\rho^{M-1}) < 1$) and \cref{lem:amp}(ii) yields coherent error relative to $U_f(T,0)$ at most
  \begin{equation}\label{eq:err}
    O\!\left(\eta + \frac{(\alpha T)^5}{M^4} + \left(\frac{\beta T^2}{M}\right)^2 + \frac{\alpha\beta T^3}{M^2} + \left(\frac{\beta T^2}{M}\right)^3\right)
  \end{equation}
  (when $\beta T^2/M \le \alpha T$ for $n > 1$), using $O(p + \alpha T + 1)$ queries, $O((p + \alpha T + 1)(a + \log(J+1)))$ gates, and $a + \log_2 J + O(1)$ ancilla qubits.
\end{enumerate}
\end{lemma}
\begin{proof}
For (i), prepare a branch qubit uniformly. On its first branch prepare the fine register uniformly by Hadamards; on its second branch prepare the fixed central offset by bit flips. Conjugate the physical reflection oracle by this controlled preparation, and multiply its second branch by $-1$. The signed oracle is a reflection, and conjugation preserves that property. Its zero block, including the branch, fine, and original block registers, is
\[
 \tfrac12\left(\frac{\overline H_j}{\alpha}-\frac{H_{c,j}}{\alpha}\right)=D_j.
\]
The preparation and its inverse cost $O(a+\log(J+1))$ known gates and use one physical query. The coarse index is preserved.

For (ii), the two-reflection invariant-plane calculation in \cref{prop:two-reflections} gives the zero block of $(R_\Delta O_\Delta)^n$ as $T_n(D_j)$. For odd $n$, multiplication by the known phase $(-1)^{(n-1)/2}$ turns this into $\sin(n\arcsin D_j)$. For $|x|\le1/2$,
\[
 |\sin(n\arcsin x)-nx|
 \le|\sin(n\arcsin x)-n\arcsin x|
       +n|\arcsin x-x|
 \le Cn^3|x|^3.
\]
Here $|\arcsin x|\le C|x|$, $|\arcsin x-x|\le C|x|^3$, and $|\sin y-y|\le|y|^3/6$ justify the bound. At $n=1$ the expression equals $x$ exactly. The least odd $n\ge32\alpha T$ has $n=O(1+\alpha T)$; if $n>1$, it also has $n/(\alpha T)\le96$. Each walk factor uses one difference reflection and one known zero-ancilla reflection, giving the stated resources.

  For (iii), let $L_c,R_c$ be the ideal prefix and suffix columns for $U_c$.
  Their norms are at most one, since the squared geometric weights sum to
  at most one.
  By \cref{lem:tap}, fourth-order splitting, and \cref{lem:amp}(ii), $P_c$
  approximates $U_c$ to $O(\eta+(\alpha T)^5/M^4)$, while the selected
  blocks $L',R'$ approximate $L_c/2,R_c/2$ to the same order.
  The ideal columns have the original block ancilla in $\ket{0^a}$;
  including this zero test in the selected output cannot increase the
  approximation error.

  We first implement the residual product on shared registers.
  Let $U_L,U_R$ be the unitary prefix/suffix circuits, with their
  constant-size local output coordinates mapped to zero by known basis
  permutations.
  Pad unused local registers with zeros so that these circuits and the
  difference-walk unitary $U_\Delta$ act on the same registers.
  The output selector $\Vout$ embeds the $M$ coarse labels by appending
  zeros in the fine register, the original $a$ block qubits, and all local
  auxiliary registers.
  Set $\Pi_0=(\Vout\Vout^*)\otimes I_S$; it preserves the coarse label $j$
  and the system.
  Writing $\ket0$ for the initial state of all registers except the system
  and the two new failure flags, the selected maps are
  \begin{align*}
    L'&=(\Vout^*\otimes I_S)U_L(\ket0\otimes I_S),\\
    R'&=(\Vout^*\otimes I_S)U_R(\ket0\otimes I_S),\\
    (\Vout^*\otimes I_S)U_\Delta(\Vout\otimes I_S)
      &=\bigoplus_j g_n(D_j).
  \end{align*}
  Apply \cref{lem:shared-workspace} with
  $(U_1,U_2,U_3)=(U_L,U_\Delta,U_R^\dagger)$.
  Its selected block, including the original input/output zero registers,
  is exactly
  \begin{align*}
    &(\bra0\otimes I_S)U_R^\dagger\Pi_0U_\Delta\Pi_0U_L
      (\ket0\otimes I_S)\\
    &\qquad=R'^\dagger\bigl((\Vout^*\otimes I_S)
      U_\Delta(\Vout\otimes I_S)\bigr)L'\\
    &\qquad=R'^\dagger\Bigl(\bigoplus_j g_n(D_j)\Bigr)L'.
  \end{align*}
  Thus the two intermediate projections are implemented by the two
  preserved flags, without measuring or resetting the shared workspace.
  The second test follows the complete difference walk, not its individual
  factors; inserting tests inside that walk would change its block.
  Each selected block is a contraction.
  In particular, the middle block has norm at most one, so
  \begin{align*}
    &\norm{R'^\dagger\Bigl(\bigoplus_j g_n(D_j)\Bigr)L'
      -\tfrac14 R_c^\dagger\Bigl(\bigoplus_j g_n(D_j)\Bigr)L_c}\\
    &\qquad\le\norm{R'-R_c/2}\norm{L'}
      +\tfrac12\norm{R_c}\norm{L'-L_c/2}.
  \end{align*}
  The prefix/suffix approximation error in this product therefore remains
  $O(\eta+(\alpha T)^5/M^4)$.

For $M\ge2$, $\rho^{M-1}\ge e^{-1/2}$; at $M=1$ the empty power is interpreted as one. The weights in $L_c,R_c$ have product $\rho^{M-1}/M$, independent of $j$. Substituting $D_j=(\overline H_j-H_{c,j})/(2\alpha)$ and $c_\Delta=8\alpha T/(n\rho^{M-1})$ therefore gives the exact normalization
\[
 \frac{c_\Delta}{4}R_c^\dagger\Bigl(\bigoplus_j nD_j\Bigr)L_c
 =h\sum_jU_c(T,t_j)(\overline H_j-H_{c,j})U_c(t_j,0).
\]
Also $\norm{D_j}\le\beta T/(2\alpha M)$. When $n>1$, the hypothesis makes this at most $1/2$, so the cubic estimate in (ii), $n/(\alpha T)\le96$, and $c_\Delta\le\sqrt e/4$ bound the amplified difference error by $O((\beta T^2/M)^3)$. When $n=1$ there is no Chebyshev error.

The three LCU weights $(1,c_\Delta,1-c_\Delta)$ are nonnegative and sum to two. The zero branch contributes the zero operator; the other branches contribute $P_c$ and $-ic_\Delta R'^\dagger(\bigoplus_jg_n(D_j))L'$. Thus the LCU block is one half of an approximation to the right side of \eqref{eq:correction}. Its error before the final amplification is bounded by the five terms in \eqref{eq:err}, using \cref{lem:duhamel} for the residual $E$. Cubic amplification converts this block approximation to coherent error with only a constant factor by \cref{lem:amp}(ii).

  In the residual LCU branch, use the full unitary from
  \cref{lem:shared-workspace}, including both failure flags.
  The base branch leaves those flags zero, and the zero branch contributes
  zero by flipping an additional flag qubit.
  The LCU zero-ancilla selector includes all these flags.
  The reflections in cubic amplification use the same selector, and each
  inverse call reverses the complete circuit, including both tests.

  The base and prefix/suffix circuits use $O(p)$ queries, and the
  difference walk uses $O(1+\alpha T)$.
  The two tests act on $a+\log_2(J/M)+O(1)$ workspace qubits, excluding the
  coarse index and system.
  They add $O(a+\log(J+1))$ gates and no input-oracle queries, using two
  failure flags and $O(1)$ temporary ancillae.
  Their gate cost is absorbed by the stated bound because
  $p+\alpha T+1\ge1$.
  The condition $J/M\ge8p$ permits the same fine register to hold the
  degree register during prefix/suffix synthesis and the sample register
  during the difference walk.
  On the component selected by the two zero flags, it is zero at each
  boundary; other components remain orthogonal to the selected flags.
  LCU and amplification change these costs only by constant factors.
  The original $a$ block qubits, $\log_2J$ index qubits, and constant-size
  local registers, failure flags, and temporary ancillae give the total
  $a+\log_2J+O(1)$ ancilla qubits.
\end{proof}

\begin{proof}[Proof of \cref{dyn:ham-windows}]
Write the interval count as $W=\Theta(\alpha T/\log((2+\alpha T)/\varepsilon))$, rounded to a power of two within a constant factor. The assumed long-time inequality, with sufficiently large $C$, ensures that one can choose this rounding with $W\ge8p_w$, where $p_w$ is the cutoff below. Also $W\le J$ because $J\ge\alpha T$.

On one interval the total angle in the symmetric fine-grid lifted product is $O(\alpha T/W)=O(\log((2+\alpha T)/\varepsilon))$. Apply \cref{lem:factorial} with tail tolerance a sufficiently small multiple of $\varepsilon/W$. It gives a power-of-two cutoff $p_w=O(\log((2+\alpha T)/\varepsilon))$, since $\log(W/\varepsilon)$ has the same order. The full-product version of \cref{lem:tap} and cubic amplification then give coherent polynomial-truncation error at most $\varepsilon/(8W)$. The symmetric fine-grid splitting error on the interval is at most $(\alpha T)^3/(16J^2W)\le\varepsilon/(16W)$. Their sum is less than $\varepsilon/(4W)$ relative to the corresponding interval of $U_f$.

During a fixed interval's circuit its high $\log_2W$ time bits are known and constant. Since $W\ge8p_w$, they have room for the degree register and its constant-size flags. Reversibly mapping each active degree value to that interval's fixed high address during a query, and restoring it afterward, is the same register reuse as in \cref{lem:tap}. Thus the circuit uses $a+\log_2J+O(1)$ qubits and $O(p_w(a+\log(J+1)))$ gates per interval.

The ideal interval evolutions preserve zero workspace, so \cref{lem:telescoping} sums the coherent errors to at most $\varepsilon/4$. Each amplified selected block $P_w$ is a reflection polynomial of degree $O(p_w)$ and has norm at most one. The product $P=P_{W-1}\cdots P_0$ consequently has degree $O(Wp_w)=O(\alpha T)$, and summing its block errors against the unitary interval products gives $\norm{P-U_f}\le\varepsilon/4$. Finally, the same identity $Wp_w=O(\alpha T)$ proves the claimed query and gate bounds.
\end{proof}

\begin{proof}[Proof of \cref{dyn:ham-coarse}]
Since $J$ and $8p$ are powers of two and $J>8p$, $M=J/(8p)$ is an integer power of two, at least two. The regime upper bound on $\alpha T$, together with \cref{lem:factorial}, gives $p=O((1+\log(1/\varepsilon))^2)$. To apply \cref{lem:diffamp}, we verify all its smallness conditions from \eqref{eq:grid}.

First $J\ge\beta T^2/\varepsilon$ gives $\beta T^2/M\le8p\varepsilon$. Second, $J\ge(\alpha T)^{3/2}/\sqrt\varepsilon$ and $\alpha T>\varepsilon^{1/8}$ give
\[
 \frac{\alpha T}{M}\le8p\sqrt{\frac\varepsilon{\alpha T}}
 \le8p\varepsilon^{7/16},\qquad
 \frac{\beta T^2}{M\alpha T}\le8p\varepsilon^{7/8}.
\]
Both tend uniformly to zero as $\varepsilon\to0$, because $p$ grows at most as a fixed power of its logarithm. They ensure the small-angle condition for fourth-order splitting and the difference-amplification hypothesis.

For the remaining error terms, the same inequalities give
\[
 \frac{(\alpha T)^5}{M^4}
 \le(8p)^4\frac{\varepsilon^2}{\alpha T}
 \le(8p)^4\varepsilon^{15/8},\qquad
 \frac{\alpha\beta T^3}{M^2}
 \le(8p)^2\varepsilon^{23/16}.
\]
The squared and cubed variation terms in \eqref{eq:err} are at most $(8p)^2\varepsilon^2$ and $(8p)^3\varepsilon^3$. Every displayed exponent exceeds one, so all four non-tail contributions are $o(\varepsilon)$ uniformly in the present regime. Fix $\varepsilon_0$ small enough that their sum, with the constants of \cref{lem:diffamp}, is at most $\varepsilon/4$. The cutoff choice makes $\eta\le c_0\varepsilon$; fix $c_0$ so that its contribution is also at most $\varepsilon/4$.

Thus \cref{lem:diffamp} gives coherent error at most $\varepsilon/2$ relative to $U_f$, with its query, gate, and space bounds. Its selected zero block is the polynomial $P_{\mathrm{corr}}$. The base, prefix/suffix, and Chebyshev blocks have total reflection degree $O(p+\alpha T+1)$, and a constant number of products in the LCU and cubic amplification preserve this degree order. This proves both assertions.
\end{proof}

\begin{algorithm}[htbp]
\caption{Space-efficient time-dependent Hamiltonian simulation (\cref{thm:hammain})}\label{alg:ham}
\begin{algorithmic}[1]
  \Require $\alpha, T > 0$, $\beta \ge 0$, $0 < \varepsilon \le 1/2$, and midpoint oracle $O$ on the grid \eqref{eq:grid}.
  \Ensure Coherent error at most $\varepsilon$ using $a + \log_2 J + O(1)$ ancilla qubits.
  \If{$\alpha T \le \varepsilon$} \Return $I$. \EndIf
  \State Fix the absolute constants from \cref{dyn:ham-windows,dyn:ham-coarse} and choose the least power of two $p \ge \max\{1, 3C_4\alpha T\}$ with $(3e C_4\alpha T/p)^p \le c_0\varepsilon$.
  \If{$\alpha T \ge C\log^2((2+\alpha T)/\varepsilon)$}
    \State Execute the time-interval fine-grid synthesis of \cref{dyn:ham-windows}.
  \ElsIf{$p \le p_0$}
    \State Execute fine-grid synthesis (\cref{lem:tap}) with a constant-size degree register.
  \ElsIf{$J \le 8p$}
    \State Execute the fine-grid second-order reflection product directly.
  \Else
    \State Set $M \gets J/(8p)$ and take the least odd $n \ge 32\alpha T$.
    \State Synthesize and amplify the coarse base block $P_c$, the prefix/suffix blocks $L', R'$, and the difference block $\bigoplus_j g_n(D_j)$ (\cref{fig:ham-reuse}).
    \State Combine via the three-branch LCU of \cref{lem:diffamp} and apply cubic amplification (\cref{lem:amp}(ii)).
  \EndIf
\end{algorithmic}
\end{algorithm}

% ==============================================================================
\section{Polynomial-Time Classical Preprocessing}\label{app:bits}
% ==============================================================================

Classical preprocessing for scalar QSP has been studied through Laurent
factorization, numerical optimization, and stable phase
factorization~\cite{Haa19,DMWL21,Yin22}.
The finite-bit guarantee of \cref{thm:bits} applies to all elementary gates generated by the synthesis while leaving the given oracle untouched. Establishing polynomial conditioning for the local completions and dyadic merges suffices by unitary error accumulation.

\begin{lemma}[Conditioning of the cubic completion]\label{dyn:cubic-conditioning}
The local completion in \cref{lem:cubic} and its three degree-reduction steps can be computed to matrix error $\delta$ using $O(\log(1/\delta))$ bits of working precision, with no arbitrarily small singular-value inversion.
\end{lemma}
\begin{proof}
The coefficients $A,D$ in \cref{lem:cubic} are obtained by a fixed number of arithmetic operations on bounded trigonometric values. Their nonnegative radicands may vanish at an endpoint, but $|\sqrt x-\sqrt y|\le\sqrt{|x-y|}$ for $x,y\ge0$ controls these square roots without dividing by their size. Thus all entries of the local polynomial unitary are computed with an error bounded by a constant times the square root of the arithmetic error.

In a right degree-reduction step, let $P$ project onto the kernel of the constant matrix and let $r$ be its top constant row. Since $rP=0$, the new top constant row after multiplying by $I-P+z^{-1}P$ is $r+r'P$, where $r'$ is the old degree-one row. These two summands are orthogonal: $r(r'P)^*=rPr'^*=0$. Its norm therefore does not decrease. Initially it is at least
\[
 |f_\theta(0)|=\cos\theta(1-\sin|\theta|)\ge\sqrt3/4.
\]
The determinant at each nonfinal step still vanishes at zero, so this nonzero row spans the rank-one constant row space and determines its kernel. For $r=(r_0,r_1)$, the normalized kernel vector is $(-r_1,r_0)^T/\norm r$; its only norm denominator is bounded below as above. Complete it to a unitary by choosing a coordinate pivot of magnitude at least $1/\sqrt2$. These normalizations are uniformly Lipschitz on the specified range.

There are only three reductions. Their fixed number of bounded operations and uniformly bounded inverses propagate the original square-root error by only a constant factor. Taking arithmetic error $O(\delta^2)$ therefore gives matrix error at most $\delta$, requiring $O(\log(1/\delta))$ bits. No inverse of a small singular value or of a vanishing radicand is used, including at zero angle.
\end{proof}

\begin{lemma}[Conditioning of equal-angle merges]\label{dyn:merge-conditioning}
For $b \in [0,1]$, set $s \coloneqq \sqrt{1-b^2}$ and $t \coloneqq \sqrt{1+b^2}$. Then
\[
  \begin{pmatrix} b^2 & -bs & -s \\ s & b & 0 \\ bs & -s^2 & b \end{pmatrix}
  = \left(1 \oplus \frac{1}{t}\begin{pmatrix} 1 & -b \\ b & 1 \end{pmatrix}\right)
    \begin{pmatrix} b^2 & -st & 0 \\ st & b^2 & 0 \\ 0 & 0 & 1 \end{pmatrix}
    \left(1 \oplus \frac{1}{t}\begin{pmatrix} b & 1 \\ -1 & b \end{pmatrix}\right).
\]
Consequently, a dyadic rotation sequence on at most $J$ blocks is specified to gate error $\delta$ using $O(\log((J+1)/\delta))$ working bits whenever its constant-size block basis changes are polynomially conditioned.
\end{lemma}
\begin{proof}
Multiply the right auxiliary factor into the middle rotation and then the left auxiliary factor. Using $s^2=1-b^2$ and $t^2=1+b^2$ gives the displayed matrix entry by entry. Both auxiliary matrices are orthogonal because their columns have squared norm $(1+b^2)/t^2=1$ and zero inner product. The middle matrix is also a rotation, since $b^4+s^2t^2=1$. All divisions are by $t\ge1$, so the factorization remains defined at $b=0$ and $b=1$; at the latter endpoint the auxiliary rotations cancel and the original product is the identity.

At level $\ell$ of equal-angle merging the surviving cosine is $b^{2^\ell}$. For real $x,y\in[0,1]$, factoring $x^n-y^n$ gives $|x^n-y^n|\le n|x-y|$. All powers through a tree of at most $J$ leaves therefore amplify cosine error by at most $J$. Computing $\sqrt{1-b^{2^{\ell+1}}}$ can introduce square-root sensitivity at one, but no division by that small quantity occurs in the displayed formula. The entries consequently have error at most a polynomial in $J$ times the square root of their input arithmetic error. The assumed polynomial conditioning of the constant-size block basis changes adds only another polynomial factor. Requiring this total to be at most $\delta$ needs $O(\log((J+1)/\delta))$ working bits, as asserted.
\end{proof}

\begin{table}[htbp]
\centering\small
\renewcommand{\arraystretch}{1.24}
\begin{tabularx}{\textwidth}{@{}>{\raggedright\arraybackslash}p{0.27\textwidth} >{\raggedright\arraybackslash}p{0.34\textwidth} >{\raggedright\arraybackslash}X@{}}
\toprule
\textbf{Classical subroutine} & \textbf{Denominator / lower bound} & \textbf{Error amplification from $\delta_{\mathrm{fp}}$} \\
\midrule
Cubic completion \& $3$ reductions (\cref{dyn:cubic-conditioning}) & Top row norm $\norm{r} \ge \sqrt{3}/4$ & $O(\delta_{\mathrm{fp}}^{1/2})$ (square roots, $O(1)$ ops) \\
Local rank-one CSD, with prefix output (\cref{lem:tap}) & $\sqrt{1-\beta^2} \ge \sqrt{1-\rho^2} = 1/\sqrt{M} \ge 1/\sqrt{J}$ & $O(\sqrt{J}\,\delta_{\mathrm{fp}}^{1/2})$ \\
Local rank-one CSD, direct circuit (\cref{lem:tap}) & $|\theta| = \Omega(\varepsilon/J) \Rightarrow \sqrt{1-\beta^2} = \Omega(\sqrt{\varepsilon/J})$ & $O(\sqrt{J/\varepsilon}\,\delta_{\mathrm{fp}}^{1/2})$ \\
Equal-angle dyadic merges (\cref{dyn:merge-conditioning}) & $t = \sqrt{1+b^2} \ge 1$, $|x^{2^\ell}-y^{2^\ell}| \le J|x-y|$ & $O(J\,\delta_{\mathrm{fp}}^{1/2})$ across $\log_2 M$ levels \\
Three-branch LCU weights (\cref{lem:diffamp}) & $\rho^{M-1} \ge e^{-1/2}$, $c_\Delta \le \sqrt{e}/4 < 0.42$ & $O(\delta_{\mathrm{fp}}^{1/2})$ ($1 - c_\Delta > 0.58$) \\
Pivoted Givens decomposition ($O(1)\times O(1)$) & Pivot magnitude $\ge \Omega(1)$ & $O(\delta_{\mathrm{fp}})$ \\
Chebyshev, Hadamard, XOR, flags & Exact discrete gates & $0$ \\
\bottomrule
\end{tabularx}
\caption{Conditioning and error-amplification summary for all classical subroutines in \cref{thm:bits}. Here $\delta_{\mathrm{fp}} = 2^{-b_{\mathrm{work}}}$ denotes the unit roundoff at working precision $b_{\mathrm{work}}$.}
\label{tab:conditioning}
\end{table}

\begin{proof}[Proof of \cref{thm:bits}]
Let $G = O((a + \log(J+1))(\alpha T + \log(1/\varepsilon) + 1))$ denote the total elementary gate count of \cref{alg:ham}. Reserve $\varepsilon/4$ of the total error for finite-bit elementary-gate rounding (the proof of \cref{thm:hammain} already leaves this $\varepsilon/4$ slack) and require each elementary gate to be specified to operator error at most $\delta_{\mathrm{gate}} \coloneqq \varepsilon/(4G)$. By unitary error accumulation (\cref{lem:telescoping}), this guarantees total coherent error at most $\varepsilon$.

\emph{Certified regime selection with boundary slack.}
To avoid instability near regime thresholds, every branch test in \cref{alg:ham} is evaluated with constant-factor overlap:
\begin{enumerate}
  \item \emph{Trivial-evolution threshold ($\alpha T \approx \varepsilon$).} Evaluate $\alpha T$ against $\frac{3}{4}\varepsilon$ to additive accuracy $\varepsilon/8$. If the rounded test reports $\alpha T \le \frac{3}{4}\varepsilon$, then truly $\alpha T \le \frac{7}{8}\varepsilon < \varepsilon$, so returning $I$ is certified valid. Otherwise $\alpha T > \frac{5}{8}\varepsilon$, which certifies the lower bound $|\theta| = \Omega(\alpha T/J) = \Omega(\varepsilon/J)$ for every nontrivial direct-circuit block.
  \item \emph{Time-interval vs.\ coarse-grid threshold.} Both \cref{dyn:ham-windows} and \cref{dyn:ham-coarse} remain valid across a constant-factor overlap $\alpha T \in [C\log^2((2+\alpha T)/\varepsilon),\ 2C\log^2((2+\alpha T)/\varepsilon)]$ (adjusting the absolute constants $c_0, \varepsilon_0$ once). Evaluating the threshold comparison to relative error $1/4$ guarantees that the selected branch lies strictly inside its valid regime.
  \item \emph{Integer cutoffs ($p \le p_0$, $J \le 8p$).} Compute $p$ as the smallest power of two for which a certified upper-rounded evaluation of $(3e C_4\alpha T/p)^p$ is at most $c_0\varepsilon$; all subsequent comparisons $p \le p_0$ and $J \le 8p$ are exact integer tests.
\end{enumerate}

\emph{Error propagation.}
As summarized in \cref{tab:conditioning}, every classical subroutine is a fixed-depth composition of arithmetic operations and square roots whose denominators are bounded below by $1/\poly(J, 1/\varepsilon)$:
\begin{itemize}
  \item By \cref{dyn:cubic-conditioning}, the cubic completion and its three degree-reduction steps have uniform lower bound $\norm{r} \ge \sqrt{3}/4$.
  \item In the local rank-one cosine--sine decomposition of \cref{lem:tap}, a block with a prefix output satisfies $\sqrt{1-\beta^2} \ge \sqrt{1-\rho^2} = 1/\sqrt{M} \ge 1/\sqrt{J}$, while a nontrivial direct-circuit block has angle $|\theta| = \Omega(\varepsilon/J)$ and $1 - |f_\theta(0)|^2 \ge \sin|\theta| = \Omega(\varepsilon/J)$.
  \item By \cref{dyn:merge-conditioning}, all denominators in the equal-angle dyadic merges satisfy $t \ge 1$ and the power sensitivity is at most $J$.
  \item In the three-branch LCU of \cref{lem:diffamp}, $\rho^{M-1} \ge e^{-1/2}$ and $n \ge 32\alpha T$ imply $c_\Delta = 8\alpha T/(n\rho^{M-1}) \le \sqrt{e}/4 < 0.42$, keeping $\sqrt{1 - c_\Delta} > 0.76$ uniformly bounded away from zero.
  \item Constant-size unitaries ($O(1)\times O(1)$) decompose into elementary gates via pivoted Givens elimination with $O(1)$ condition number, while Chebyshev layers, Hadamards, XOR reindexing, and Boolean flags are exact.
\end{itemize}
Combining all factors in \cref{tab:conditioning}, each elementary gate's parameter error is bounded by $\poly(J, a, 1/\varepsilon, \alpha T + \log(1/\varepsilon) + 1)\,\delta_{\mathrm{fp}}^{1/2}$. Setting this below $\delta_{\mathrm{gate}} = \varepsilon/(4G)$ requires working precision
\[
  b_{\mathrm{work}} = O\!\left(\log\frac{(J+1)(a+1)(\alpha T + \log(1/\varepsilon) + 1)}{\varepsilon}\right)
\]
bits. The values $b^{2^\ell}$ needed by the merge tree can be generated by repeated squaring in $O(\log(J+1))$ arithmetic operations; trigonometric functions, square roots, and rotation angles are evaluated with certified intervals to the same precision. These computations take time polynomial in their bit precision and input bit length. Regime comparisons use the stated overlap, so an interval that straddles a cutoff can be resolved by choosing a valid overlapping branch rather than testing equality of exact real numbers. The selected power-of-two grid has $J$ polynomially bounded by $1+\alpha T+\beta T^2/\varepsilon+(\alpha T)^{3/2}/\sqrt\varepsilon$, and $\log(\log(1/\varepsilon)+1)=O(\log(1/\varepsilon))$. Substitution in the displayed precision bound gives exactly the order stated in \cref{thm:bits}. Each gate specification is thus computable in polynomial time, and producing all $G$ specifications takes time polynomial in input bit length, $G$, and working precision.
\end{proof}

% ==============================================================================
\section{Conditional and Supplementary Hard-Cutoff Constructions}\label{app:supplementary}
% ==============================================================================

For completeness, we record supplementary hard-cutoff constructions not used in our main results: maximum-index profile invariance, a block-sequential synthesis outline for \cref{thm:defect}, and a conditional shifted-Cauchy gate bound for equal-angle products.

Given positive weights $w_1,\ldots,w_K$ and $w_S = \prod_{j\in S} w_j$, an ordered polynomial column has \emph{maximum-index profiles} if the coefficient of $y_S = \prod_{j\in S}^{\leftarrow}(-ix_j)$ is $v_{k,j} w_S$ whenever $|S| = k \ge 1$ and $\max S = j$ (plus $v_\varnothing$).

\begin{lemma}[Maximum-index profile invariance]\label{lem:profiles}
For a degree-$r$, ancilla-dimension-$m$ formal polynomial isometry with maximum-index profiles $\{v_{k,j}\}$ and degree-$r$ leading-letter subspaces $\mathcal{V}_i$: (i) $\mathcal{V}_i = \spanof\{v_{r,i}\}$; (ii) $\mathcal{V}_i \perp v_{k,j}$ for all $j > i$; (iii) for $k < r$, the projection of $v_{k,j}$ onto $\mathcal{V}_i$ is independent of feasible $j < i$; and (iv) degree reduction (\cref{thm:factor}) preserves maximum-index profiles and computes each layer in $O(m K^2 r)$ exact scalar operations.
\end{lemma}
\begin{proof}
For (i), all degree-$r$ words with maximum index $i$ have coefficient proportional to $v_{r,i}$, and their positive weight products are nonzero. Thus their ranges span exactly $\spanof\{v_{r,i}\}$. If $v_{r,i}=0$, this subspace is zero and all projection claims for that index hold automatically.

For (ii), take a descending leading word $a$ of length $r$ with maximum $i$, and a descending word $b$ of maximum $j>i$. In the reduced word $a^*b$, the split $(a,b)$ is the only possible contributing pair of descending words of lengths at most $r$. Moving the split through the larger central letter would require more than $r$ letters on the leading side; moving it the other way violates descending order. A nonempty common cancelled prefix also exceeds the leading length. Its coefficient in $\Psi^*\Psi=I$ is therefore the nonzero scalar weight product times $\langle v_{r,i},v_{k,j}\rangle$, which must vanish. This proves the claimed orthogonality.

For (iii), take $|a|=k<r$, $\max a<i$, and write a descending leading word $b=y_ib'$ with $|b|=r$. Compare the coefficient of $a^*b$. The allowable splits are $(a,b)$, $(y_ia,b')$, and $(y_\ell y_ia,y_\ell b')$ for $\ell>i$ when $k+2\le r$. There are no longer common prefixes, since their second word would exceed length $r$, and other split positions violate descending order. The first contribution has sign $+1$. The other two have sign $-1$, since $y_i^*=-y_i$ and $y_\ell^*y_\ell=I$. Dividing the coefficient identity by the positive product $w_aw_b$ gives
\[
 \langle v_{k,\max a},v_{r,i}\rangle
 -\langle v_{k+1,i},v_{r-1,\max b'}\rangle
 -\mathbf1_{k+2\le r}\sum_{\ell>i}w_\ell^2
                   \langle v_{k+2,\ell},v_{r,\ell}\rangle=0.
\]
When $a$ or $b'$ is empty, its coefficient vector in this expression means $v_\varnothing$, so no maximum of an empty set is taken. Fix $b$; the last two terms are independent of the feasible choice of $\max a<i$. Hence the projection of $v_{k,\max a}$ onto the line $\mathcal V_i$ is independent of that choice, proving (iii).

For (iv), multiplication by a degree-reducing layer either leaves a coefficient unchanged, prepends a letter, or cancels its first letter. Part (ii) forbids prepending a smaller letter than the current maximum; part (iii) makes the projected coefficient of a prepended larger letter depend only on its new length and maximum. Cancellation has the same profile property, because its original maximum is precisely the cancelled letter. Thus every updated coefficient still depends only on length and maximum after its scalar weight product is removed. The layer's coupling acts on the one-dimensional subspaces in (i), so it is computed from their profile vectors and the inner products just described. There are $O(Kr)$ profiles and at most $K$ leading lines, with $O(m)$ scalar operations per projection or inner product. Updating them and the scalar coupling angles therefore takes $O(mK^2r)$ exact scalar operations per layer. Zero lines are omitted throughout.
\end{proof}

\begin{remark}[Block-sequential synthesis outline]\label{prop:staircase}
For $1 \le p \le K+1$, the completion of \cref{thm:defect} has ancilla dimension $O(Kp)$ and uses at most $2(p-1)$ queries. A block-sequential organization allocating one shared state and, per occurrence $i$, a constant-dimensional subspace for $R_i Y_i$ plus states for $Z_{i,1},\ldots,Z_{i,p-1}$ aims to align each leading line inside a $5$-dimensional local subspace via a descending rotation sequence and \cref{lem:dyadic-merge}, targeting $O(Kp)$ scalar operations, $O(Kp)$ elementary gates, and $O(\log(Kp+1))$ ancilla qubits. Establishing these bounds rigorously requires explicit update recurrences preserving the constant-dimensional shared subspace in $O(1)$ amortized operations per occurrence and degree, together with an $O(K)$-gate implementation of each indexed rotation sequence (which does not follow from \cref{lem:profiles} alone). We therefore record the $O(Kp)$ gate count as a synthesis target rather than an unconditional theorem.
\end{remark}

\begin{theorem}[Conditional shifted-Cauchy synthesis]\label{thm:shifted}
For $K$ equal tangent weights $w = \tan\theta > 0$ and $P_d \coloneqq (1+w^2)^{-K/2}\sum_{k=0}^d Q_k$ ($1 \le d < K$), suppose $d+1 \ge 2Kw$ and $4\sqrt{d+1}(eKw/(d+1))^{d+1} \le 2 - \sqrt{2}$. Consider the moment construction for $d\mu(t) = \frac{R\,dt}{\pi((t-1)^2 + R^2)}$ ($R = 1/(Kw)$), and assume:
\begin{enumerate}
  \item Its degree-$K$ moment isometry has ancilla dimension $K+1$ and the selector for $P_d$ has norm at most $\sqrt{2} + 4\sqrt{d+1}(eKw/(d+1))^{d+1}$.
  \item After target-output-preserving degree reduction, its ancilla basis changes and endpoint preparations are $O(d+1)$ shared-state rotation sequences whose level rotation angles decompose into $O(d+1)$ sparse binary prefix partitions (\cref{lem:sharedphase}), with rotation entries analytic and $e^{O(d+1)}$-bounded on $|z - j_0| \le 8M$.
\end{enumerate}
Then $P_d$ admits a $(\lambda, d, K+1)$-isometric completion ($\lambda \le 2$) synthesized to coherent gate error $\delta \in (0,1/2]$ using at most $2d$ queries, $\lceil\log_2 K\rceil + O(1)$ ancilla qubits, and
\begin{equation}\label{eq:shiftedgate}
  O\!\left(d^2\log^2(K+1)\left[d + \log(K+1) + \log\frac{d\log(K+1)}{\delta}\right]\right)
\end{equation}
additional elementary gates.
\end{theorem}
\begin{proof}
Let $e$ be the selector supplied by assumption (i), and set $\lambda=\norm e$. The selected polynomial $P_d$ is nonzero, so $\lambda>0$. The assumed tail inequality and selector estimate give
\[
 \lambda\le\sqrt2+4\sqrt{d+1}(eKw/(d+1))^{d+1}\le2.
\]
Normalize the selector to $e/\lambda$. It is a unit vector selecting $P_d/\lambda$. Since $\deg P_d\le d$, \cref{obs:completion-degree} reduces the moment isometry from degree $K$ to at most $d$ while keeping this selector and its $K+1$ coordinates. \Cref{thm:factor} therefore uses at most $2d$ queries. The structured register organization in assumption (ii) uses one occurrence register and a constant number of work qubits, giving the stated physical space.

It remains to bound the known gates under assumption (ii). Put $D=O(d+1)$ for the growth exponent and partition count in that assumption. A function bounded by $e^{O(D)}$ on the radius-$8M$ complex disk has a Taylor remainder at most $e^{O(D)}$ times a geometrically decreasing factor on the corresponding real interval. Thus approximation error $\xi$ requires degree $O(D+\log(1/\xi))$. The cutoff-and-rescaling construction in \cref{lem:sharedphase} has the same degree order; the larger analytic bound only adds $O(D)$ to its required cutoff degree.

For an $m$-bit level register, applying that construction on the $O(D+1)$ sparse partitions costs
\[
 O\bigl((D+1)(m+1)[D+m+\log(1/\xi)+1]\bigr)
\]
gates, including the prefix-to-suffix permutation and the shared signal phases. There are $O((d+1)\log(K+1))$ such multiplexors across all sequences and merge levels. Choose $\xi$ to be a sufficiently small constant multiple of $\delta/((d+1)\log(K+1))$ for their coherent errors; where a block approximation is used, take its tolerance proportional to $\xi^2$, which only doubles the logarithm in this cost. \Cref{lem:telescoping} then bounds their total coherent error by $\delta$. Substitute $m=O(\log(K+1))$, $D=O(d+1)$, and $d\ge1$ to obtain \eqref{eq:shiftedgate}.
\end{proof}

\begin{remark}[Status of the shifted-Cauchy assumptions]\label{dyn:shifted-status}
Establishing assumptions (i)--(ii) unconditionally for this shifted-Cauchy family requires separate upper- and lower-half-plane Hardy estimates near the real axis, explicit recurrences for all auxiliary Jacobi profiles, and uniform pole separation beyond a rational-degree bound alone. \Cref{thm:shifted} is therefore recorded as a conditional implication.
\end{remark}

\begin{corollary}[Conditional interval-splitting space--gate trade-off]\label{cor:windowed-shifted}
For $K$ equal-angle rotations ($0 < \theta \le \pi/6$) whose time intervals satisfy the assumptions of \cref{thm:shifted}, for $0 < \varepsilon \le 1/2$ and $K\theta > \varepsilon$, interval splitting and cubic amplification achieve coherent error $\varepsilon$ using $O\!\bigl(K\theta + \frac{\log(1/\varepsilon)}{\log(e+\log(1/\varepsilon)/(K\theta))}\bigr)$ queries, $\lceil\log_2 K\rceil + O(1)$ ancilla qubits, and $O\!\bigl(\bigl[K\theta + \frac{\log(1/\varepsilon)}{\log(e+\log(1/\varepsilon)/(K\theta))}\bigr]\log^4\frac{K+1}{\varepsilon}\bigr)$ additional gates (the identity suffices if $K\theta \le \varepsilon$).
\end{corollary}
\begin{proof}
If $K\theta\le\varepsilon$, the identity has error at most $K\theta$ by summing the individual rotation errors. Otherwise split the ordered list into consecutive intervals. When $K\theta$ exceeds a sufficiently large constant multiple of $\log((K+1)/\varepsilon)$, take $W=\Theta(K\theta/\log((K+1)/\varepsilon))$ intervals, with total angle of that logarithmic order on each. In the remaining regime use a single interval. Rounding interval endpoints changes their angle sums by at most $\theta\le\pi/6$.

On each interval choose a hard cutoff degree $d$ whose tail is at most $\varepsilon/(CW)$ for a sufficiently large absolute $C$. The absolute coefficient bound for the ordered expansion is at most $\bigl(e\sum_{\text{interval}}\tan\theta/(d+1)\bigr)^{d+1}$, since $(d+1)!\ge((d+1)/e)^{d+1}$; the sum runs over its factors. Since $\tan\theta=\Theta(\theta)$ in the stated range, \cref{lem:factorial} gives $d=O(\log((K+1)/\varepsilon))$ in every interval. In the single-interval case it gives the sharper order in the theorem's query expression. By hypothesis, the selected intervals meet the assumptions of \cref{thm:shifted}; if a cutoff reaches the interval length, the exact direct sequence may be used instead.

The conditional completion has subnormalization $\lambda\le2$. Multiply its selected block by $\lambda/2$ using a known constant-size rotation, obtaining a block $P_d/2$. Cubic amplification by \cref{lem:amp}(ii) turns the tail error into at most four times that error coherently. Allocate at most $\varepsilon/(2W)$ to this approximation and $\varepsilon/(2W)$ to its gate synthesis. The same ancilla register is reused across intervals, and the ideal interval evolutions preserve zero ancillae. Therefore \cref{lem:telescoping} gives total coherent error at most $\varepsilon$ in $\lceil\log_2K\rceil+O(1)$ qubits.

In the multiple-interval regime, $\sum d=O(W\log((K+1)/\varepsilon))=O(K\theta)$. In the single-interval regime, factorial inversion gives
\[
 \sum d=O\!\left(K\theta+
 \frac{\log(1/\varepsilon)}{\log(e+\log(1/\varepsilon)/(K\theta))}\right).
\]
These prove the query bound after the constant-factor amplification. In \eqref{eq:shiftedgate}, use $d=O(\log((K+1)/\varepsilon))$ and gate error $\delta=\Theta(\varepsilon/W)$. One factor of $d$ and all logarithms beyond the remaining linear factor are then bounded by $O(\log^4((K+1)/\varepsilon))$. Summing the resulting $O(d\log^4((K+1)/\varepsilon))$ cost over intervals gives the asserted gate bound.
\end{proof}

% ==============================================================================
\section{Reflection-Domain versus Complex-Contraction Separations}\label{sec:normseparation}
% ==============================================================================

For a holomorphic noncommutative polynomial representative $B$ (evaluated without imposing $x_i^2 = 1$), let $\norm{B}_{\ctrnorm}$ be its supremum over finite-dimensional tuples of complex matrix contractions $\norm{A_i} \le 1$.

\begin{proposition}[Multiaffine norm separation]\label{prop:normsep}
If $B$ is a scalar-coefficient multiaffine polynomial of degree $d$ in $K \ge 2$ variables satisfying $\norm{B - P_K\cdots P_1}_{\refnorm} \le \varepsilon \le 1/8$ ($P_j = (I + x_j)/2$), then $\norm{B}_{\ctrnorm} = \Omega(K/d)$. In particular, degree-$O(\sqrt{K})$ multiaffine projector approximants have complex-contraction norm $\Omega(\sqrt{K})$.
\end{proposition}
\begin{proof}
Set $b(t)=B(t,\ldots,t)$. For each $t\in[-1,1]$, choose independent signs with mean $t$. Every monomial of a multiaffine polynomial uses each variable at most once, so its expected value equals its value with all variables set to $t$. Taking expectations in the assumed reflection-domain approximation therefore gives
\[
 \left|b(t)-\left(\frac{1+t}{2}\right)^K\right|\le\varepsilon.
\]
At $t=1$ the target is one, while at $t=1-2/K$ it is $(1-1/K)^K\le e^{-1}$. Hence the two values of $b$ differ in modulus by at least $1-e^{-1}-2\varepsilon$, a positive absolute constant for $\varepsilon\le1/8$. Integrating $b'$ along this interval of length $2/K$ gives $\sup_{[-1,1]}|b'|=\Omega(K)$. This argument also shows that a constant $b$, and thus $d=0$, cannot satisfy the hypothesis.

The complex Bernstein inequality for a polynomial of degree at most $d$ gives
\[
 \sup_{|z|\le1}|b'(z)|\le d\sup_{|z|\le1}|b(z)|.
\]
Every scalar tuple $(z,\ldots,z)$ with $|z|\le1$ is an allowed contraction tuple, so $\sup_{|z|\le1}|b(z)|\le\norm B_{\ctrnorm}$. Combining these inequalities yields $\norm B_{\ctrnorm}=\Omega(K/d)$ and its stated specialization.
\end{proof}

\begin{proposition}[Exponential norm separation for reduced Kraus and drift polynomials]\label{prop:expnormsep}
For the reduced weighted-degree truncated Kraus column $P_{<p}$ of \cref{lem:kraus-tail} ($h = T/K$):
\begin{enumerate}
  \item For pure dissipation $L_j = \sqrt{\gamma}(x_j + y_j)/2$ ($\alpha = \gamma$), whenever $p \ge 8\gamma T$ and $K$ is sufficiently large, $\norm{P_{<p}}_{\refnorm} \le 1 + \eta_p \le 3$ whereas $\norm{P_{<p}}_{\ctrnorm} = \Omega(e^{\gamma T/2})$, giving $\norm{P_{<p}}_{\ctrnorm}/\norm{P_{<p}}_{\refnorm} = \Omega(e^{\gamma T/2})$.
  \item For pure Hamiltonian drift $H_j = \alpha x_j$, whenever $p \ge 8\alpha T$ and $K$ is sufficiently large, $\norm{P_{<p}}_{\refnorm} \le 1 + \eta_p \le 3$ whereas $\norm{P_{<p}}_{\ctrnorm} = \Omega(e^{\alpha T})$, giving $\norm{P_{<p}}_{\ctrnorm}/\norm{P_{<p}}_{\refnorm} = \Omega(e^{\alpha T})$ (and even at $x_j = I$, $\norm{F(e^{i\pi/4})} \to e^{\alpha T}$).
\end{enumerate}
\end{proposition}
\begin{proof}
In both parts, \cref{lem:kraus-tail} gives $\norm{F(1)}_{\refnorm}\le1$ and $\norm{P_{<p}-F(1)}_{\refnorm}\le\eta_p$. The condition $p\ge8\alpha T$ implies $\eta_p\le2(e/4)^{p/2}\le2$. Hence $\norm{P_{<p}}_{\refnorm}\le3$.

For dissipation, reducing $L_j^*L_j$ using $x_j^2=y_j^2=1$ gives $\gamma(2+x_jy_j+y_jx_j)/4$. Substitute the scalar contractions $x_j=y_j=i$ into this reduced representative. Its drift term becomes zero, while its jump term is $i\sqrt\gamma$. A history with $k$ jumps therefore has squared modulus $(h\gamma)^k/(1+h^2\gamma^2/4)^K$, and distinct histories are orthogonal environment entries. A jump has weighted degree one, so truncation retains exactly the histories with $k<p$. It follows that
\[
 \norm{P_{<p}(i,\ldots,i)}^2
 =\frac{\sum_{k=0}^{\min\{p-1,K\}}\binom Kk(h\gamma)^k}
 {(1+h^2\gamma^2/4)^K}
 \longrightarrow\sum_{k=0}^{p-1}\frac{(\gamma T)^k}{k!}
\]
as $K\to\infty$ with $T,\gamma,p$ fixed. The last sum is $e^{\gamma T}$ times the probability that a Poisson variable of mean $\gamma T$ is less than $p$. Markov's inequality bounds the omitted probability by $\gamma T/p\le1/8$. Thus the limit is at least $7e^{\gamma T}/8$, and for sufficiently large finite $K$ it is at least a fixed positive multiple of $e^{\gamma T}$. Taking square roots proves the first contraction-norm lower bound.

For pure drift, the same substitution $x_j=i$ turns each no-jump factor into $(1+h\alpha)/\sqrt{1+h^2\alpha^2}$. A drift has weighted degree two, so the truncated numerator retains powers $k$ with $2k<p$. Consequently its value tends to
\[
 \sum_{k=0}^{\lfloor(p-1)/2\rfloor}\frac{(\alpha T)^k}{k!}.
\]
The first omitted index is $\lceil p/2\rceil\ge4\alpha T$, so the same Poisson argument bounds the omitted fraction by $1/4$. The limit is at least $3e^{\alpha T}/4$, proving the second lower bound for large finite $K$. This argument includes small $\alpha T$, without an extra condition such as $\alpha T\ge1/2$. Finally, at the reflection tuple $x_j=I$ and $z=e^{i\pi/4}$, one has $-iz^2=1$, so the untruncated drift product has norm $(1+h\alpha)^K/(1+h^2\alpha^2)^{K/2}\to e^{\alpha T}$ as stated. Dividing the two contraction-norm bounds by the reflection-norm upper bound $3$ proves both ratios.
\end{proof}

\begin{remark}[Circuit-induced contractive extensions]\label{rem:ctr-extension}
Replacing every controlled reflection in a quantum circuit by a controlled
contraction always yields a contractive holomorphic extension of its selected
block (possibly containing repeated letters and differing from the reduced
representative). Thus \cref{prop:normsep,prop:expnormsep} show that reduced
reflection-domain approximants cannot be transferred directly onto a contraction
domain, without implying a query separation from multivariate QSP or
Schur--Agler synthesis~\cite{Low26,SWY+26}.
\end{remark}

\end{document}